\documentclass[
reprint,
amsmath,
amssymb,
aps,
prx,
longbibliography,
nofootinbib,
superscriptaddress,
floatfix
]{revtex4-2}

\usepackage{graphicx}
\usepackage{bm}
\usepackage{mathtools}
\usepackage{amsthm}
\usepackage{booktabs}
\usepackage{multirow}
\usepackage{xcolor}
\usepackage{hyperref}
\usepackage{cleveref}
\usepackage{tikz}
\usepackage{tikz-cd}
\usepackage{enumitem}
\usepackage{microtype}
\usepackage{url}
\usepackage{physics}

\ifdefined\DeclareUnicodeCharacter
  \DeclareUnicodeCharacter{2010}{-}
  \DeclareUnicodeCharacter{03C3}{\ensuremath{\sigma}}
\else
  \usepackage{newunicodechar}
  \newunicodechar{‐}{-}
  \newunicodechar{σ}{\ensuremath{\sigma}}
\fi

\ExplSyntaxOn
\ProvideDocumentCommand \bibnamefont { m } { #1 }
\RenewDocumentCommand \bibnamefont { m }
 {
  \group_begin:
  \tl_set:Nn \l_tmpa_tl { #1 }
  \tl_replace_all:Nnn \l_tmpa_tl { ı́ } { \'{\i} }
  \tl_use:N \l_tmpa_tl
  \group_end:
 }

\cs_new_eq:NN \fspt_bibitem_open: \BibitemOpen
\cs_set_protected:Npn \BibitemOpen #1 \BibitemShut
 {
  \fspt_bibitem_open:
  \tl_set:Nn \l_tmpa_tl {#1}
  \regex_replace_once:nnN
   { \s \( \c{bibinfo} \{year\} [^)]* \) ( , . \c{Eprint} \{ https://arxiv\.org/ ) }
   { \1 } \l_tmpa_tl
  \tl_use:N \l_tmpa_tl
  \BibitemShut
 }
\ExplSyntaxOff

\def\Bar{\overline}

\usetikzlibrary{arrows.meta,positioning,calc,decorations.pathmorphing,shapes.geometric,decorations.markings}

\definecolor{fInk}{RGB}{24,24,26}
\definecolor{fGold}{RGB}{166,132,74}
\definecolor{fGoldLight}{RGB}{214,192,150}
\definecolor{fGray}{RGB}{122,120,116}
\definecolor{fIvory}{RGB}{243,237,226}
\definecolor{fBordeaux}{RGB}{122,30,44}
\definecolor{fSlate}{RGB}{46,64,82}
\pgfdeclareradialshading{goldball}{\pgfqpoint{-10bp}{10bp}}{color(0bp)=(white); color(9bp)=(white); color(18bp)=(fGoldLight!55!white); color(25bp)=(fGoldLight); color(50bp)=(fGold)}
\tikzset{
  edge arrow/.style={postaction={decorate},decoration={markings,mark=at position 0.58 with {\arrow{Stealth[length=4pt]}}}},
  edge arrow late/.style={postaction={decorate},decoration={markings,mark=at position 0.75 with {\arrow{Stealth[length=4pt]}}}},
  bdry/.style={draw=fGold,line width=0.8pt,postaction={decorate},decoration={markings,
    mark=at position 0.125 with {\arrow{Stealth[length=5pt,width=4.5pt]}},
    mark=at position 0.625 with {\arrow{Stealth[length=5pt,width=4.5pt]}}}},
  pair/.style={fBordeaux,line width=0.7pt,postaction={decorate},
    decoration={markings,mark=at position 0.6 with {\arrow{Stealth[length=4.2pt,width=3.4pt]}}}},
  pair flip/.style={fSlate,line width=0.85pt,postaction={decorate},
    decoration={markings,mark=at position 0.6 with {\arrow{Stealth[length=5pt,width=4.2pt]}}}},
  ref flip/.style={fSlate,line width=0.8pt,dash pattern=on 2.4pt off 1.3pt,postaction={decorate},
    decoration={markings,mark=at position 0.6 with {\arrow{Stealth[length=5pt,width=4.2pt]}}}},
  ref bond/.style={fBordeaux!80,line width=0.5pt,dash pattern=on 2.2pt off 1.4pt,postaction={decorate},
    decoration={markings,mark=at position 0.6 with {\arrow{Stealth[length=3.8pt,width=3.1pt]}}}},
}

\hypersetup{
colorlinks=true,
linkcolor=magenta,
citecolor=blue,
filecolor=magenta,
urlcolor=magenta,
bookmarksopen=true,
bookmarksnumbered=true,
pdfstartview=FitH
}

\newcommand{\Z}{\mathbb Z}
\newcommand{\Ztwo}{\mathbb Z_2}
\newcommand{\Uone}{\mathrm U(1)}
\newcommand{\RZ}{\mathbb R/\mathbb Z}

\newcommand{\cupp}{\mathbin{\smile}}
\newcommand{\cupone}{\cupp_1}
\newcommand{\cuptwo}{\cupp_2}
\newcommand{\cupthree}{\cupp_3}
\newcommand{\Sq}{\mathrm{Sq}}

\newcommand{\Spin}{\mathrm{Spin}}

\newcommand{\MSO}{M\mathrm{SO}}

\newcommand{\Hom}{\operatorname{Hom}}
\newcommand{\Ker}{\operatorname{Ker}}
\newcommand{\pt}{\mathrm{pt}}

\newcommand{\half}{\tfrac12}

\newtheorem{theorem}{Theorem}

\newtheorem{lemma}{Lemma}

\begin{document}

\title{Higher-Form Fermionic Symmetry-Protected Topological Phases:\\ Lattice Models, Complete Classification, and Stacking Rules}

\author{Weizhen Jia}
\thanks{These authors contributed equally to this work.}
\affiliation{Department of Physics, The Chinese University of Hong Kong, Shatin, New Territories, Hong Kong, China}
\author{Xing-Yu Ren}
\thanks{These authors contributed equally to this work.}
\affiliation{Department of Physics, The Chinese University of Hong Kong, Shatin, New Territories, Hong Kong, China}
\author{Hao-Ran Zhang}
\thanks{These authors contributed equally to this work.}
\affiliation{State Key Laboratory of Low-Dimensional Quantum Physics, Department of Physics, Tsinghua University, Beijing 100084, China}
\author{Shuo Yang}
\affiliation{State Key Laboratory of Low-Dimensional Quantum Physics, Department of Physics, Tsinghua University, Beijing 100084, China}
\affiliation{Frontier Science Center for Quantum Information, Beijing, China}
\affiliation{Hefei National Laboratory, Hefei 230088, China}
\author{Qing-Rui Wang}
\email{wangqr@mail.tsinghua.edu.cn}
\affiliation{Yau Mathematical Sciences Center, Tsinghua University, Beijing 100084, China}
\author{Zheng-Cheng Gu}
\email{zcgu@phy.cuhk.edu.hk}
\affiliation{Department of Physics, The Chinese University of Hong Kong, Shatin, New Territories, Hong Kong, China}

\begin{abstract}
In recent years, higher-form symmetry has become an important and intriguing subject in both condensed matter and high energy physics. We construct lattice models of interacting fermionic symmetry-protected topological phases with higher-form symmetry within the framework of fermionic symmetric local unitary transformations and classify their symmetry-dependent topological responses. We show that untwisted finite Abelian pure $k$-form symmetry supports no intrinsically fermionic phase through $k+4$ spacetime dimensions. For finite symmetry, the only intrinsically fermionic phases through $4+1$ dimensions occur for twisted 1-form symmetry in $3+1$ dimensions, where symmetry defects couple to fermion parity. Every nonzero twist supports a Majorana-chain decoration, and we determine precisely which twists also permit an independent complex-fermion decoration. We obtain the full stacking groups, including the nontrivial extensions between fermionic and bosonic layers. The obstruction equations, trivialization relations, and stacking formulas for 0-form FSPT phases carry over to cochains on the higher-form classifying spaces. For twisted $\Z_2$ 1-form symmetry in $3+1$D, we construct a commuting-projector parent Hamiltonian for the Majorana root state that generates the $\Z_{16}$ stacking group. Two copies of this state are equivalent to the complex-fermion root state, four copies to a bosonic root state, and sixteen copies to the trivial phase. Finally, for discrete $\Z$ 1-form symmetry in $4+1$ dimensions, the cochain equations admit an additional integer layer obtained by decorating symmetry defects with $p+ip$ superconductors.
\end{abstract}

\maketitle

\tableofcontents

\section{Introduction}
\label{sec:introduction}
\subsection{Overview}

Symmetry-protected topological (SPT) phases are gapped phases without intrinsic topological order. As long as the symmetry is preserved, they cannot be continuously deformed into a trivial state without closing the bulk gap~\cite{gu2009tensor,chen2010local,chen2010classification,pollmann2009symmetry,schuch2010classifying}. This distinction can be detected through quantized responses and anomalous boundary states~\cite{senthil2014symmetry,wen2016zoo,wen2013classifying,else2014classifying,qi2008topological,wang2014field,ye2015topological,tantivasadakarn2017dimensional,kapustin2014symmetry}. This bulk-boundary relation is described by anomaly inflow in quantum field theory~\cite{Callan:1984sa,Witten:2019bou}, where the bulk response, encoded by an invertible topological field theory, cancels the 't Hooft anomaly of the boundary symmetry~\cite{Freed:2014iua,freed2012relative}. Topological insulators and superconductors provide familiar fermionic examples~\cite{hasan2010topological,qi2010topological,schnyder2008classification,kitaev2009periodic,ryu2009topological,sato2016topological}, but interactions can identify phases that are distinct in band theory~\cite{fidkowski2009effects,fidkowski2010topological,turner2010topological,morimoto2015breakdown,ryu2012interacting,qi2012new,yao2012interaction,gu2013effect,you2014symmetry} and produce phases with no free-fermion counterpart~\cite{cheng2015classification,wang2016interacting,wang2013classification,chen2018free,wang2014interacting}. A classification of interacting fermionic SPT (FSPT) phases therefore requires a description in terms of many-body states.

For ordinary 0-form symmetry, group supercohomology extends the bosonic group-cohomology construction~\cite{Chen:2011pg,Chen:2012ctz} to interacting fermions, providing explicit wave functions and lattice Hamiltonians~\cite{GuWen2014}. More general constructions decorate symmetry domain walls and their intersections with lower-dimensional invertible states and superpose the decorated configurations to restore the symmetry~\cite{Chen2014,Wang2018,Wang2020}. An invertible state can be stacked with its inverse to give a state equivalent to the trivial state. These constructions combine bosonic phase amplitudes with decorations by complex fermions, Majorana chains, and $p+ip$ superconductors~\cite{kitaev2000unpaired,read1999paired,tarantino2016discrete,bhardwaj2016state,kapustin2017fermionic,wang2017exactly}. Local consistency gives cochain obstruction equations, and stacking determines how the surviving decoration layers combine~\cite{ren2023stacking,ning2025classification,ouyang2020computing}. We use the $3+1$D classification and stacking formulas and the $4+1$D construction developed in companion works~\cite{Ren3DFSPT2026,Ren4DFSPT2026}. These constructions have a broader formulation in terms of spaces of invertible states and generalized cohomology~\cite{freed2014short,Kitaev2015Talk,Gaiotto2019}. Spin bordism organizes their topological responses~\cite{KapustinThorngrenTurzilloWang2015,FreedHopkins2021,Yonekura:2018ufj}, and spin field theories and symmetry-defect methods describe the fermionic signs and boundary anomalies~\cite{GaiottoKapustin2016,witten2015fermion,thorngren2018anomalies,barkeshli2021classification,bulmash2021fermionic,bulmash2021anomaly}.

Higher-form symmetries act on extended charged operators~\cite{kapustin2013higher,GaiottoKapustinSeibergWillett2015,Sharpe:2015mja,gomes2023introduction,bhardwaj2023lectures,Luo:2023ive,Iqbal:2024pee,Kaidi:2026urc}. A $k$-form symmetry acts on $k$-dimensional charged operators and is generated by topological operators of codimension $k+1$ in spacetime. Thus, in $D$ spacetime dimensions, a nontrivial higher-form symmetry satisfies $1\leqslant k\leqslant D-1$. Familiar examples include the electric and magnetic 1-form symmetries of pure Maxwell theory in $3+1$ dimensions and the $\Z_N$ center 1-form symmetry of pure $SU(N)$ Yang--Mills theory. In condensed matter, examples include the 1-form symmetries generated by closed string operators in the $2+1$D toric code, with broader realizations in topologically ordered phases and stabilizer codes~\cite{nussinov2007symmetry,wen2018emergent,mcgreevy2022generalized,barkeshli2022higher}. Their background gauge fields probe topological responses, while symmetry defects reveal the associated anomalies~\cite{thorngren2015higher,hsin2018comments}. Continuous 1-form anomalies have been studied through anomaly descent~\cite{Jia:2026vsb} and bordism~\cite{Jia:2026jhj}. Lattice formulations provide a microscopic description of anomalies~\cite{Cheng:2022sgb,kapustin2025higher,feng2025higher,chavda2026fermionic}. Bosonic higher-form SPT phases admit explicit lattice constructions of the bulk and its anomalous boundary~\cite{yoshida2015topological,tsui2019lattice,zhu2018topological}, with applications to quantum information and, under suitable symmetry constraints, protection at nonzero temperature~\cite{yoshida2015topological,roberts2016symmetry}.

In this paper, our purpose is to systematically determine which higher-form symmetries support intrinsically fermionic SPT phases and how these phases can be constructed on a lattice. Here a phase is intrinsically fermionic if it cannot be realized using only bosonic degrees of freedom. Each local move of the decorated configurations must preserve the higher-form symmetry and total fermion parity. Different sequences of moves connecting the same configurations must also give the same state. Even when these conditions are satisfied, a decoration may become equivalent to a bosonic state or to the trivial state.

We focus on pure higher-form symmetries. Here ``pure'' means that fermion parity is the only 0-form symmetry. As we will see, such symmetries are necessarily unitary. We denote the higher-form symmetry group by $G$ and take it to be finite Abelian unless otherwise specified. For 1-form symmetry, the fermionic lift $\omega_2$ is a 2-cocycle that specifies how symmetry defects couple to fermion parity. We call the symmetry untwisted when $\omega_2=0$ and twisted otherwise. This coupling to fermion parity changes the local reconnection rules and can permit a fermionic phase that is obstructed in the untwisted case. Pure $k$-form symmetries with $k>1$ admit no nonzero $\omega_2$.

\subsection{Summary of main results}
The simplest nontrivial example is twisted $\Z_2$ 1-form symmetry in $3+1$D. Ref.~\cite{KobayashiPremYu2026} obtained its $\Z_{16}$ response classification and a geometric response formula for the Majorana root state, which generates the stacking group. The lattice construction in that work realizes the complex-fermion phase using the Walker--Wang model~\cite{WalkerWang2012}. We construct a decorated lattice representative of the Majorana root state, specifying its local symmetry operators, Majorana reconnection rules, and phase amplitudes. The explicit cochains are given in Eq.~\eqref{eq:31d-z2-roots}.

We decorate closed loops of the resolved dual lattice with Majorana chains, following the pairing conventions of the 0-form decorated-domain-wall construction. For a closed surface bounding a region, the nontrivial $\Z_2$ symmetry operation includes the fermion parity of that region and reverses the signs of the Majorana pairings crossing the surface. For the Majorana root state, this change of signs cancels the fermion-parity mismatch in local reconnections. We also derive the $\Z_{16}$ stacking relations from the explicit cochains. Two copies of the Majorana root state are equivalent to the complex-fermion root state, four copies to a nontrivial bosonic root state, and sixteen copies to the trivial phase.

\begin{table}[tb]
\caption{Classification for finite Abelian pure higher-form symmetry through $4+1$D. ``Fermionic'' indicates intrinsically fermionic phases. ``Bosonic only'' allows nontrivial bosonic responses but no independent fermionic layer. ``Trivial'' denotes the absence of nontrivial phases. The cited equations give the full stacking groups. We omit the cases $D=k+1$, which admit only the bosonic responses given in Eqs.~\eqref{eq:app-free-11d-phase} and~\eqref{eq:app-free-top-form}.}
\label{tab:higherform-nogo-overview}
\setlength{\tabcolsep}{4pt}\renewcommand{\arraystretch}{1.2}
\begin{ruledtabular}
\begin{tabular}{lll}
Spacetime & Symmetry and twist & Classification \\
\hline
$2+1$D & 1-form, any $\omega_2$ & Trivial \\
\hline
\multirow{3}{*}{$3+1$D}
 & 1-form, $\omega_2=0$ & Bosonic only \eqref{eq:31d-split-product} \\
 & 1-form, $\omega_2\ne0$ & \textbf{Fermionic} \eqref{eq:31d-general-classification} \\
 & 2-form & Trivial \\
\hline
\multirow{3}{*}{$4+1$D}
 & 1-form, any $\omega_2$ & Bosonic only \eqref{eq:41d-oneform-stacking-group} \\
 & 2-form & Trivial \\
 & 3-form & Trivial \\
\end{tabular}
\end{ruledtabular}
\end{table}

\begin{table*}[t]
\caption{Decoration layers and stacking groups for twisted $\Z_N$ 1-form symmetry in $3+1$D. A nonzero twist requires even $N$. The arrows indicate obstructions in the complex-fermion layer. The full stacking group need not be the direct product of the three layers.}
\label{tab:classification-cyclic}
\setlength{\tabcolsep}{2pt}\renewcommand{\arraystretch}{1.52}
\begin{ruledtabular}
\begin{tabular}{ccccc}
$N\bmod 8$ & Majorana chains $n_2$ & Complex fermions $n_3$ & Bosonic layer $\nu_4$ & Full stacking group \\
\hline
$2,6$ & $\Z_2$ & $\Z_2$ & $\Z_{2N}$ & $\Z_{8N}$ \\
$4$ & $\Z_2$ & $\Z_2\to 0$ & $\Z_{2N}$ & $\Z_{4N}$ \\
$0$ & $\Z_2$ & $\Z_2\to 0$ & $\Z_{2N}$ & $\Z_{2N}\times\Z_2$ \\
\end{tabular}
\end{ruledtabular}
\end{table*}

\begin{table*}[t]
\caption{Decoration layers and stacking groups for twisted $\Z_N\times\Z_M$ 1-form symmetry in $3+1$D. Here $d=\gcd(N,M)$, and the twist is nonzero only on $\Z_N$, with $N$ even. A twist on both factors can be brought to this form by a change of generators, up to relabeling. Diagonal responses involve a single cyclic factor, while mixed responses involve both. The arrows indicate obstructions in the fermionic layers and trivializations in the bosonic layer. For even $M$, $d/2$ copies of the mixed response are equivalent to a diagonal response, leaving an independent mixed factor $\Z_{d/2}$.}
\label{tab:classification-product}
\setlength{\tabcolsep}{2pt}\renewcommand{\arraystretch}{1.52}
\begin{ruledtabular}
\begin{tabular}{ccccccc}
\multirow{2}{*}{$M$} & \multirow{2}{*}{$N\bmod 8$} & Majorana chains & Complex fermions & \multicolumn{2}{c}{Bosonic layer $\nu_4$} & Full stacking \\
\cline{5-6}
 & & $n_2$ & $n_3$ & Diagonal & Mixed & group \\
\hline
\multirow{3}{*}{Odd} & $2,6$ & \multirow{3}{*}{$\Z_2$} & $\Z_2$ & \multirow{3}{*}{$\Z_{2N}\times\Z_M$} & \multirow{3}{*}{$\Z_d$} & $\Z_{8N}\times\Z_M\times\Z_d$ \\
 & $4$ & & $\Z_2\to 0$ & & & $\Z_{4N}\times\Z_M\times\Z_d$ \\
 & $0$ & & $\Z_2\to 0$ & & & $\Z_{2N}\times\Z_2\times\Z_M\times\Z_d$ \\
\hline
\multirow{3}{*}{Even} & $2,6$ & \multirow{3}{*}{$\Z_2^2\to\Z_2$} & $\Z_2^2\to\Z_2$ & \multirow{3}{*}{$\Z_{2N}\times\Z_{2M}$} & \multirow{3}{*}{$\Z_d\to\Z_{d/2}$} & $\Z_{8N}\times\Z_{2M}\times\Z_{d/2}$ \\
 & $4$ & & $\Z_2^2\to 0$ & & & $\Z_{4N}\times\Z_{2M}\times\Z_{d/2}$ \\
 & $0$ & & $\Z_2^2\to 0$ & & & $\Z_{2N}\times\Z_2\times\Z_{2M}\times\Z_{d/2}$ \\
\end{tabular}
\end{ruledtabular}
\end{table*}

Our approach is based on the framework of fermionic symmetric local unitary (FSLU) transformations. We construct fixed-point wave functions by decorating symmetry defects and their intersections with lower-dimensional invertible fermionic states. Local consistency conditions give rise to obstruction equations, while FSLU equivalences determine which decoration data represent distinct phases. Stacking two fixed-point states and rearranging their decorations gives the stacking rules.

The obstruction equations, trivialization relations, and stacking formulas of Refs.~\cite{GuWen2014,Wang2018,Wang2020,ren2023stacking,ning2025classification,Ren3DFSPT2026,Ren4DFSPT2026,WangQiGu2019ASPT} take the same form for higher-form symmetry when evaluated on the corresponding classifying spaces. In the untwisted case, the Pontryagin duals of the reduced spin bordism groups in three and four dimensions admit explicit cochain descriptions~\cite{brumfiel2016pontrjagin,brumfiel2018pontrjagin}. These descriptions hold for arbitrary spaces and hence apply here as well.

We verify this correspondence for the obstruction equations by constructing the local 1-form symmetry action in $2+1$D and $3+1$D and deriving the resulting consistency equations. Without a twist, the local fermion reordering is the same as in the 0-form construction. With a twist, the symmetry action supplies the additional $\omega_2$-dependent factors.

Combining this lattice construction with a spin bordism analysis, we prove that untwisted finite Abelian pure higher-form symmetry supports no intrinsically fermionic SPT phase for $D\leqslant k+4$. Bosonic responses to the symmetry background may nevertheless remain nontrivial. For finite symmetry, the only intrinsically fermionic phases through $4+1$ spacetime dimensions are the twisted 1-form FSPTs in $3+1$D. Every nonzero twist then supports a $\Z_2$ Majorana-chain layer, and a $\Z_2$ complex-fermion layer survives precisely when $\Sq^1\omega_2\ne0$, where $\Sq^1$ is the first Steenrod square. Table~\ref{tab:higherform-nogo-overview} summarizes the finite-symmetry classification.

Tables~\ref{tab:classification-cyclic} and~\ref{tab:classification-product} summarize the decoration layers and stacking groups for twisted 1-form symmetry in $3+1$D for $\Z_N$ and $\Z_N\times\Z_M$, respectively. For twisted $\Z_2$ and $\Z_4$ 1-form symmetries, the Majorana root state generates $\Z_{16}$. However, two copies give the complex-fermion root state for $\Z_2$ and the bosonic root state for $\Z_4$. For twisted $\Z_8$, two copies of a suitable Majorana root state stack to the trivial phase, and the stacking group splits into a bosonic $\Z_{16}$ factor and a fermionic $\Z_2$ factor. For a product $\Z_N\times\Z_M$, only even-order factors can carry a nonzero twist, and a twist on both is equivalent under a group automorphism to one on $\Z_N$ alone, where $N$ has the smaller power of two. When the largest powers of two dividing $N$ and $M$ agree, the two single-factor twists are equivalent. For example, a twist on both factors of $\Z_4\times\Z_2$ is equivalent to one on $\Z_2$ alone. Both inequivalent nonzero twists support a $\Z_2$ Majorana layer, while the complex-fermion layer survives only when the twist is nonzero on the $\Z_2$ factor. In both cases, an order-two bosonic response is trivialized, leaving the same bosonic layer $\Z_8\times\Z_4$. We derive these results in Sec.~\ref{subsec:31d-cochain-realization} and give the general decomposition into cyclic groups in Appendix~\ref{app:cochain-twisted}.

Fermionic degrees of freedom can trivialize certain bosonic SPT phases through finite-depth FSLU transformations. On a closed spatial manifold, these transformations connect the bulk state to a product state. On a manifold with boundary, the corresponding construction leaves a gapped, symmetric anomalous SPT (ASPT) state without intrinsic topological order~\cite{WangQiGu2019ASPT}. The boundary decoration alone cannot satisfy the local consistency conditions. Its obstruction is canceled by the bulk. For example, in $3+1$D with untwisted $\Z_2$ 1-form symmetry, an anomalous complex-fermion boundary decoration trivializes the order-two element of the bosonic $\Z_4$ response group, leaving a $\Z_2$ bosonic layer. For $\Z_N\times\Z_M$ with $N$ and $M$ even and a twist on one or both factors, a $2+1$D complex-fermion boundary decoration trivializes an order-two combination involving the $\Z_d$ mixed bosonic response, where $d=\gcd(N,M)$. This explains the independent $\Z_{d/2}$ mixed factor in Table~\ref{tab:classification-product}. Table~\ref{tab:aspt-boundaries} lists the boundary decorations and the bulk data they trivialize.

\begin{table*}[t]
\caption{Anomalous SPT boundary decorations and the bulk data they trivialize for pure higher-form symmetry. A boundary decoration gives an ASPT only when its obstruction is nonzero in cohomology. The $n_j$ are $\Z_2$-valued decoration cochains, and products denote cup products. We write the bosonic phases $\nu_D$ additively in $\RZ$, with $\tfrac12$ denoting the coefficient map $\Z_2\to\RZ$ that sends $1$ to $1/2$. For the Majorana boundary in $3+1$D, the bulk decoration $n_4$ must be accompanied by the phase in Eq.~\eqref{eq:41d-oneform-full-coboundary}.}
\label{tab:aspt-boundaries}
\setlength{\tabcolsep}{4pt}\renewcommand{\arraystretch}{1.65}
\begin{ruledtabular}
\begin{tabular}{cccccc}
Boundary & Symmetry & Boundary decoration & Bulk & Trivialized bulk data & Calculation \\
\hline
$1+1$D & 1-form & Majorana chain $n_0=1$ & $2+1$D & Complex-fermion decoration $n_2=\omega_2$ & \eqref{eq:21d-incoming-equivalence}--\eqref{eq:21d-explicit-trivialization} \\
\hline
$2+1$D & 1-form & Complex fermions $n_2$ & $3+1$D & Bosonic response $\nu_4=\frac12(n_2^2+\omega_2n_2)$ & \eqref{eq:31d-boundary-pentagon} \\
\hline
\multirow{3}{*}{$3+1$D} & 1-form & Majorana chains $n_2$ & $4+1$D & Complex-fermion decoration $n_4=n_2^2+\omega_2n_2$ & \eqref{eq:41d-oneform-full-coboundary}--\eqref{eq:app41d-majorana-phase-check} \\
        & 1-form & Complex fermions $n_3$ & $4+1$D & Bosonic response $\nu_5=\frac12(\Sq^2n_3+\omega_2n_3)$ & \eqref{eq:41d-oneform-bosonic-quotient} \\
        & 2-form & Complex fermions $n_3$ & $4+1$D & Bosonic response $\nu_5=\frac12\Sq^2n_3$ & \eqref{eq:higherform-nogo-bosonic-quotient} \\
\end{tabular}
\end{ruledtabular}
\end{table*}

Finally, we extend the cochain analysis beyond finite symmetry to include continuous $\Uone$ and discrete $\Z$ factors. For 1-form symmetry in $4+1$D, the discrete $\Z$ factors allow an additional integer layer of $p+ip$ decorations.

\subsection{Organization}

The rest of the paper is organized as follows. Section~\ref{sec:review_zeroform} reviews the 0-form construction. Section~\ref{sec:general_framework} introduces the simplex labels, cochain conventions, and decoration data for higher-form symmetry. Section~\ref{sec:oneform-lattice} constructs the twisted 1-form lattice models in $2+1$D and $3+1$D, together with the anomalous FSPT states on their boundaries and the parent Hamiltonians of the $2+1$D model with its boundary, the $1+1$D and $2+1$D anomalous FSPT states without the bulk, and the $3+1$D Majorana root state. Section~\ref{sec:nogo-oneform} begins with the classifying spaces and the decoration equations and then proves the no-go theorem for untwisted symmetry by the general bordism calculation. In Sec.~\ref{sec:31d-solutions}, we construct the twisted $3+1$D phases and determine their stacking relations. We use twisted spin bordism to establish the completeness of the response classification for finite symmetry and then discuss the extension to continuous $\Uone$ and discrete $\Z$ factors. We summarize our results and discuss future directions in Sec.~\ref{sec:summary}.

Appendix~\ref{app:cohomology} collects the cohomology generators, operations, and homology pairings used in both approaches. For finite 1-form symmetry, we give the detailed cochain calculations in Appendix~\ref{app:cochain-nogo} for $2+1$D and $4+1$D and in Appendix~\ref{app:cochain-twisted} for the twisted $3+1$D case. In Appendix~\ref{app:free-integer-cochains}, we determine the allowed $p+ip$ decorations in $4+1$D and the full cochain stacking groups beyond finite symmetry. Appendices~\ref{app:nogo-proof} and~\ref{app:31d-oneform} give the untwisted and twisted bordism calculations, both of which allow continuous $\Uone$ factors. For untwisted 1-form symmetry, we also include discrete $\Z$ factors through degree five. Appendix~\ref{app:ordinary-bordism} extends the ordinary $\Z_2$ 1-form spin-bordism calculation through degree nine.

\section{Review of 0-Form FSPT Lattice Models}
\label{sec:review_zeroform}

We review the decorated-domain-wall construction of 0-form FSPT states~\cite{Wang2018,Wang2020}, focusing on the symmetry action, decoration data, and local consistency conditions used below. The cochain equations and phase conventions follow the $3+1$D and $4+1$D constructions~\cite{Ren3DFSPT2026,Ren4DFSPT2026}. We illustrate the decorations on a three-dimensional spatial lattice. A local retriangulation, or $F$ move, maps decorated states between triangulations. These moves must preserve the symmetry and total fermion parity, and different sequences connecting the same configurations must agree.

\subsection{0-form fermionic symmetry}
\label{subsec:0-form fermionic symmetry}

Let $G_f$ be the full internal symmetry group. Since every physical symmetry preserves fermion parity $P_f$, the subgroup $\Z_2^f=\{1,P_f\}$ is central in $G_f$. The bosonic quotient $G_b=G_f/\Z_2^f$ fits into the extension
\begin{equation}
1 \rightarrow \mathbb Z_{2}^{f} \rightarrow G_{f} \rightarrow G_{b} \rightarrow 1\,.
\label{eq:zeroform-symmetry-extension}
\end{equation}
The extension is specified by a class $[\omega_2]\in\mathcal H^2(G_b,\Z_2)$. We choose a cocycle representative $\omega_2$. The corresponding lifts $U(g)$ of the quotient symmetry multiply according to $U(g)U(h)=P_f^{\omega_2(g,h)}U(gh)$.

The homomorphism $s_1:G_b\to\mathbb Z_2$ distinguishes unitary elements, with $s_1(g)=0$, from anti-unitary elements, with $s_1(g)=1$. We keep $s_1$ in the 0-form formulas. For pure higher-form symmetries, we will see that $s_1$ necessarily vanishes.

We write $C^q(G_b,A)$ for the group of degree-$q$ cochains on $G_b$ with values in an Abelian group $A$ and $\mathcal H^q(G_b,A)$ for their cohomology, with Borel cohomology understood for continuous groups. A cochain $x$ with $\mathrm dx=0$ is a cocycle. Its class $[x]$ is unchanged upon adding a coboundary $\mathrm dy$. The symmetry acts trivially on the $\Z_2$ coefficients. For the coefficients $\Z_T$ and $\Uone_T$, the subscript $T$ indicates that an anti-unitary element reverses the sign of an integer and complex conjugates a phase.

A homogeneous cochain is an $A$-valued function of $q+1$ vertex labels $g_0,\ldots,g_q$ and transforms under simultaneous left multiplication according to the action on $A$. Its inhomogeneous form is obtained by setting the first vertex label to the identity and depends on the $q$ relative edge labels $g_0^{-1}g_1,\ldots,g_{q-1}^{-1}g_q$.

\subsection{Decoration data and consistency conditions}
\label{subsec:0-form classification data}

The decorations must remain compatible under local moves. The $p+ip$ superconductors must fit together without leaving uncanceled chiral boundary modes, and the combined decorations must leave no unpaired Majorana modes. If a Majorana reconnection changes fermion parity, the complex-fermion occupation must compensate for this change. Once parity is conserved, different sequences of moves must also give the same amplitude.

The constructions through $4+1$D involve up to four layers. In $d$ spatial dimensions, we specify them as follows.
\begin{enumerate}
\item $n_{d-2}\in\mathcal H^{d-2}(G_b,\mathbb Z_T)$ specifies the $p+ip$ superconductor decoration.
\item $n_{d-1}\in C^{d-1}(G_b,\mathbb Z_2)$ specifies the Majorana-chain decoration.
\item $n_d\in C^d(G_b,\mathbb Z_2)$ specifies the physical complex-fermion occupation.
\item $\nu_{d+1}\in C^{d+1}(G_b,\Uone_T)$ is the phase cochain of the local move.
\end{enumerate}
The subscripts give the cochain degrees. In the equations, $n_{d-2}$ denotes a chosen cocycle representative of the integer class.

We use the physical phase convention of Refs.~\cite{Ren3DFSPT2026,Ren4DFSPT2026}. The consistency equations use inhomogeneous cochains, with $\nu_{d+1}$ specifying the phase of the standard move whose first vertex label is the identity. The coefficient of a general move follows from the symmetry covariance of the full fermionic operator and can include signs from its fermion factors. The standard forward $F$ move carries the phase $\nu_{d+1}$, and the inverse move carries $\nu_{d+1}^{-1}$.

We identify $\RZ$ with $\Uone$ through $x\mapsto \exp(2\pi\mathrm{i}x)$ and use the same symbol for a phase and its additive representative. Below we write the phase equations additively modulo one and the equations for $\Z_2$-valued decorations modulo two. The differential $\mathrm d_{s_1}$ includes the coefficient action specified above and reduces to $\mathrm d$ when $s_1=0$. The local consistency conditions give
\begin{align}
&\mathrm d_{s_1} n_{d-2} = 0\,,\label{eq:zeroform-integer-closure}\\
&\mathrm d n_{d-1} = \mathcal{O}_{d}[n_{d-2}] \mod 2\,,\label{eq:zeroform-majorana-consistency}\\
&\mathrm d n_{d} = \mathcal{O}_{d+1}[n_{d-2}, n_{d-1}] \mod 2\,,\label{eq:zeroform-parity-consistency}\\
&\mathrm d_{s_1} \nu_{d+1} = \mathcal{O}_{d+2}[n_{d-2}, n_{d-1}, n_{d}]\,.\label{eq:zeroform-phase-consistency}
\end{align}
Here the subscript of $\mathcal O$ gives its cochain degree, and its arguments list the lower decorations. We usually leave the dependence on the fixed symmetry data $\omega_2$ and $s_1$ implicit.

The lower decorations determine the differential of each higher cochain, and hence the decorations need not be cocycles individually. The equation $\mathrm dn_j=\mathcal O_{j+1}$ admits a solution precisely when $\mathcal O_{j+1}$ is a coboundary, which need not vanish pointwise. We follow Ref.~\cite{RenFSPTAHSS} for the cochain operations and the formulas involving $p+ip$ decorations.

\subsection{Stacking group}

The consistency equations determine the allowed fixed-point states. Two states represent the same phase if they are related by an FSLU transformation, a finite-depth circuit whose local gates preserve fermion parity and the symmetry~\cite{Wang2020}. Such transformations can trivialize nonzero decoration data. Thus, distinct solutions of the consistency equations can describe the same phase. For finite higher-form symmetry, we assume that two states with the same normalized response, as defined in Sec.~\ref{subsec:higherform-response-convention}, are related by an FSLU transformation.

We stack two states with the same symmetry data $(G_b,\omega_2,s_1)$ and use local rearrangements to bring the combined decorations back to the chosen form. We denote stacking by $\boxtimes$ and use primes for the second state. The resulting decoration data are
\begin{align}
& (n_{d-2},n_{d-1},n_d,\nu_{d+1})\boxtimes(n'_{d-2},n'_{d-1},n'_d,\nu'_{d+1})\nonumber\\
={}& (N_{d-2},N_{d-1},N_d,\mathcal V_{d+1})\,.
\end{align}
The integer decorations add directly. The local rearrangements can modify the higher decorations and the phase, giving
\begin{align}
N_{d-2} &= n_{d-2}+n'_{d-2}\,,\\
N_{d-1} &= n_{d-1}+n'_{d-1}+\mathcal E_{d-1}\pmod{2}\,,\\
N_d &= n_d+n'_d+\mathcal E_d\pmod{2}\,,\\
\mathcal V_{d+1} &= \nu_{d+1}+\nu'_{d+1}+\mathcal E_{d+1}\pmod{1}\,.
\end{align}
Each stacking correction $\mathcal E_j$, also called a stacking twister, depends on the lower-degree decorations of both states and on $\omega_2$ and $s_1$. In the obstruction and stacking formulas, the superscripts $c$, $\gamma$, and $\psi$ denote contributions from complex fermions, Majorana chains, and $p+ip$ superconductors, respectively.

When we stack two copies of a state, its leading $\Z_2$ decoration can cancel while higher decorations remain nontrivial. Thus, the full stacking group need not be the direct product of the surviving layers.\footnote{For explicit stacking laws in one spatial dimension, see Refs.~\cite{turzillo2017fermionic,bultinck2016fermionic,kapustin2016spin,aksoy2022elementary,turzillo2023duality}.}

\subsection{Domain wall decorations}

We illustrate the construction for a finite group $G_b$ in three spatial dimensions~\cite{Wang2018,Wang2020}. For a fixed configuration of the bosonic vertex labels, fermionic invertible states decorate the domain walls and their intersections. The FSPT wave function is a symmetry-invariant superposition of these decorated configurations, extending the decorated-domain-wall construction of bosonic SPT phases~\cite{Chen2014}.

We use an ordered triangulation of the spatial manifold. Orienting each link $\langle ij\rangle$ from $i$ to $j$ for $i<j$ gives a branching structure, with no oriented loop in any triangle. Each vertex carries a bosonic state $\ket{g_i}$, with $g_i\in G_b$. To realize the extension for arbitrary finite $G_b$, we use fermion species labeled by $\sigma\in G_b$. The symmetry permutes these species and supplies the signs required by $\omega_2$, as described below. On a simplex whose first vertex is $i$, the decoration uses the species $\sigma=g_i$.

\begin{figure*}
    \centering
    \input{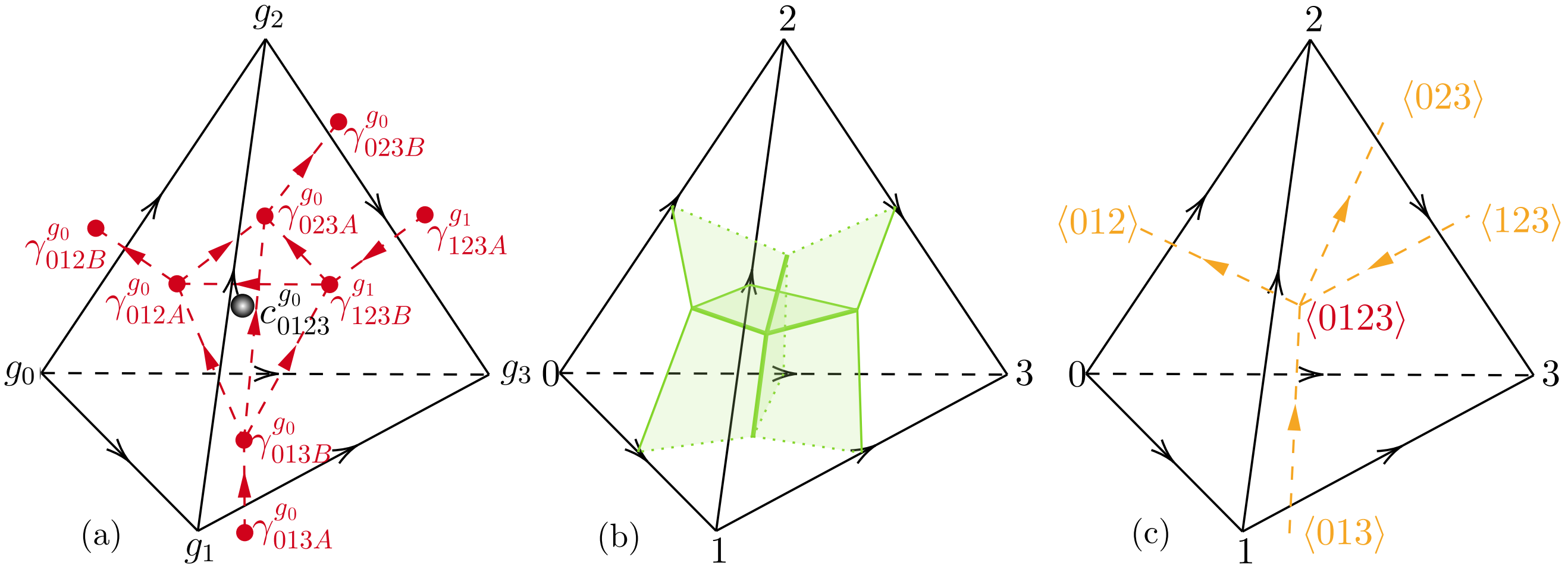}
\caption{Spatial realization of the three fermionic decorations in a tetrahedron, with bosonic labels $g_i$ on its vertices. (a) The complex fermion lies at the tetrahedron center, and the Majorana modes lie on opposite sides of its triangular faces. The red resolved dual graph specifies the possible pairings and their reference directions. (b) The green surfaces, dual to the original links, support the $p\pm ip$ sheets. (c) The unresolved dual graph, used when the individual Majorana modes and pairings need not be shown.}
    \label{fig:decorations}
\end{figure*}

Figure~\ref{fig:decorations} illustrates the three fermionic decorations.
\begin{enumerate}
\item \textit{Complex fermions.} Each tetrahedron $\langle ijkl\rangle$ carries modes $c^\sigma_{ijkl}$ at its center. The value $n_3(g_i,g_j,g_k,g_l)=1$ occupies $c^{g_i}_{ijkl}$, while $n_3=0$ leaves it empty. All modes with $\sigma\ne g_i$ remain empty.

\item \textit{Majorana chains.} Each triangle $\langle ijk\rangle$ carries a complex mode $f^\sigma_{ijk}=(\gamma^\sigma_{ijk,A}+\mathrm{i}\gamma^\sigma_{ijk,B})/2$, whose two Majorana modes lie on opposite sides of the triangle. The value $n_2(g_i,g_j,g_k)=1$ decorates the link dual to this triangle with a Majorana chain. The active modes $\gamma^{g_i}_{ijk,A}$ and $\gamma^{g_i}_{ijk,B}$ pair with modes on neighboring decorated triangles. When the triangle is undecorated, these modes have the vacuum pairing $-\mathrm{i}\gamma^{g_i}_{ijk,A}\gamma^{g_i}_{ijk,B}=1$. The other species always remain in vacuum pairings, $-\mathrm{i}\gamma^\sigma_{ijk,A}\gamma^\sigma_{ijk,B}=1$ for $\sigma\ne g_i$. The directions of the nontrivial pairings are specified on the resolved dual lattice.

\item \textit{$p+ip$ superconductors.} The integer $n_1(g_i,g_j)$ specifies the signed number of two-dimensional superconducting sheets on the surface dual to the link $\langle ij\rangle$. Positive and negative values give $p+ip$ and $p-ip$ sheets, respectively, and $n_1=0$ gives no decoration. An anti-unitary symmetry reverses their chirality, accounting for the $\mathbb Z_T$ coefficients of $n_1$. The boundary-mode realization of this chiral layer is described in Ref.~\cite{Wang2020}.
\end{enumerate}

In Fig.~\ref{fig:decorations}, the black arrows specify the branching, while the red arrows specify the reference directions for Majorana pairings on the resolved dual lattice, with a chosen spin structure~\cite{Wang2018,Wang2020}. A decoration configuration selects the actual pairings from this graph.

The remaining datum $\nu_4$ specifies the phase of the local $F$ move associated with a spacetime four-simplex $\langle ijklm\rangle$. This move relates the wave-function amplitudes on the initial and final triangulations. The consistency equations and trivializations of these decorations can be organized by an Atiyah--Hirzebruch spectral sequence~\cite{wang2021domain,Gaiotto2019,shiozaki2018generalized}.

\subsection{Symmetry transformations}

The symmetry action must realize the fermion-parity extension specified by $\omega_2$. For $g\in G_b$, the bosonic states transform by left multiplication,
\begin{equation}
U(g)\ket{g_i}=\ket{gg_i}\,.
\end{equation}
The complex modes transform as
\begin{equation}
U(g)c^\sigma_{ijkl}U^\dagger(g)
=(-1)^{\omega_2(g,\sigma)}c^{g\sigma}_{ijkl}\,.
\end{equation}
The species permutation and cocycle sign give a canonical projective action of $G_b$ on odd fermion modes, and hence a linear action of $G_f$~\cite{Wang2020}. They also map the active species $g_i$ to the active species $gg_i$ of the transformed bosonic configuration.

The triangle modes $f^\sigma_{ijk}$ transform in the same way. Together with their Majorana components, they obey
\begin{align}
U(g)f^\sigma_{ijk}U^\dagger(g)
&=(-1)^{\omega_2(g,\sigma)}f^{g\sigma}_{ijk}\,,\\
U(g)\gamma^\sigma_{ijk,A}U^\dagger(g)
&=(-1)^{\omega_2(g,\sigma)}\gamma^{g\sigma}_{ijk,A}\,,
\label{eq:sym trans Majorana A}\\
U(g)\gamma^\sigma_{ijk,B}U^\dagger(g)
&=(-1)^{\omega_2(g,\sigma)+s_1(g)}\gamma^{g\sigma}_{ijk,B}\,.
\label{eq:sym trans Majorana B}
\end{align}
The extra $s_1(g)$ in the last line follows from $\mathrm{i}\mapsto-\mathrm{i}$ under an anti-unitary transformation in the decomposition of $f$. These rules preserve the vacuum pairing, while nontrivial pairings between triangles can change direction.

\begin{figure*}
    \centering
    \includegraphics[width=1.0\textwidth]{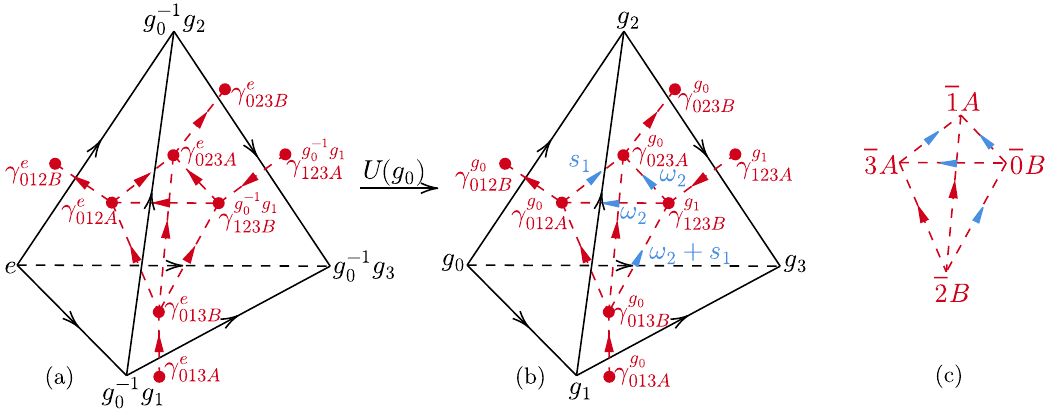}
\caption{From standard to general Majorana pairing directions. (a) The first vertex has label $e$, and the pairings use the reference directions on the resolved dual lattice. (b) Applying $U(g_0)$ gives the configuration with vertex labels $g_0,g_1,g_2,g_3$. Blue arrows mark directions that can reverse. Their labels abbreviate $s_1(g_0)$, $\omega_2(g_0,g_0^{-1}g_1)$, or their sum. (c) The inner resolved graph is a small tetrahedron, which suffices when the external parts need not be drawn. An overline in its geometric face labels omits that vertex. For example, $\Bar{0}B:=123B$.}
    \label{fig:resolved dual lattice}
\end{figure*}

To define these pairings, we first choose their directions in the standard tetrahedron with vertex labels $(e,g_0^{-1}g_1,g_0^{-1}g_2,g_0^{-1}g_3)$, where $e$ is the identity element. Applying $U(g_0)$ gives the pairings for the general configuration $(g_0,g_1,g_2,g_3)$, as shown in Fig.~\ref{fig:resolved dual lattice}. The possible arrow reversals in this figure are controlled by $s_1(g_0)$ and $\omega_2(g_0,g_0^{-1}g_1)$~\cite{Wang2020}. The former comes from anti-unitarity. The latter gives the relative sign between modes that become species $g_0$ and $g_1$ inside the tetrahedron.

The $F$ move for general vertex labels is obtained in the same way, by transforming the full fermionic operator. The transformation law of its phase coefficient is determined together with the occupation and pairing factors.

For higher-form symmetry, the symmetry labels and their action on the fermions change, while the local consistency requirements remain the same. We introduce the labels in Sec.~\ref{sec:general_framework} and derive the symmetry action and consistency equations for the lattice models in Sec.~\ref{sec:oneform-lattice}.

\section{Framework of Higher-Form FSPT Lattice Models}
\label{sec:general_framework}

\subsection{Bosonic link variables and invariant fluxes}
\label{subsec:hf-local-labels}

In the 0-form construction, the bosonic states on the vertices are labeled by $g_i$. The symmetry operator changes the vertex labels $g_i$ while leaving the domain walls $g_i^{-1}g_j$ unchanged. The decoration functions depend on these relative labels. To construct their 1-form counterparts, we first identify the invariant combinations of the physical lattice variables.

We now consider a pure 1-form symmetry $G$, where $G$ is a finite Abelian group written additively. Since the charged operators of 1-form symmetry are line operators instead of point operators in 0-form case, we place a bosonic state $\ket{a_{ij}}$ on each oriented edge, with $a_{ij}\in G$ and $a_{ji}=-a_{ij}$. On a $d$-dimensional spatial triangulation, the bosonic 1-form symmetry operator associated with a closed oriented $(d-1)$-dimensional dual sublattice $\Sigma$ acts as
\begin{equation}
U_\Sigma(h)\ket{a_{ij}}
=\ket{a_{ij}+\langle\Sigma,ij\rangle h}\,,
\qquad h\in G\,.
\label{eq:hf-bosonic-symmetry}
\end{equation}
Here $\langle\Sigma,ij\rangle$ is the oriented intersection number. More generally, the bosonic labels transform by a closed shift $\lambda$ according to
\begin{equation}
\begin{aligned}
a_{ij}&\longmapsto a_{ij}+\lambda_{ij}\,,\\
(\mathrm d\lambda)_{ijk}&=\lambda_{ij}+\lambda_{jk}-\lambda_{ik}=0\,.
\end{aligned}
\label{eq:hf-closed-link-shift}
\end{equation}
All sums are taken in $G$. For Eq.~\eqref{eq:hf-bosonic-symmetry}, $\lambda_{ij}=\langle\Sigma,ij\rangle h$, and the triangle condition follows from the closure of $\Sigma$. These equations specify the bosonic action. The fermionic action for a nonzero twist is constructed in Sec.~\ref{sec:oneform-lattice}.

The invariant combination of physical lattice variables is the flux through a triangle,
\begin{equation}
a_{ijk}:=(\mathrm da)_{ijk}=a_{ij}+a_{jk}-a_{ik}\,.
\label{eq:hf-triangle-flux}
\end{equation}
Here $\mathrm d$ acts on the edge field. The change of this flux under Eq.~\eqref{eq:hf-closed-link-shift} is $\lambda_{ij}+\lambda_{jk}-\lambda_{ik}=0$. On a tetrahedron, the fluxes obey
\begin{equation}
a_{jkl}-a_{ikl}+a_{ijl}-a_{ijk}=0\,.
\label{eq:hf-flux-conservation}
\end{equation}
Each edge enters this sum twice with opposite signs, and hence the relation holds for every edge configuration. It expresses conservation of the triangle fluxes even when individual fluxes are nonzero.

On a simplex, two distinct bosonic basis states have the same triangle fluxes precisely when their edge labels differ by a closed shift as in Eq.~\eqref{eq:hf-closed-link-shift}. Thus, the triangle fluxes specify the local invariant data on which scalar decoration functions can depend.

These observations also give a convenient standard configuration. On an ordered $q$-simplex $\langle0\cdots q\rangle$, choose
\begin{equation}
\lambda_{0i}=-a_{0i}\,,
\qquad
\lambda_{ij}=a_{0i}-a_{0j}\,,\qquad 0<i<j\,.
\label{eq:hf-standard-link-shift}
\end{equation}
This assignment is closed. It sends every edge $a_{0i}$ to zero and sends each remaining edge $a_{ij}$ to $a_{ij}+a_{0i}-a_{0j}=a_{0ij}$. The fluxes $a_{0ij}$ are therefore independent labels for this configuration. Every other triangle flux is fixed by
\begin{equation}
a_{ijk}=a_{0jk}-a_{0ik}+a_{0ij}\,,
\qquad 0<i<j<k\,.
\label{eq:hf-independent-triangle-labels}
\end{equation}
There are $\binom q2$ independent fluxes on a $q$-simplex. The standard configuration and the original one are related by the physical symmetry action. Their comparison will also require its fermionic part in the twisted model.

In Sec.~\ref{subsec:classifying-spaces}, we identify these assignments of triangle fluxes with the simplices of the classifying space for 1-form symmetry and interpret the local decoration functions introduced below as cochains on this space.

\subsection{Flux decorations and cochain equations}
\label{subsec:hf-decoration-cochains}

In three spatial dimensions, a triangle is dual to a link. The triangle flux labels this dual link, and Eq.~\eqref{eq:hf-flux-conservation} expresses flux conservation at the dual vertex inside a tetrahedron. We decorate this flux network using the fermionic degrees of freedom of Sec.~\ref{sec:review_zeroform}.

On a spatial triangle $\langle ijk\rangle$, $n_2(ijk)\in\Ztwo$ specifies whether the dual link carries a Majorana chain. When $n_2(ijk)=0$, the two modes on opposite sides of the triangle have the vacuum pairing, $-\mathrm{i}\gamma_{ijk,A}\gamma_{ijk,B}=1$; when $n_2(ijk)=1$, they join the chain through neighboring decorated links. The complex fermion $c_{ijkl}$ in a tetrahedron is occupied when $n_3(ijkl)=1$. The remaining function $\nu_4$ supplies the phase of a standard $F$ move on the spacetime four-simplex $\langle ijklm\rangle$. We use the additive and multiplicative phase conventions of Sec.~\ref{subsec:0-form classification data}; the full symmetry transformation of the move is addressed below.

These decorations depend on the invariant triangle fluxes. With the independent coordinates chosen above, their local rules are
\begin{align}
\begin{aligned}
n_2(012)&=n_2(a_{012})\,,\\
n_3(0123)&=n_3(a_{012},a_{013},a_{023})\,,\\
\nu_4(01234)&=\nu_4(a_{012},a_{013},a_{014},a_{023},a_{024},a_{034})\,.
\end{aligned}
\label{eq:31d-inhomogeneous-data}
\end{align}
A choice of $n_2,n_3,\nu_4$ specifies the local decoration and phase rules on every triangulation. These functions assign values to flux-labeled triangles, tetrahedra, and four-simplices, respectively, and are therefore cochains of degrees two, three, and four. Their numbers of independent flux arguments are one, three, and six, respectively.

At the dual vertex inside a tetrahedron, an even number of decorated dual links must meet so that all Majorana modes can be paired. Thus,
\begin{equation}
\begin{aligned}
&n_2(a_{123})+n_2(a_{023})\\
&\qquad+n_2(a_{013})+n_2(a_{012})=0\pmod 2\,,
\end{aligned}
\label{eq:framework-majorana-closure}
\end{equation}
where $a_{123}=a_{023}-a_{013}+a_{012}$. This equation must hold for every choice of the three independent triangle fluxes.

The four terms evaluate the same function on the boundary faces of the tetrahedron. This gives the general coboundary rule. For an additive degree-$q$ cochain $x$ with trivial coefficient action, define
\begin{equation}
(\mathrm dx)(0\cdots q+1)
=\sum_{j=0}^{q+1}(-1)^j
  x(0\cdots\widehat j\cdots q+1)\,.
\label{eq:framework-cochain-coboundary}
\end{equation}
The hat indicates the omitted vertex, and each face inherits its triangle labels. The signs disappear for $\Ztwo$ coefficients. For multiplicative phases, the sum becomes a product and negative signs become inverses. Equation~\eqref{eq:framework-majorana-closure} is therefore $\mathrm dn_2=0$. Applying the coboundary formula twice gives two terms for each face obtained by deleting two vertices. The two deletion orders give opposite signs, and hence these terms cancel and $\mathrm d^2x=0$.

For example, the coboundary rule on a degree-three function reads
\begin{equation}
\begin{aligned}
(\mathrm dx)(01234)
={}&x(a_{123},a_{124},a_{134})\\
&-x(a_{023},a_{024},a_{034})\\
&+x(a_{013},a_{014},a_{034})\\
&-x(a_{012},a_{014},a_{024})\\
&+x(a_{012},a_{013},a_{023})\,.
\end{aligned}
\label{eq:framework-degree-three-coboundary}
\end{equation}
The first face starts at vertex $1$, and hence we obtain its three arguments from the original independent fluxes using Eq.~\eqref{eq:hf-independent-triangle-labels}.

A cochain $x$ is a cocycle if $\mathrm dx=0$ and a coboundary if $x=\mathrm dy$ for a cochain $y$ of one lower degree. Cocycles that differ by a coboundary represent the same cohomology class.

We write $xy$ for the ordered cup product $x\cupp y$ and $\cupp_i$ for the higher cup products, with $\cupp_0=\cupp$. For example, for two degree-two cochains, $(x\cupp y)(01234)=x(012)y(234)$. The explicit cochain operations are given in Appendix~\ref{app:31d-cochain-conventions}.

\subsection{Fermionic symmetry and decoration data}
\label{subsec:hf-fermionic-data}

The flux labels specify the inputs of the decoration functions. To determine the consistency equations, we must also specify how the symmetry acts on the fermions. For 1-form symmetry, the twist assigns an additional fermion-parity flux $\omega_2(h)\in\mathbb Z_2$ to a symmetry defect labeled by $h\in G$. These fluxes add under defect fusion, and hence $\omega_2(h+h')=\omega_2(h)+\omega_2(h')$ modulo two. Thus, $\omega_2:G\to\mathbb Z_2$ is a homomorphism. On a triangle, we write $\omega_2(ijk)=\omega_2(a_{ijk})$. As a local cochain, $\omega_2$ has degree two and depends on one triangle-flux argument, whereas the 0-form extension cocycle $\omega_2(g,h)$ depends on two relative group arguments.

We compare and stack states at fixed $\omega_2$. For $\omega_2=0$, the symmetry acts trivially on the fermions. For nonzero $\omega_2$, we must include its action on the fermionic modes in the local moves. Reconnecting Majorana chains can change their fermion parity, which must be compensated by a change in complex-fermion occupation. Section~\ref{sec:oneform-lattice} constructs the fermionic symmetry action and derives the parity and phase consistency conditions for these moves.

In the 0-form construction, a degree-one decoration can depend on the invariant edge label $g_i^{-1}g_j$. For 1-form symmetry, invariant flux labels first appear on triangles. The edge label $a_{ij}$ can be shifted arbitrarily by the symmetry, and hence a degree-one decoration must take a constant value $n_1=r$. The decorated cells dual to edges meet at junctions dual to triangles. They must join without leaving unpaired Majorana modes in $2+1$D or net chiral boundary modes in $3+1$D. This requires $n_1(ij)+n_1(jk)=n_1(ik)$, with $\mathbb Z_2$ coefficients for Majorana chains and integer coefficients for $p+ip$ sheets. A constant assignment then obeys $r+r=r$, and hence $r=0$. Thus, the Majorana-chain layer in $2+1$D and the $p+ip$ layer in $3+1$D are absent.\footnote{Equivalently, the classifying space for 1-form symmetry has trivial first cohomology for both choices of coefficients.} The same argument shows that the degree-one cocycle $s_1$ specifying anti-unitarity must vanish, and hence the symmetry is unitary.

Through $4+1$D, the candidate data have the layered form
\begin{equation}
(n_{d-2},n_{d-1},n_d,\nu_{d+1})\,.
\label{eq:higherform-four-layers}
\end{equation}
The coefficient groups are given in Sec.~\ref{subsec:0-form classification data}. For 1-form symmetry, the remaining tuples are $(n_2,\nu_3)$ in $2+1$D, $(n_2,n_3,\nu_4)$ in $3+1$D, and $(n_2,n_3,n_4,\nu_5)$ in $4+1$D. In the last case, $n_2$ is the integer $p+ip$ decoration, which we include among the candidate data. For finite $G$, it is always a coboundary and can be removed, as shown in Appendix~\ref{sec:41d-oneform}. Solving the local equations determines the allowed states. The equivalences of Sec.~\ref{sec:review_zeroform} must still be imposed to classify their phases.

More generally, the same reasoning applies to pure $k$-form symmetries. The analogous bosonic construction places physical lattice variables on $k$-simplices. Their discrete derivative gives invariant labels on $(k+1)$-simplices, subject to the corresponding closure identity. Local decoration functions are evaluated on these labels by the same face rule. Pure $k$-form symmetries with $k>1$ admit no nonzero degree-two twist $\omega_2$, as shown in Sec.~\ref{subsec:higherform-nogo}.

A key observation is that the cochain equations for classifying 0-form FSPT phases extend directly to the higher-form symmetries considered here. The obstruction functions, trivialization relations, and stacking formulas~\cite{GuWen2014,Wang2018,Wang2020,ren2023stacking,ning2025classification,Ren3DFSPT2026,Ren4DFSPT2026,WangQiGu2019ASPT} retain their original form. We replace the group cochains of $G_b$ by cochains of the higher-form background gauge field and interpret the symmetry data $s_1$ and $\omega_2$ as described above. For untwisted symmetries in $2+1$D and $3+1$D, the cochain models of Refs.~\cite{brumfiel2016pontrjagin,brumfiel2018pontrjagin} likewise apply to these higher-form backgrounds. In Sec.~\ref{sec:oneform-lattice}, we derive the local parity and phase conditions in the $2+1$D and $3+1$D 1-form lattice models and show that they reproduce the 0-form obstruction equations, including the $\omega_2$-dependent terms.

\section{1-Form FSPT Lattice Models}
\label{sec:oneform-lattice}

In $2+1$D, each triangle can carry a complex fermion. Its transformation under the 1-form symmetry determines the extra sign in the super pentagon equation. We derive this equation first for $\omega_2=0$ and then trace the twist contribution to a single fermion in one of the five moves. The resulting decoration $n_2=\omega_2$ can be removed by an FSLU transformation that leaves a Kitaev chain on the boundary.

In $3+1$D the symmetry acts on Majorana pairings as well. We show how this action enters fermion parity conservation and the superfusion hexagon equation. In Sec.~\ref{sec:parent-hamiltonian}, we write the commuting-projector Hamiltonians of the $2+1$D bulk with its anomalous boundary, of the $1+1$D and $2+1$D anomalous FSPT states without the bulk, and of the $3+1$D Majorana root state. Table~\ref{tab:zero-one-form} compares the 0-form and 1-form constructions.

\begin{table}[tb]
\caption{Comparison of the 0-form and 1-form lattice constructions. The 1-form column gives the fermion positions used in the twisted model. In the untwisted model, the fermions can be placed at the centers of triangles.}
\label{tab:zero-one-form}
\setlength{\tabcolsep}{3pt}\renewcommand{\arraystretch}{1.2}
\begin{ruledtabular}
\begin{tabular}{lll}
 & 0-form & 1-form \\
\hline
Bosonic states & $\ket{g_i}$ & $\ket{a_{ij}}$ \\
Label of $\langle012\rangle$ & $g_{01},\,g_{12}$ & $a_{012}$ \\
Symmetry operator & $U(g)$ & $[P_R^f]^{\omega_2(h)}U_{\partial R}(h)$ \\
Fermion position & at the center & near the first vertex \\
Standard configuration & $g_0=e$ & $a_{0r}=e$ \\
Twist on $\langle ijk\rangle$ & $\omega_2(g_{ij},g_{jk})$ & $\omega_2(a_{ijk})$ \\
\end{tabular}
\end{ruledtabular}
\end{table}

\subsection{Untwisted 2+1D model}
\label{sec:21d-oneform}
\label{sec:21d-untwisted}

We start with the untwisted case, $\omega_2=0$. The 1-form symmetry then acts only on the bosonic states, and the fermions are decorated as for a 0-form symmetry with $\omega_2=0$~\cite{Wang2020}.
Since the background gauge field has values only on triangles, there is no Majorana-chain decoration, and the decoration data are $(n_2,\nu_3)$.

\subsubsection{Symmetry action}
\label{subsec:21d-untwisted-action}
\begin{figure*}[t]
\centering
\begin{tikzpicture}[x=0.62cm,y=0.62cm]
\begin{scope}[shift={(0.00,0)}]
\draw[fInk,line width=0.6pt,edge arrow] (0.000,0.000) -- (1.700,2.600);
\draw[fInk,line width=0.6pt,edge arrow] (1.700,2.600) -- (3.400,0.000);
\draw[fInk,line width=0.6pt,edge arrow] (0.000,0.000) -- (3.400,0.000);
\foreach \q in {(0.000,0.000),(1.700,2.600),(3.400,0.000)}{\fill[fInk] \q circle (1.3pt);}
\shade[ball color=fInk!70] (1.700,0.867) circle (2.6pt);
\node[anchor=west,inner sep=2pt,font=\footnotesize] at (1.700,0.867) {$c_{012}$};
\node[anchor=north east,inner sep=3pt,font=\small] at (0.000,0.000) {$g_0$};
\node[anchor=south,inner sep=3pt,font=\small] at (1.700,2.600) {$g_1$};
\node[anchor=north west,inner sep=3pt,font=\small] at (3.400,0.000) {$g_2$};
\end{scope}
\draw[-{Stealth[length=5pt]},fInk,line width=0.6pt] (4.30,1.3) -- node[above,font=\small]{$U(g)$} (6.10,1.3);
\begin{scope}[shift={(7.00,0)}]
\draw[fInk,line width=0.6pt,edge arrow] (0.000,0.000) -- (1.700,2.600);
\draw[fInk,line width=0.6pt,edge arrow] (1.700,2.600) -- (3.400,0.000);
\draw[fInk,line width=0.6pt,edge arrow] (0.000,0.000) -- (3.400,0.000);
\foreach \q in {(0.000,0.000),(1.700,2.600),(3.400,0.000)}{\fill[fInk] \q circle (1.3pt);}
\shade[ball color=fInk!70] (1.700,0.867) circle (2.6pt);
\node[anchor=west,inner sep=2pt,font=\footnotesize] at (1.700,0.867) {$c_{012}$};
\node[anchor=north east,inner sep=3pt,font=\small,text=fGold!80!black] at (0.000,0.000) {$gg_0$};
\node[anchor=south,inner sep=3pt,font=\small,text=fGold!80!black] at (1.700,2.600) {$gg_1$};
\node[anchor=north west,inner sep=3pt,font=\small,text=fGold!80!black] at (3.400,0.000) {$gg_2$};
\node[font=\small] at (1.7,-1.0) {$c_{012}\mapsto c_{012}$};
\end{scope}
\begin{scope}[shift={(13.60,0)}]
\draw[fInk,line width=0.6pt,edge arrow] (0.000,0.000) -- (1.700,2.600);
\draw[fInk,line width=0.6pt,edge arrow] (1.700,2.600) -- (3.400,0.000);
\draw[fInk,line width=0.6pt,edge arrow] (0.000,0.000) -- (3.400,0.000);
\draw[bdry] (1.700,2.600) circle (0.85);
\node[text=fGold!80!black,font=\small,anchor=east] at (0.8,3.3) {$\Sigma$};
\foreach \q in {(0.000,0.000),(1.700,2.600),(3.400,0.000)}{\fill[fInk] \q circle (1.3pt);}
\shade[ball color=fInk!70] (1.700,0.867) circle (2.6pt);
\node[anchor=west,inner sep=2pt,font=\footnotesize] at (1.700,0.867) {$c_{012}$};
\node[anchor=north east,inner sep=1.5pt,text=fGray,font=\footnotesize] at (0,0) {0};
\node[anchor=south,inner sep=2pt,text=fGray,font=\footnotesize] at (1.7,3.45) {1};
\node[anchor=north west,inner sep=1.5pt,text=fGray,font=\footnotesize] at (3.4,0) {2};
\node[anchor=east,inner sep=3pt,font=\small] at (0.850,1.300) {$a_{01}$};
\node[anchor=west,inner sep=3pt,font=\small] at (2.550,1.300) {$a_{12}$};
\node[anchor=north,inner sep=3pt,font=\small] at (1.700,0.000) {$a_{02}$};
\end{scope}
\draw[-{Stealth[length=5pt]},fInk,line width=0.6pt] (18.00,1.3) -- node[above,font=\small]{$U_\Sigma(h)$} (19.80,1.3);
\begin{scope}[shift={(21.60,0)}]
\draw[fInk,line width=0.6pt,edge arrow] (0.000,0.000) -- (1.700,2.600);
\draw[fInk,line width=0.6pt,edge arrow] (1.700,2.600) -- (3.400,0.000);
\draw[fInk,line width=0.6pt,edge arrow] (0.000,0.000) -- (3.400,0.000);
\foreach \q in {(0.000,0.000),(1.700,2.600),(3.400,0.000)}{\fill[fInk] \q circle (1.3pt);}
\shade[ball color=fInk!70] (1.700,0.867) circle (2.6pt);
\node[anchor=west,inner sep=2pt,font=\footnotesize] at (1.700,0.867) {$c_{012}$};
\node[anchor=north east,inner sep=1.5pt,text=fGray,font=\footnotesize] at (0,0) {0};
\node[anchor=south,inner sep=2pt,text=fGray,font=\footnotesize] at (1.7,2.6) {1};
\node[anchor=north west,inner sep=1.5pt,text=fGray,font=\footnotesize] at (3.4,0) {2};
\node[anchor=east,inner sep=3pt,font=\small,text=fGold!80!black] at (0.850,1.300) {$a_{01}+h$};
\node[anchor=west,inner sep=3pt,font=\small,text=fGold!80!black] at (2.550,1.300) {$a_{12}-h$};
\node[anchor=north,inner sep=3pt,font=\small] at (1.700,0.000) {$a_{02}$};
\node[font=\small] at (1.7,-1.0) {$c_{012}\mapsto c_{012}$};
\end{scope}
\node[font=\small] at (5.2,-1.9) {(a) 0-form};
\node[font=\small] at (19.3,-1.9) {(b) 1-form};
\end{tikzpicture}
\caption{Untwisted symmetry actions on a triangle in $2+1$D. (a) A 0-form operator $U(g)$ changes every vertex label $g_i$ to $gg_i$, and $g_i^{-1}g_j$ is unchanged. (b) A 1-form operator $U_\Sigma(h)$ on a closed line $\Sigma$ around vertex $1$ shifts the edge entering $\Sigma$ by $+h$ and the edge leaving it by $-h$, and hence $a_{012}$ is unchanged. In both cases, the complex fermion $c_{012}$ sits at the center of the triangle and is unchanged.}
\label{fig:21d-untwisted-action}
\end{figure*}
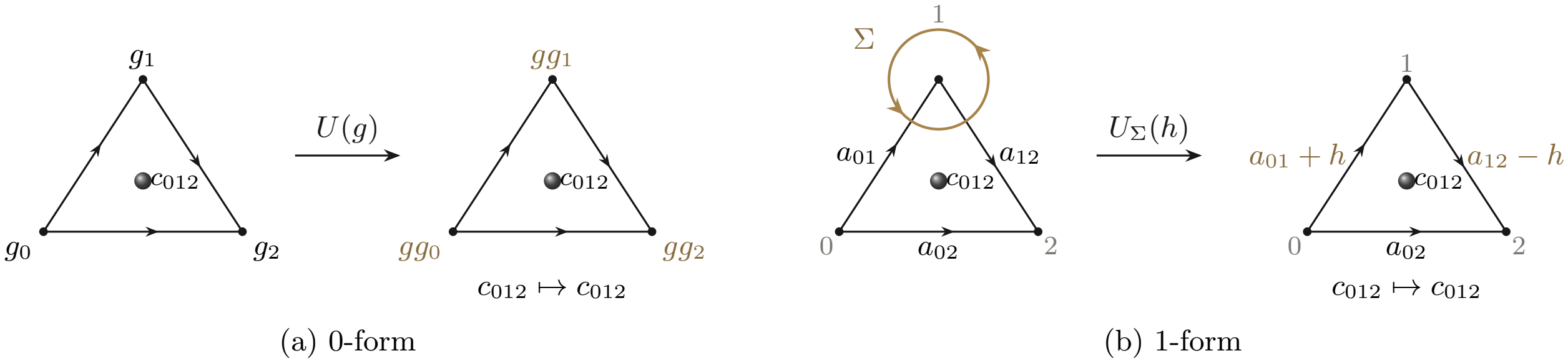

We use the link states $\lvert a_{ij}\rangle$, triangle labels $a_{ijk}$, and bosonic symmetry operators $U_\Sigma(h)$ defined in Sec.~\ref{subsec:hf-local-labels}. We write the identity of $G$ as $e=0$. In the untwisted model, $U_\Sigma(h)$ is the full symmetry operator and acts trivially on the fermions, as shown in Fig.~\ref{fig:21d-untwisted-action}.

We place one complex fermion $c_{ijk}$ at the center of each triangle $\langle ijk\rangle$. Its occupation is $n_2(ijk):=n_2(a_{ijk})$, where $n_2:G\to\mathbb Z_2$. The phase of an $F$ move on $\langle ijkl\rangle$ is
\begin{equation}
\nu_3(ijkl):=\nu_3(a_{ijk},a_{ijl},a_{ikl})\,,
\qquad \nu_3:G^3\to \Uone\,.
\label{eq:21d-cochain-data}
\end{equation}
On a given triangulation, the fixed-point wave function is
\begin{equation}
|\Psi\rangle=
\sum_{\{a_{ij}\}}\Psi(\{a_{ij}\})\,
|\{a_{ij}\}\rangle\otimes
\prod_{\langle ijk\rangle}(c_{ijk}^{\dagger})^{n_2(ijk)}|0\rangle\,,
\label{eq:21d-fixed-point-state}
\end{equation}
where $|0\rangle$ is the fermion vacuum and the fermion operators are applied in a fixed order. The $F$ moves discussed below relate amplitudes on different triangulations.

Since $U_\Sigma(h)$ leaves each triangle label unchanged and acts trivially on the fermions, the decoration factors and the $F$ moves below commute with this symmetry. As in the untwisted 0-form model, one fermion per triangle suffices since it carries no group-element species label~\cite{Wang2020}.

\subsubsection{\texorpdfstring{$F$}{F} moves and the super pentagon equation}
\label{subsec:21d-untwisted-pentagon}

An $F$ move changes the triangulation of a quadrilateral $\langle0123\rangle$ from the diagonal $\langle13\rangle$ to the diagonal $\langle02\rangle$. As in the 0-form construction, it relates the amplitudes of the two triangulations:
\begin{equation}
\Psi\left(\vcenter{\hbox{\begin{tikzpicture}[x=0.56cm,y=0.56cm]
\draw[fInk,line width=0.6pt,edge arrow] (0.000,0.000) -- (0.000,2.400);
\draw[fInk,line width=0.6pt,edge arrow] (0.000,2.400) -- (2.400,2.400);
\draw[fInk,line width=0.6pt,edge arrow] (2.400,2.400) -- (2.400,0.000);
\draw[fInk,line width=0.6pt,edge arrow] (0.000,0.000) -- (2.400,0.000);
\draw[fInk,line width=0.6pt,edge arrow] (0.000,0.000) -- (2.400,2.400);
\fill[fInk] (0.000,0.000) circle (1.2pt);
\fill[fInk] (0.000,2.400) circle (1.2pt);
\fill[fInk] (2.400,2.400) circle (1.2pt);
\fill[fInk] (2.400,0.000) circle (1.2pt);
\node[anchor=north east,inner sep=1.5pt,text=fGray,font=\footnotesize] at (0.000,0.000) {0};
\node[anchor=south east,inner sep=1.5pt,text=fGray,font=\footnotesize] at (0.000,2.400) {1};
\node[anchor=south west,inner sep=1.5pt,text=fGray,font=\footnotesize] at (2.400,2.400) {2};
\node[anchor=north west,inner sep=1.5pt,text=fGray,font=\footnotesize] at (2.400,0.000) {3};
\node[anchor=east,inner sep=2.2pt,font=\scriptsize] at (0.000,1.200) {$a_{01}$};
\node[anchor=south,inner sep=2.2pt,font=\scriptsize] at (1.200,2.400) {$a_{12}$};
\node[anchor=west,inner sep=2.2pt,font=\scriptsize] at (2.400,1.200) {$a_{23}$};
\node[anchor=north,inner sep=2.2pt,font=\scriptsize] at (1.200,0.000) {$a_{03}$};
\node[anchor=center,fill=white,inner sep=1pt,font=\scriptsize] at (1.200,1.200) {$a_{02}$};
\shade[ball color=fInk!70] (0.800,1.600) circle (2.3pt);
\node[anchor=south,inner sep=2.6pt,font=\scriptsize] at (0.800,1.600) {$c_{012}$};
\shade[ball color=fInk!70] (1.600,0.800) circle (2.3pt);
\node[anchor=north,inner sep=2.6pt,font=\scriptsize] at (1.600,0.800) {$c_{023}$};
\end{tikzpicture}}}\right)
=F_{0123}\,
\Psi\left(\vcenter{\hbox{\begin{tikzpicture}[x=0.56cm,y=0.56cm]
\draw[fInk,line width=0.6pt,edge arrow] (0.000,0.000) -- (0.000,2.400);
\draw[fInk,line width=0.6pt,edge arrow] (0.000,2.400) -- (2.400,2.400);
\draw[fInk,line width=0.6pt,edge arrow] (2.400,2.400) -- (2.400,0.000);
\draw[fInk,line width=0.6pt,edge arrow] (0.000,0.000) -- (2.400,0.000);
\draw[fInk,line width=0.6pt,edge arrow] (0.000,2.400) -- (2.400,0.000);
\fill[fInk] (0.000,0.000) circle (1.2pt);
\fill[fInk] (0.000,2.400) circle (1.2pt);
\fill[fInk] (2.400,2.400) circle (1.2pt);
\fill[fInk] (2.400,0.000) circle (1.2pt);
\node[anchor=north east,inner sep=1.5pt,text=fGray,font=\footnotesize] at (0.000,0.000) {0};
\node[anchor=south east,inner sep=1.5pt,text=fGray,font=\footnotesize] at (0.000,2.400) {1};
\node[anchor=south west,inner sep=1.5pt,text=fGray,font=\footnotesize] at (2.400,2.400) {2};
\node[anchor=north west,inner sep=1.5pt,text=fGray,font=\footnotesize] at (2.400,0.000) {3};
\node[anchor=east,inner sep=2.2pt,font=\scriptsize] at (0.000,1.200) {$a_{01}$};
\node[anchor=south,inner sep=2.2pt,font=\scriptsize] at (1.200,2.400) {$a_{12}$};
\node[anchor=west,inner sep=2.2pt,font=\scriptsize] at (2.400,1.200) {$a_{23}$};
\node[anchor=north,inner sep=2.2pt,font=\scriptsize] at (1.200,0.000) {$a_{03}$};
\node[anchor=center,fill=white,inner sep=1pt,font=\scriptsize] at (1.200,1.200) {$a_{13}$};
\shade[ball color=fInk!70] (0.800,0.800) circle (2.3pt);
\node[anchor=north,inner sep=2.6pt,font=\scriptsize] at (0.800,0.800) {$c_{013}$};
\shade[ball color=fInk!70] (1.600,1.600) circle (2.3pt);
\node[anchor=south,inner sep=2.6pt,font=\scriptsize] at (1.600,1.600) {$c_{123}$};
\end{tikzpicture}}}\right)\,,
\label{eq:21d-fmove-amplitude}
\end{equation}
where $F_{0123}$ annihilates the fermions on $\langle013\rangle$ and $\langle123\rangle$ and creates those on $\langle012\rangle$ and $\langle023\rangle$ according to their occupations. The vertices in Eq.~\eqref{eq:21d-fmove-amplitude} are ordered clockwise. For counterclockwise order, the operator convention of Ref.~\cite{Wang2020} gives
\begin{equation}
\begin{aligned}
F_{0123}={}&\nu_3(0123)
(c_{012}^\dagger)^{n_2(012)}
(c_{023}^\dagger)^{n_2(023)}\\
&\times(c_{013})^{n_2(013)}(c_{123})^{n_2(123)}\,.
\end{aligned}
\label{eq:21d-untwisted-fmove}
\end{equation}
For the clockwise order in Eq.~\eqref{eq:21d-fmove-amplitude}, we replace $\nu_3$ by $\nu_3^{-1}$ and reverse the order of the two creation operators and of the two annihilation operators. In either orientation, the move preserves fermion parity precisely when
\begin{equation}
\begin{aligned}
[\mathrm dn_2](0123)={}&n_2(012)+n_2(013)\\
&+n_2(023)+n_2(123)=0\,.
\end{aligned}
\label{eq:21d-closed-occupation}
\end{equation}

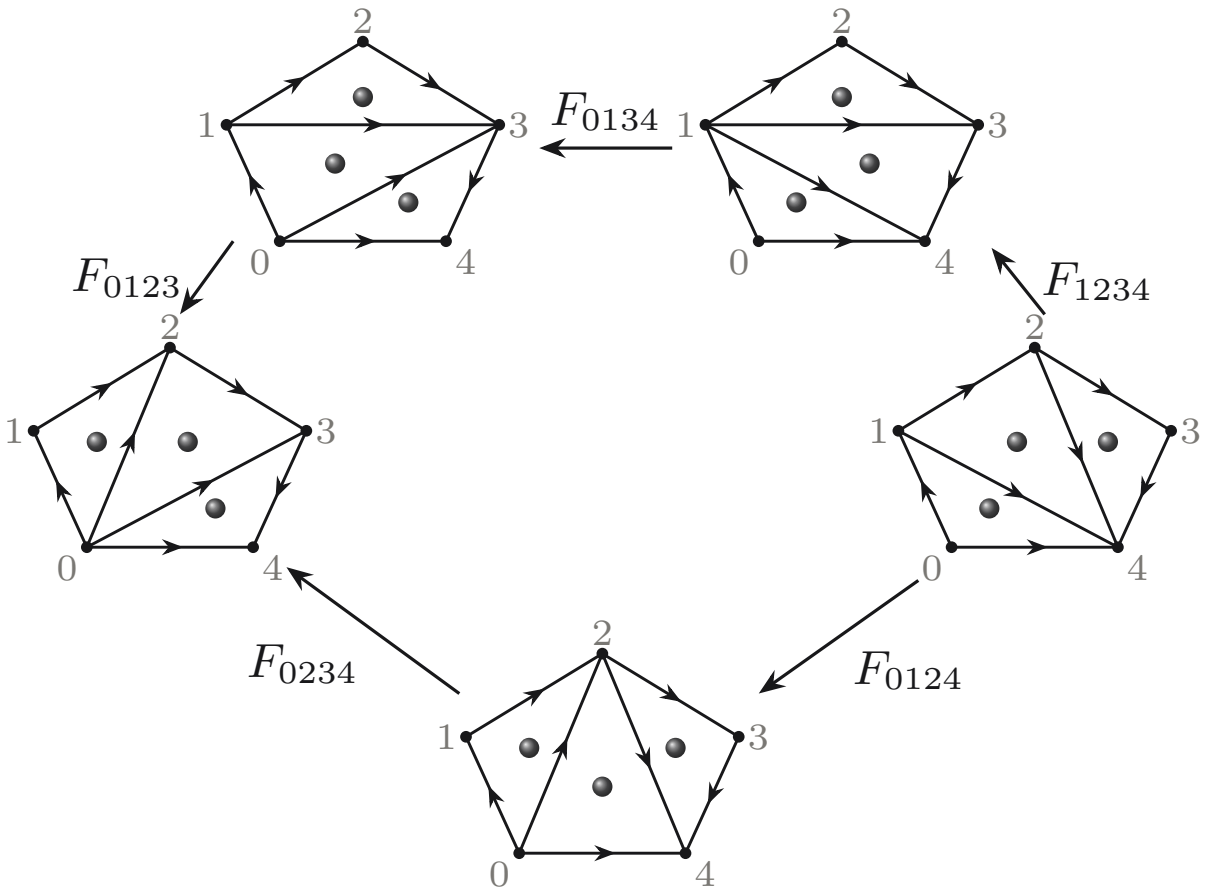
\begin{figure}[t]
\centering
\begin{tikzpicture}[x=0.44cm,y=0.44cm]
\begin{scope}[shift={(0.00,4.60)}]
\draw[fInk,line width=0.55pt,edge arrow] (0.000,0.000) -- (-0.800,1.750);
\draw[fInk,line width=0.55pt,edge arrow] (0.000,0.000) -- (1.250,3.000);
\draw[fInk,line width=0.55pt,edge arrow] (0.000,0.000) -- (3.300,1.750);
\draw[fInk,line width=0.55pt,edge arrow] (0.000,0.000) -- (2.500,0.000);
\draw[fInk,line width=0.55pt,edge arrow] (-0.800,1.750) -- (1.250,3.000);
\draw[fInk,line width=0.55pt,edge arrow] (1.250,3.000) -- (3.300,1.750);
\draw[fInk,line width=0.55pt,edge arrow] (3.300,1.750) -- (2.500,0.000);
\fill[fInk] (0.000,0.000) circle (1.1pt);
\fill[fInk] (-0.800,1.750) circle (1.1pt);
\fill[fInk] (1.250,3.000) circle (1.1pt);
\fill[fInk] (3.300,1.750) circle (1.1pt);
\fill[fInk] (2.500,0.000) circle (1.1pt);
\node[anchor=north east,inner sep=1.5pt,text=fGray,font=\scriptsize] at (0.000,0.000) {0};
\node[anchor=east,inner sep=1.5pt,text=fGray,font=\scriptsize] at (-0.800,1.750) {1};
\node[anchor=south,inner sep=1.5pt,text=fGray,font=\scriptsize] at (1.250,3.000) {2};
\node[anchor=west,inner sep=1.5pt,text=fGray,font=\scriptsize] at (3.300,1.750) {3};
\node[anchor=north west,inner sep=1.5pt,text=fGray,font=\scriptsize] at (2.500,0.000) {4};
\shade[ball color=fInk!70] (0.150,1.583) circle (1.9pt);
\shade[ball color=fInk!70] (1.517,1.583) circle (1.9pt);
\shade[ball color=fInk!70] (1.933,0.583) circle (1.9pt);
\end{scope}
\begin{scope}[shift={(6.50,0.00)}]
\draw[fInk,line width=0.55pt,edge arrow] (0.000,0.000) -- (-0.800,1.750);
\draw[fInk,line width=0.55pt,edge arrow] (0.000,0.000) -- (1.250,3.000);
\draw[fInk,line width=0.55pt,edge arrow] (0.000,0.000) -- (2.500,0.000);
\draw[fInk,line width=0.55pt,edge arrow] (-0.800,1.750) -- (1.250,3.000);
\draw[fInk,line width=0.55pt,edge arrow] (1.250,3.000) -- (3.300,1.750);
\draw[fInk,line width=0.55pt,edge arrow] (1.250,3.000) -- (2.500,0.000);
\draw[fInk,line width=0.55pt,edge arrow] (3.300,1.750) -- (2.500,0.000);
\fill[fInk] (0.000,0.000) circle (1.1pt);
\fill[fInk] (-0.800,1.750) circle (1.1pt);
\fill[fInk] (1.250,3.000) circle (1.1pt);
\fill[fInk] (3.300,1.750) circle (1.1pt);
\fill[fInk] (2.500,0.000) circle (1.1pt);
\node[anchor=north east,inner sep=1.5pt,text=fGray,font=\scriptsize] at (0.000,0.000) {0};
\node[anchor=east,inner sep=1.5pt,text=fGray,font=\scriptsize] at (-0.800,1.750) {1};
\node[anchor=south,inner sep=1.5pt,text=fGray,font=\scriptsize] at (1.250,3.000) {2};
\node[anchor=west,inner sep=1.5pt,text=fGray,font=\scriptsize] at (3.300,1.750) {3};
\node[anchor=north west,inner sep=1.5pt,text=fGray,font=\scriptsize] at (2.500,0.000) {4};
\shade[ball color=fInk!70] (0.150,1.583) circle (1.9pt);
\shade[ball color=fInk!70] (1.250,1.000) circle (1.9pt);
\shade[ball color=fInk!70] (2.350,1.583) circle (1.9pt);
\end{scope}
\begin{scope}[shift={(13.00,4.60)}]
\draw[fInk,line width=0.55pt,edge arrow] (0.000,0.000) -- (-0.800,1.750);
\draw[fInk,line width=0.55pt,edge arrow] (0.000,0.000) -- (2.500,0.000);
\draw[fInk,line width=0.55pt,edge arrow] (-0.800,1.750) -- (1.250,3.000);
\draw[fInk,line width=0.55pt,edge arrow] (-0.800,1.750) -- (2.500,0.000);
\draw[fInk,line width=0.55pt,edge arrow] (1.250,3.000) -- (3.300,1.750);
\draw[fInk,line width=0.55pt,edge arrow] (1.250,3.000) -- (2.500,0.000);
\draw[fInk,line width=0.55pt,edge arrow] (3.300,1.750) -- (2.500,0.000);
\fill[fInk] (0.000,0.000) circle (1.1pt);
\fill[fInk] (-0.800,1.750) circle (1.1pt);
\fill[fInk] (1.250,3.000) circle (1.1pt);
\fill[fInk] (3.300,1.750) circle (1.1pt);
\fill[fInk] (2.500,0.000) circle (1.1pt);
\node[anchor=north east,inner sep=1.5pt,text=fGray,font=\scriptsize] at (0.000,0.000) {0};
\node[anchor=east,inner sep=1.5pt,text=fGray,font=\scriptsize] at (-0.800,1.750) {1};
\node[anchor=south,inner sep=1.5pt,text=fGray,font=\scriptsize] at (1.250,3.000) {2};
\node[anchor=west,inner sep=1.5pt,text=fGray,font=\scriptsize] at (3.300,1.750) {3};
\node[anchor=north west,inner sep=1.5pt,text=fGray,font=\scriptsize] at (2.500,0.000) {4};
\shade[ball color=fInk!70] (0.567,0.583) circle (1.9pt);
\shade[ball color=fInk!70] (0.983,1.583) circle (1.9pt);
\shade[ball color=fInk!70] (2.350,1.583) circle (1.9pt);
\end{scope}
\begin{scope}[shift={(10.10,9.20)}]
\draw[fInk,line width=0.55pt,edge arrow] (0.000,0.000) -- (-0.800,1.750);
\draw[fInk,line width=0.55pt,edge arrow] (0.000,0.000) -- (2.500,0.000);
\draw[fInk,line width=0.55pt,edge arrow] (-0.800,1.750) -- (1.250,3.000);
\draw[fInk,line width=0.55pt,edge arrow] (-0.800,1.750) -- (3.300,1.750);
\draw[fInk,line width=0.55pt,edge arrow] (-0.800,1.750) -- (2.500,0.000);
\draw[fInk,line width=0.55pt,edge arrow] (1.250,3.000) -- (3.300,1.750);
\draw[fInk,line width=0.55pt,edge arrow] (3.300,1.750) -- (2.500,0.000);
\fill[fInk] (0.000,0.000) circle (1.1pt);
\fill[fInk] (-0.800,1.750) circle (1.1pt);
\fill[fInk] (1.250,3.000) circle (1.1pt);
\fill[fInk] (3.300,1.750) circle (1.1pt);
\fill[fInk] (2.500,0.000) circle (1.1pt);
\node[anchor=north east,inner sep=1.5pt,text=fGray,font=\scriptsize] at (0.000,0.000) {0};
\node[anchor=east,inner sep=1.5pt,text=fGray,font=\scriptsize] at (-0.800,1.750) {1};
\node[anchor=south,inner sep=1.5pt,text=fGray,font=\scriptsize] at (1.250,3.000) {2};
\node[anchor=west,inner sep=1.5pt,text=fGray,font=\scriptsize] at (3.300,1.750) {3};
\node[anchor=north west,inner sep=1.5pt,text=fGray,font=\scriptsize] at (2.500,0.000) {4};
\shade[ball color=fInk!70] (0.567,0.583) circle (1.9pt);
\shade[ball color=fInk!70] (1.250,2.167) circle (1.9pt);
\shade[ball color=fInk!70] (1.667,1.167) circle (1.9pt);
\end{scope}
\begin{scope}[shift={(2.90,9.20)}]
\draw[fInk,line width=0.55pt,edge arrow] (0.000,0.000) -- (-0.800,1.750);
\draw[fInk,line width=0.55pt,edge arrow] (0.000,0.000) -- (3.300,1.750);
\draw[fInk,line width=0.55pt,edge arrow] (0.000,0.000) -- (2.500,0.000);
\draw[fInk,line width=0.55pt,edge arrow] (-0.800,1.750) -- (1.250,3.000);
\draw[fInk,line width=0.55pt,edge arrow] (-0.800,1.750) -- (3.300,1.750);
\draw[fInk,line width=0.55pt,edge arrow] (1.250,3.000) -- (3.300,1.750);
\draw[fInk,line width=0.55pt,edge arrow] (3.300,1.750) -- (2.500,0.000);
\fill[fInk] (0.000,0.000) circle (1.1pt);
\fill[fInk] (-0.800,1.750) circle (1.1pt);
\fill[fInk] (1.250,3.000) circle (1.1pt);
\fill[fInk] (3.300,1.750) circle (1.1pt);
\fill[fInk] (2.500,0.000) circle (1.1pt);
\node[anchor=north east,inner sep=1.5pt,text=fGray,font=\scriptsize] at (0.000,0.000) {0};
\node[anchor=east,inner sep=1.5pt,text=fGray,font=\scriptsize] at (-0.800,1.750) {1};
\node[anchor=south,inner sep=1.5pt,text=fGray,font=\scriptsize] at (1.250,3.000) {2};
\node[anchor=west,inner sep=1.5pt,text=fGray,font=\scriptsize] at (3.300,1.750) {3};
\node[anchor=north west,inner sep=1.5pt,text=fGray,font=\scriptsize] at (2.500,0.000) {4};
\shade[ball color=fInk!70] (0.833,1.167) circle (1.9pt);
\shade[ball color=fInk!70] (1.933,0.583) circle (1.9pt);
\shade[ball color=fInk!70] (1.250,2.167) circle (1.9pt);
\end{scope}
\draw[fInk,line width=0.6pt,-{Stealth[length=5pt]}] (14.4,8.1) -- node[right=1pt,font=\small]{$F_{1234}$} (13.6,9.1);
\draw[fInk,line width=0.6pt,-{Stealth[length=5pt]}] (8.8,10.6) -- node[above,font=\small]{$F_{0134}$} (6.8,10.6);
\draw[fInk,line width=0.6pt,-{Stealth[length=5pt]}] (2.2,9.2) -- node[left=1pt,font=\small]{$F_{0123}$} (1.4,8.1);
\draw[fInk,line width=0.6pt,-{Stealth[length=5pt]}] (12.5,4.1) -- node[below right=-1pt,font=\small]{$F_{0124}$} (10.1,2.4);
\draw[fInk,line width=0.6pt,-{Stealth[length=5pt]}] (5.6,2.4) -- node[below left=-1pt,font=\small]{$F_{0234}$} (3.0,4.3);
\end{tikzpicture}
\caption{The super pentagon equation of the untwisted model. The five triangulations of $\langle01234\rangle$ are related by $F$ moves, and the two paths from the right triangulation to the left one must give the same result. Each complex fermion (ball) sits at the center of its triangle.}
\label{fig:21d-untwisted-pentagon}
\end{figure}

The $F$ moves must be consistent with each other. On a pentagon $\langle01234\rangle$, two sequences of $F$ moves change the triangulation $\{014,124,234\}$ into $\{012,023,034\}$ (Fig.~\ref{fig:21d-untwisted-pentagon}): $F_{0124}$ followed by $F_{0234}$, or $F_{1234}$, $F_{0134}$, and $F_{0123}$. The two results must agree, which is the super pentagon equation
\begin{equation}
F_{0234}F_{0124}=F_{0123}F_{0134}F_{1234}\,.
\label{eq:21d-pentagon-equation}
\end{equation}
We evaluate all five moves in the counterclockwise convention of Eq.~\eqref{eq:21d-untwisted-fmove}. For the reflected pentagon, reversing both pairs in each move gives the sign $(-1)^{n_2(012)n_2(023)+n_2(013)n_2(123)}$ in local vertex labels.
By Eq.~\eqref{eq:21d-closed-occupation}, the exponent equals $(\mathrm dn_2)(0123)/2$ modulo two when we evaluate the differential using the integer values $0,1$. Thus, these signs cancel around the pentagon since $\mathrm d^2=0$.

\begin{figure*}[t]
\centering
\begin{tikzpicture}[x=0.86cm,y=0.8cm,font=\small]
\draw[fGold,line width=0.8pt] (0.000,2.070) .. controls (0.000,1.050) and (1.200,1.300) .. (1.200,0.280);
\draw[fGold,line width=0.8pt] (1.886,2.070) .. controls (1.886,1.050) and (6.000,1.300) .. (6.000,0.280);
\draw[fGold,line width=0.8pt] (5.657,2.070) .. controls (5.657,1.050) and (13.200,1.300) .. (13.200,0.280);
\draw[fGold,line width=0.8pt] (7.543,2.070) .. controls (7.543,1.050) and (0.000,1.300) .. (0.000,0.280);
\draw[fGold,line width=0.8pt] (11.314,2.070) .. controls (11.314,1.050) and (7.200,1.300) .. (7.200,0.280);
\draw[fGold,line width=0.8pt] (13.200,2.070) .. controls (13.200,1.050) and (12.000,1.300) .. (12.000,0.280);
\draw[fGold,line width=0.8pt] (3.771,2.070) .. controls (3.771,1.160) and (9.429,1.160) .. (9.429,2.070);
\draw[fGold,line width=0.8pt] (2.400,0.280) .. controls (2.400,0.930) and (4.800,0.930) .. (4.800,0.280);
\draw[fGold,line width=0.8pt] (3.600,0.280) .. controls (3.600,1.230) and (9.600,1.230) .. (9.600,0.280);
\draw[fGold,line width=0.8pt] (8.400,0.280) .. controls (8.400,0.930) and (10.800,0.930) .. (10.800,0.280);
\foreach \p in {(1.035,0.818),(3.882,1.186),(5.150,0.913),(9.318,1.186),(12.165,0.818),(7.385,1.411),(5.815,1.411),(8.050,0.913),(4.161,0.717),(9.039,0.717),(6.600,1.552)}{\fill[white] \p circle (2.6pt); \fill[fGray!70] \p circle (1.6pt);}
\node[inner sep=1pt] at (0.000,2.350) {$c^\dagger_{023}$};
\node[inner sep=1pt] at (1.886,2.350) {$c^\dagger_{034}$};
\node[inner sep=1pt] at (3.771,2.350) {$c_{024}$};
\node[inner sep=1pt,text=fBordeaux] at (5.657,2.350) {$c_{234}$};
\node[inner sep=1pt,text=fBordeaux] at (7.543,2.350) {$c^\dagger_{012}$};
\node[inner sep=1pt] at (9.429,2.350) {$c^\dagger_{024}$};
\node[inner sep=1pt] at (11.314,2.350) {$c_{014}$};
\node[inner sep=1pt] at (13.200,2.350) {$c_{124}$};
\node[inner sep=1pt,text=fBordeaux] at (0.000,0.000) {$c^\dagger_{012}$};
\node[inner sep=1pt] at (1.200,0.000) {$c^\dagger_{023}$};
\node[inner sep=1pt] at (2.400,0.000) {$c_{013}$};
\node[inner sep=1pt] at (3.600,0.000) {$c_{123}$};
\node[inner sep=1pt] at (4.800,0.000) {$c^\dagger_{013}$};
\node[inner sep=1pt] at (6.000,0.000) {$c^\dagger_{034}$};
\node[inner sep=1pt] at (7.200,0.000) {$c_{014}$};
\node[inner sep=1pt] at (8.400,0.000) {$c_{134}$};
\node[inner sep=1pt] at (9.600,0.000) {$c^\dagger_{123}$};
\node[inner sep=1pt] at (10.800,0.000) {$c^\dagger_{134}$};
\node[inner sep=1pt] at (12.000,0.000) {$c_{124}$};
\node[inner sep=1pt,text=fBordeaux] at (13.200,0.000) {$c_{234}$};
\draw[fGoldLight,line width=0.5pt] (-0.400,2.670) -- (-0.400,2.790) -- (6.057,2.790) -- (6.057,2.670); \node[font=\footnotesize,text=fGray] at (2.829,3.070) {$F_{0234}$};
\draw[fGoldLight,line width=0.5pt] (7.143,2.670) -- (7.143,2.790) -- (13.600,2.790) -- (13.600,2.670); \node[font=\footnotesize,text=fGray] at (10.371,3.070) {$F_{0124}$};
\draw[fGoldLight,line width=0.5pt] (-0.400,-0.320) -- (-0.400,-0.440) -- (4.000,-0.440) -- (4.000,-0.320); \node[font=\footnotesize,text=fGray] at (1.800,-0.720) {$F_{0123}$};
\draw[fGoldLight,line width=0.5pt] (4.400,-0.320) -- (4.400,-0.440) -- (8.800,-0.440) -- (8.800,-0.320); \node[font=\footnotesize,text=fGray] at (6.600,-0.720) {$F_{0134}$};
\draw[fGoldLight,line width=0.5pt] (9.200,-0.320) -- (9.200,-0.440) -- (13.600,-0.440) -- (13.600,-0.320); \node[font=\footnotesize,text=fGray] at (11.400,-0.720) {$F_{1234}$};
\end{tikzpicture}
\caption{Fermion reordering in the $2+1$D pentagon. The upper row lists the fermion operators of $F_{0234}F_{0124}$, and the lower row those of $F_{0123}F_{0134}F_{1234}$; each is present when the $n_2$ of its triangle is one. A line joins the same fermion on the two sides, or a fermion created and annihilated within one side. Each crossing of two lines gives one sign. For closed $n_2$, the product of all these signs is $(-1)^{n_2(012)n_2(234)}$.}
\label{fig:21d-reorder}
\end{figure*}
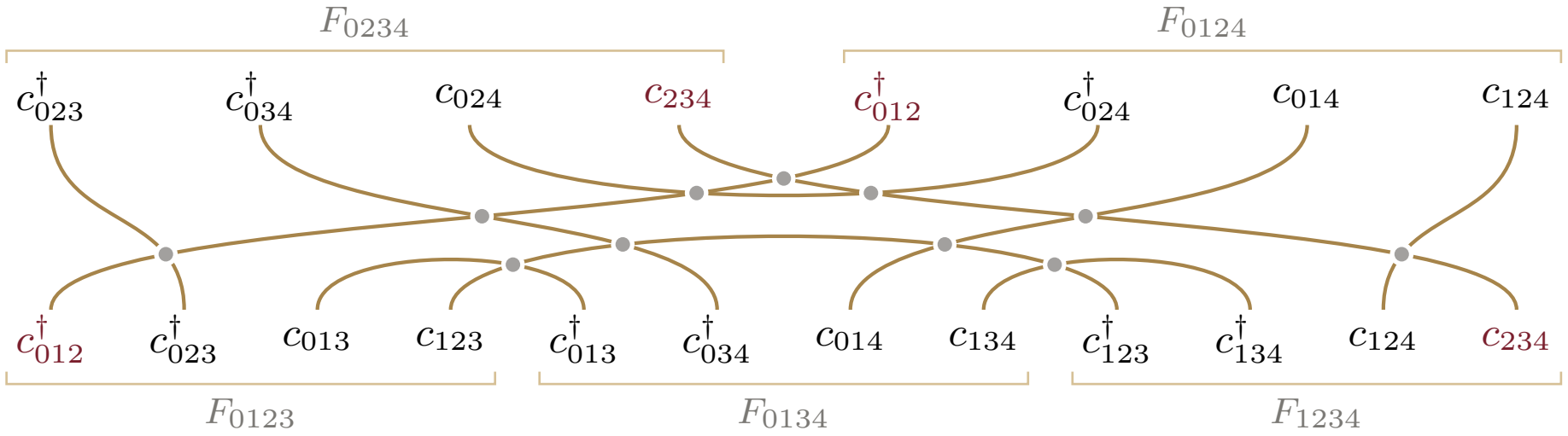

The two paths in Eq.~\eqref{eq:21d-pentagon-equation} differ in their intermediate triangles. When occupied, the mode $c_{024}$ is created and annihilated along the left path, whereas $c_{013}$, $c_{123}$, and $c_{134}$ are created and annihilated along the right path. After contracting these pairs, we order the remaining operators in the same way on both sides. Each crossing in Fig.~\ref{fig:21d-reorder} contributes a minus sign when both lines are occupied. Using $\mathrm dn_2=0$, we obtain the total sign
\begin{equation}
(-1)^{n_2(012)n_2(234)}=(-1)^{(n_2\cupp n_2)(01234)}\,.
\label{eq:21d-reordering-sign}
\end{equation}

The ratio of the two products of $F$-move phases must therefore equal this sign,
\begin{equation}
\frac{\nu_3(1234)\,\nu_3(0134)\,\nu_3(0123)}{\nu_3(0234)\,\nu_3(0124)}
=(-1)^{n_2(012)n_2(234)}\,.
\label{eq:21d-untwisted-pentagon-phases}
\end{equation}
The left side is $\mathrm d\nu_3(01234)$ in the multiplicative $\Uone$ convention used for these lattice amplitudes, and hence
\begin{equation}
\mathrm d\nu_3=(-1)^{n_2\cupp n_2}\,.
\label{eq:21d-untwisted-dnu}
\end{equation}
This is the 0-form equation with $\omega_2=0$~\cite{Wang2020}, evaluated on the 1-form labels. It obstructs every nonzero class $n_2$ (Appendix~\ref{subsec:21d-complete-solution}). The twist adds one more sign to this equation, as we show next.

\subsection{Twisted 2+1D model}
\label{sec:21d-twisted}

We now turn on the twist, $\omega_2\ne0$. For 0-form symmetry, the twist makes the symmetry act on the fermions as $U(g)c^\sigma U(g)^\dagger=(-1)^{\omega_2(g,\sigma)}c^{g\sigma}$. This sign depends on the species $\sigma$, and hence each simplex carries $|G_b|$ species of fermions (Sec.~\ref{sec:review_zeroform}).
For 1-form symmetry, the same group element $h$ acts on every fermion inside $R$ by the sign $(-1)^{\omega_2(h)}$. Since this sign is independent of the fermion species and the edge labels, one complex fermion per triangle suffices. To determine which fermions acquire the sign, we must specify their positions relative to $\partial R$. We then use the symmetry action to evaluate the five $F$ moves in a common configuration of the pentagon.

\subsubsection{Symmetry action}
\label{subsec:21d-oneform-symmetry}
\label{subsec:21d-oneform-action}

For a 1-form symmetry defect labeled by $h\in G$, the fermion-parity contribution is determined by $\omega_2(h)$. Since $\omega_2$ is a homomorphism,
\begin{equation}
\omega_2(h_1+h_2)=\omega_2(h_1)+\omega_2(h_2)\pmod2\,.
\label{eq:21d-parity-character}
\end{equation}
For $G=\Ztwo$, the nontrivial choice is $\omega_2(h)=h$.

The link states and invariant triangle labels are those of Sec.~\ref{subsec:hf-local-labels}. The decoration functions $n_2,\nu_3$ and the fixed-point wave function are those of Sec.~\ref{sec:21d-untwisted}. There is again one complex fermion $c_{ijk}$ in each triangle $\langle ijk\rangle$, but it is now placed near the first vertex $i$, as we explain below.

The fermionic symmetry operator includes the parity of the modes inside $R$:
\begin{equation}
\mathcal U_R(h)=[P_R^f]^{\omega_2(h)}U_{\partial R}(h)\,.
\label{eq:21d-fermionic-surface}
\end{equation}
Here $U_{\partial R}(h)$ is the bosonic operator defined in Eq.~\eqref{eq:hf-bosonic-symmetry}, supported on the boundary line $\partial R$. Its orientation shifts an edge entering $R$ by $+h$ and an edge leaving $R$ by $-h$. For $\omega_2=0$, $\mathcal U_R(h)$ reduces to this untwisted operator. Accordingly,
\begin{equation}
\mathcal U_R(h)c_{ijk}\mathcal U_R(h)^\dagger
=\begin{cases}
(-1)^{\omega_2(h)}c_{ijk}\,,&\text{inside }R\,,\\
c_{ijk}\,,&\text{outside }R\,.
\end{cases}
\label{eq:21d-complex-action}
\end{equation}
Creation operators transform in the same way. Eq.~\eqref{eq:21d-parity-character} ensures that the parity factors compose with the bosonic shifts. The filling $R$ is part of this fermionic operator. Its action on the edge labels is an exact shift, while the general closed shift in Eq.~\eqref{eq:hf-closed-link-shift} need not admit a filling.

A closed shift $\lambda$ preserves the spin structure precisely when $\omega_2(\lambda)$ is the coboundary of a $\Z_2$-valued vertex field (Sec.~\ref{subsec:higherform-response-convention}). We then include the fermion parity at the vertices where this field equals one. Otherwise, the shift relates different spin structures.

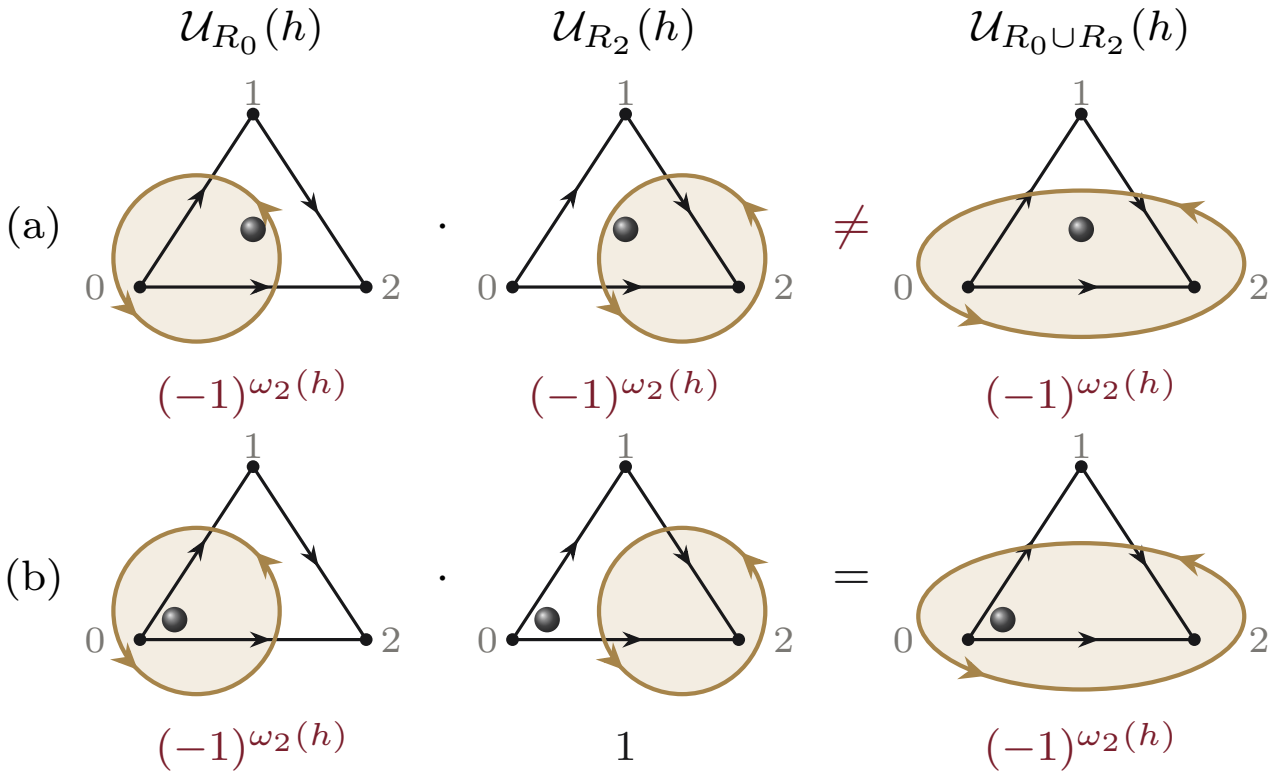
\begin{figure}[t]
\centering
\begin{tikzpicture}[x=0.44cm,y=0.44cm]
\begin{scope}[shift={(0.00,0.00)}]
\fill[fIvory] (0.850,0.430) circle (1.25);
\draw[fInk,line width=0.6pt,edge arrow] (0,0) -- (1.7,2.6);
\draw[fInk,line width=0.6pt,edge arrow] (1.7,2.6) -- (3.4,0);
\draw[fInk,line width=0.6pt,edge arrow] (0,0) -- (3.4,0);
\draw[bdry] (0.850,0.430) circle (1.25);
\foreach \q in {(0,0),(1.7,2.6),(3.4,0)}{\fill[fInk] \q circle (1.2pt);}
\shade[ball color=fInk!70] (1.700,0.867) circle (2.4pt);
\node[anchor=east,inner sep=1pt,text=fGray,font=\scriptsize] at (-0.42,0) {0};
\node[anchor=south,inner sep=1.5pt,text=fGray,font=\scriptsize] at (1.7,2.6) {1};
\node[anchor=west,inner sep=1pt,text=fGray,font=\scriptsize] at (3.52,0) {2};
\node[font=\footnotesize,text=fBordeaux] at (1.7,-1.6) {$(-1)^{\omega_2(h)}$};
\end{scope}
\begin{scope}[shift={(5.60,0.00)}]
\fill[fIvory] (2.550,0.430) circle (1.25);
\draw[fInk,line width=0.6pt,edge arrow] (0,0) -- (1.7,2.6);
\draw[fInk,line width=0.6pt,edge arrow] (1.7,2.6) -- (3.4,0);
\draw[fInk,line width=0.6pt,edge arrow] (0,0) -- (3.4,0);
\draw[bdry] (2.550,0.430) circle (1.25);
\foreach \q in {(0,0),(1.7,2.6),(3.4,0)}{\fill[fInk] \q circle (1.2pt);}
\shade[ball color=fInk!70] (1.700,0.867) circle (2.4pt);
\node[anchor=east,inner sep=1pt,text=fGray,font=\scriptsize] at (-0.12,0) {0};
\node[anchor=south,inner sep=1.5pt,text=fGray,font=\scriptsize] at (1.7,2.6) {1};
\node[anchor=west,inner sep=1pt,text=fGray,font=\scriptsize] at (3.82,0) {2};
\node[font=\footnotesize,text=fBordeaux] at (1.7,-1.6) {$(-1)^{\omega_2(h)}$};
\end{scope}
\begin{scope}[shift={(12.45,0.00)}]
\fill[fIvory] (1.700,0.350) ellipse (2.45 and 1.1);
\draw[fInk,line width=0.6pt,edge arrow] (0,0) -- (1.7,2.6);
\draw[fInk,line width=0.6pt,edge arrow] (1.7,2.6) -- (3.4,0);
\draw[fInk,line width=0.6pt,edge arrow] (0,0) -- (3.4,0);
\draw[bdry] (1.700,0.350) ellipse (2.45 and 1.1);
\foreach \q in {(0,0),(1.7,2.6),(3.4,0)}{\fill[fInk] \q circle (1.2pt);}
\shade[ball color=fInk!70] (1.700,0.867) circle (2.4pt);
\node[anchor=east,inner sep=1pt,text=fGray,font=\scriptsize] at (-0.72,0) {0};
\node[anchor=south,inner sep=1.5pt,text=fGray,font=\scriptsize] at (1.7,2.6) {1};
\node[anchor=west,inner sep=1pt,text=fGray,font=\scriptsize] at (4.12,0) {2};
\node[font=\footnotesize,text=fBordeaux] at (1.7,-1.6) {$(-1)^{\omega_2(h)}$};
\end{scope}
\node[font=\small] at (4.55,0.90) {$\cdot$};
\node[font=\small,text=fBordeaux] at (10.7,0.90) {$\neq$};
\node[font=\footnotesize] at (-1.6,0.90) {(a)};
\begin{scope}[shift={(0.00,-5.30)}]
\fill[fIvory] (0.850,0.430) circle (1.25);
\draw[fInk,line width=0.6pt,edge arrow] (0,0) -- (1.7,2.6);
\draw[fInk,line width=0.6pt,edge arrow] (1.7,2.6) -- (3.4,0);
\draw[fInk,line width=0.6pt,edge arrow] (0,0) -- (3.4,0);
\draw[bdry] (0.850,0.430) circle (1.25);
\foreach \q in {(0,0),(1.7,2.6),(3.4,0)}{\fill[fInk] \q circle (1.2pt);}
\shade[ball color=fInk!70] (0.520,0.300) circle (2.4pt);
\node[anchor=east,inner sep=1pt,text=fGray,font=\scriptsize] at (-0.42,0) {0};
\node[anchor=south,inner sep=1.5pt,text=fGray,font=\scriptsize] at (1.7,2.6) {1};
\node[anchor=west,inner sep=1pt,text=fGray,font=\scriptsize] at (3.52,0) {2};
\node[font=\footnotesize,text=fBordeaux] at (1.7,-1.6) {$(-1)^{\omega_2(h)}$};
\end{scope}
\begin{scope}[shift={(5.60,-5.30)}]
\fill[fIvory] (2.550,0.430) circle (1.25);
\draw[fInk,line width=0.6pt,edge arrow] (0,0) -- (1.7,2.6);
\draw[fInk,line width=0.6pt,edge arrow] (1.7,2.6) -- (3.4,0);
\draw[fInk,line width=0.6pt,edge arrow] (0,0) -- (3.4,0);
\draw[bdry] (2.550,0.430) circle (1.25);
\foreach \q in {(0,0),(1.7,2.6),(3.4,0)}{\fill[fInk] \q circle (1.2pt);}
\shade[ball color=fInk!70] (0.520,0.300) circle (2.4pt);
\node[anchor=east,inner sep=1pt,text=fGray,font=\scriptsize] at (-0.12,0) {0};
\node[anchor=south,inner sep=1.5pt,text=fGray,font=\scriptsize] at (1.7,2.6) {1};
\node[anchor=west,inner sep=1pt,text=fGray,font=\scriptsize] at (3.82,0) {2};
\node[font=\footnotesize,text=fInk] at (1.7,-1.6) {$1$};
\end{scope}
\begin{scope}[shift={(12.45,-5.30)}]
\fill[fIvory] (1.700,0.350) ellipse (2.45 and 1.1);
\draw[fInk,line width=0.6pt,edge arrow] (0,0) -- (1.7,2.6);
\draw[fInk,line width=0.6pt,edge arrow] (1.7,2.6) -- (3.4,0);
\draw[fInk,line width=0.6pt,edge arrow] (0,0) -- (3.4,0);
\draw[bdry] (1.700,0.350) ellipse (2.45 and 1.1);
\foreach \q in {(0,0),(1.7,2.6),(3.4,0)}{\fill[fInk] \q circle (1.2pt);}
\shade[ball color=fInk!70] (0.520,0.300) circle (2.4pt);
\node[anchor=east,inner sep=1pt,text=fGray,font=\scriptsize] at (-0.72,0) {0};
\node[anchor=south,inner sep=1.5pt,text=fGray,font=\scriptsize] at (1.7,2.6) {1};
\node[anchor=west,inner sep=1pt,text=fGray,font=\scriptsize] at (4.12,0) {2};
\node[font=\footnotesize,text=fBordeaux] at (1.7,-1.6) {$(-1)^{\omega_2(h)}$};
\end{scope}
\node[font=\small] at (4.55,-4.40) {$\cdot$};
\node[font=\small,text=fInk] at (10.7,-4.40) {$=$};
\node[font=\footnotesize] at (-1.6,-4.40) {(b)};
\node[font=\footnotesize] at (1.70,3.85) {$\mathcal U_{R_0}(h)$};
\node[font=\footnotesize] at (7.30,3.85) {$\mathcal U_{R_2}(h)$};
\node[font=\footnotesize] at (14.15,3.85) {$\mathcal U_{R_0\cup R_2}(h)$};
\end{tikzpicture}
\caption{Fusion of the fermionic symmetry operators of two regions, $R_0$ around vertex $0$ and $R_2$ around vertex $2$. The regions overlap near the center of the triangle, where there is no vertex. (a) A fermion at the center lies in both regions: the product $\mathcal U_{R_0}(h)\,\mathcal U_{R_2}(h)$ gives no sign, while $\mathcal U_{R_0\cup R_2}(h)$ gives $(-1)^{\omega_2(h)}$. (b) A fermion near vertex $0$ lies only in $R_0$, and the two sides agree.}
\label{fig:21d-fusion}
\end{figure}

\begin{figure*}[t]
\centering
\begin{tabular}{@{}c@{\hspace{1.1cm}}c@{\hspace{0.8cm}}c@{}}
\begin{tikzpicture}[x=0.72cm,y=0.72cm]
  \coordinate (P0) at (0,0); \coordinate (P1) at (1.7,2.6); \coordinate (P2) at (3.4,0);
  \fill[fIvory] (P1) circle (0.85);
  \draw[fInk,line width=0.6pt,edge arrow] (P0) -- (P1);
  \draw[fInk,line width=0.6pt,edge arrow] (P1) -- (P2);
  \draw[fInk,line width=0.6pt,edge arrow] (P0) -- (P2);
  \draw[bdry] (P1) circle (0.85);
  \foreach \q in {P0,P1,P2}{\fill[fInk] (\q) circle (1.3pt);}
  \node[anchor=east,inner sep=3pt,font=\small] at (0.85,1.3) {$a_{01}$};
  \node[anchor=west,inner sep=3pt,font=\small] at (2.55,1.3) {$a_{12}$};
  \node[anchor=north,inner sep=3pt,font=\small] at (1.7,0) {$a_{02}$};
  \node[text=fGold!80!black,font=\small] at (1.2,2.92) {$R$};
  \node[anchor=south,inner sep=2pt,text=fGray,font=\footnotesize] at (P1) {1};
  \node[text=fGold!80!black,font=\small,anchor=east] at (0.8,3.3) {$\partial R$};
  \node[anchor=north east,inner sep=1.5pt,text=fGray,font=\footnotesize] at (P0) {0};
  \node[anchor=north west,inner sep=1.5pt,text=fGray,font=\footnotesize] at (P2) {2};
  \draw[-{Stealth[length=5pt]},fInk,line width=0.6pt] (4.5,1.3) -- node[above,font=\small]{$U_{\partial R}(h)$} (6.7,1.3);
  \begin{scope}[xshift=8.6*0.72cm]
  \coordinate (Q0) at (0,0); \coordinate (Q1) at (1.7,2.6); \coordinate (Q2) at (3.4,0);
  \draw[fInk,line width=0.6pt,edge arrow] (Q0) -- (Q1);
  \draw[fInk,line width=0.6pt,edge arrow] (Q1) -- (Q2);
  \draw[fInk,line width=0.6pt,edge arrow] (Q0) -- (Q2);
  \foreach \q in {Q0,Q1,Q2}{\fill[fInk] (\q) circle (1.3pt);}
  \node[anchor=east,inner sep=3pt,font=\small,text=fGold!80!black] at (0.85,1.3) {$a_{01}+h$};
  \node[anchor=west,inner sep=3pt,font=\small,text=fGold!80!black] at (2.55,1.3) {$a_{12}-h$};
  \node[anchor=north,inner sep=3pt,font=\small] at (1.7,0) {$a_{02}$};
  \node[anchor=south,inner sep=2pt,text=fGray,font=\footnotesize] at (Q1) {1};
  \node[anchor=north east,inner sep=1.5pt,text=fGray,font=\footnotesize] at (Q0) {0};
  \node[anchor=north west,inner sep=1.5pt,text=fGray,font=\footnotesize] at (Q2) {2};
  \end{scope}
\end{tikzpicture}
&
\begin{tikzpicture}[x=0.72cm,y=0.72cm]
  \coordinate (P0) at (0,0); \coordinate (P1) at (1.7,2.6); \coordinate (P2) at (3.4,0);
  \fill[fIvory] (P1) circle (0.85);
  \draw[fInk,line width=0.6pt,edge arrow] (P0) -- (P1);
  \draw[fInk,line width=0.6pt,edge arrow] (P1) -- (P2);
  \draw[fInk,line width=0.6pt,edge arrow] (P0) -- (P2);
  \draw[bdry] (P1) circle (0.85);
  \foreach \q in {P0,P1,P2}{\fill[fInk] (\q) circle (1.3pt);}
  \shade[ball color=fInk!70] (0.52,0.3) circle (2.6pt);
  \node[anchor=north east,inner sep=1.5pt,text=fGray,font=\footnotesize] at (P0) {0};
  \node[anchor=south,inner sep=2pt,text=fGray,font=\footnotesize] at (1.7,3.45) {1};
  \node[anchor=north west,inner sep=1.5pt,text=fGray,font=\footnotesize] at (P2) {2};
  \node[font=\small] at (1.7,-1.25) {$c_{012}\mapsto c_{012}$};
\end{tikzpicture}
&
\begin{tikzpicture}[x=0.72cm,y=0.72cm]
  \coordinate (P0) at (0,0); \coordinate (P1) at (1.7,2.6); \coordinate (P2) at (3.4,0);
  \fill[fIvory] (P0) circle (0.85);
  \draw[fInk,line width=0.6pt,edge arrow] (P0) -- (P1);
  \draw[fInk,line width=0.6pt,edge arrow] (P1) -- (P2);
  \draw[fInk,line width=0.6pt,edge arrow] (P0) -- (P2);
  \draw[bdry] (P0) circle (0.85);
  \foreach \q in {P0,P1,P2}{\fill[fInk] (\q) circle (1.3pt);}
  \shade[ball color=fInk!70] (0.52,0.3) circle (2.6pt);
  \node[anchor=north east,inner sep=1.5pt,text=fGray,font=\footnotesize] at (P0) {0};
  \node[anchor=south,inner sep=2pt,text=fGray,font=\footnotesize] at (1.7,2.6) {1};
  \node[anchor=north west,inner sep=1.5pt,text=fGray,font=\footnotesize] at (P2) {2};
  \node[font=\small] at (1.7,-1.25) {$c_{012}\mapsto(-1)^{\omega_2(h)}c_{012}$};
\end{tikzpicture}
\\[0.2em]
(a) & (b) & (c)
\end{tabular}
\caption{The fermionic 1-form symmetry action $\mathcal U_R(h)=[P_R^f]^{\omega_2(h)}U_{\partial R}(h)$ in $2+1$D. (a) The region $R$ (shaded) contains vertex $1$. Its oriented boundary $\partial R$ shifts the edge entering $R$ by $+h$ and the edge leaving it by $-h$, and hence $a_{012}$ is unchanged. (b), (c) The parity factor multiplies the fermions inside $R$ by $(-1)^{\omega_2(h)}$. Since $c_{012}$ sits near vertex $0$, it is outside a region around vertex $1$ and inside a region around vertex $0$.}
\label{fig:21d-symmetry-action}
\end{figure*}
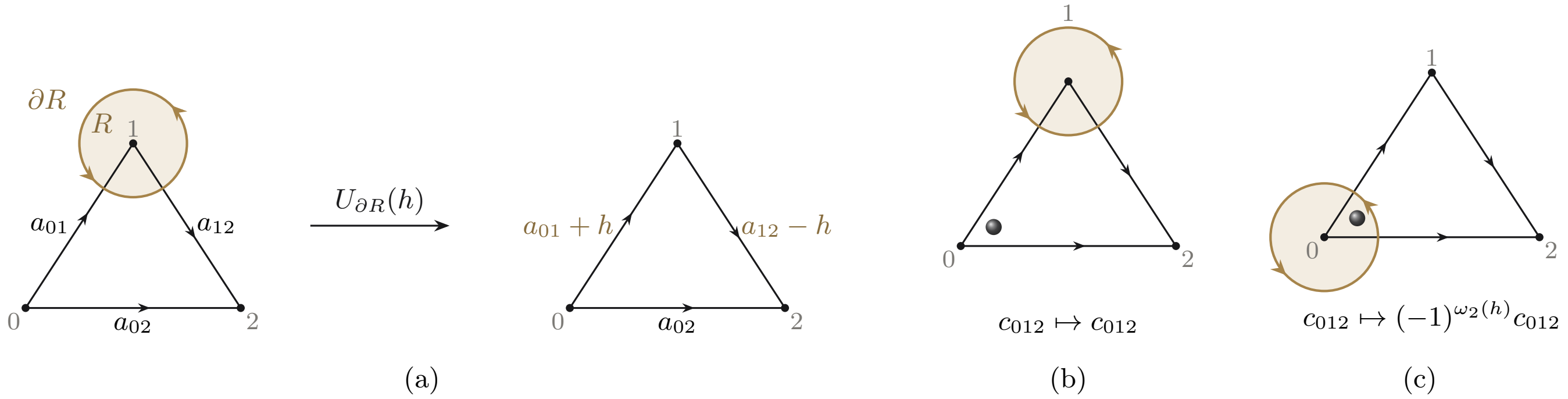

The dependence on $R$ also determines where we place the fermions. By Eq.~\eqref{eq:hf-bosonic-symmetry}, $U_{\partial R}(h)$ depends on $R$ only through the vertices it contains. It shifts $a_{ij}$ by $+h$ when $j$ lies in $R$ and $i$ does not, and by $-h$ in the opposite case. Take a region $R_0$ that contains only the vertex $0$ of a triangle $\langle012\rangle$ and a region $R_2$ that contains only the vertex $2$. The two regions can overlap near the center of the triangle (Fig.~\ref{fig:21d-fusion}), but the overlap contains no vertex, and hence
\begin{equation}
U_{\partial R_0}(h)\,U_{\partial R_2}(h)=U_{\partial(R_0\cup R_2)}(h)\,.
\label{eq:21d-fusion}
\end{equation}
The parity factors fuse in the same way only if no fermion lies in the overlap. A fermion at the center of the triangle, as in the untwisted model, would be counted twice by $\mathcal U_{R_0}(h)\,\mathcal U_{R_2}(h)$, which gives no sign, but only once by $\mathcal U_{R_0\cup R_2}(h)$, which gives $(-1)^{\omega_2(h)}$ [Fig.~\ref{fig:21d-fusion}(a)]. We therefore place each fermion so close to a vertex, the first vertex of its simplex, that it lies inside $R$ precisely when this vertex does [Fig.~\ref{fig:21d-fusion}(b)]. Then $\mathcal U_R(h)$ also depends only on the vertices in $R$, and the fermionic operators fuse as the bosonic ones do. This fusion is used below, where a generic configuration is obtained from a standard one by a product of operators around different vertices. We fix the small neighborhoods of the vertices once and use them on every triangulation in a consistency equation; no mode is placed on their boundaries [Figs.~\ref{fig:21d-symmetry-action}(b) and \ref{fig:21d-symmetry-action}(c)].

The local moves below are obtained from a standard configuration by the symmetry operators themselves [Eq.~\eqref{eq:21d-generic-fmove}]. They are therefore symmetric under every $\mathcal U_R(h)$, as in the 0-form construction~\cite{Wang2020}. In Sec.~\ref{sec:21d-hamiltonian}, we show how the spin structure fixes the signs needed to make the state~\eqref{eq:21d-fixed-point-state} symmetric.

\subsubsection{\texorpdfstring{$F$}{F} moves and the super pentagon equation}
\label{subsec:oneform-standard}
\label{subsec:21d-pentagon}

\begin{figure*}[t]
\centering
\begin{tikzpicture}[x=0.82cm,y=0.82cm]
\begin{scope}[shift={(0.00,4.60)}]
\draw[fInk,line width=0.6pt,edge arrow] (0.000,0.000) -- (0.000,2.400);
\draw[fInk,line width=0.6pt,edge arrow] (0.000,2.400) -- (2.400,2.400);
\draw[fInk,line width=0.6pt,edge arrow] (2.400,2.400) -- (2.400,0.000);
\draw[fInk,line width=0.6pt,edge arrow] (0.000,0.000) -- (2.400,0.000);
\draw[fInk,line width=0.6pt,edge arrow] (0.000,0.000) -- (2.400,2.400);
\fill[fInk] (0.000,0.000) circle (1.2pt);
\fill[fInk] (0.000,2.400) circle (1.2pt);
\fill[fInk] (2.400,2.400) circle (1.2pt);
\fill[fInk] (2.400,0.000) circle (1.2pt);
\node[anchor=north east,inner sep=1.5pt,text=fGray,font=\footnotesize] at (0.000,0.000) {0};
\node[anchor=south east,inner sep=1.5pt,text=fGray,font=\footnotesize] at (0.000,2.400) {1};
\node[anchor=south west,inner sep=1.5pt,text=fGray,font=\footnotesize] at (2.400,2.400) {2};
\node[anchor=north west,inner sep=1.5pt,text=fGray,font=\footnotesize] at (2.400,0.000) {3};
\node[anchor=east,inner sep=2pt,font=\scriptsize] at (0.000,1.200) {$a_{01}$};
\node[anchor=south,inner sep=2pt,font=\scriptsize] at (1.200,2.400) {$a_{12}$};
\node[anchor=west,inner sep=2pt,font=\scriptsize] at (2.400,1.200) {$a_{23}$};
\node[anchor=north,inner sep=2pt,font=\scriptsize] at (1.200,0.000) {$a_{03}$};
\node[anchor=north west,inner sep=2pt,font=\scriptsize] at (1.620,1.620) {$a_{02}$};
\shade[ball color=fInk!70] (0.360,1.020) circle (2.3pt);
\node[anchor=south west,inner sep=2.2pt,font=\scriptsize] at (0.360,1.020) {$c_{012}$};
\shade[ball color=fInk!70] (1.020,0.360) circle (2.3pt);
\node[anchor=north west,inner sep=2.2pt,font=\scriptsize] at (1.020,0.360) {$c_{023}$};
\end{scope}
\begin{scope}[shift={(5.60,4.60)}]
\draw[fInk,line width=0.6pt,edge arrow] (0.000,0.000) -- (0.000,2.400);
\draw[fInk,line width=0.6pt,edge arrow] (0.000,2.400) -- (2.400,2.400);
\draw[fInk,line width=0.6pt,edge arrow] (2.400,2.400) -- (2.400,0.000);
\draw[fInk,line width=0.6pt,edge arrow] (0.000,0.000) -- (2.400,0.000);
\draw[fInk,line width=0.6pt,edge arrow] (0.000,2.400) -- (2.400,0.000);
\fill[fInk] (0.000,0.000) circle (1.2pt);
\fill[fInk] (0.000,2.400) circle (1.2pt);
\fill[fInk] (2.400,2.400) circle (1.2pt);
\fill[fInk] (2.400,0.000) circle (1.2pt);
\node[anchor=north east,inner sep=1.5pt,text=fGray,font=\footnotesize] at (0.000,0.000) {0};
\node[anchor=south east,inner sep=1.5pt,text=fGray,font=\footnotesize] at (0.000,2.400) {1};
\node[anchor=south west,inner sep=1.5pt,text=fGray,font=\footnotesize] at (2.400,2.400) {2};
\node[anchor=north west,inner sep=1.5pt,text=fGray,font=\footnotesize] at (2.400,0.000) {3};
\node[anchor=east,inner sep=2pt,font=\scriptsize] at (0.000,1.200) {$a_{01}$};
\node[anchor=south,inner sep=2pt,font=\scriptsize] at (1.200,2.400) {$a_{12}$};
\node[anchor=west,inner sep=2pt,font=\scriptsize] at (2.400,1.200) {$a_{23}$};
\node[anchor=north,inner sep=2pt,font=\scriptsize] at (1.200,0.000) {$a_{03}$};
\node[anchor=south west,inner sep=2pt,font=\scriptsize] at (1.620,0.780) {$a_{13}$};
\shade[ball color=fInk!70] (0.500,0.500) circle (2.3pt);
\node[anchor=west,inner sep=2.2pt,font=\scriptsize] at (0.500,0.500) {$c_{013}$};
\shade[ball color=fInk!70] (0.520,2.000) circle (2.3pt);
\node[anchor=south west,inner sep=2.2pt,font=\scriptsize] at (0.520,2.000) {$c_{123}$};
\end{scope}
\begin{scope}[shift={(0.00,0.00)}]
\fill[fIvory] (0.000,2.400) circle (0.78);
\fill[fIvory] (2.400,2.400) circle (0.55);
\fill[fIvory] (2.400,0.000) circle (0.55);
\draw[fInk,line width=0.6pt,edge arrow] (0.000,0.000) -- (0.000,2.400);
\draw[fInk,line width=0.6pt,edge arrow] (0.000,2.400) -- (2.400,2.400);
\draw[fInk,line width=0.6pt,edge arrow] (2.400,2.400) -- (2.400,0.000);
\draw[fInk,line width=0.6pt,edge arrow] (0.000,0.000) -- (2.400,0.000);
\draw[fInk,line width=0.6pt,edge arrow] (0.000,0.000) -- (2.400,2.400);
\draw[bdry] (0.000,2.400) circle (0.78);
\draw[bdry] (2.400,2.400) circle (0.55);
\draw[bdry] (2.400,0.000) circle (0.55);
\node[anchor=south east,inner sep=1pt,text=fGold!80!black,font=\footnotesize] at (-0.5,2.95) {$R_1$};
\node[anchor=south west,inner sep=1pt,text=fGold!80!black,font=\footnotesize] at (2.8,2.8) {$R_2$};
\node[anchor=north west,inner sep=1pt,text=fGold!80!black,font=\footnotesize] at (2.8,-0.4) {$R_3$};
\fill[fInk] (0.000,0.000) circle (1.2pt);
\fill[fInk] (0.000,2.400) circle (1.2pt);
\fill[fInk] (2.400,2.400) circle (1.2pt);
\fill[fInk] (2.400,0.000) circle (1.2pt);
\node[anchor=north east,inner sep=1.5pt,text=fGray,font=\footnotesize] at (0.000,0.000) {0};
\node[anchor=south east,inner sep=1.5pt,text=fGray,font=\footnotesize] at (0.000,2.400) {1};
\node[anchor=south west,inner sep=1.5pt,text=fGray,font=\footnotesize] at (2.400,2.400) {2};
\node[anchor=north west,inner sep=1.5pt,text=fGray,font=\footnotesize] at (2.400,0.000) {3};
\node[anchor=east,inner sep=2pt,font=\scriptsize] at (0.000,1.200) {$e$};
\node[anchor=south,inner sep=2pt,font=\scriptsize] at (1.200,2.400) {$a_{012}$};
\node[anchor=west,inner sep=2pt,font=\scriptsize] at (2.400,1.200) {$a_{023}$};
\node[anchor=north,inner sep=2pt,font=\scriptsize] at (1.200,0.000) {$e$};
\node[anchor=north west,inner sep=2pt,font=\scriptsize] at (1.620,1.620) {$e$};
\shade[ball color=fInk!70] (0.360,1.020) circle (2.3pt);
\node[anchor=south west,inner sep=2.2pt,font=\scriptsize] at (0.360,1.020) {$c_{012}$};
\shade[ball color=fInk!70] (1.020,0.360) circle (2.3pt);
\node[anchor=north west,inner sep=2.2pt,font=\scriptsize] at (1.020,0.360) {$c_{023}$};
\end{scope}
\begin{scope}[shift={(5.60,0.00)}]
\fill[fIvory] (0.000,2.400) circle (0.78);
\fill[fIvory] (2.400,2.400) circle (0.55);
\fill[fIvory] (2.400,0.000) circle (0.55);
\draw[fInk,line width=0.6pt,edge arrow] (0.000,0.000) -- (0.000,2.400);
\draw[fInk,line width=0.6pt,edge arrow] (0.000,2.400) -- (2.400,2.400);
\draw[fInk,line width=0.6pt,edge arrow] (2.400,2.400) -- (2.400,0.000);
\draw[fInk,line width=0.6pt,edge arrow] (0.000,0.000) -- (2.400,0.000);
\draw[fInk,line width=0.6pt,edge arrow] (0.000,2.400) -- (2.400,0.000);
\draw[bdry] (0.000,2.400) circle (0.78);
\draw[bdry] (2.400,2.400) circle (0.55);
\draw[bdry] (2.400,0.000) circle (0.55);
\node[anchor=south east,inner sep=1pt,text=fGold!80!black,font=\footnotesize] at (-0.5,2.95) {$R_1$};
\node[anchor=south west,inner sep=1pt,text=fGold!80!black,font=\footnotesize] at (2.8,2.8) {$R_2$};
\node[anchor=north west,inner sep=1pt,text=fGold!80!black,font=\footnotesize] at (2.8,-0.4) {$R_3$};
\fill[fInk] (0.000,0.000) circle (1.2pt);
\fill[fInk] (0.000,2.400) circle (1.2pt);
\fill[fInk] (2.400,2.400) circle (1.2pt);
\fill[fInk] (2.400,0.000) circle (1.2pt);
\node[anchor=north east,inner sep=1.5pt,text=fGray,font=\footnotesize] at (0.000,0.000) {0};
\node[anchor=south east,inner sep=1.5pt,text=fGray,font=\footnotesize] at (0.000,2.400) {1};
\node[anchor=south west,inner sep=1.5pt,text=fGray,font=\footnotesize] at (2.400,2.400) {2};
\node[anchor=north west,inner sep=1.5pt,text=fGray,font=\footnotesize] at (2.400,0.000) {3};
\node[anchor=east,inner sep=2pt,font=\scriptsize] at (0.000,1.200) {$e$};
\node[anchor=south,inner sep=2pt,font=\scriptsize] at (1.200,2.400) {$a_{012}$};
\node[anchor=west,inner sep=2pt,font=\scriptsize] at (2.400,1.200) {$a_{023}$};
\node[anchor=north,inner sep=2pt,font=\scriptsize] at (1.200,0.000) {$e$};
\node[anchor=south west,inner sep=2pt,font=\scriptsize] at (1.620,0.780) {$a_{013}$};
\shade[ball color=fInk!70] (0.500,0.500) circle (2.3pt);
\node[anchor=west,inner sep=2.2pt,font=\scriptsize] at (0.500,0.500) {$c_{013}$};
\shade[ball color=fBordeaux] (0.520,2.000) circle (2.3pt);
\draw[fGray!70,line width=0.3pt] (0.6,1.94) -- (3.45,1.5);
\node[anchor=west,inner sep=1pt,font=\scriptsize,text=fBordeaux] at (3.45,1.5) {$c_{123}$: $(-1)^{\omega_2(a_{01})n_2(123)}$};
\end{scope}
\draw[fInk,line width=0.6pt,-{Stealth[length=5pt]}] (4.95,5.8) -- node[above,font=\small]{$F_{0123}$} (3.45,5.8);
\draw[fInk,line width=0.6pt,-{Stealth[length=5pt]}] (4.95,1.2) -- node[above,font=\small]{$F^{\mathrm{std}}_{0123}$} (3.45,1.2);
\draw[fInk,line width=0.6pt,-{Stealth[length=5pt]}] (1.20,3.25) -- node[right,font=\scriptsize]{$\prod_{r=1}^{3}\mathcal U_{R_r}(a_{0r})$} (1.20,4.05);
\draw[fInk,line width=0.6pt,-{Stealth[length=5pt]}] (6.80,3.25) -- node[right,font=\scriptsize]{$\prod_{r=1}^{3}\mathcal U_{R_r}(a_{0r})$} (6.80,4.05);
\end{tikzpicture}
\caption{The $2+1$D $F$ move in the standard convention. The upper row shows a general configuration. In the lower row, the edges from vertex $0$ carry $e$ and the other edges carry $a_{012},a_{013},a_{023}$. The vertical arrows are $\prod_{r=1}^{3}\mathcal U_{R_r}(a_{0r})$, acting in the three shaded regions $R_1,R_2,R_3$ around vertices $1,2,3$: they shift $a_{0r}$ from $e$ to $a_{0r}$, and $a_{rs}$ from $a_{0rs}$ to $a_{rs}$. Of the fermions, only $c_{123}$ lies in a region, $R_1$, and it gives the sign $(-1)^{\omega_2(a_{01})n_2(123)}$.}
\label{fig:21d-fmove}
\end{figure*}
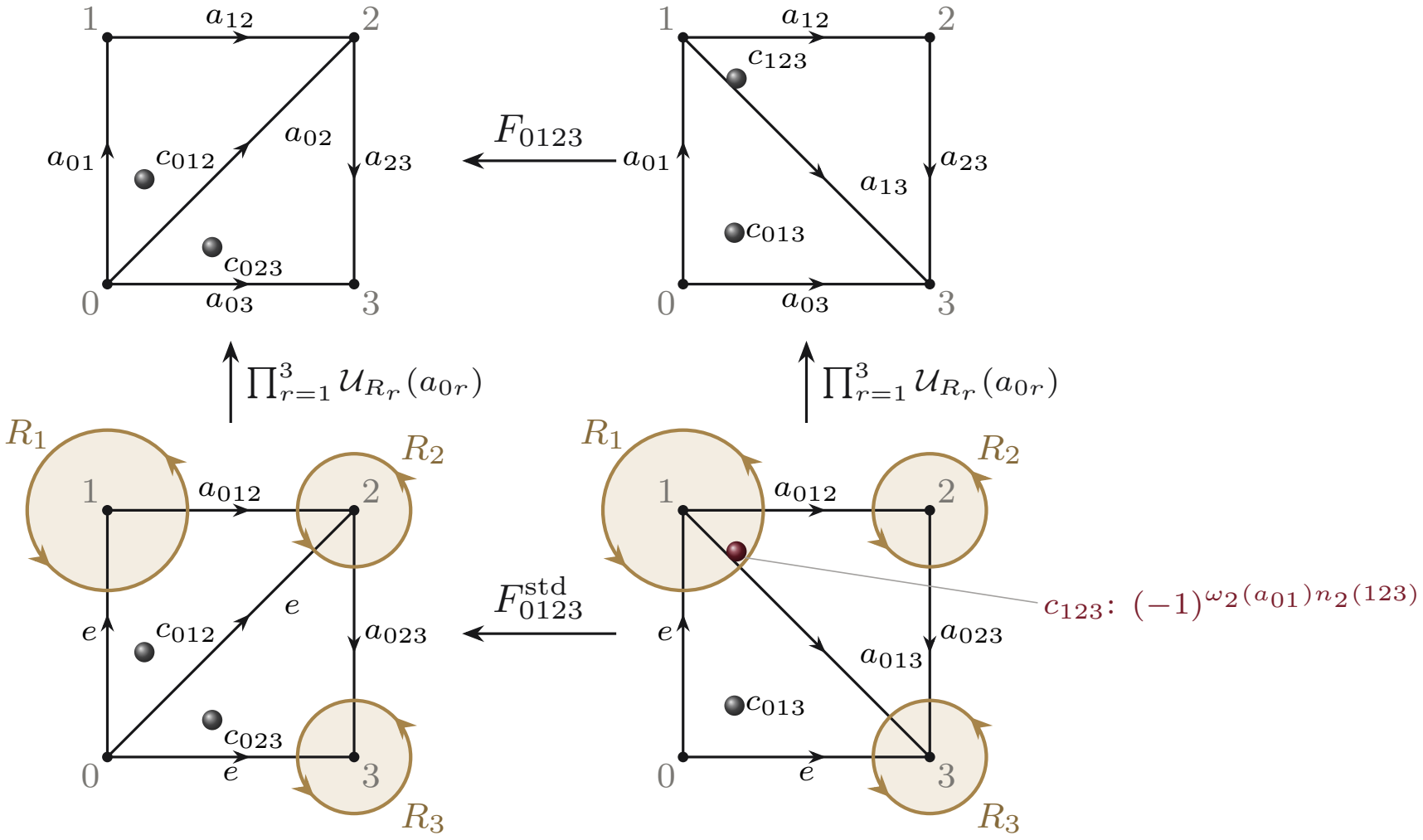

As in the untwisted model, an $F$ move $F_{0123}$ changes the diagonal of a quadrilateral $\langle0123\rangle$ from $\langle13\rangle$ to $\langle02\rangle$ and relates the amplitudes of the two triangulations by Eq.~\eqref{eq:21d-fmove-amplitude}. For the clockwise order in Fig.~\ref{fig:21d-fmove}, we use the reflected move of Sec.~\ref{subsec:21d-untwisted-pentagon} before applying the symmetry operators.

For an ordered simplex $\langle0\,1\,\cdots\,m\rangle$, we call the configuration \emph{standard} when all the links from its first vertex carry the identity:
\begin{equation}
a_{01}=a_{02}=\cdots=a_{0m}=e\,.
\label{eq:oneform-standard-definition}
\end{equation}
A fixed assignment of the edge states is brought to this form by
\begin{equation}
\prod_{r=1}^{m}\mathcal U_{R_r}(-a_{0r})\,,
\label{eq:oneform-standardization}
\end{equation}
where $R_r$ is a small neighborhood of vertex $r$. These are the symmetry operators of Eq.~\eqref{eq:21d-fermionic-surface} with fixed group elements. They give
\begin{equation}
\begin{aligned}
a_{0r}&\longmapsto e\,,\\
a_{rs}&\longmapsto a_{rs}+a_{0r}-a_{0s}=a_{0rs}\,.
\end{aligned}
\label{eq:oneform-standard-labels}
\end{equation}
Here $0<r<s\leqslant m$.
Thus, the remaining edges carry the triangle labels, which themselves are unchanged.

Conversely, a generic configuration is obtained from the standard one by $\prod_r\mathcal U_{R_r}(a_{0r})$. In expressions for a move between two triangulations, the product on the left acts on the target triangulation and its adjoint on the right acts on the source triangulation. The same neighborhoods and group elements must be used whenever an intermediate triangulation reappears. Then these symmetry operators cancel between successive moves. Modes not used by a triangulation may remain in their fixed vacuum state, as in the 0-form construction.

For $F_{0123}$ the standard edge labels are
\begin{equation}
\begin{gathered}
a_{01}=a_{02}=a_{03}=e\,,\\
a_{12}=a_{012}\,,\qquad a_{13}=a_{013}\,,\qquad a_{23}=a_{023}\,.
\end{gathered}
\label{eq:21d-standard-labels}
\end{equation}
We denote the untwisted operator for the chosen orientation and these standard labels by $F^{\mathrm{std}}_{0123}$. Its parity is even for closed $n_2$ [Eq.~\eqref{eq:21d-closed-occupation}]. The generic move is
\begin{equation}
F_{0123}
=\left[\prod_{r=1}^{3}\mathcal U_{R_r}(a_{0r})\right]
F^{\mathrm{std}}_{0123}
\left[\prod_{r=1}^{3}\mathcal U_{R_r}(a_{0r})\right]^\dagger\,.
\label{eq:21d-generic-fmove}
\end{equation}
All three regions $R_1,R_2,R_3$ are needed to bring the edges into the standard form (Fig.~\ref{fig:21d-fmove}). Among the fermions, only $c_{123}$ lies in one of them, $R_1$, since it sits near vertex $1$; the other three sit near vertex $0$. The conjugation therefore contributes the single symmetry factor
\begin{equation}
(-1)^{\omega_2(a_{01})n_2(123)}\,.
\label{eq:21d-local-symmetry-factor}
\end{equation}

We evaluate the super pentagon equation~\eqref{eq:21d-pentagon-equation} in the standard configuration of Eq.~\eqref{eq:oneform-standard-definition} with $m=4$: $a_{0r}=e$ and $a_{rs}=a_{0rs}$. The four moves containing vertex $0$ are then standard. The remaining move $F_{1234}$ inherits $a_{1r}=a_{01r}$, rather than $a_{1r}=e$, and is the only non-standard move. The pentagon equation becomes
\begin{equation}
F^{\mathrm{std}}_{0234}F^{\mathrm{std}}_{0124}
=F^{\mathrm{std}}_{0123}F^{\mathrm{std}}_{0134}F_{1234}\,,
\label{eq:21d-standard-pentagon-equation}
\end{equation}
with
\begin{equation}
F_{1234}
=\left[\prod_{r=2}^{4}\mathcal U_{R_r}(a_{01r})\right]
F^{\mathrm{std}}_{1234}
\left[\prod_{r=2}^{4}\mathcal U_{R_r}(a_{01r})\right]^\dagger\,.
\label{eq:21d-opposite-fmove}
\end{equation}
This product also matches every other edge of the move: starting from its own standard labels, $a_{rs}=a_{1rs}$ becomes
\begin{equation}
a_{1rs}+a_{01s}-a_{01r}=a_{0rs}\,.
\label{eq:oneform-transition-labels}
\end{equation}
Hence, the non-standard move has exactly the edge configuration required by the pentagon.

\begin{figure*}[t]
\centering
\input{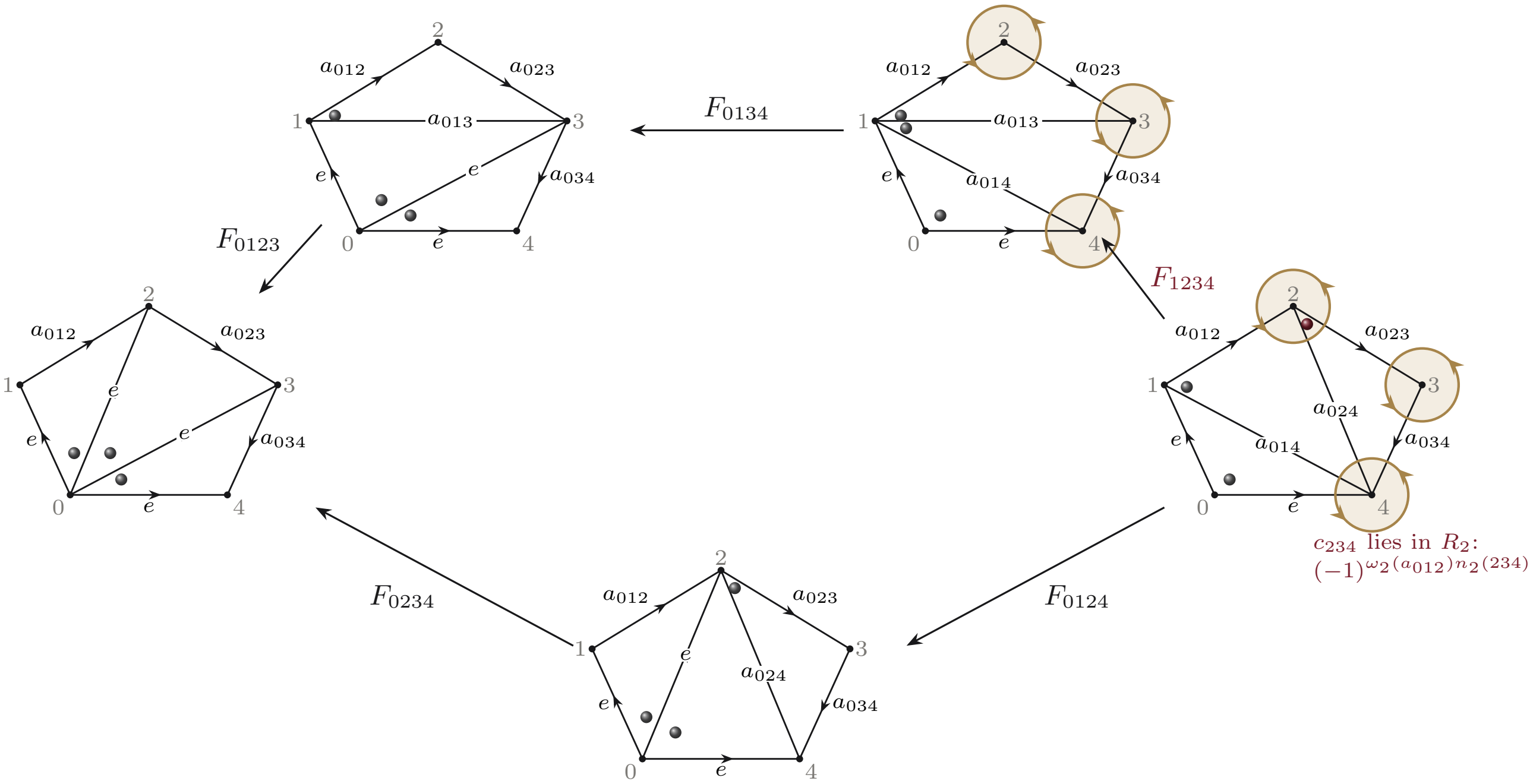}
\caption{The super pentagon equation in the standard configuration. The five triangulations of $\langle01234\rangle$ are related by $F$ moves, and the two paths from the right triangulation to the left one must give the same result. The edges from vertex $0$ carry $e$ and every other edge $rs$ carries $a_{0rs}$. Each complex fermion (ball) sits near the first vertex of its triangle. The four moves containing vertex $0$ are standard. The move $F_{1234}$ is the standard move conjugated by $\prod_{r=2}^{4}\mathcal U_{R_r}(a_{01r})$, acting in the shaded regions. Its only fermion inside them is $c_{234}$, in $R_2$, which gives the twist sign.}
\label{fig:21d-pentagon}
\end{figure*}

Two signs arise when the moves are inserted into Eq.~\eqref{eq:21d-standard-pentagon-equation}. The first comes from the symmetry action in Eq.~\eqref{eq:21d-opposite-fmove}. The fermions $c_{123}$, $c_{124}$, and $c_{134}$ of $F_{1234}$ sit near vertex $1$, outside $R_2,R_3,R_4$, whereas $c_{234}$ sits near vertex $2$, inside $R_2$. It acquires
\begin{equation}
(-1)^{\omega_2(a_{012})n_2(234)}
=(-1)^{(\omega_2\cupp n_2)(01234)}\,.
\label{eq:21d-pentagon-symmetry-factor}
\end{equation}
Thus, the symmetry contribution comes entirely from one non-standard move, just as in the 0-form pentagon.

The second sign comes from the order of the fermion operators. The moves contain the same fermion operators as in the untwisted model, and hence the reordering gives the sign~\eqref{eq:21d-reordering-sign} of Fig.~\ref{fig:21d-reorder}.

After reordering, the two sides of Eq.~\eqref{eq:21d-standard-pentagon-equation} contain the same fermion operators, and the remaining numbers must agree. The phases of the five moves and the two signs give
\begin{equation}
\begin{aligned}
&\frac{\nu_3(1234)\,\nu_3(0134)\,\nu_3(0123)}{\nu_3(0234)\,\nu_3(0124)}\\
&\qquad=(-1)^{\omega_2(a_{012})n_2(234)+n_2(012)n_2(234)}\,.
\end{aligned}
\label{eq:21d-pentagon-phases}
\end{equation}
The left side is again $\mathrm d\nu_3(01234)$, and thus
\begin{equation}
\mathrm d\nu_3=(-1)^{\omega_2\cupp n_2+n_2\cupp n_2}\,.
\label{eq:21d-top-obstruction}
\end{equation}
Equivalently, $\mathrm d\nu_3=\mathcal O_4 =\half(\omega_2\cupp n_2+n_2\cupp n_2)$ modulo one, in the convention of Ref.~\cite{RenFSPTAHSS}.
The twist term comes from the 1-form symmetry action on the single non-standard move, and the reordering term is the same as for 0-form symmetry. Together they give the 0-form obstruction formula evaluated on the 1-form labels.

For finite Abelian $G$, the only allowed decoration classes are $[n_2]=0$ and $[n_2]=[\omega_2]$. At fixed $n_2$, any two solutions for $\nu_3$ differ by a coboundary (Appendix~\ref{subsec:21d-complete-solution}). 

\subsection{Anomalous FSPT}
\label{sec:anomalous-fspt}

For \(n_2=\omega_2\ne 0\), the two signs in Eq.~\eqref{eq:21d-top-obstruction} cancel, and hence we can take \(\nu_3=1\). Nevertheless, this solution describes a trivial FSPT phase. To see this, consider a \(1+1\)D Kitaev chain with \(n_0=1\) and the same twisted 1-form symmetry. A local reconnection of the Majorana pairs can change the fermion parity of the chain by \((-1)^{\omega_2(a_{012})}\). This parity change cannot be compensated by a symmetry-invariant complex-fermion decoration in \(1+1\)D, and thus the Kitaev chain cannot be realized by itself with this symmetry.

On the boundary of a \(2+1\)D bulk, the missing fermion parity can be supplied by a complex fermion on the triangle \(\langle012\rangle\). The total fermion parity is conserved precisely when \(n_2=\omega_2\). The Kitaev chain then realizes an anomalous FSPT (ASPT) state~\cite{WangQiGu2019ASPT}. The obstruction of the boundary Kitaev chain is precisely the bulk complex-fermion decoration that it trivializes. We show this explicitly by constructing an FSLU transformation~\cite{Wang2020} that takes the bulk to a product state while leaving the Kitaev chain along its boundary.

\subsubsection{Fermion parity violation in \texorpdfstring{$1+1$D}{1+1D}}
\label{subsec:11d-parity-violation}

We first try to construct the Kitaev chain as a purely $1+1$D state. The space is a closed chain, and each link $\langle ij\rangle$ carries a state $\ket{a_{ij}}$, as in $2+1$D. In addition, we place two Majorana fermions at the two ends of each link. So there are two Majorana fermions near each vertex $i$, which belong to the two links next to it. We denote them by $\gamma_{iA}$ and $\gamma_{iB}$. The symmetry action $\mathcal U_R(h)$ multiplies both of them by $(-1)^{\omega_2(h)}$ if $R$ contains $i$, and leaves them unchanged otherwise. When a Majorana fermion $\gamma_x$ near $i$ and a Majorana fermion $\gamma_y$ near $j$ are paired across the link $\langle ij\rangle$, the pairing carries the sign of the link:
\begin{equation}
P^{ij}_{x\to y}=\frac12\bigl[1-(-1)^{\omega_2(a_{ij})}\,\mathrm{i}\gamma_x\gamma_y\bigr]\,.
\label{eq:21d-link-pairing}
\end{equation}
This pairing is symmetric. If $R$ contains $j$ but not $i$, then $\mathcal U_R(h)$ shifts $a_{ij}$ by $+h$ and multiplies $\gamma_y$ by $(-1)^{\omega_2(h)}$, and the two signs cancel; the other cases are the same. A pairing of two Majorana fermions near the same vertex needs no sign. In the trivial state with $n_0=0$, the two Majorana fermions near the same vertex are in the vacuum pairing $\gamma_{iA}\to\gamma_{iB}$. In the Kitaev chain with $n_0=1$, the two Majorana fermions of the same link are paired, i.e., $\gamma_{iB}$ is paired with $\gamma_{jA}$ of the next vertex $j$.

The signs $(-1)^{\omega_2(a_{ij})}$ act on the Majorana fermions as a $\Z_2$ gauge field. Its flux through a triangle $\langle ijk\rangle$ is $\omega_2(a_{ijk})$, since $\omega_2$ is a homomorphism and $a_{ijk}=a_{ij}+a_{jk}-a_{ik}$. As for a Kitaev ring threaded by a $\pi$ flux~\cite{kitaev2000unpaired}, the fermion parity of a closed Kitaev chain depends on this flux. On the smallest closed chain, the boundary of a triangle $\langle012\rangle$, the pairings $\gamma_{0B}\to\gamma_{1A}$, $\gamma_{1B}\to\gamma_{2A}$, and $\gamma_{0A}\to\gamma_{2B}$ across the three links form a small Kitaev chain [Fig.~\ref{fig:21d-aspt}(a)]. If $\omega_2$ vanishes on the three links, this chain has the same fermion parity as the vacuum pairs~\cite{Wang2020}. Each link with $\omega_2(a_{ij})=1$ reverses one pairing and flips this parity. Relative to the vacuum pairs, the parity of the small Kitaev chain is therefore
\begin{equation}
(-1)^{\omega_2(a_{01})+\omega_2(a_{12})+\omega_2(a_{02})}
=(-1)^{\omega_2(a_{012})}\,.
\label{eq:21d-loop-holonomy}
\end{equation}

This dependence obstructs the $1+1$D state. The $1+1$D $F$ move replaces the links $\langle01\rangle,\langle12\rangle$ by $\langle02\rangle$. It replaces the pairings $\gamma_{0B}\to\gamma_{1A}$ and $\gamma_{1B}\to\gamma_{2A}$ by $\gamma_{0B}\to\gamma_{2A}$ and returns $\gamma_{1A},\gamma_{1B}$ to their vacuum pairing [Figs.~\ref{fig:21d-aspt}(c) and~\ref{fig:21d-aspt}(d)]. The old and new pairings together form a closed loop around $\langle012\rangle$ through the three links. By the same counting, the move changes the Majorana fermion parity by $(-1)^{\omega_2(a_{012})}$. 
For $\omega_2\ne0$, the superposition contains configurations with both values of $\omega_2(a_{012})$. A compensating complex fermion would have to live on a link. As in Sec.\ref{subsec:hf-fermionic-data}, its symmetry-invariant occupation can only be a constant $n_1=r$. Its coboundary on a triangle is $r$ modulo two. For a Kitaev chain with $n_0=1$, parity conservation would therefore require $r=\omega_2(a_{012})$ for every flux $a_{012}$, which is impossible.

\subsubsection{Boundary ASPT of the \texorpdfstring{$2+1$D}{2+1D} bulk}
\label{subsec:21d-aspt}

\begin{figure*}[t]
\centering
\begin{tabular}{@{}c@{\hspace{0.3cm}}c@{\hspace{0.6cm}}c@{\hspace{0.1cm}}c@{\hspace{0.1cm}}c@{}}
\begin{tikzpicture}[x=0.9cm,y=0.9cm]
\draw[fInk,line width=0.6pt,edge arrow] (0,0) -- (1.7,2.6);
\draw[fInk,line width=0.6pt,edge arrow] (1.7,2.6) -- (3.4,0);
\draw[fInk,line width=0.6pt,edge arrow] (0,0) -- (3.4,0);
\fill[fInk] (0.000,0.000) circle (1.2pt);
\fill[fInk] (1.700,2.600) circle (1.2pt);
\fill[fInk] (3.400,0.000) circle (1.2pt);
\node[anchor=north east,inner sep=1.5pt,text=fGray,font=\footnotesize] at (0,0) {0};
\node[anchor=south,inner sep=2pt,text=fGray,font=\footnotesize] at (1.7,2.6) {1};
\node[anchor=north west,inner sep=1.5pt,text=fGray,font=\footnotesize] at (3.4,0) {2};
\draw[ref bond] (1.249,0.191) -- (0.812,0.860);
\draw[ref bond] (1.262,1.549) -- (2.138,1.549);
\draw[ref bond] (2.588,0.860) -- (2.151,0.191);
\draw[pair] (0.812,0.860) -- (1.262,1.549);
\draw[pair] (2.138,1.549) -- (2.588,0.860);
\draw[pair] (1.249,0.191) -- (2.151,0.191);
\node[font=\scriptsize] at (1.7,-0.62) {$(-1)^{\omega_2(a_{012})}$};
\fill[white] (0.812,0.860) circle (2.2pt); \fill[fBordeaux] (0.812,0.860) circle (1.6pt);
\fill[white] (1.262,1.549) circle (2.2pt); \fill[fBordeaux] (1.262,1.549) circle (1.6pt);
\fill[white] (2.138,1.549) circle (2.2pt); \fill[fBordeaux] (2.138,1.549) circle (1.6pt);
\fill[white] (2.588,0.860) circle (2.2pt); \fill[fBordeaux] (2.588,0.860) circle (1.6pt);
\fill[white] (2.151,0.191) circle (2.2pt); \fill[fBordeaux] (2.151,0.191) circle (1.6pt);
\fill[white] (1.249,0.191) circle (2.2pt); \fill[fBordeaux] (1.249,0.191) circle (1.6pt);
\end{tikzpicture}
&
\begin{tikzpicture}[x=0.9cm,y=0.9cm]
\fill[fIvory!60] (0,0) -- (1.7,2.6) -- (3.4,0) -- cycle;
\draw[fInk,line width=0.6pt,edge arrow] (0,0) -- (1.7,2.6);
\draw[fInk,line width=0.6pt,edge arrow] (1.7,2.6) -- (3.4,0);
\draw[fInk,line width=0.6pt,edge arrow] (0,0) -- (3.4,0);
\fill[fInk] (0.000,0.000) circle (1.2pt);
\fill[fInk] (1.700,2.600) circle (1.2pt);
\fill[fInk] (3.400,0.000) circle (1.2pt);
\node[anchor=north east,inner sep=1.5pt,text=fGray,font=\footnotesize] at (0,0) {0};
\node[anchor=south,inner sep=2pt,text=fGray,font=\footnotesize] at (1.7,2.6) {1};
\node[anchor=north west,inner sep=1.5pt,text=fGray,font=\footnotesize] at (3.4,0) {2};
\draw[ref bond] (1.249,0.191) -- (0.812,0.860);
\draw[ref bond] (1.262,1.549) -- (2.138,1.549);
\draw[ref bond] (2.588,0.860) -- (2.151,0.191);
\draw[pair] (0.812,0.860) -- (1.262,1.549);
\draw[pair] (2.138,1.549) -- (2.588,0.860);
\draw[pair] (1.249,0.191) -- (2.151,0.191);
\shade[ball color=fInk!70] (0.500,0.200) circle (2.4pt);
\node[anchor=west,inner sep=2.5pt,font=\scriptsize] at (0.500,0.200) {$c_{012}$};
\node[font=\scriptsize] at (1.7,-0.62) {$(-1)^{\omega_2(a_{012})+n_2(012)}=1$};
\fill[white] (0.812,0.860) circle (2.2pt); \fill[fBordeaux] (0.812,0.860) circle (1.6pt);
\fill[white] (1.262,1.549) circle (2.2pt); \fill[fBordeaux] (1.262,1.549) circle (1.6pt);
\fill[white] (2.138,1.549) circle (2.2pt); \fill[fBordeaux] (2.138,1.549) circle (1.6pt);
\fill[white] (2.588,0.860) circle (2.2pt); \fill[fBordeaux] (2.588,0.860) circle (1.6pt);
\fill[white] (2.151,0.191) circle (2.2pt); \fill[fBordeaux] (2.151,0.191) circle (1.6pt);
\fill[white] (1.249,0.191) circle (2.2pt); \fill[fBordeaux] (1.249,0.191) circle (1.6pt);
\end{tikzpicture}
&
\begin{tikzpicture}[x=0.85cm,y=0.85cm]
\fill[fIvory] (-0.750,1.600) -- (0.000,1.600) -- (1.700,-0.500) -- (3.400,1.600) -- (4.150,1.600) -- (4.15,-0.95) -- (-0.75,-0.95) -- cycle;
\draw[fInk,line width=1.1pt,edge arrow] (0.000,1.600) -- (1.700,-0.500);
\draw[fInk,line width=1.1pt,edge arrow] (1.700,-0.500) -- (3.400,1.600);
\draw[fInk,line width=1.1pt] (-0.75,1.6) -- (0.000,1.600);
\draw[fInk,line width=1.1pt] (3.400,1.600) -- (4.15,1.6);
\draw[pair] (0.131,1.088) -- (1.227,-0.265);
\draw[pair] (2.173,-0.265) -- (3.269,1.088);

\draw[fBordeaux,line width=0.7pt,dash pattern=on 1.3pt off 1.2pt] (-0.75,1.40) -- (-0.420,1.400);
\draw[fBordeaux,line width=0.7pt,dash pattern=on 1.3pt off 1.2pt] (3.820,1.400) -- (4.15,1.40);
\fill[white] (-0.420,1.400) circle (2.2pt); \fill[fBordeaux] (-0.420,1.400) circle (1.6pt);
\fill[white] (3.820,1.400) circle (2.2pt); \fill[fBordeaux] (3.820,1.400) circle (1.6pt);
\fill[white] (0.131,1.088) circle (2.2pt); \fill[fBordeaux] (0.131,1.088) circle (1.6pt);
\fill[white] (1.227,-0.265) circle (2.2pt); \fill[fBordeaux] (1.227,-0.265) circle (1.6pt);
\fill[white] (2.173,-0.265) circle (2.2pt); \fill[fBordeaux] (2.173,-0.265) circle (1.6pt);
\fill[white] (3.269,1.088) circle (2.2pt); \fill[fBordeaux] (3.269,1.088) circle (1.6pt);
\node[anchor=north east,inner sep=1pt,font=\tiny,text=fBordeaux] at (0.131,1.088) {$\gamma_{0B}$};
\node[anchor=north east,inner sep=1pt,font=\tiny,text=fBordeaux] at (1.227,-0.265) {$\gamma_{1A}$};
\node[anchor=north west,inner sep=1pt,font=\tiny,text=fBordeaux] at (2.173,-0.265) {$\gamma_{1B}$};
\node[anchor=north west,inner sep=1pt,font=\tiny,text=fBordeaux] at (3.269,1.088) {$\gamma_{2A}$};
\fill[fInk] (0.000,1.600) circle (1.2pt);
\fill[fInk] (1.700,-0.500) circle (1.2pt);
\fill[fInk] (3.400,1.600) circle (1.2pt);
\node[anchor=south,inner sep=2pt,text=fGray,font=\footnotesize] at (0.000,1.600) {0};
\node[anchor=north,inner sep=2pt,text=fGray,font=\footnotesize] at (1.700,-0.500) {1};
\node[anchor=south,inner sep=2pt,text=fGray,font=\footnotesize] at (3.400,1.600) {2};
\end{tikzpicture}
&
\raisebox{1.0cm}{$\xrightarrow{\ F_{012}\ }$}
&
\begin{tikzpicture}[x=0.85cm,y=0.85cm]
\fill[fIvory] (-0.750,1.600) -- (0.000,1.600) -- (3.400,1.600) -- (4.150,1.600) -- (4.15,-0.95) -- (-0.75,-0.95) -- cycle;
\fill[fGoldLight!45] (0.000,1.600) -- (1.700,-0.500) -- (3.400,1.600) -- cycle;
\draw[fInk,line width=0.6pt,edge arrow] (0.000,1.600) -- (1.700,-0.500);
\draw[fInk,line width=0.6pt,edge arrow] (1.700,-0.500) -- (3.400,1.600);
\draw[fInk,line width=1.1pt,edge arrow] (0.000,1.600) -- (3.400,1.600);
\draw[fInk,line width=1.1pt] (-0.75,1.6) -- (0.000,1.600);
\draw[fInk,line width=1.1pt] (3.400,1.600) -- (4.15,1.6);
\draw[pair] (0.750,1.380) -- (2.650,1.380);
\draw[pair] (1.400,0.100) -- (2.000,0.100);

\draw[fBordeaux,line width=0.7pt,dash pattern=on 1.3pt off 1.2pt] (-0.75,1.40) -- (-0.420,1.400);
\draw[fBordeaux,line width=0.7pt,dash pattern=on 1.3pt off 1.2pt] (3.820,1.400) -- (4.15,1.40);
\fill[white] (-0.420,1.400) circle (2.2pt); \fill[fBordeaux] (-0.420,1.400) circle (1.6pt);
\fill[white] (3.820,1.400) circle (2.2pt); \fill[fBordeaux] (3.820,1.400) circle (1.6pt);
\fill[white] (0.750,1.380) circle (2.2pt); \fill[fBordeaux] (0.750,1.380) circle (1.6pt);
\fill[white] (2.650,1.380) circle (2.2pt); \fill[fBordeaux] (2.650,1.380) circle (1.6pt);
\fill[white] (1.400,0.100) circle (2.2pt); \fill[fBordeaux] (1.400,0.100) circle (1.6pt);
\fill[white] (2.000,0.100) circle (2.2pt); \fill[fBordeaux] (2.000,0.100) circle (1.6pt);
\node[anchor=north,inner sep=1pt,font=\tiny,text=fBordeaux] at (0.750,1.380) {$\gamma_{0B}$};
\node[anchor=north,inner sep=1pt,font=\tiny,text=fBordeaux] at (2.650,1.380) {$\gamma_{2A}$};
\node[anchor=south,inner sep=1pt,font=\tiny,text=fBordeaux] at (1.400,0.100) {$\gamma_{1A}$};
\node[anchor=south,inner sep=1pt,font=\tiny,text=fBordeaux] at (2.000,0.100) {$\gamma_{1B}$};
\shade[ball color=fInk!70] (0.850,0.980) circle (2.3pt);
\node[anchor=west,inner sep=2pt,font=\scriptsize] at (0.850,0.980) {$c_{012}$};
\fill[fInk] (0.000,1.600) circle (1.2pt);
\fill[fInk] (1.700,-0.500) circle (1.2pt);
\fill[fInk] (3.400,1.600) circle (1.2pt);
\node[anchor=south,inner sep=2pt,text=fGray,font=\footnotesize] at (0.000,1.600) {0};
\node[anchor=north,inner sep=2pt,text=fGray,font=\footnotesize] at (1.700,-0.500) {1};
\node[anchor=south,inner sep=2pt,text=fGray,font=\footnotesize] at (3.400,1.600) {2};
\end{tikzpicture}
\\[2pt]
{\small(a)} & {\small(b)} & {\small(c)} & & {\small(d)}
\end{tabular}
\caption{The $1+1$D anomalous FSPT state. (a) On the smallest closed chain, the boundary of a triangle, the Kitaev chain has fermion parity $(-1)^{\omega_2(a_{012})}$, which depends on the configuration. (b) With the triangle filled by the bulk, the complex fermion $c_{012}$ with $n_2(012)=\omega_2(a_{012})$ makes the total parity even. (c), (d) The boundary $F$ move glues the triangle $\langle012\rangle$ onto the bulk. The pairings $\gamma_{0B}\to\gamma_{1A}$ and $\gamma_{1B}\to\gamma_{2A}$ become $\gamma_{0B}\to\gamma_{2A}$, the Majorana fermions near vertex $1$ return to their vacuum pairing, and the glued triangle brings $c_{012}$.}
\label{fig:21d-aspt}
\end{figure*}
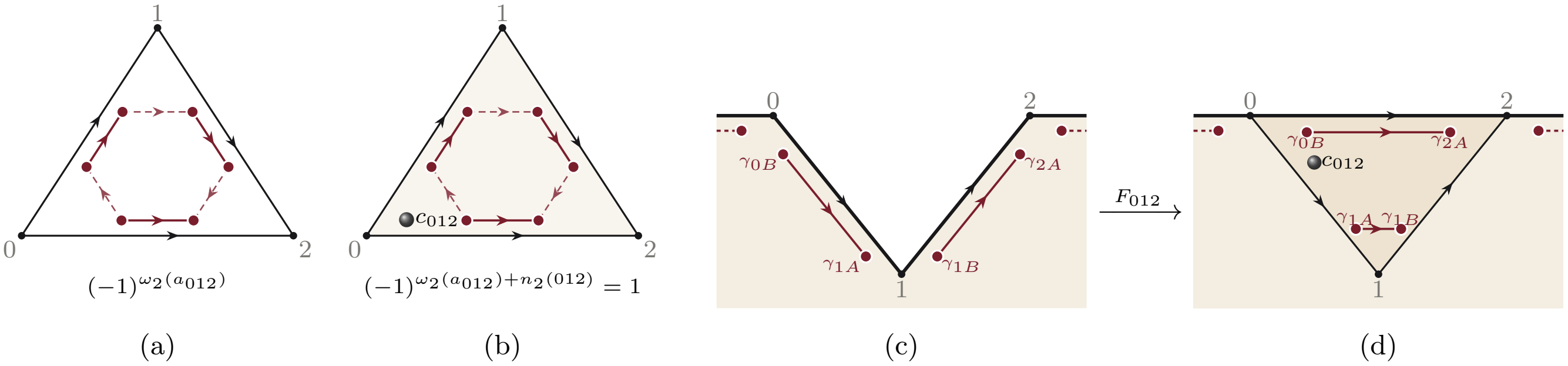

In $2+1$D, the bulk complex-fermion decoration $n_2=\omega_2$ compensates for the change in fermion parity on the $1+1$D boundary. The complex fermion $c_{ijk}$ is occupied precisely in the triangles with flux $\omega_2(a_{ijk})=1$. The small Kitaev chain of Fig.~\ref{fig:21d-aspt}(a) now encloses a filled triangle with the complex fermion $c_{012}$, and the total parity is even [Fig.~\ref{fig:21d-aspt}(b)]. Likewise, the boundary $F$ move glues the triangle $\langle012\rangle$ onto the bulk and creates its complex fermion,
\begin{equation}
F_{012}=\nu_2(012)\,\bigl(c^\dagger_{012}\bigr)^{n_2(012)}X_{012}\,,
\label{eq:21d-aspt-fmove}
\end{equation}
where $\nu_2(012)$ is a phase and $X_{012}$ is the change of Majorana pairings described above. The total parity is conserved precisely when $n_2=\omega_2$. Thus, the obstruction $\omega_2\cupp n_0$ of the $1+1$D state is exactly the $2+1$D decoration that compensates it. Compared with the 0-form ASPT state, $\omega_2(g_0^{-1}g_1,g_1^{-1}g_2)$ is replaced by $\omega_2(a_{012})$.

\subsubsection{FSLU to trivialize the \texorpdfstring{$2+1$D}{2+1D} bulk}
\label{subsec:21d-loop-equivalence}

The bulk decoration $n_2=\omega_2$ is itself trivial.
To see how to disentangle the bulk, consider again the
boundary $F$ move in Eq.~\eqref{eq:21d-aspt-fmove}.
The Majorana pairings before and after the move together
form a loop around $\langle012\rangle$.
By Eq.~\eqref{eq:21d-loop-holonomy}, a Kitaev chain along this loop has the same
fermion parity as $c_{012}$.
We can therefore replace the complex-fermion decoration
on each triangle by such a Kitaev chain and then reconnect
these chains across interior links.

\begin{figure*}[t]
\centering
\begin{tabular}{@{}c@{\hspace{0.2cm}}c@{\hspace{0.2cm}}c@{\hspace{0.2cm}}c@{\hspace{0.2cm}}c@{}}
\begin{tikzpicture}[x=1.2cm,y=1.2cm]
\fill[fIvory!60] (0,0) -- (1.7,2.6) -- (3.4,0) -- cycle;
\draw[fInk,line width=0.6pt,edge arrow] (0,0) -- (1.7,2.6);
\draw[fInk,line width=0.6pt,edge arrow] (1.7,2.6) -- (3.4,0);
\draw[fInk,line width=0.6pt,edge arrow] (0,0) -- (3.4,0);
\fill[fInk] (0.000,0.000) circle (1.2pt);
\fill[fInk] (1.700,2.600) circle (1.2pt);
\fill[fInk] (3.400,0.000) circle (1.2pt);
\node[anchor=north east,inner sep=1.5pt,text=fGray,font=\footnotesize] at (0,0) {0};
\node[anchor=south,inner sep=2pt,text=fGray,font=\footnotesize] at (1.7,2.6) {1};
\node[anchor=north west,inner sep=1.5pt,text=fGray,font=\footnotesize] at (3.4,0) {2};
\draw[ref bond] (0.812,0.860) -- (1.262,1.549);
\draw[ref bond] (2.138,1.549) -- (2.588,0.860);
\draw[ref bond] (1.249,0.191) -- (2.151,0.191);
\draw[pair] (1.249,0.191) -- (0.812,0.860);
\draw[pair] (1.262,1.549) -- (2.138,1.549);
\draw[pair] (2.588,0.860) -- (2.151,0.191);
\shade[ball color=fInk!70] (0.500,0.200) circle (2.4pt);
\node[anchor=west,inner sep=2.5pt,font=\scriptsize] at (0.500,0.200) {$c_{012}$};
\fill[white] (0.812,0.860) circle (2.2pt); \fill[fBordeaux] (0.812,0.860) circle (1.6pt);
\fill[white] (1.262,1.549) circle (2.2pt); \fill[fBordeaux] (1.262,1.549) circle (1.6pt);
\fill[white] (2.138,1.549) circle (2.2pt); \fill[fBordeaux] (2.138,1.549) circle (1.6pt);
\fill[white] (2.588,0.860) circle (2.2pt); \fill[fBordeaux] (2.588,0.860) circle (1.6pt);
\fill[white] (2.151,0.191) circle (2.2pt); \fill[fBordeaux] (2.151,0.191) circle (1.6pt);
\fill[white] (1.249,0.191) circle (2.2pt); \fill[fBordeaux] (1.249,0.191) circle (1.6pt);
\node[anchor=west,inner sep=1.2pt,font=\tiny,text=fBordeaux] at (0.812,0.860) {$\gamma_{0B}$};
\node[anchor=north west,inner sep=1.2pt,font=\tiny,text=fBordeaux] at (1.262,1.549) {$\gamma_{1A}$};
\node[anchor=north east,inner sep=1.2pt,font=\tiny,text=fBordeaux] at (2.138,1.549) {$\gamma_{1B}$};
\node[anchor=east,inner sep=1.2pt,font=\tiny,text=fBordeaux] at (2.588,0.860) {$\gamma_{2A}$};
\node[anchor=south east,inner sep=1.2pt,font=\tiny,text=fBordeaux] at (2.151,0.191) {$\gamma_{2B}$};
\node[anchor=south west,inner sep=1.2pt,font=\tiny,text=fBordeaux] at (1.249,0.191) {$\gamma_{0A}$};
\end{tikzpicture}
&
\raisebox{1.5cm}{$\xrightarrow{\ U_1\ }$}
&
\begin{tikzpicture}[x=1.2cm,y=1.2cm]
\fill[fIvory!60] (0,0) -- (1.7,2.6) -- (3.4,0) -- cycle;
\draw[fInk,line width=0.6pt,edge arrow] (0,0) -- (1.7,2.6);
\draw[fInk,line width=0.6pt,edge arrow] (1.7,2.6) -- (3.4,0);
\draw[fInk,line width=0.6pt,edge arrow] (0,0) -- (3.4,0);
\fill[fInk] (0.000,0.000) circle (1.2pt);
\fill[fInk] (1.700,2.600) circle (1.2pt);
\fill[fInk] (3.400,0.000) circle (1.2pt);
\node[anchor=north east,inner sep=1.5pt,text=fGray,font=\footnotesize] at (0,0) {0};
\node[anchor=south,inner sep=2pt,text=fGray,font=\footnotesize] at (1.7,2.6) {1};
\node[anchor=north west,inner sep=1.5pt,text=fGray,font=\footnotesize] at (3.4,0) {2};
\draw[ref bond] (1.249,0.191) -- (0.812,0.860);
\draw[ref bond] (1.262,1.549) -- (2.138,1.549);
\draw[ref bond] (2.588,0.860) -- (2.151,0.191);
\draw[pair] (0.812,0.860) -- (1.262,1.549);
\draw[pair] (2.138,1.549) -- (2.588,0.860);
\draw[pair] (1.249,0.191) -- (2.151,0.191);
\fill[white] (0.812,0.860) circle (2.2pt); \fill[fBordeaux] (0.812,0.860) circle (1.6pt);
\fill[white] (1.262,1.549) circle (2.2pt); \fill[fBordeaux] (1.262,1.549) circle (1.6pt);
\fill[white] (2.138,1.549) circle (2.2pt); \fill[fBordeaux] (2.138,1.549) circle (1.6pt);
\fill[white] (2.588,0.860) circle (2.2pt); \fill[fBordeaux] (2.588,0.860) circle (1.6pt);
\fill[white] (2.151,0.191) circle (2.2pt); \fill[fBordeaux] (2.151,0.191) circle (1.6pt);
\fill[white] (1.249,0.191) circle (2.2pt); \fill[fBordeaux] (1.249,0.191) circle (1.6pt);
\node[anchor=west,inner sep=1.2pt,font=\tiny,text=fBordeaux] at (0.812,0.860) {$\gamma_{0B}$};
\node[anchor=north west,inner sep=1.2pt,font=\tiny,text=fBordeaux] at (1.262,1.549) {$\gamma_{1A}$};
\node[anchor=north east,inner sep=1.2pt,font=\tiny,text=fBordeaux] at (2.138,1.549) {$\gamma_{1B}$};
\node[anchor=east,inner sep=1.2pt,font=\tiny,text=fBordeaux] at (2.588,0.860) {$\gamma_{2A}$};
\node[anchor=south east,inner sep=1.2pt,font=\tiny,text=fBordeaux] at (2.151,0.191) {$\gamma_{2B}$};
\node[anchor=south west,inner sep=1.2pt,font=\tiny,text=fBordeaux] at (1.249,0.191) {$\gamma_{0A}$};
\end{tikzpicture}
&
\raisebox{1.5cm}{$\xrightarrow{\ U_2\ }$}
&
\begin{tikzpicture}[x=0.8cm,y=0.8cm,baseline=(current bounding box.south)]
\fill[fIvory!60] (0,0) -- (2.300,0.000) -- (1.150,1.992) -- cycle;
\fill[fIvory!60] (0,0) -- (1.150,1.992) -- (-1.150,1.992) -- cycle;
\fill[fIvory!60] (0,0) -- (-1.150,1.992) -- (-2.300,0.000) -- cycle;
\fill[fIvory!60] (0,0) -- (-2.300,0.000) -- (-1.150,-1.992) -- cycle;
\fill[fIvory!60] (0,0) -- (-1.150,-1.992) -- (1.150,-1.992) -- cycle;
\fill[fIvory!60] (0,0) -- (1.150,-1.992) -- (2.300,0.000) -- cycle;
\draw[fInk,line width=0.6pt,edge arrow] (0,0) -- (2.300,0.000);
\draw[fInk,line width=0.6pt,edge arrow] (0,0) -- (1.150,1.992);
\draw[fInk,line width=0.6pt,edge arrow] (0,0) -- (-1.150,1.992);
\draw[fInk,line width=0.6pt,edge arrow] (0,0) -- (-2.300,0.000);
\draw[fInk,line width=0.6pt,edge arrow] (0,0) -- (-1.150,-1.992);
\draw[fInk,line width=0.6pt,edge arrow] (0,0) -- (1.150,-1.992);
\draw[fInk,line width=0.6pt,edge arrow] (2.300,0.000) -- (1.150,1.992);
\draw[fInk,line width=0.6pt,edge arrow] (1.150,1.992) -- (-1.150,1.992);
\draw[fInk,line width=0.6pt,edge arrow] (-1.150,1.992) -- (-2.300,0.000);
\draw[fInk,line width=0.6pt,edge arrow] (-2.300,0.000) -- (-1.150,-1.992);
\draw[fInk,line width=0.6pt,edge arrow] (-1.150,-1.992) -- (1.150,-1.992);
\draw[fInk,line width=0.6pt,edge arrow] (2.300,0.000) -- (1.150,-1.992);
\draw[ref bond] (0.937,0.287) -- (0.717,0.668);
\draw[ref bond] (0.220,0.955) -- (-0.220,0.955);
\draw[ref bond] (-0.717,0.668) -- (-0.937,0.287);
\draw[ref bond] (-0.937,-0.287) -- (-0.717,-0.668);
\draw[ref bond] (-0.220,-0.955) -- (0.220,-0.955);
\draw[ref bond] (0.717,-0.668) -- (0.937,-0.287);
\draw[pair] (0.937,-0.287) -- (0.937,0.287);
\draw[pair] (0.717,0.668) -- (0.220,0.955);
\draw[pair] (-0.220,0.955) -- (-0.717,0.668);
\draw[pair] (-0.937,0.287) -- (-0.937,-0.287);
\draw[pair] (-0.717,-0.668) -- (-0.220,-0.955);
\draw[pair] (0.220,-0.955) -- (0.717,-0.668);
\fill[white] (0.937,0.287) circle (2.2pt); \fill[fBordeaux] (0.937,0.287) circle (1.6pt);
\fill[white] (0.717,0.668) circle (2.2pt); \fill[fBordeaux] (0.717,0.668) circle (1.6pt);
\fill[white] (0.220,0.955) circle (2.2pt); \fill[fBordeaux] (0.220,0.955) circle (1.6pt);
\fill[white] (-0.220,0.955) circle (2.2pt); \fill[fBordeaux] (-0.220,0.955) circle (1.6pt);
\fill[white] (-0.717,0.668) circle (2.2pt); \fill[fBordeaux] (-0.717,0.668) circle (1.6pt);
\fill[white] (-0.937,0.287) circle (2.2pt); \fill[fBordeaux] (-0.937,0.287) circle (1.6pt);
\fill[white] (-0.937,-0.287) circle (2.2pt); \fill[fBordeaux] (-0.937,-0.287) circle (1.6pt);
\fill[white] (-0.717,-0.668) circle (2.2pt); \fill[fBordeaux] (-0.717,-0.668) circle (1.6pt);
\fill[white] (-0.220,-0.955) circle (2.2pt); \fill[fBordeaux] (-0.220,-0.955) circle (1.6pt);
\fill[white] (0.220,-0.955) circle (2.2pt); \fill[fBordeaux] (0.220,-0.955) circle (1.6pt);
\fill[white] (0.717,-0.668) circle (2.2pt); \fill[fBordeaux] (0.717,-0.668) circle (1.6pt);
\fill[white] (0.937,-0.287) circle (2.2pt); \fill[fBordeaux] (0.937,-0.287) circle (1.6pt);
\fill[fInk] (0,0) circle (1.2pt);
\fill[fInk] (2.300,0.000) circle (1.2pt);
\fill[fInk] (1.150,1.992) circle (1.2pt);
\fill[fInk] (-1.150,1.992) circle (1.2pt);
\fill[fInk] (-2.300,0.000) circle (1.2pt);
\fill[fInk] (-1.150,-1.992) circle (1.2pt);
\fill[fInk] (1.150,-1.992) circle (1.2pt);
\end{tikzpicture}
\\
(a) & & (b) & & (c)
\end{tabular}
\caption{FSLU transformations that trivialize the decoration $n_2=\omega_2$. Solid arrows are Majorana pairings; dashed arrows are pairings that are not used. (a) The complex fermion $c_{012}$ near vertex $0$ and the auxiliary Majorana fermions near the corners, in their vacuum pairings. (b) After $U_1$, the complex fermion is annihilated and a small Kitaev chain runs along the boundary of the triangle. The pairing across the link $\langle ij\rangle$ carries the sign $(-1)^{\omega_2(a_{ij})}$. (c) After $U_2$, the Majorana fermions near each vertex form a small Kitaev chain around it, shown for the central vertex.}
\label{fig:21d-kitaev-fslu}
\end{figure*}
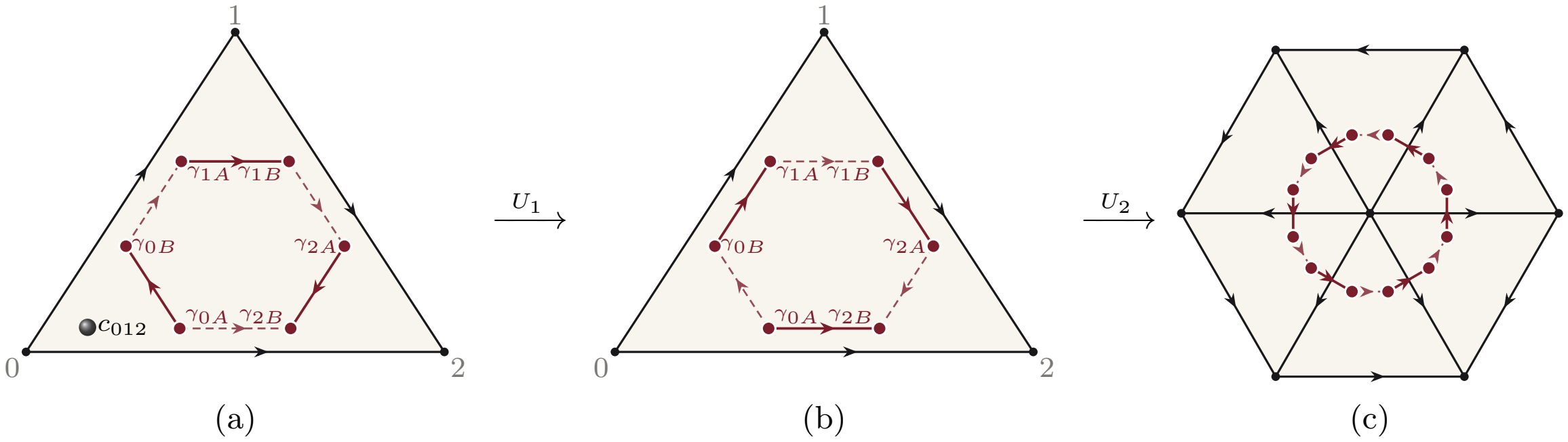

At each corner \(v\) of a triangle \(\langle ijk\rangle\), we introduce a pair of auxiliary Majorana fermions \(\gamma_{vA},\gamma_{vB}\) in their vacuum pairing [Fig.~\ref{fig:21d-kitaev-fslu}(a)]. Different triangles carry independent pairs even at a shared vertex. The first FSLU transformation \(U_1\) leaves \(c_{ijk}\) empty and pairs the six Majoranas around the triangle [Fig.~\ref{fig:21d-kitaev-fslu}(b)]. On the decorated input states, its action is
\begin{equation}
\begin{aligned}
U_1\propto\prod_{\langle ijk\rangle}{}&\bigl(c_{ijk}\bigr)^{n_2(ijk)}
P^{ij}_{iB\to jA}P^{jk}_{jB\to kA}\\
&\times P^{ik}_{iA\to kB}
\bigl(\gamma_{iA}\bigr)^{n_2(ijk)}\,.
\end{aligned}
\label{eq:21d-U1}
\end{equation}
For \(n_2(ijk)=0\), the new pairing has the same parity as the vacuum pairing. For \(n_2(ijk)=1\), the two parities are opposite [Eq.~\eqref{eq:21d-loop-holonomy}]. In this case \(\gamma_{iA}\) flips the auxiliary parity before projection, giving a nonzero overlap with the new pairing, and \(c_{ijk}\) removes the occupied fermion. Together they preserve fermion parity. Since both operators are near \(i\), they acquire the same sign under the symmetry. The pairing projectors are symmetric by Eq.~\eqref{eq:21d-link-pairing}. With the normalization factor $2$ for each triangle and the phase factor $\mathrm i^{n_2(ijk)}$ for each counterclockwise triangle, the gates preserve the norm on the decorated states. For each flux, we extend the gate to a unitary in each parity sector for one choice of link labels and obtain the others by symmetry. This is well defined since transformations fixing the labels act by the identity or total fermion parity.

The second FSLU transformation $U_2$ reconnects these Kitaev chains. An interior link $\langle ij\rangle$ is shared by two triangles, and after $U_1$ each of them pairs a Majorana fermion near $i$ with one near $j$ across the link. $U_2$ replaces these two pairings by a pairing of the two Majorana fermions near $i$ and a pairing of the two near $j$. For example, let us consider the link $\langle13\rangle$ shared by the triangles $\langle013\rangle$ and $\langle123\rangle$. We denote by $\gamma_{1B},\gamma_{3A}$ the two Majorana fermions next to this link in the triangle $\langle013\rangle$, and by $\gamma'_{1A},\gamma'_{3B}$ those in the triangle $\langle123\rangle$. After $U_1$, there are two pairs $\gamma_{1B}\to\gamma_{3A}$ and $\gamma'_{1A}\to\gamma'_{3B}$ across the link, and both of them have the sign $(-1)^{\omega_2(a_{13})}$. The gate in $U_2$ for this link is
\begin{equation}
\frac{1+(-1)^{\omega_2(a_{13})}\gamma'_{1A}\gamma_{3A}}{\sqrt2}\,,
\label{eq:21d-U2-gate}
\end{equation}
where we use the orientation in Fig.~\ref{fig:21d-hamiltonian}(a) and assume that $\langle13\rangle$ does not lie on a singular line (Sec.~\ref{sec:21d-hamiltonian}). This gate is unitary and symmetric. It changes the two pairs across the link to the pair $\gamma_{1B}\to\gamma'_{1A}$ near the vertex $1$ and the pair $\gamma'_{3B}\to\gamma_{3A}$ near the vertex $3$. The new pairs do not depend on the label $a_{13}$.

For a link oriented from $i$ to $j$, the bilinear in Eq.~\eqref{eq:21d-U2-gate} uses the Majorana fermion on the right at $i$ followed by the one on the left at $j$. The new pairings point from left to right at $i$ and from right to left at $j$. We reverse both arrows and the sign of the bilinear if the vertices of the triangle on the right are ordered clockwise, and again if the link lies on a singular line.

On a closed surface, these pairings form a small Kitaev chain around each vertex [Fig.~\ref{fig:21d-kitaev-fslu}(c)]. When $\omega_2(a'_{13}-a_{13})=1$, changing $a_{13}$ to $a'_{13}$ flips the occupations of $c_{013}$ and $c_{123}$. After $U_1$, both modes are empty, and the change of the label is accompanied by the operator $-\mathrm i\gamma_{1B}\gamma'_{1A}$, which reverses the two Majorana pairs across the link. This operator anticommutes with $\gamma'_{1A}\gamma_{3A}$ and hence compensates the sign change in Eq.~\eqref{eq:21d-U2-gate}. It acts as $+1$ on the final pair. For a general link the same orientation and spin signs enter both the operator and the final pairing. Thus, the final state is an equal-weight superposition of all the labels on each link, with a fixed fermionic state near each vertex. With a bounded number of links per vertex, both transformations have finite depth since gates with disjoint supports can be applied simultaneously.

On a surface with boundary, fix the boundary labels and apply the same circuit to the bulk decoration. The interior links again disentangle. Since \(U_2\) acts only across interior links, one Majorana pair remains across each boundary link, with the sign in Eq.~\eqref{eq:21d-link-pairing}. These pairs give the Kitaev-chain pairing pattern of Sec.~\ref{subsec:21d-aspt} (Table~\ref{tab:aspt-boundaries}). We return to the dynamics of the boundary labels in Sec.~\ref{sec:parent-hamiltonian}.

In the AHSS, this trivialization is the differential $d_2$ in Eq.~\eqref{eq:21d-incoming-equivalence}; the accompanying change of $\nu_3$ and the reduction to the trivial state are given in Eqs.~\eqref{eq:21d-loop-cochain-equivalence} and~\eqref{eq:21d-explicit-trivialization}. Since \(n_2=\omega_2\) is the only possible nonzero decoration class and there is no independent bosonic phase, the \(2+1\)D FSPT classification is trivial for every finite Abelian \(G\).

\subsubsection{Example: \texorpdfstring{$\Z_2$}{Z2} 1-form symmetry}
\label{subsec:21d-z2-example}

The simplest example is $G=\Z_2$ (Table~\ref{tab:21d-z2}). We denote the only nonzero decoration class by $\iota_2$ and use the same symbol for its cocycle representative $\iota_2(012)=a_{012}$. Thus, the complex fermion $c_{012}$ is occupied precisely when $a_{012}=1$. The twist is either $\omega_2=0$ or $\omega_2=\iota_2$.

\begin{table}[tb]
\caption{Obstructions and trivializations for $\Z_2$ 1-form symmetry in $2+1$D. The complex-fermion decoration $n_2=\iota_2$ is obstructed in the untwisted case and trivialized by the $1+1$D Kitaev chain in the twisted case. Both cases give a trivial FSPT classification.}
\label{tab:21d-z2}
\setlength{\tabcolsep}{2pt}\renewcommand{\arraystretch}{1.15}
\begin{ruledtabular}
\begin{tabular}{cccc}
 & Obstruction & $\omega_2=0$ & $\omega_2=\iota_2$ \\
\hline
$2+1$D & \multirow{2}{*}{$\half(n_2^2+\omega_2n_2)$} & $\half\iota_2^2\neq0$ & $\half(\iota_2^2+\iota_2^2)=0$ \\
$n_2=\iota_2$ & & \textit{obstructed} & \textit{obstruction-free} \\[5pt]
$1+1$D & \multirow{2}{*}{$\omega_2n_0$} & $0$ & $\iota_2$ \\
$n_0=1$ & & \textit{no trivialization} & \textit{trivializes $n_2=\iota_2$} \\
\hline
\multicolumn{2}{c}{$2+1$D FSPT phases} & trivial & trivial \\
\end{tabular}
\end{ruledtabular}
\end{table}

Without the twist, the obstruction of $n_2=\iota_2$ is $\half\iota_2^2$, which is not a coboundary (Appendix~\ref{subsec:21d-complete-solution}). No $\nu_3$ solves the super pentagon equation, and the decoration is obstructed. The Kitaev chain has the obstruction $\omega_2\cupp n_0=0$. It is not anomalous and trivializes nothing.

With the twist, the two terms of the obstruction cancel, $\half(\iota_2^2+\iota_2^2)=0$ modulo one, and $n_2=\iota_2$ solves the super pentagon equation with $\nu_3=1$. This decoration is $n_2=\omega_2$. The Kitaev chain now has the obstruction $\omega_2\cupp n_0=\iota_2$, and it is the anomalous FSPT state on the boundary of this bulk. By Sec.~\ref{subsec:21d-loop-equivalence}, the bulk is trivialized.

In both cases, there is no nontrivial $2+1$D FSPT phase. The obstructed decoration of the untwisted case has a boundary interpretation one dimension higher. It is an anomalous FSPT state on the boundary of the $3+1$D bosonic SPT phase $\nu_4=\half\iota_2^2$ and trivializes this phase. We describe this mechanism after the $3+1$D construction, in Sec.~\ref{subsec:31d-trivialization}.

\subsection{3+1D lattice model}
\label{sec:31d-oneform}

In $2+1$D, the twist enters an $F$ move through the sign acquired by a complex fermion inside $R$. In $3+1$D, the two Majorana modes of a pair can lie on opposite sides of $\partial R$. When $\omega_2(h)=1$, the symmetry reverses the direction of such a pairing. This reversal enters the parity condition for a local reconnection.

The decoration data are $(n_2,n_3,\nu_4)$, where $n_2$ now specifies the Majorana chains and $n_3$ the complex fermions (Sec.~\ref{subsec:hf-fermionic-data}). We use the pairing and insertion conventions of Ref.~\cite{Ren3DFSPT2026}. As in Sec.~\ref{subsec:oneform-standard}, we set all edges from the first vertex to $e$ in the standard configuration and obtain a general move by conjugating with the corresponding symmetry operators $\mathcal U_R(h)$.

\subsubsection{Symmetry action and Majorana parity}
\label{subsec:31d-oneform-action}
\label{subsec:31d-majorana-parity}

The homogeneous bosonic states remain $\ket{a_{ij}}$, and the inhomogeneous triangle variables remain $a_{ijk}=a_{ij}+a_{jk}-a_{ik}$. The spatial fermionic degrees of freedom are a complex fermion $c_{ijkl}$ in each tetrahedron and a complex fermion $f_{ijk}=(\gamma_{ijk,A}+\mathrm{i}\gamma_{ijk,B})/2$ on each triangle. The two Majorana modes are on opposite sides of the triangle. Both $c_{ijkl}$ and the modes $\gamma_{ijk,A/B}$ are placed near the first vertex $i$ of their respective simplices. This fixes which modes lie inside each $R_i$.

The functions $n_2,n_3,\nu_4$ are defined in Eq.~\eqref{eq:31d-inhomogeneous-data}. For each edge configuration, $n_2$ selects the Majorana chains and $n_3$ selects the occupied complex fermions. The fixed-point state sums over these decorated edge configurations, and the $F$ moves relate amplitudes on different triangulations. The closure condition $\mathrm dn_2=0$ ensures that the Majorana chains have no endpoints; the parity calculation below determines the condition on $\mathrm dn_3$.

\begin{figure}[t]
\centering
\begin{tikzpicture}[x=0.0262cm,y=-0.0227cm]
\draw[fInk!75,line width=0.45pt,dash pattern=on 2.4pt off 1.6pt,edge arrow] (100.97,170.00) -- (301.31,170.70);
\draw[fInk,line width=0.6pt,edge arrow] (100.97,170.00) -- (170.97,240.70);
\draw[fInk,line width=0.6pt,edge arrow] (100.97,170.00) -- (201.31,20.37);
\draw[fInk,line width=0.6pt,edge arrow] (170.97,240.70) -- (201.31,20.37);
\draw[fInk,line width=0.6pt,edge arrow] (201.31,20.37) -- (301.31,170.70);
\draw[fInk,line width=0.6pt,edge arrow late] (170.97,240.70) -- (301.31,170.70);
\draw[ref bond] (146.43,190.41) -- (198.43,211.21);
\draw[ref bond] (146.43,190.41) -- (128.83,149.61);
\draw[ref bond] (146.43,190.41) -- (155.36,140.05);
\draw[ref bond] (198.43,211.21) -- (128.83,149.61);
\draw[ref bond] (198.43,211.21) -- (155.36,140.05);
\draw[ref bond] (128.83,149.61) -- (155.36,140.05);
\draw[ref bond] (128.83,149.61) -- (109.10,126.01);
\draw[ref bond] (141.50,237.03) -- (146.43,190.41);
\draw[ref bond] (259.85,209.03) -- (198.43,211.21);
\draw[ref bond] (155.36,140.05) -- (179.45,118.72);
\fill[white] (128.83,149.61) circle (2.3pt); \fill[fBordeaux] (128.83,149.61) circle (1.7pt);
\fill[white] (109.10,126.01) circle (2.3pt); \fill[fBordeaux] (109.10,126.01) circle (1.7pt);
\fill[white] (155.36,140.05) circle (2.3pt); \fill[fBordeaux] (155.36,140.05) circle (1.7pt);
\fill[white] (179.45,118.72) circle (2.3pt); \fill[fBordeaux] (179.45,118.72) circle (1.7pt);
\fill[white] (146.43,190.41) circle (2.3pt); \fill[fBordeaux] (146.43,190.41) circle (1.7pt);
\fill[white] (141.50,237.03) circle (2.3pt); \fill[fBordeaux] (141.50,237.03) circle (1.7pt);
\fill[white] (198.43,211.21) circle (2.3pt); \fill[fBordeaux] (198.43,211.21) circle (1.7pt);
\fill[white] (259.85,209.03) circle (2.3pt); \fill[fBordeaux] (259.85,209.03) circle (1.7pt);
\shade[ball color=fInk!70] (123.77,179.07) circle (2.6pt);
\node[anchor=east,inner sep=0.5pt,font=\scriptsize,text=fBordeaux] at (110.83,150.61) {$\gamma_{012A}$};
\node[anchor=east,inner sep=0.5pt,font=\scriptsize,text=fBordeaux] at (104.10,125.01) {$\gamma_{012B}$};
\node[anchor=west,inner sep=0.5pt,font=\scriptsize,text=fBordeaux] at (160.36,141.55) {$\gamma_{023A}$};
\node[anchor=south east,inner sep=0.5pt,font=\scriptsize,text=fBordeaux] at (183.45,113.72) {$\gamma_{023B}$};
\node[anchor=north west,inner sep=0.5pt,font=\scriptsize,text=fBordeaux] at (148.43,203.41) {$\gamma_{013B}$};
\node[anchor=east,inner sep=0.5pt,font=\scriptsize,text=fBordeaux] at (136.50,240.03) {$\gamma_{013A}$};
\node[anchor=south west,inner sep=0.5pt,font=\scriptsize,text=fBordeaux] at (203.43,205.71) {$\gamma_{123B}$};
\node[anchor=north,inner sep=0.5pt,font=\scriptsize,text=fBordeaux] at (261.85,215.03) {$\gamma_{123A}$};
\node[anchor=north east,inner sep=0.5pt,font=\scriptsize,text=fGold] at (135.47,212.88) {$\ket{a_{01}}$};
\node[anchor=south east,inner sep=0.5pt,font=\scriptsize,text=fGold] at (156.18,74.23) {$\ket{a_{02}}$};
\node[anchor=south,inner sep=0.5pt,font=\scriptsize,text=fGold] at (261.24,167.56) {$\ket{a_{03}}$};
\node[anchor=west,inner sep=0.5pt,font=\scriptsize,text=fGold] at (194.78,104.10) {$\ket{a_{12}}$};
\node[anchor=north west,inner sep=0.5pt,font=\scriptsize,text=fGold] at (289.06,186.50) {$\ket{a_{13}}$};
\node[anchor=south west,inner sep=0.5pt,font=\scriptsize,text=fGold] at (257.31,93.53) {$\ket{a_{23}}$};
\node[anchor=east,inner sep=0.5pt,font=\scriptsize] at (107.00,186.00) {$c_{0123}$};
\node[anchor=east,inner sep=2pt,text=fGray,font=\footnotesize] at (100.97,170.00) {0};
\node[anchor=north,inner sep=2pt,text=fGray,font=\footnotesize] at (170.97,240.70) {1};
\node[anchor=south,inner sep=2pt,text=fGray,font=\footnotesize] at (201.31,20.37) {2};
\node[anchor=west,inner sep=2pt,text=fGray,font=\footnotesize] at (301.31,170.70) {3};
\end{tikzpicture}
\caption{A tetrahedron of the $3+1$D lattice model: spins $\ket{a_{ij}}$ on the links, the complex fermion $c_{0123}$, and the Majorana fermions $\gamma_{ijk,A/B}$ on the two sides of each triangle. Every fermion sits near the first vertex of its simplex. The dashed arrows are the links of the resolved dual lattice with their standard directions.}
\label{fig:31d-lattice}
\end{figure}
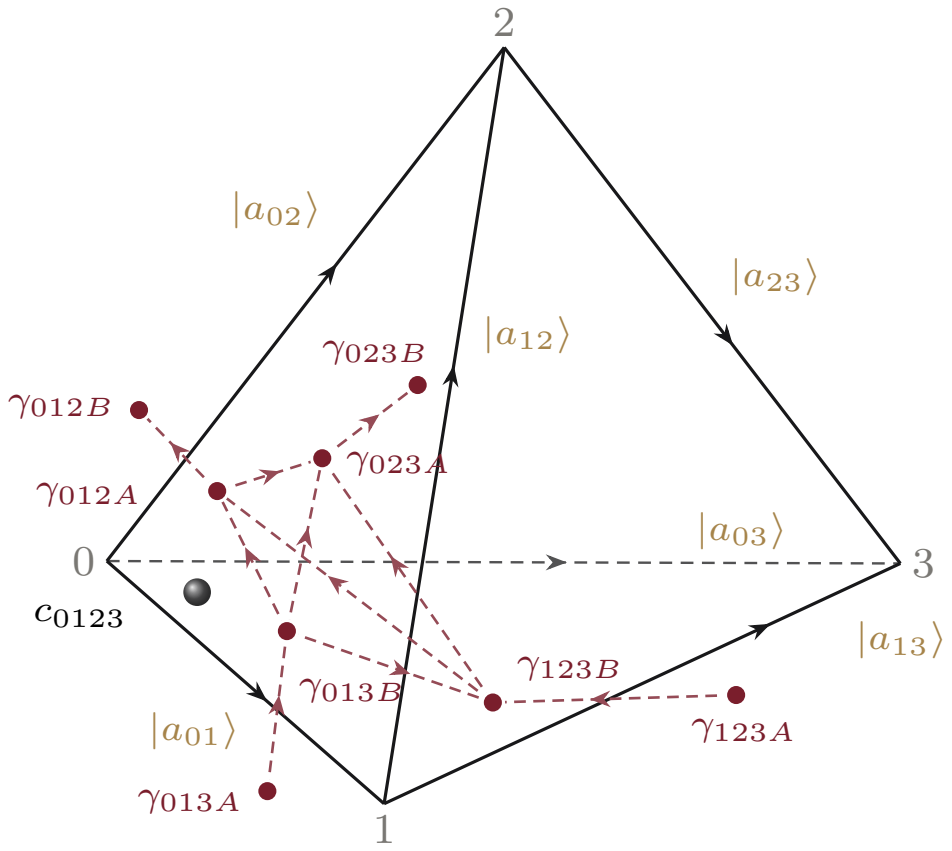

\begin{figure*}[t]
\centering
\input{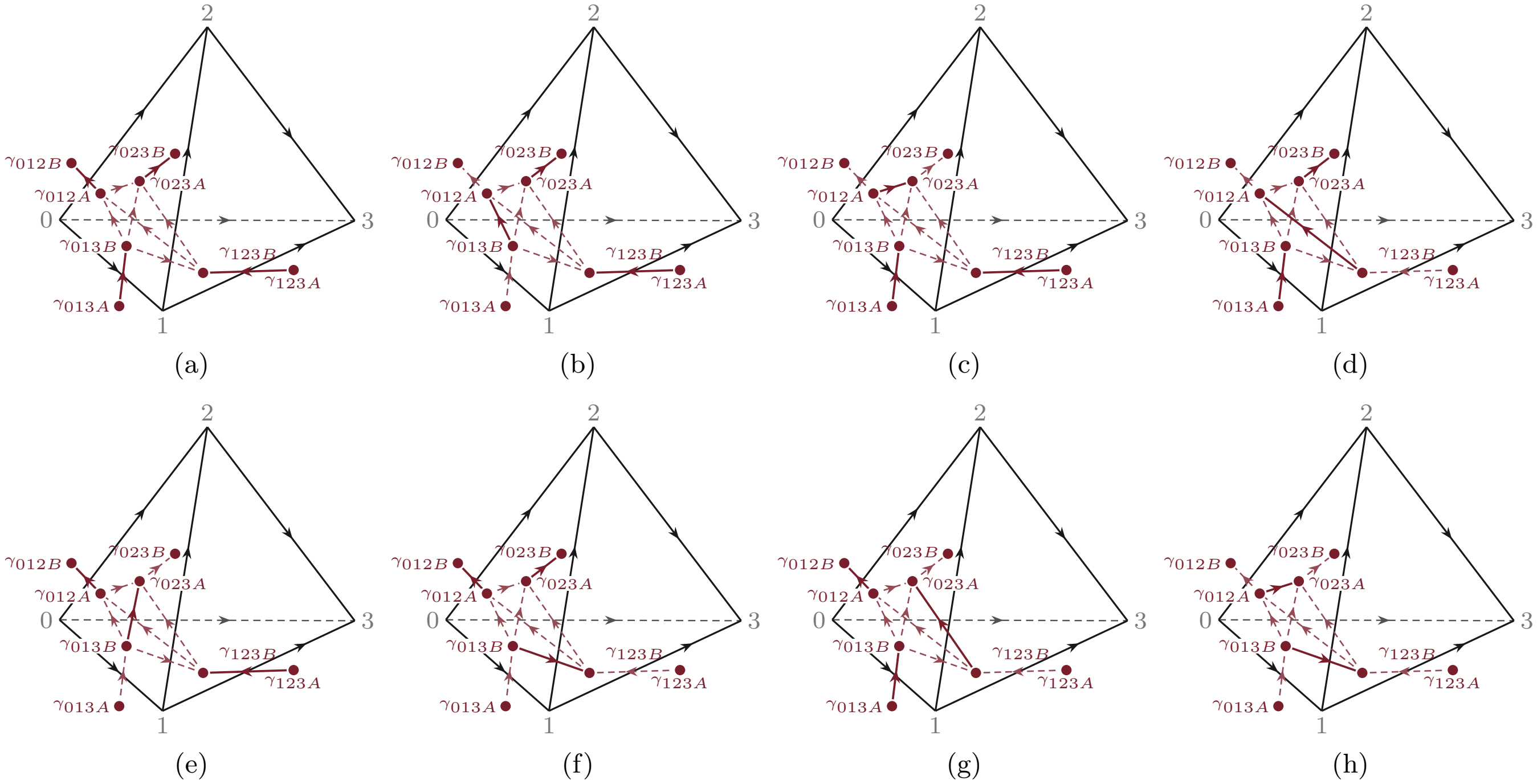}
\caption{The eight Majorana-chain decorations of a standard tetrahedron $\langle0123\rangle$. Solid arrows are Majorana pairings; dashed arrows are links that are not paired. (a) Vacuum, all $n_2=0$. (b)--(g) Two decorated triangles, whose inner Majorana fermions are paired along the link between them: (b) $012,013$; (c) $012,023$; (d) $012,123$; (e) $013,023$; (f) $013,123$; (g) $023,123$. The outer Majorana fermions of a decorated triangle are paired in the neighboring tetrahedron. (h) All four triangles decorated, with the pairings $\gamma_{013B}\to\gamma_{123B}$ and $\gamma_{012A}\to\gamma_{023A}$~\cite{Ren3DFSPT2026}.}
\label{fig:majorana-configurations}
\end{figure*}

The Majorana chains live on the resolved dual lattice, as in the 0-form construction~\cite{Wang2018,Ren3DFSPT2026}. Inside a positively oriented tetrahedron $\langle0123\rangle$, the four Majorana fermions on the inner sides of its triangles, $\gamma_{012A}$, $\gamma_{013B}$, $\gamma_{023A}$, and $\gamma_{123B}$, are joined by six links, and four more links cross the triangles to the outer Majorana fermions (Fig.~\ref{fig:31d-lattice}). The arrow on each link specifies the direction of the corresponding Majorana pairing. In the ordering $\gamma_{013B},\gamma_{123B},\gamma_{012A},\gamma_{023A}$, each inner link points from the earlier mode to the later one. A vacuum pairing points from $\gamma_A$ to $\gamma_B$. A pairing $\gamma_1\to\gamma_2$ is the state with $-\mathrm{i}\gamma_1\gamma_2=1$. Since the chains are closed, a tetrahedron has zero, two, or four decorated triangles; Fig.~\ref{fig:majorana-configurations} shows all eight pairing patterns.

For the opposite orientation, we interchange the $A$ and $B$ sides of each triangle and reverse the inner arrows. Thus, neighboring tetrahedra use opposite Majorana modes on their common triangle.

Whether a local move conserves the Majorana parity is decided by the Kasteleyn orientation~\cite{Kasteleyn1963,Wang2018}. Superimposing the initial and final pairings gives closed transition loops. Traverse a loop and count the pairings that point against the direction of traversal. If this number is odd, the loop is Kasteleyn oriented and the two pairing states have the same fermion parity; if it is even, the parity changes. Reversing one pairing therefore changes the parity of its loop. The links dual to the triangles sharing a given lattice link form a small loop around it. To fix the spin structure, we choose a surface $S$ bounded by the lattice links for which these loops are not Kasteleyn oriented. We keep the vacuum pairing $A\to B$ fixed and reverse the direction of the pairing involving the $B$ mode of each decorated triangle on this surface~\cite{Wang2018}.

On a three-dimensional spatial slice, $R$ is a bulk region and $\partial R=\Sigma$ is a closed dual surface. Eq.~\eqref{eq:21d-fermionic-surface} gives the same bosonic edge shifts and, for modes inside $R$,
\begin{align}
\mathcal U_R(h)c_{ijkl}\mathcal U_R(h)^\dagger
&=(-1)^{\omega_2(h)}c_{ijkl}\,,\\
\mathcal U_R(h)\gamma_{ijk,A/B}\mathcal U_R(h)^\dagger
&=(-1)^{\omega_2(h)}\gamma_{ijk,A/B}\,.
\label{eq:31d-majorana-symmetry-action}
\end{align}
Modes outside $R$ are unchanged. Since $s_1=0$, the $A$ and $B$ modes obey the same transformation law.

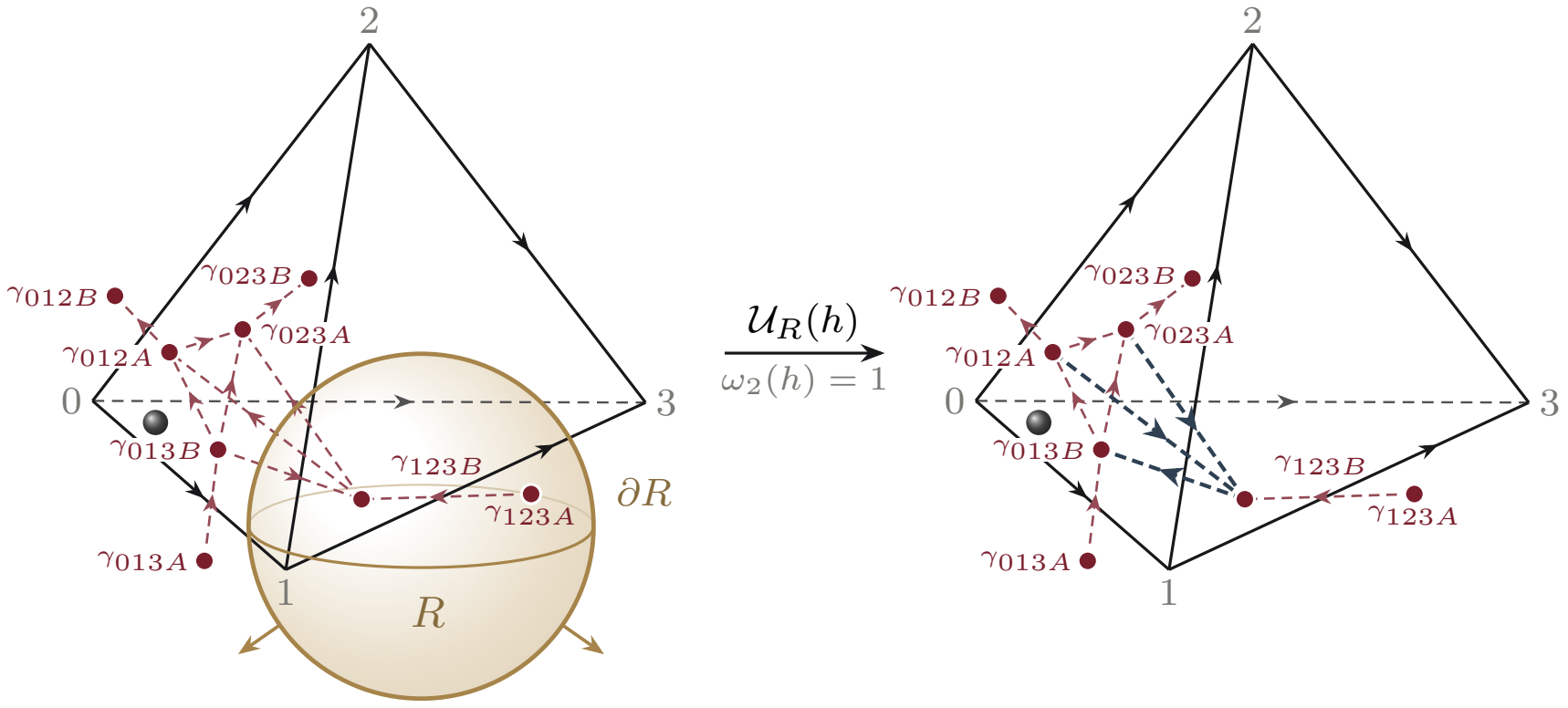
\begin{figure*}[t]
\centering
\begin{tikzpicture}[x=0.0200cm,y=-0.0173cm]
\begin{scope}
\coordinate (Rc) at (220,222.5);
\shade[shading=goldball,opacity=0.5] (Rc) circle (1.25cm);
\draw[fGold!45,line width=0.4pt] ([shift={(0:1.25cm)}]Rc) arc[start angle=0,end angle=180,x radius=1.25cm,y radius=0.3cm];
\draw[fInk!75,line width=0.45pt,dash pattern=on 2.4pt off 1.6pt,edge arrow] (100.97,170.00) -- (301.31,170.70);
\draw[fInk,line width=0.6pt,edge arrow] (100.97,170.00) -- (170.97,240.70);
\draw[fInk,line width=0.6pt,edge arrow] (100.97,170.00) -- (201.31,20.37);
\draw[fInk,line width=0.6pt,edge arrow] (170.97,240.70) -- (201.31,20.37);
\draw[fInk,line width=0.6pt,edge arrow] (201.31,20.37) -- (301.31,170.70);
\draw[fInk,line width=0.6pt,edge arrow late] (170.97,240.70) -- (301.31,170.70);
\draw[ref bond] (146.43,190.41) -- (198.43,211.21);
\draw[ref bond] (146.43,190.41) -- (128.83,149.61);
\draw[ref bond] (146.43,190.41) -- (155.36,140.05);
\draw[ref bond] (198.43,211.21) -- (128.83,149.61);
\draw[ref bond] (198.43,211.21) -- (155.36,140.05);
\draw[ref bond] (128.83,149.61) -- (155.36,140.05);
\draw[ref bond] (128.83,149.61) -- (109.10,126.01);
\draw[ref bond] (141.50,237.03) -- (146.43,190.41);
\draw[ref bond] (259.85,209.03) -- (198.43,211.21);
\draw[ref bond] (155.36,140.05) -- (179.45,118.72);
\fill[white] (128.83,149.61) circle (2.3pt); \fill[fBordeaux] (128.83,149.61) circle (1.7pt);
\fill[white] (109.10,126.01) circle (2.3pt); \fill[fBordeaux] (109.10,126.01) circle (1.7pt);
\fill[white] (155.36,140.05) circle (2.3pt); \fill[fBordeaux] (155.36,140.05) circle (1.7pt);
\fill[white] (179.45,118.72) circle (2.3pt); \fill[fBordeaux] (179.45,118.72) circle (1.7pt);
\fill[white] (146.43,190.41) circle (2.3pt); \fill[fBordeaux] (146.43,190.41) circle (1.7pt);
\fill[white] (141.50,237.03) circle (2.3pt); \fill[fBordeaux] (141.50,237.03) circle (1.7pt);
\fill[white] (198.43,211.21) circle (2.3pt); \fill[fBordeaux] (198.43,211.21) circle (1.7pt);
\fill[white] (259.85,209.03) circle (2.3pt); \fill[fBordeaux] (259.85,209.03) circle (1.7pt);
\shade[ball color=fInk!70] (123.77,179.07) circle (2.6pt);
\node[anchor=east,inner sep=0.5pt,font=\tiny,text=fBordeaux,fill=white] at (142.93,190.41) {$\gamma_{013B}$};
\node[anchor=west,inner sep=0.5pt,font=\tiny,text=fBordeaux,fill=white] at (160.36,141.85) {$\gamma_{023A}$};
\node[anchor=east,inner sep=0.5pt,font=\tiny,text=fBordeaux,fill=white] at (125.33,151.41) {$\gamma_{012A}$};
\node[anchor=south west,inner sep=0.5pt,font=\tiny,text=fBordeaux] at (207.53,202.11) {$\gamma_{123B}$};
\node[anchor=east,inner sep=0.5pt,font=\tiny,text=fBordeaux] at (175.95,116.92) {$\gamma_{023B}$};
\node[anchor=east,inner sep=0.5pt,font=\tiny,text=fBordeaux] at (105.60,126.01) {$\gamma_{012B}$};
\node[anchor=east,inner sep=0.5pt,font=\tiny,text=fBordeaux] at (138.00,237.03) {$\gamma_{013A}$};
\node[anchor=north,inner sep=0.5pt,font=\tiny,text=fBordeaux] at (259.85,212.53) {$\gamma_{123A}$};
\node[anchor=east,inner sep=2pt,text=fGray,font=\footnotesize] at (100.97,170.00) {0};
\node[anchor=north,inner sep=2pt,text=fGray,font=\footnotesize] at (170.97,240.70) {1};
\node[anchor=south,inner sep=2pt,text=fGray,font=\footnotesize] at (201.31,20.37) {2};
\node[anchor=west,inner sep=2pt,text=fGray,font=\footnotesize] at (301.31,170.70) {3};
\draw[fGold,line width=0.9pt] (Rc) circle (1.25cm);
\draw[fGold,line width=0.6pt] ([shift={(180:1.25cm)}]Rc) arc[start angle=180,end angle=360,x radius=1.25cm,y radius=0.3cm];
\foreach \t in {-35,-145}{\draw[fGold,line width=0.7pt,-{Stealth[length=4.5pt]}] ([shift={(\t:1.25cm)}]Rc) -- ([shift={(\t:1.62cm)}]Rc);}
\node[text=fGold!80!black,font=\small] at ([shift={(0.05cm,-0.62cm)}]Rc) {$R$};
\node[text=fGold!80!black,font=\footnotesize,anchor=west] at ([shift={(1.3cm,0.25cm)}]Rc) {$\partial R$};
\end{scope}
\draw[fInk,line width=0.6pt,-{Stealth[length=5pt]}] (330,150) -- (388,150);
\node[font=\footnotesize,anchor=south] at (359,152) {$\mathcal U_R(h)$};
\node[font=\scriptsize,text=fGray,anchor=north] at (359,148) {$\omega_2(h)=1$};
\begin{scope}[xshift=320*0.0200cm]
\draw[fInk!75,line width=0.45pt,dash pattern=on 2.4pt off 1.6pt,edge arrow] (100.97,170.00) -- (301.31,170.70);
\draw[fInk,line width=0.6pt,edge arrow] (100.97,170.00) -- (170.97,240.70);
\draw[fInk,line width=0.6pt,edge arrow] (100.97,170.00) -- (201.31,20.37);
\draw[fInk,line width=0.6pt,edge arrow] (170.97,240.70) -- (201.31,20.37);
\draw[fInk,line width=0.6pt,edge arrow] (201.31,20.37) -- (301.31,170.70);
\draw[fInk,line width=0.6pt,edge arrow late] (170.97,240.70) -- (301.31,170.70);
\draw[ref flip] (198.43,211.21) -- (146.43,190.41);
\draw[ref bond] (146.43,190.41) -- (128.83,149.61);
\draw[ref bond] (146.43,190.41) -- (155.36,140.05);
\draw[ref flip] (128.83,149.61) -- (198.43,211.21);
\draw[ref flip] (155.36,140.05) -- (198.43,211.21);
\draw[ref bond] (128.83,149.61) -- (155.36,140.05);
\draw[ref bond] (128.83,149.61) -- (109.10,126.01);
\draw[ref bond] (141.50,237.03) -- (146.43,190.41);
\draw[ref bond] (259.85,209.03) -- (198.43,211.21);
\draw[ref bond] (155.36,140.05) -- (179.45,118.72);
\fill[white] (128.83,149.61) circle (2.3pt); \fill[fBordeaux] (128.83,149.61) circle (1.7pt);
\fill[white] (109.10,126.01) circle (2.3pt); \fill[fBordeaux] (109.10,126.01) circle (1.7pt);
\fill[white] (155.36,140.05) circle (2.3pt); \fill[fBordeaux] (155.36,140.05) circle (1.7pt);
\fill[white] (179.45,118.72) circle (2.3pt); \fill[fBordeaux] (179.45,118.72) circle (1.7pt);
\fill[white] (146.43,190.41) circle (2.3pt); \fill[fBordeaux] (146.43,190.41) circle (1.7pt);
\fill[white] (141.50,237.03) circle (2.3pt); \fill[fBordeaux] (141.50,237.03) circle (1.7pt);
\fill[white] (198.43,211.21) circle (2.3pt); \fill[fBordeaux] (198.43,211.21) circle (1.7pt);
\fill[white] (259.85,209.03) circle (2.3pt); \fill[fBordeaux] (259.85,209.03) circle (1.7pt);
\shade[ball color=fInk!70] (123.77,179.07) circle (2.6pt);
\node[anchor=east,inner sep=0.5pt,font=\tiny,text=fBordeaux,fill=white] at (142.93,190.41) {$\gamma_{013B}$};
\node[anchor=west,inner sep=0.5pt,font=\tiny,text=fBordeaux,fill=white] at (160.36,141.85) {$\gamma_{023A}$};
\node[anchor=east,inner sep=0.5pt,font=\tiny,text=fBordeaux,fill=white] at (125.33,151.41) {$\gamma_{012A}$};
\node[anchor=south west,inner sep=0.5pt,font=\tiny,text=fBordeaux] at (207.53,202.11) {$\gamma_{123B}$};
\node[anchor=east,inner sep=0.5pt,font=\tiny,text=fBordeaux] at (175.95,116.92) {$\gamma_{023B}$};
\node[anchor=east,inner sep=0.5pt,font=\tiny,text=fBordeaux] at (105.60,126.01) {$\gamma_{012B}$};
\node[anchor=east,inner sep=0.5pt,font=\tiny,text=fBordeaux] at (138.00,237.03) {$\gamma_{013A}$};
\node[anchor=north,inner sep=0.5pt,font=\tiny,text=fBordeaux] at (259.85,212.53) {$\gamma_{123A}$};
\node[anchor=east,inner sep=2pt,text=fGray,font=\footnotesize] at (100.97,170.00) {0};
\node[anchor=north,inner sep=2pt,text=fGray,font=\footnotesize] at (170.97,240.70) {1};
\node[anchor=south,inner sep=2pt,text=fGray,font=\footnotesize] at (201.31,20.37) {2};
\node[anchor=west,inner sep=2pt,text=fGray,font=\footnotesize] at (301.31,170.70) {3};
\end{scope}
\end{tikzpicture}
\caption{The twisted symmetry acting on the resolved dual lattice of a tetrahedron. The region $R$ is a ball around vertex $1$ with oriented boundary $\partial R$. For $\omega_2(h)=1$, the three links that cross $\partial R$, all with one endpoint at $\gamma_{123B}$, reverse their directions (dark arrows); the links with both ends on the same side are unchanged. Among the inner Majorana fermions, only $\gamma_{123B}$ lies near vertex $1$, and hence the cut separates it from the other three.}
\label{fig:31d-majorana-action}
\end{figure*}

A directed pairing $\gamma_1\to\gamma_2$ has projector $(1-\mathrm{i}\gamma_1\gamma_2)/2$. If exactly one endpoint is inside $R$, then
\begin{equation}
\mathcal U_R(h)\frac{1-\mathrm{i}\gamma_1\gamma_2}{2}\mathcal U_R(h)^\dagger
=\frac{1-(-1)^{\omega_2(h)}\mathrm{i}\gamma_1\gamma_2}{2}\,.
\label{eq:31d-projector-action}
\end{equation}
Thus, a pairing that crosses $\partial R$ reverses its direction when $\omega_2(h)=1$, while a pairing with both ends on the same side is unchanged (Fig.~\ref{fig:31d-majorana-action}). This is the 1-form counterpart of the 0-form rule, in which $U(g)$ reverses a pairing according to $\omega_2(g,g^{-1}h)$~\cite{Ren3DFSPT2026}. All projectors, including the vacuum pairings, transform in this way together with the fermion operators.

A standard tetrahedron $\langle0123\rangle$ has $a_{01}=a_{02}=a_{03}=e$. Its generic counterpart is obtained by $\prod_{r=1}^{3}\mathcal U_{R_r}(a_{0r})$. Of its four face endpoints, only the endpoint on $123$ lies near vertex $1$; the other three are near $0$. Therefore, only $\mathcal U_{R_1}(a_{01})$ changes its internal pairing arrows.

In an occupied pairing configuration, the number of internal links incident on that endpoint is odd exactly when $n_2(123)=1$. This remains true when all four faces are decorated: the endpoint on $123$ is paired once, and the remaining two endpoints are paired with one another. For the cut by $\partial R_1$, this gives
\begin{equation}
\#\{\text{occupied cut links}\}
=n_2(123)\pmod2\,.
\label{eq:oneform-cut-parity}
\end{equation}
Reversing one arrow changes whether the corresponding transition loop is Kasteleyn oriented. Hence, the relative symmetry contribution of the pairings in this tetrahedron is $(-1)^{\omega_2(a_{01})n_2(123)}$.

\begin{figure}[t]
\centering
\begin{tikzpicture}[scale=0.84,font=\scriptsize,
  chain/.style={fBordeaux,line width=1.6pt,line cap=round},
  dual/.style={fGray!60,line width=0.5pt},
  node dot/.style={circle,fill=fInk,inner sep=1.5pt},
  tet/.style={text=fGray,font=\tiny}]
\begin{scope}
  \coordinate (TL) at (-1.3,0.72); \coordinate (TR) at (1.3,0.72);
  \coordinate (BL) at (-1.3,-0.72); \coordinate (BR) at (1.3,-0.72);
  \coordinate (L) at (-1.45,0); \coordinate (R) at (1.45,0);
  \coordinate (A) at (0,0.46); \coordinate (B) at (-0.12,0); \coordinate (C) at (0,-0.46);
  \draw[dual] (L) -- (B); \draw[dual] (A) -- (B) -- (C);
  \draw[dual] (A) to[out=-20,in=90] (0.5,0) to[out=-90,in=20] (C);
  \draw[white,line width=2.4pt] (0.38,0) -- (0.62,0); \draw[dual] (B) -- (R);
  \draw[chain] (TL) to[out=-25,in=180] (A) to[out=0,in=205] (TR);
  \draw[chain] (BL) to[out=25,in=180] (C) to[out=0,in=155] (BR);
  \foreach \p in {A,B,C} \node[node dot] at (\p) {};
  \node[tet,anchor=south] at ($(A)+(0,0.06)$) {0123};
  \node[tet,anchor=east] at ($(B)+(-0.06,0.13)$) {0134};
  \node[tet,anchor=north] at ($(C)+(0,-0.06)$) {1234};
  \node[text=fBordeaux,anchor=south east] at (TL) {$012$};
  \node[text=fBordeaux,anchor=south west] at (TR) {$023$};
  \node[text=fBordeaux,anchor=north east] at (BL) {$124$};
  \node[text=fBordeaux,anchor=north west] at (BR) {$234$};
  \node[text=fGray,anchor=east] at (L) {$014$};
  \node[text=fGray,anchor=west] at (R) {$034$};
\end{scope}
\draw[fInk,line width=0.6pt,-{Stealth[length=5pt]}] (2.2,0) -- (3.5,0);
\node[font=\footnotesize,anchor=south] at (2.85,0.05) {$F_{01234}$};
\begin{scope}[xshift=5.75cm]
  \coordinate (TL) at (-1.3,0.72); \coordinate (TR) at (1.3,0.72);
  \coordinate (BL) at (-1.3,-0.72); \coordinate (BR) at (1.3,-0.72);
  \coordinate (L) at (-1.45,0); \coordinate (R) at (1.45,0);
  \coordinate (D) at (-0.55,0); \coordinate (E) at (0.55,0);
  \draw[dual] (L) -- (D) -- (E) -- (R);
  \draw[chain] (TL) to[out=-55,in=90] (D) to[out=-90,in=55] (BL);
  \draw[chain] (TR) to[out=-125,in=90] (E) to[out=-90,in=125] (BR);
  \node[node dot] at (D) {};
  \shade[ball color=fInk!70] (E) circle (3.4pt);
  \node[tet,anchor=north west] at ($(D)+(0.07,-0.06)$) {0124};
  \node[anchor=south east,inner sep=1pt] at ($(E)+(-0.07,0.06)$) {$c_{0234}$};
  \node[text=fBordeaux,anchor=south east] at (TL) {$012$};
  \node[text=fBordeaux,anchor=south west] at (TR) {$023$};
  \node[text=fBordeaux,anchor=north east] at (BL) {$124$};
  \node[text=fBordeaux,anchor=north west] at (BR) {$234$};
  \node[text=fGray,anchor=east] at (L) {$014$};
  \node[text=fGray,anchor=west] at (R) {$034$};
\end{scope}
\end{tikzpicture}
\caption{An untwisted $F$ move exchanges the partners of two Kitaev chains, drawn on the dual graph: nodes are tetrahedra and legs are triangles. With the decorated triangles $012,023,124,234$, the chains $012$--$023$ and $124$--$234$ before the move become $012$--$124$ and $023$--$234$ after it. The Majorana parity changes, and the complex fermion $c_{0234}$ compensates it.}
\label{fig:31d-swap}
\end{figure}
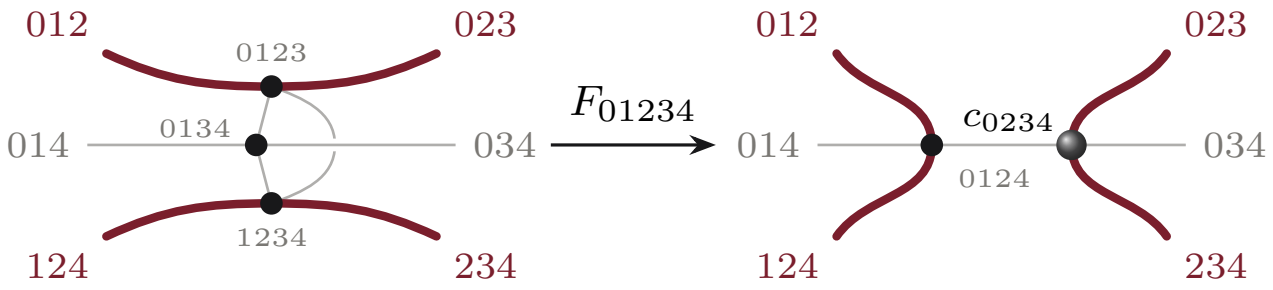

For $F_{01234}$, use the standard configuration of Eq.~\eqref{eq:oneform-standard-definition} with $m=4$.
The four tetrahedra containing $0$ are standard. The opposite tetrahedron $1234$ instead inherits $a_{1r}=a_{01r}$ for $r=2,3,4$. Its complete symmetry transformation is $\prod_{r=2}^{4}\mathcal U_{R_r}(a_{01r})$. Only the endpoint on face $234$, near vertex $2$, contributes to the internal cut parity. Thus,
\begin{equation}
(-1)^{\omega_2(a_{012})n_2(234)}
=(-1)^{(\omega_2\cupp n_2)(01234)}\,.
\label{eq:oneform-majorana-covariant}
\end{equation}
Without the twist, the Kasteleyn orientation gives the Majorana parity change $n_2(012)n_2(234)$ of $F_{01234}$~\cite{Wang2020}. Its origin is that an $F$ move can exchange the partners of two Kitaev chains (Fig.~\ref{fig:31d-swap}). For example, decorate the triangles $\langle012\rangle$, $\langle023\rangle$, $\langle124\rangle$, and $\langle234\rangle$. Before the move, one chain passes through the tetrahedron $\langle0123\rangle$ from $\langle012\rangle$ to $\langle023\rangle$, and another through $\langle1234\rangle$ from $\langle124\rangle$ to $\langle234\rangle$. After the move, the chains join $\langle012\rangle$ to $\langle124\rangle$ through $\langle0124\rangle$, and $\langle023\rangle$ to $\langle234\rangle$ through $\langle0234\rangle$. With the directions of Fig.~\ref{fig:31d-lattice}, the transition loop is not Kasteleyn oriented. Thus, the Majorana parity changes, in agreement with $n_2(012)n_2(234)=1$, and a complex fermion must be created to conserve the total parity.

Combining the two contributions, fermion-parity conservation gives
\begin{equation}
\mathrm dn_3=n_2\cupp n_2+\omega_2\cupp n_2\pmod2\,.
\label{eq:31d-lattice-parity-condition}
\end{equation}
The symmetry term is therefore obtained from one non-standard tetrahedron inside a standard $F$ move, using exactly the same standard configuration as for the super pentagon equation.

\subsubsection{The complete \texorpdfstring{$F$}{F} operator}
\label{subsec:31d-complete-fmove}

In this configuration, the standard move is
\begin{equation}
\begin{aligned}
F^{\mathrm{std}}_{01234}:={}&\nu_4(01234)
(c_{0124}^\dagger)^{n_3(0124)}
(c_{0234}^\dagger)^{n_3(0234)}\\
&\times(c_{0123})^{n_3(0123)}(c_{0134})^{n_3(0134)}\\
&\times(c_{1234})^{n_3(1234)}X^{\mathrm{std}}_{01234}[n_2]\,.
\end{aligned}
\label{eq:31d-standard-fmove}
\end{equation}
The Majorana operator is not a product of projectors alone. With the specified insertion ordering,
\begin{align}
X^{\mathrm{std}}_{01234}[n_2]
&=P^{\mathrm{std}}_{01234}\Gamma^{\mathrm{std}}_{01234}\,,
\label{eq:31d-X-definition}\\
\Gamma^{\mathrm{std}}_{01234}
&=(\gamma_{234,B})^{\alpha(01234)}
(\gamma_{123,A})^{\beta(01234)}\,.
\label{eq:31d-corrected-Gamma}
\end{align}
Here $P^{\mathrm{std}}_{01234}$ contains the target-state pairing projectors and their transition-loop normalization. We take this normalization to be positive and absorb the remaining local phase into $\nu_4(01234)$ in Eq.~\eqref{eq:31d-standard-fmove}. Each parity-changing transition loop carries exactly one Majorana insertion. The insertion is $\gamma_{234,B}$ when the loop contains it and $\gamma_{123,A}$ otherwise. We keep the notation of the 0-form construction for the two possible insertions. Their exponents satisfy
\begin{equation}
\alpha(01234)+\beta(01234)
=[\mathrm dn_3](01234)\pmod2\,.
\label{eq:31d-Gamma-parity}
\end{equation}
For the pairings in Fig.~\ref{fig:majorana-configurations}, we can check all 128 assignments of the six independent values of $n_2$ and the sign $(-1)^{\omega_2(a_{012})}$. Superposing the initial and final pairings, we find that 32 configurations have one parity-changing loop, always containing $\gamma_{234,B}$, and the others have none. Thus, $\alpha(01234)=[\mathrm dn_3](01234)$ and $\beta(01234)=0$.

The five complex-fermion factors in Eq.~\eqref{eq:31d-standard-fmove} have parity $[\mathrm dn_3](01234)$. The projectors are even, and Eq.~\eqref{eq:31d-Gamma-parity} gives the same parity for $X^{\mathrm{std}}_{01234}$. Thus, the complete $F$ is even. For the twisted \(\mathbb Z_2\) Majorana root state \(n_2=\omega_2\), the two terms in Eq.~\eqref{eq:31d-lattice-parity-condition} cancel on every four-simplex and no Majorana insertion is needed.

The non-standard move is defined by the full conjugation
\begin{equation}
F_{01234}
=\left[\prod_{r=1}^{4}\mathcal U_{R_r}(a_{0r})\right]
F^{\mathrm{std}}_{01234}
\left[\prod_{r=1}^{4}\mathcal U_{R_r}(a_{0r})\right]^\dagger\,.
\label{eq:31d-generic-fmove}
\end{equation}
The same conjugation defines $P_{01234}$ and $X_{01234}$ from their standard counterparts. The complex fermion $c_{1234}$ and $\gamma_{123,A}$ are near vertex $1$, whereas $\gamma_{234,B}$ is near vertex $2$. Consequently,
\begin{equation}
\begin{aligned}
\Gamma_{01234}={}&
\left[(-1)^{\omega_2(a_{02})}\gamma_{234,B}\right]^{\alpha(01234)}\\
&\times\left[(-1)^{\omega_2(a_{01})}\gamma_{123,A}\right]^{\beta(01234)}\,.
\end{aligned}
\label{eq:31d-Gamma-symmetry}
\end{equation}
The complex-fermion part contributes $(-1)^{\omega_2(a_{01})n_3(1234)}$. The complete explicit symmetry factor is therefore
\begin{align}
 (-1)^{\omega_2(a_{01})[n_3(1234)+\beta(01234)]} \times(-1)^{\omega_2(a_{02})\alpha(01234)}\,.
 \label{eq:31d-local-full-symmetry}
\end{align}
The reversed pairing directions are contained in $P_{01234}$.

\begin{figure*}[t]
\centering
\input{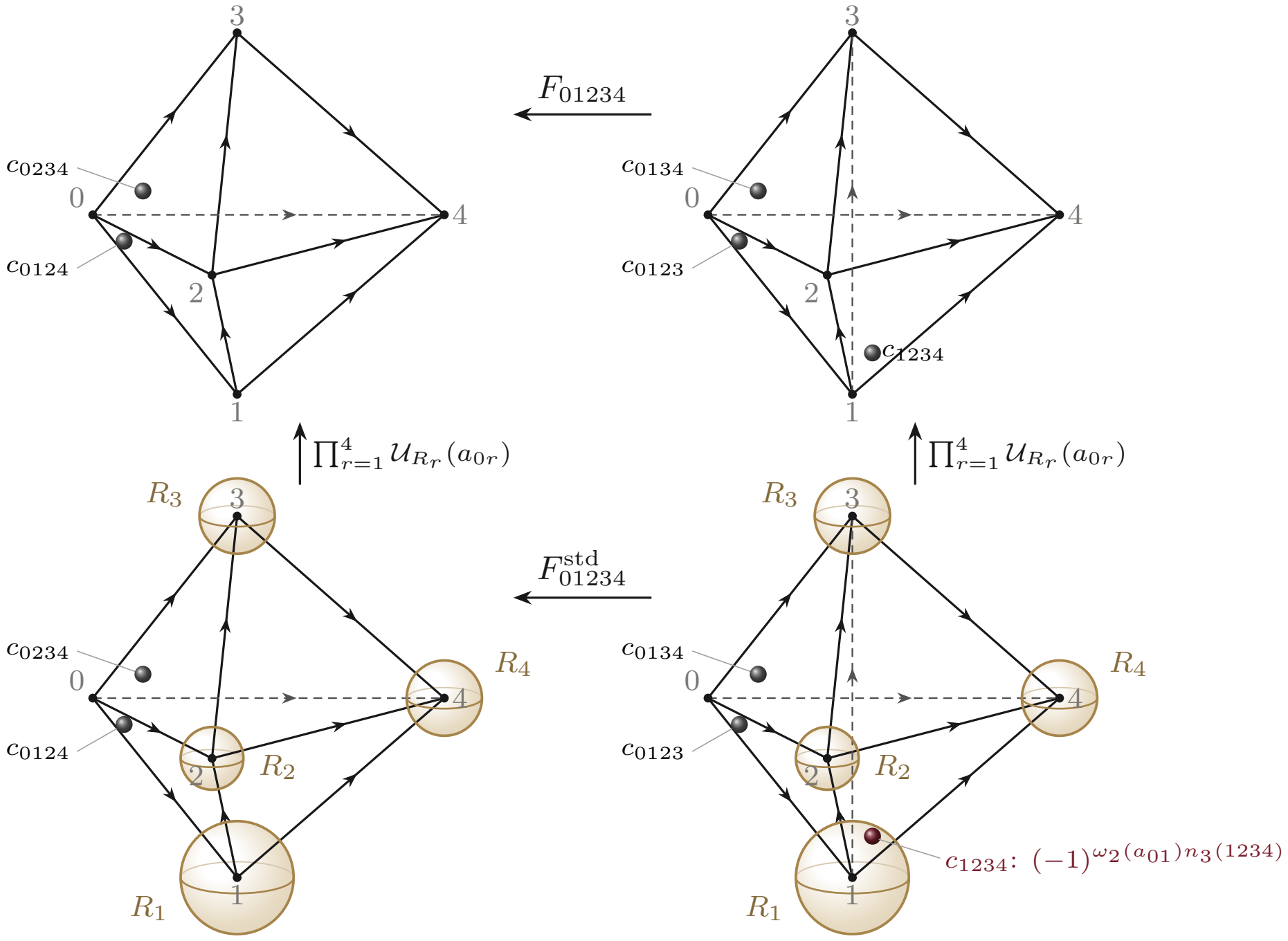}
\caption{From the standard move $F^{\mathrm{std}}_{01234}$ to the general move $F_{01234}$. In the lower row, the edges $01,02,03,04$ carry $e$. The vertical arrows stand for $\prod_{r=1}^{4}\mathcal U_{R_r}(a_{0r})$. They act in the four shaded regions $R_1,\ldots,R_4$ around vertices $1,\ldots,4$. The signs of Eq.~\eqref{eq:31d-local-full-symmetry} come from $c_{1234}$ and $\gamma_{123,A}^{\beta}$ in $R_1$ and from $\gamma_{234,B}^{\alpha}$ in $R_2$; $R_3$ and $R_4$ contain none of these operators. Only the complex fermions are drawn, and the sign near $c_{1234}$ is their contribution.}
\label{fig:31d-fmove}
\end{figure*}

For the inverse move, we replace $\nu_4$ by $\nu_4^{-1}$ and take the adjoints of the fermion operators in reverse order. Moving the complex fermions back to the left gives the sign $(-1)^{[\mathrm dn_3](01234)}$ since the two sets of operators have the same parity. On the decorated states the inverse Majorana operator is
\begin{align}
X^{\mathrm{rev,std}}_{01234}
&=P^{\mathrm{rev,std}}_{01234}\Gamma^{\mathrm{rev,std}}_{01234}\,,\nonumber\\
\Gamma^{\mathrm{rev,std}}_{01234}
&=(\Gamma^{\mathrm{std}}_{01234})^\dagger\label{eq:31d-inverse-Gamma}\\
&=(\gamma_{123,A})^{\beta(01234)}
(\gamma_{234,B})^{\alpha(01234)}\,.\nonumber
\end{align}
Here $P^{\mathrm{rev}}$ projects onto the initial pairing state with the corresponding normalization. The reverse move inverts the forward move on the decorated states, and its non-standard version is obtained by the same symmetry conjugation.

For the reflected move, we complex conjugate the coefficients and exchange the two Majorana modes on each triangle. This reverses the inner arrows and preserves the vacuum pairings. As in Ref.~\cite{Wang2018}, the $1\leftrightarrow4$ moves are obtained by composing the standard move or its inverse with the creation or removal of two oppositely oriented tetrahedra carrying the same triangle labels.

\subsubsection{Superfusion hexagon equation}
\label{subsec:31d-oneform-complex-lattice}
\label{subsec:31d-compatible-symmetry}

\begin{figure*}[t]
\centering
\input{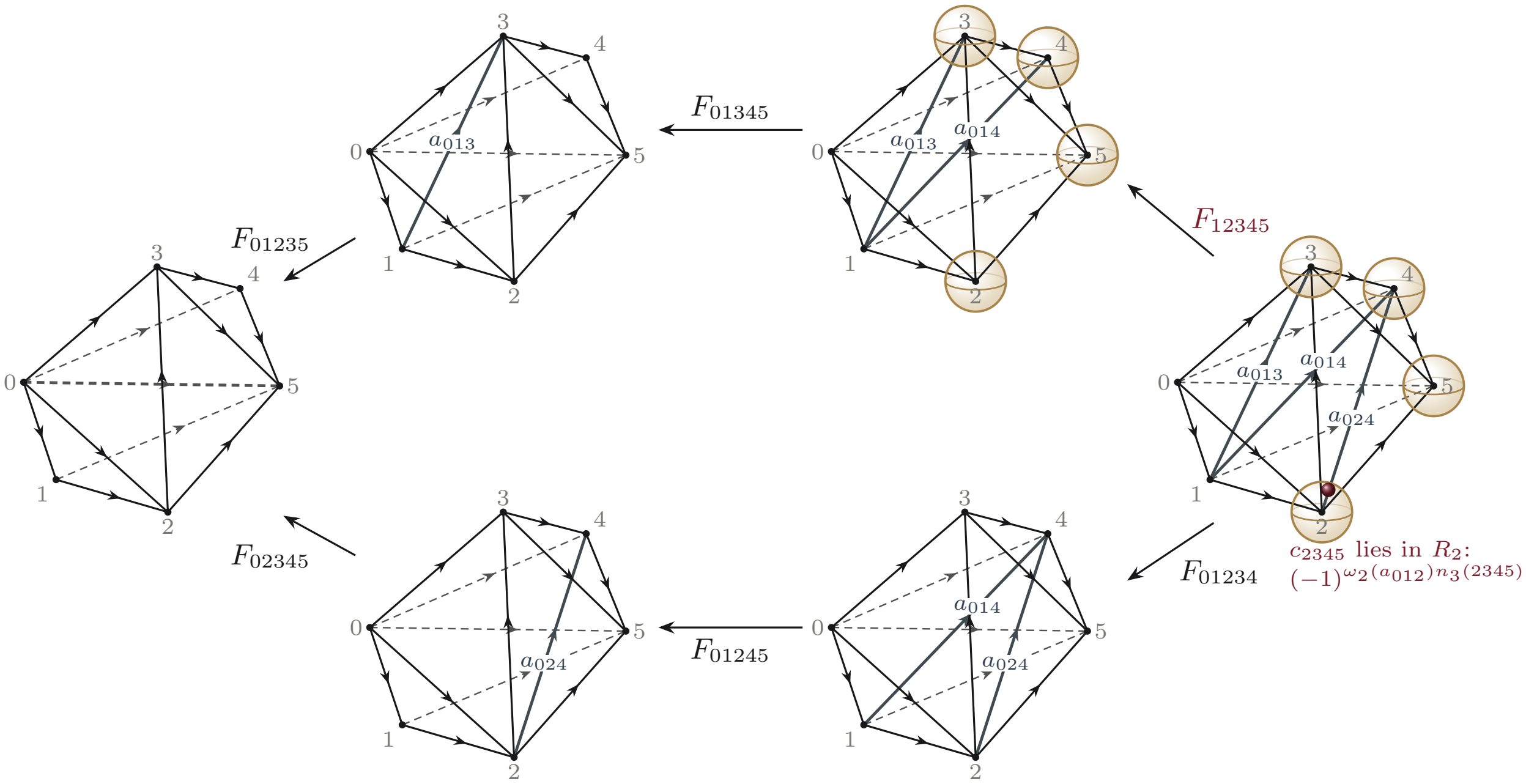}
\caption{The superfusion hexagon equation in the standard configuration. The six triangulations of $\langle012345\rangle$ are related by $F$ moves, and the two paths from the right triangulation to the left one must give the same result. The edges from vertex $0$ carry $e$ and every other edge $rs$ carries $a_{0rs}$; the labels are shown on the inner edges, which change along the paths. The five moves containing vertex $0$ are standard. The move $F_{12345}$ is the standard move conjugated by $\prod_{r=2}^{5}\mathcal U_{R_r}(a_{01r})$, acting in the balls around vertices $2,\ldots,5$. Of its complex fermions, only $c_{2345}$ lies in one of them, $R_2$, and gives the sign shown; the Majorana signs are given in Eq.~\eqref{eq:31d-three-explicit-signs}.}
\label{fig:31d-hexagon}
\end{figure*}

The $F$ moves must satisfy the superfusion hexagon equation~\cite{Wang2020,Ren3DFSPT2026}. On $\langle012345\rangle$, two sequences of $F$ moves change the triangulation $\{0123,0134,1234,\allowbreak 0145,1245,2345\}$ into $\{0125,0235,0345\}$ (Fig.~\ref{fig:31d-hexagon}): $F_{01234}$, $F_{01245}$, and $F_{02345}$, or $F_{12345}$, $F_{01345}$, and $F_{01235}$. The two results must agree. We evaluate this equation in the standard configuration of Eq.~\eqref{eq:oneform-standard-definition} with $m=5$: $a_{0r}=e$ and $a_{rs}=a_{0rs}$ on every triangulation of the hexagon. It is obtained from any configuration by $\prod_{r=1}^{5}\mathcal U_{R_r}(-a_{0r})$, with the same regions and group elements on both paths. All five moves containing vertex $0$ are then standard, and the hexagon equation becomes
\begin{equation}
\begin{aligned}
F^{\mathrm{std}}_{02345}F^{\mathrm{std}}_{01245}F^{\mathrm{std}}_{01234}
={}&F^{\mathrm{std}}_{01235}F^{\mathrm{std}}_{01345}F_{12345}\,.
\end{aligned}
\label{eq:31d-standard-hexagon}
\end{equation}
Only $F_{12345}$ is non-standard: its edges from its own first vertex are $a_{1r}=a_{01r}$, $r=2,3,4,5$. Its complete definition is
\begin{equation}
F_{12345}
=\left[\prod_{r=2}^{5}\mathcal U_{R_r}(a_{01r})\right]
F^{\mathrm{std}}_{12345}
\left[\prod_{r=2}^{5}\mathcal U_{R_r}(a_{01r})\right]^\dagger\,.
\label{eq:31d-opposite-fmove}
\end{equation}
Every edge matches: the product sends $a_{1r}=e$ to $a_{01r}$ and sends an edge $rs$ of its own standard move from $a_{1rs}$ to $a_{1rs}+a_{01s}-a_{01r}=a_{0rs}$. Thus, Eq.~\eqref{eq:31d-opposite-fmove} is one symmetry transformation of the whole move, including all its projectors and the insertion operator.

In $F_{12345}$ the operators that can acquire explicit signs are $c_{2345}$ and $\gamma_{234,A}$ near vertex $2$, and $\gamma_{345,B}$ near vertex $3$. Their transformations give, respectively,
\begin{equation}
\begin{gathered}
(-1)^{\omega_2(a_{012})n_3(2345)}\,,\qquad
(-1)^{\omega_2(a_{012})\beta(12345)}\,,\\
(-1)^{\omega_2(a_{013})\alpha(12345)}\,.
\end{gathered}
\label{eq:31d-three-explicit-signs}
\end{equation}
Combining them yields
\begin{widetext}
\begin{equation}
\exp \bigl(2\pi\mathrm{i}\mathcal O^{\mathrm{sym}}_5(012345)\bigr)
=(-1)^{\omega_2(a_{012})[n_3(2345)+\beta(12345)]+\omega_2(a_{013})\alpha(12345)}\,.
\label{eq:31d-full-hexagon-symmetry}
\end{equation}
\end{widetext}
This is the symmetry-factor structure of the 0-form construction, with $\omega_2(012)$ and $\omega_2(013)$ replaced by $\omega_2(a_{012})$ and $\omega_2(a_{013})$; the decorations, the exponents of the dangling Majorana insertions, and their ordering are unchanged. All three factors follow from the single symmetry transformation of $F_{12345}$ in Eq.~\eqref{eq:31d-opposite-fmove}. For our pairing convention the second factor is unity since $\beta=0$.

The complex-fermion factor is
\begin{equation}
(-1)^{\omega_2(a_{012})n_3(2345)}
=(-1)^{(\omega_2\cupp n_3)(012345)}\,.
\label{eq:31d-complex-hexagon-factor}
\end{equation}
In the pure complex-fermion sector $n_2=0$, both exponents $\alpha,\beta$ vanish and $\mathrm dn_3=0$. The standard complex-fermion reordering then gives
\begin{equation}
\mathrm d\nu_4=(-1)^{\omega_2\cupp n_3+n_3\cupp_1 n_3}\,,
\qquad n_2=0\,.
\label{eq:31d-pure-complex-obstruction}
\end{equation}
In additive notation this is $\mathrm d\nu_4=\half(\omega_2\cupp n_3+n_3\cupp_1n_3)$ modulo one.

For a mixed decoration, the Majorana factors in Eq.~\eqref{eq:31d-full-hexagon-symmetry} must be included in the complete Majorana matrix element. With the positive normalization of the pairing projectors, we obtain
\begin{equation}
\begin{aligned}
\exp\bigl(2\pi\mathrm{i}\mathcal O_5^\gamma[n_2]\bigr)
=\langle\psi|\,&X^{\mathrm{rev}}_{12345}X^{\mathrm{rev,std}}_{01345}
X^{\mathrm{rev,std}}_{01235}\\
&\times X^{\mathrm{std}}_{02345}X^{\mathrm{std}}_{01245}
X^{\mathrm{std}}_{01234}|\psi\rangle\,.
\end{aligned}
\label{eq:31d-Majorana-hexagon}
\end{equation}
Here \(|\psi\rangle\) is the normalized Majorana pairing state on the initial triangulation of the hexagon in Fig.~\ref{fig:31d-hexagon}. Only $X^{\mathrm{rev}}_{12345}$ is non-standard, with the insertion operator of Eq.~\eqref{eq:31d-inverse-Gamma}. In Eq.~\eqref{eq:31d-Majorana-hexagon}, we apply the forward moves on the left-hand side of Eq.~\eqref{eq:31d-standard-hexagon} and then the inverse moves on its right-hand side. The pairing resolution, ordered contractions, and symmetry factors agree with those in the 0-form calculation.

The Majorana contribution in Eq.~\eqref{eq:31d-Majorana-hexagon} agrees with the cochain representative in Eq.~\eqref{eq:31d-summary-O5} up to a coboundary~\cite{Ren3DFSPT2026}. We can remove this difference by a local redefinition of $\nu_4$ without changing the classification. For the Majorana root state, the result is given in Eq.~\eqref{eq:app31d-majorana-nu4}.

Collecting all contributions, the consistency equations of the $3+1$D model are those of the 0-form construction~\cite{Ren3DFSPT2026} without the $p+ip$ layer and with $s_1=0$, evaluated on the 1-form labels. In additive notation,
\begin{align}
\mathrm dn_2&=0\pmod2\,,
\label{eq:31d-summary-closed}\\
\mathrm dn_3&=n_2\cupp n_2+\omega_2\cupp n_2\pmod2\,,
\label{eq:31d-summary-parity}\\
\mathrm d\nu_4&=\mathcal O_5^c+\mathcal O_5^{c\gamma}+\mathcal O_5^\gamma\pmod1\,,
\label{eq:31d-summary-phase}
\end{align}
with
\begin{equation}
\begin{aligned}
\mathcal O_5^c&=\tfrac12\bigl(\omega_2\cupp n_3+n_3\cupp_1n_3+\mathrm dn_3\cupp_2n_3\bigr)\,,\\
\mathcal O_5^{c\gamma}&=\tfrac12\,\mathrm dn_3\cupp_3\mathrm dn_3\,,\\
\mathcal O_5^\gamma&=\tfrac12\bigl[\zeta_{2,2}(\omega_2,n_2)+\mathcal X_5(n_2)\\
&\qquad+(n_2\cupp n_2)\cupp_3(\omega_2\cupp n_2)\bigr]\\
&\quad+\tfrac14\bigl[\omega_2\cupp\beta n_2+\beta n_2\cupp_1\beta n_2\bigr]\,.
\end{aligned}
\label{eq:31d-summary-O5}
\end{equation}
$\mathcal O_5^c$ comes from reordering the complex fermions and from their symmetry signs, Eq.~\eqref{eq:31d-complex-hexagon-factor}. The mixed term $\mathcal O_5^{c\gamma}$ comes from exchanging complex fermions with Majorana fermions, and $\mathcal O_5^\gamma$ is the Majorana contribution discussed above. For the explicit cochain representative, see Appendix~\ref{app:31d-representative}. Here $\beta n_2=\mathrm dn_2/2$ is computed with the integer lift of $n_2$. The integer-lift and signed higher-cup conventions are given in Appendix~\ref{app:31d-cochain-conventions}. The Cartan cochain $\zeta_{2,2}$ and the Adem cochain $\mathcal X_5$ are defined in Eq.~\eqref{eq:app31d-cartan-adem}. For $n_2=0$, Eq.~\eqref{eq:31d-summary-phase} reduces to Eq.~\eqref{eq:31d-pure-complex-obstruction}.

Since $\mathrm d^2n_3=0$, both paths of the hexagon have the same change in complex fermion parity. Moving the Majorana operators of the inverse moves past the complex fermions of the forward moves therefore cancels the three signs from reversing the operator order. The three pairs of moves on each path give the six terms in $\mathrm dn_3\cupthree\mathrm dn_3$.

Using the higher cup identities and Eq.~\eqref{eq:app41d-majorana-phase-check} with $x=n_2$ and $n_4=\mathrm dn_3$, we find $\mathrm d\mathcal O_5^c=\mathrm d\mathcal O_5^\gamma$ and $\mathrm d\mathcal O_5^{c\gamma}=0$ modulo one. Thus, the total obstruction is closed. A solution for $\nu_4$ exists precisely when the obstruction class vanishes.

The same obstruction follows if we consider the hexagon equation with general labels instead of the standard configuration. Since $a_{1r}=a_{01r}+a_{0r}-a_{01}$ for $r=2,\ldots,5$, removing the common conjugation by $\prod_{r=1}^5\mathcal U_{R_r}(a_{0r})$ leaves a shift by $-a_{01}$ at all five vertices of $F_{12345}$. Thus, the complex fermions and the Majorana fermions in $F_{12345}$ acquire the same additional sign $(-1)^{\omega_2(a_{01})[\mathrm dn_3](12345)}$. The two signs cancel since $F_{12345}$ preserves the total fermion parity.

These $F$ moves relate the amplitudes of the decorated fixed-point wave function on each patch and respect the local symmetry action. The nontriviality and the stacking relations of the Majorana root state are established by the classification and explicit solutions in Sec.~\ref{sec:31d-solutions}.

\subsubsection{Trivialization}
\label{subsec:31d-trivialization}

As in Sec.~\ref{sec:anomalous-fspt}, a layer is trivialized by an anomalous FSPT state one dimension lower~\cite{Wang2020,WangQiGu2019ASPT}. A $2+1$D boundary has no Kitaev-chain decoration, since the background gauge field has no value on a link (Sec.~\ref{subsec:hf-fermionic-data}). In additive notation, its complex-fermion decoration $n_2$ has the pentagon obstruction $\mathcal O_4[n_2]=\frac12(\omega_2\cupp n_2+n_2\cupp n_2)$ of Eq.~\eqref{eq:21d-top-obstruction}. When this cocycle is not exact, which happens precisely for $[n_2]\notin\{0,\omega_2\}$ (Appendix~\ref{subsec:21d-complete-solution}), the decoration cannot be completed in $2+1$D. It can be completed on the boundary of the $3+1$D bosonic state with $\nu_4=\mathcal O_4[n_2]$. To evaluate the cochains in the boundary pentagon equation, we connect the vertices of the local patch to a common bulk vertex $\ast$~\cite{WangQiGu2019ASPT}. A boundary $F$ move $F_{0123}$ is then accompanied by the bulk move of the four-simplex $\langle\ast0123\rangle$, with the phase $\nu_4(\ast0123)$. Since $\mathrm d\nu_4(\ast01234)=0$, these bulk phases contribute $\nu_4(01234)$ to the boundary pentagon, and Eq.~\eqref{eq:21d-pentagon-phases} becomes
\begin{equation}
\mathrm d\nu_3 + \nu_4=\frac12 (\omega_2\cupp n_2+n_2\cupp n_2) \pmod{1}\,.
\label{eq:31d-boundary-pentagon}
\end{equation}
For $\nu_4=\mathcal O_4[n_2]$, we can take $\nu_3=0$. This gives a gapped symmetric boundary without topological order. Thus, the boundary complex-fermion decoration trivializes the bulk response $\nu_4=\mathcal O_4[n_2]$, as summarized in Table~\ref{tab:aspt-boundaries}. We discuss the Hamiltonian of this boundary state without the bulk in Sec.~\ref{sec:21d-anomalous-hamiltonian}. For twisted $\Z_2$ symmetry, the only nonzero class is $n_2=\iota_2=\omega_2$, whose obstruction $\frac12(\iota_2^2+\iota_2^2)$ vanishes, and hence no bosonic phase is trivialized (Sec.~\ref{subsec:31d-z2-solution}). Without the twist, $\frac12\iota_2^2$ is trivialized (Sec.~\ref{sec:nogo-oneform}).

\subsection{Parent Hamiltonian}
\label{sec:parent-hamiltonian}

For finite $G$, the above fixed-point wave functions admit exactly solvable parent Hamiltonians, which consist of commuting projectors with finite-dimensional local Hilbert spaces~\cite{GuWen2014,GuWangWen2015,Wang2018,Wang2020,WangQiFangChengGu2023,tsui2019lattice}. In this subsection, we give these Hamiltonians explicitly, and show that they are symmetric and have a unique gapped ground state. We first discuss the $2+1$D bulk with $n_2=\omega_2$ and its $1+1$D boundary. Then we try to construct the boundary state without the bulk, and show that the symmetry action becomes anomalous. We also discuss the similar $2+1$D state, which lives on the boundary of a $3+1$D bosonic SPT state. Finally, we discuss the $3+1$D model with Kitaev chain decoration.

In all these cases, the Hamiltonian has two types of terms. The first type enforces the decoration rule of the fermions for given link labels. The second type changes the label of a link, and changes the fermion decorations near this link accordingly. As in the 0-form case, where the label of a vertex is changed~\cite{Wang2020}, the second type is a sequence of $F$ moves.

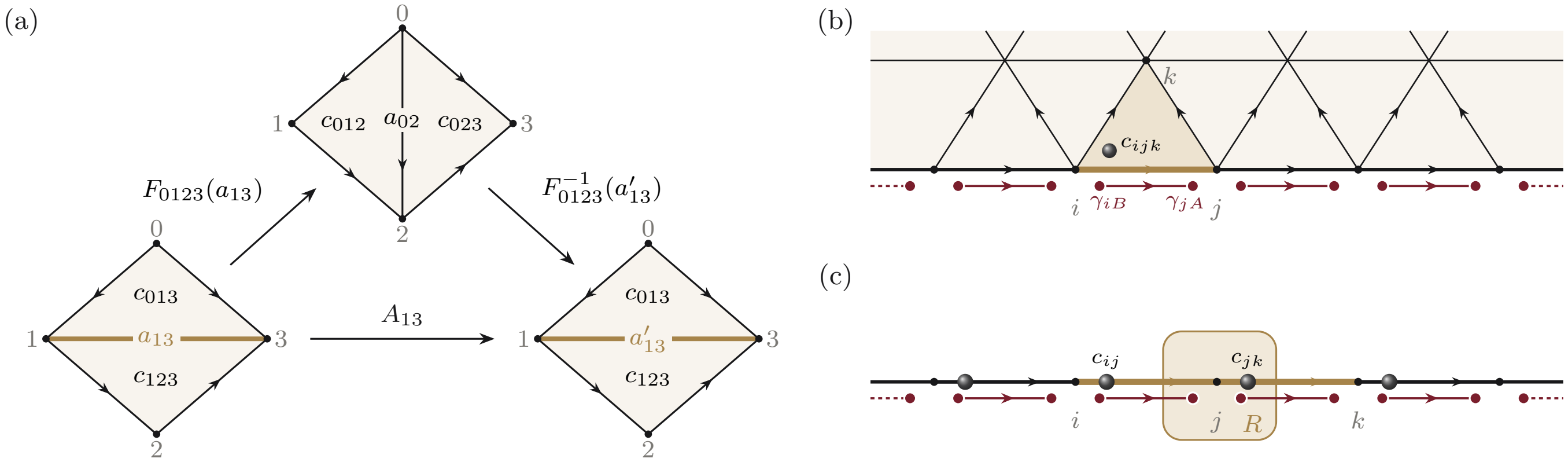
\begin{figure*}[t]
\centering
\begin{tikzpicture}[x=1pt,y=1pt,panel/.style={font=\small,inner sep=1pt,text=fInk}]
\node[panel] at (-44,103) {(a)};
\begin{scope}[vlab/.style={inner sep=2.2pt,font=\footnotesize,text=fGray},
  lk/.style={fInk,line width=0.6pt},chg/.style={fGold,line width=1.5pt},
  move/.style={fInk,line width=0.6pt,-{Stealth[length=5pt]}}]
  \foreach \xx/\yy/\stage in {0/0/0,80/70/1,160/0/2}{
    \begin{scope}[shift={(\xx,\yy)}]
      \coordinate (v0) at (0,31); \coordinate (v1) at (-36,0); \coordinate (v2) at (0,-31); \coordinate (v3) at (36,0);
      \fill[fIvory!60] (v0)--(v1)--(v2)--(v3)--cycle;
      \ifnum\stage=1
        \draw[lk,edge arrow late] (v0)--(v2);
        \node[inner sep=1.5pt,font=\footnotesize,fill=fIvory!60] at (0,1) {$a_{02}$};
        \node[font=\footnotesize,inner sep=1pt] at (-19,0) {$c_{012}$}; \node[font=\footnotesize,inner sep=1pt] at (19,0) {$c_{023}$};
      \else
        \draw[chg] (v1)--(v3);
        \node[inner sep=1.5pt,font=\footnotesize,text=fGold,fill=fIvory!60] at (0,0) {\ifnum\stage=0 $a_{13}$\else $a'_{13}$\fi};
        \node[font=\footnotesize,inner sep=1pt] at (0,14) {$c_{013}$}; \node[font=\footnotesize,inner sep=1pt] at (0,-13) {$c_{123}$};
      \fi
      \draw[lk,edge arrow] (v0)--(v1); \draw[lk,edge arrow] (v1)--(v2); \draw[lk,edge arrow] (v2)--(v3); \draw[lk,edge arrow] (v0)--(v3);
      \foreach \k in {0,1,2,3} \fill[fInk] (v\k) circle (1.2pt);
      \node[vlab,anchor=south] at (v0) {0}; \node[vlab,anchor=east] at (v1) {1};
      \node[vlab,anchor=north] at (v2) {2}; \node[vlab,anchor=west] at (v3) {3};
    \end{scope}}
  \draw[move] (24,24)--(52,49); \node[anchor=south east,font=\footnotesize,inner sep=1pt] at (36,43) {$F_{0123}(a_{13})$};
  \draw[move] (108,49)--(136,24); \node[anchor=south west,font=\footnotesize,inner sep=1pt] at (124,43) {$F^{-1}_{0123}(a'_{13})$};
  \draw[move] (50,0)--(110,0) node[midway,above=1pt,font=\footnotesize] {$A_{13}$};
\end{scope}
\tikzset{vlab/.style={inner sep=2pt,font=\footnotesize,text=fGray},
         mlab/.style={inner sep=1.5pt,font=\scriptsize,text=fBordeaux}}
\def\maj(#1,#2){\fill[white] (#1,#2) circle (2.2pt); \fill[fBordeaux] (#1,#2) circle (1.6pt);}
\node[panel] at (221,103) {(b)};
\begin{scope}[xshift=253pt,yshift=55pt,x=46pt,y=41pt]
\fill[fIvory!60] (-0.45,0)--(4.45,0)--(4.45,1.1)--(-0.45,1.1)--cycle;
\fill[fGoldLight!45] (1,0)--(2,0)--(1.5,0.866)--cycle;
\foreach \i in {0,...,3} {
  \draw[fInk,line width=0.5pt,edge arrow] (\i,0)--(\i+0.5,0.866);
  \draw[fInk,line width=0.5pt,edge arrow] (\i+1,0)--(\i+0.5,0.866);}
\draw[fInk,line width=0.5pt] (-0.45,0.866)--(4.45,0.866);
\foreach \i in {0,...,3} {\draw[fInk,line width=0.5pt] (\i+0.5,0.866)--++(0.135,0.234); \draw[fInk,line width=0.5pt] (\i+0.5,0.866)--++(-0.135,0.234);}
\draw[fInk,line width=1.1pt] (-0.45,0)--(4.45,0);
\draw[fInk,line width=1.1pt,edge arrow] (0,0)--(1,0);
\draw[fInk,line width=1.1pt,edge arrow] (2,0)--(3,0);
\draw[fInk,line width=1.1pt,edge arrow] (3,0)--(4,0);
\draw[fGold,line width=2pt,edge arrow] (1,0)--(2,0);
\foreach \i in {0,...,3} \draw[pair] (\i+0.17,-0.13)--(\i+0.83,-0.13);
\draw[fBordeaux,line width=0.7pt,dash pattern=on 1.3pt off 1.2pt] (-0.45,-0.13)--(-0.17,-0.13);
\draw[fBordeaux,line width=0.7pt,dash pattern=on 1.3pt off 1.2pt] (4.17,-0.13)--(4.45,-0.13);
\foreach \i in {0,...,4} {\maj(\i-0.17,-0.13) \maj(\i+0.17,-0.13) \fill[fInk] (\i,0) circle (1.3pt);}
\node[vlab,anchor=north] at (1,-0.18) {$i$}; \node[vlab,anchor=north] at (2,-0.18) {$j$};
\node[mlab,anchor=north] at (1.24,-0.17) {$\gamma_{iB}$}; \node[mlab,anchor=north] at (1.78,-0.17) {$\gamma_{jA}$};
\shade[ball color=fInk!70] (1.24,0.15) circle (2.4pt);
\node[inner sep=2pt,font=\scriptsize,anchor=west] at (1.27,0.19) {$c_{ijk}$};
\fill[fInk] (1.5,0.866) circle (1.3pt); \node[vlab,anchor=north west] at (1.57,0.87) {$k$};
\end{scope}
\node[panel] at (221,20) {(c)};
\begin{scope}[xshift=253pt,yshift=-14pt,x=46pt,y=41pt]
\draw[fill=fGoldLight!35,draw=fGold,line width=0.6pt,rounded corners=6pt] (1.62,-0.46) rectangle (2.42,0.40);
\draw[fInk,line width=1.1pt] (-0.45,0)--(4.45,0);
\draw[fInk,line width=1.1pt,edge arrow late] (0,0)--(1,0);
\draw[fInk,line width=1.1pt,edge arrow late] (3,0)--(4,0);
\draw[fGold,line width=2pt,edge arrow late] (1,0)--(2,0);
\draw[fGold,line width=2pt,edge arrow late] (2,0)--(3,0);
\foreach \i in {0,...,3} {\draw[pair] (\i+0.17,-0.13)--(\i+0.83,-0.13);
  \shade[ball color=fInk!70] (\i+0.22,0) circle (2.6pt);}
\draw[fBordeaux,line width=0.7pt,dash pattern=on 1.3pt off 1.2pt] (-0.45,-0.13)--(-0.17,-0.13);
\draw[fBordeaux,line width=0.7pt,dash pattern=on 1.3pt off 1.2pt] (4.17,-0.13)--(4.45,-0.13);
\foreach \i in {0,...,4} {\maj(\i-0.17,-0.13) \maj(\i+0.17,-0.13) \fill[fInk] (\i,0) circle (1.3pt);}
\node[vlab,anchor=north] at (1,-0.18) {$i$}; \node[vlab,anchor=north] at (2,-0.18) {$j$};
\node[vlab,anchor=north] at (3,-0.18) {$k$};
\node[inner sep=2pt,font=\scriptsize,anchor=south] at (1.22,0.05) {$c_{ij}$};
\node[inner sep=2pt,font=\scriptsize,anchor=south] at (2.22,0.05) {$c_{jk}$};
\node[font=\footnotesize,text=fGold] at (2.25,-0.33) {$R$};
\end{scope}
\end{tikzpicture}
\caption{Hamiltonian terms of the $2+1$D bulk and its boundary. (a) The link term $A_{13}$ of the bulk. The first $F$ move removes the link $\langle13\rangle$, and the second one adds it back with a new label $a'_{13}$. The label $a_{02}$ is the same in the two $F$ moves. (b) The link term of the boundary link $\langle ij\rangle$ (gold). The shaded triangle is removed from the bulk and glued back with a new label $a'_{ij}$. If $\omega_2(a'_{ij}-a_{ij})=1$, both the occupation of the complex fermion $c_{ijk}$ (gray ball) and the direction of the Majorana pairing $\gamma_{iB}\to\gamma_{jA}$ are changed. (c) The Kitaev chain in $1+1$D without the bulk. There is one complex fermion on each link. The symmetry action on the region $R$ (shaded) changes the labels of the two gold links, and should also change the occupations of $c_{ij}$ and $c_{jk}$.}
\label{fig:21d-hamiltonian}
\end{figure*}

\subsubsection{\texorpdfstring{$2+1$D}{2+1D} bulk and its boundary}
\label{sec:21d-hamiltonian}

We consider the complex fermion decoration $n_2=\omega_2$ as in Sec.~\ref{sec:anomalous-fspt}. The Hamiltonian of the $2+1$D bulk is
\begin{equation}
H=-\sum_{\langle ijk\rangle}P_{ijk}-\sum_{\langle ij\rangle}A_{ij}\,.
\label{eq:21d-hamiltonian}
\end{equation}
The triangle term $P_{ijk}$ enforces the decoration rule of the triangle $\langle ijk\rangle$, i.e., the complex fermion $c_{ijk}$ is occupied if and only if $n_2(ijk)=1$. So it is the projector
\begin{equation}
P_{ijk}=
\begin{cases}
c_{ijk}^\dagger c_{ijk}\,,&n_2(ijk)=1\,,\\
1-c_{ijk}^\dagger c_{ijk}\,,&n_2(ijk)=0\,.
\end{cases}
\label{eq:21d-triangle-term}
\end{equation}
The link term $A_{ij}$ changes the label $a_{ij}$ and superposes the states with different $a_{ij}$. It acts nontrivially only if the two triangles sharing this link satisfy the decoration rule, and is zero otherwise.

To be more precise, let us consider the link $\langle13\rangle$ shared by the two triangles $\langle013\rangle$ and $\langle123\rangle$ [Fig.~\ref{fig:21d-hamiltonian}(a)]. We can use two $F$ moves to change its label from $a_{13}$ to $a'_{13}$. The first one is $F_{0123}$, which removes the link $\langle13\rangle$ and adds the link $\langle02\rangle$. The second one is the inverse move, which removes the link $\langle02\rangle$ and adds the link $\langle13\rangle$ back with the new label $a'_{13}$. All the other labels, including $a_{02}$, are the same in the two $F$ moves. The link term is then
\begin{equation}
A_{13}\ket{a_{13}}=\frac{1}{|G|}\sum_{a'_{13}\in G}
F_{0123}^{-1}(a'_{13})\,F_{0123}(a_{13})\ket{a'_{13}}\,,
\label{eq:21d-link-term}
\end{equation}
where we only write the label of the link $\langle13\rangle$ in the states and in the $F$ moves.

Now we calculate the product of the two $F$ moves explicitly. From Eqs.~\eqref{eq:21d-untwisted-fmove} and~\eqref{eq:21d-local-symmetry-factor}, the first $F$ move is
\begin{equation}
\begin{aligned}
F_{0123}(a_{13})={}&\nu_3(0123)\,(-1)^{\omega_2(a_{01})n_2(123)}\\
&\times(c_{012}^\dagger)^{n_2(012)}(c_{023}^\dagger)^{n_2(023)}\\
&\times(c_{013})^{n_2(013)}(c_{123})^{n_2(123)}\,.
\end{aligned}
\end{equation}
Here the phase factor $\nu_3$ can be taken to be one. This is because for $n_2=\omega_2$, the two signs in Eq.~\eqref{eq:21d-top-obstruction} cancel, and $\nu_3$ is a coboundary because $H^3(B^2 G,\Uone)=0$ for any finite group $G$ (Appendix~\ref{subsec:21d-complete-solution}), which can be removed by a redefinition of the basis states~\cite{Wang2020}. So we only need to consider the fermion operators. The complex fermions $c_{012}$ and $c_{023}$ are created by the first $F$ move and annihilated by the second one. So they do not appear in the product, and we have
\begin{equation}
\begin{aligned}
&F_{0123}^{-1}(a'_{13})\,F_{0123}(a_{13})\\
={}&(-1)^{\omega_2(a_{01})[n_2(123)+n'_2(123)]}\,
(c_{123}^\dagger)^{n'_2(123)}\\
&\times(c_{013}^\dagger)^{n'_2(013)}
(c_{013})^{n_2(013)}(c_{123})^{n_2(123)}\,,
\end{aligned}
\label{eq:21d-link-term-product}
\end{equation}
where $n'_2$ is the decoration with the new label $a'_{13}$. Since $\omega_2$ is a homomorphism, both $n_2(013)$ and $n_2(123)$ are changed by $\omega_2(a'_{13}-a_{13})$. If $\omega_2(a'_{13}-a_{13})=0$, the decorations are unchanged and the product is one. If $\omega_2(a'_{13}-a_{13})=1$, the fermion operators in Eq.~\eqref{eq:21d-link-term-product} depend on the original occupations as
\begin{equation}
\begin{cases}
c_{123}^\dagger c_{013}^\dagger\,,&n_2(013)=0\,,\ n_2(123)=0\,,\\
c_{123}^\dagger c_{013}\,,&n_2(013)=1\,,\ n_2(123)=0\,,\\
c_{013}^\dagger c_{123}\,,&n_2(013)=0\,,\ n_2(123)=1\,,\\
c_{013}c_{123}\,,&n_2(013)=1\,,\ n_2(123)=1\,.
\end{cases}
\label{eq:21d-link-term-cases}
\end{equation}
The physical meaning is clear. If the two triangles are both empty, the link term creates two complex fermions. If only one of them is occupied, the link term moves the complex fermion to the other triangle. And if both of them are occupied, the link term annihilates the two complex fermions. If we move $c_{123}^\dagger$ to the right in the first two cases, there is a minus sign. So the four cases can be summarized as
\begin{align}
\label{eq:21d-link-term-explicit}
&F_{0123}^{-1}(a'_{13})\,F_{0123}(a_{13})\\
={}&\bigl[(-1)^{\omega_2(a_{01})}(c_{013}+c_{013}^\dagger)(c_{123}-c_{123}^\dagger)\bigr]^{\omega_2(a'_{13}-a_{13})}\,.\nonumber
\end{align}
Note that this result does not depend on the label $a_{02}$ of the intermediate state. So the link $\langle02\rangle$ is only an auxiliary link, and the link term is well defined even if there is already another link between the vertices $0$ and $2$ in the triangulation.

The $F$ moves with the other branching structures can be derived from the standard $F$ move together with the (2-0) and (0-2) moves~\cite{Wang2020}, and the link terms of all the other links have the same form. In general, if we look along the direction of the link, the operator $c+c^\dagger$ comes from the triangle on the left, and the operator $c-c^\dagger$ comes from the triangle on the right. If the link is the last link $\langle jk\rangle$ of a triangle $\langle ijk\rangle$, there is also a sign $(-1)^{\omega_2(a_{ij})}$ from this triangle. For example, the link $\langle13\rangle$ is the last link of $\langle013\rangle$ but not of $\langle123\rangle$, so there is only one sign $(-1)^{\omega_2(a_{01})}$ in Eq.~\eqref{eq:21d-link-term-explicit}.

In the following, we show that the above Hamiltonian consists of commuting projectors, has a unique gapped ground state, and is symmetric.

\paragraph{Commuting projectors.}

All the terms are local. The triangle term only acts on one triangle. The link term $A_{13}$ changes only $a_{13}$ and the fermion occupations on the two adjacent triangles. As Eq.~\eqref{eq:21d-link-term-explicit} shows, its sign also depends on $a_{01}$. When we apply $A_{13}$ twice, the label changes as $a_{13}\to a'_{13}\to a''_{13}$ and the two intermediate $F$ moves cancel, giving
\begin{equation}
\begin{aligned}
&F_{0123}^{-1}(a''_{13})F_{0123}(a'_{13})\,F_{0123}^{-1}(a'_{13})F_{0123}(a_{13})\\
={}&F_{0123}^{-1}(a''_{13})F_{0123}(a_{13})\,.
\end{aligned}
\label{eq:21d-link-term-square}
\end{equation}
The summation over $a'_{13}$ gives $|G|$, and hence $A_{13}^2=A_{13}$. Since the inverse $F$ move is the adjoint of the $F$ move, $A_{13}$ is also Hermitian. So $A_{13}$ is a projector. The link term also commutes with all the triangle terms, because it changes the label and the occupations at the same time, and preserves the decoration rule.

It remains to show that the link terms of different links commute with each other. We only need to consider two links of the same triangle, since otherwise they act on different complex fermions. For example, the links $\langle14\rangle$ and $\langle24\rangle$ of the triangle $\langle124\rangle$ belong to the pentagon $\langle01234\rangle$ with the triangles $\langle014\rangle$, $\langle124\rangle$, and $\langle234\rangle$. Similar to $F_{0123}(a_{13})$, which removes one link, let us denote by $F(a_{14},a_{24})$ the total $F$ move that removes both the links $\langle14\rangle$ and $\langle24\rangle$ of the pentagon. We only write the labels of the two links to be removed, and all the other labels are fixed. The super pentagon equation~\eqref{eq:21d-pentagon-equation} tells us that there are two ways to do this, and they give the same result:
\begin{equation}
F(a_{14},a_{24})=F_{0234}F_{0124}=F_{0123}F_{0134}F_{1234}\,.
\label{eq:21d-two-links}
\end{equation}
In the first way, the label $a_{14}$ only appears in the first step $F_{0124}$. So if we only change $a_{14}$, the other step $F_{0234}$ is canceled, and we obtain the link term $A_{14}$. In the second way, the label $a_{24}$ only appears in the first step $F_{1234}$. So if we only change $a_{24}$, the other two steps are canceled, and we obtain the link term $A_{24}$. In terms of $F(a_{14},a_{24})$, the two link terms are given by
\begin{equation}
\begin{aligned}
A_{14}:&\quad F^{-1}(a'_{14},a_{24})\,F(a_{14},a_{24})\,,\\
A_{24}:&\quad F^{-1}(a_{14},a'_{24})\,F(a_{14},a_{24})\,.
\end{aligned}
\label{eq:21d-two-link-terms}
\end{equation}
Now we apply the two link terms one after the other. The $F$ moves of the intermediate state again cancel each other, as in Eq.~\eqref{eq:21d-link-term-square}. Therefore, no matter which link term acts first, we have
\begin{equation}
\begin{aligned}
&A_{14}A_{24}\ket{a_{14},a_{24}}=A_{24}A_{14}\ket{a_{14},a_{24}}\\
={}&\frac{1}{|G|^2}\sum_{a'_{14},a'_{24}}
F^{-1}(a'_{14},a'_{24})F(a_{14},a_{24})\ket{a'_{14},a'_{24}}\,.
\end{aligned}
\label{eq:21d-link-terms-commute}
\end{equation}
So the two link terms commute with each other. This is because the wave function is at the fixed-point, i.e., the $F$ moves satisfy the super pentagon equation.

We can also check this directly from Eq.~\eqref{eq:21d-link-term-explicit} for any branching. The triangle $\langle ijk\rangle$ is on the same side of the links $\langle ij\rangle$ and $\langle jk\rangle$, so $A_{ij}$ and $A_{jk}$ contain the same fermion operator of $c_{ijk}$. If both of them change the occupation of $c_{ijk}$, there is a minus sign when we exchange them. On the other hand, $A_{ij}$ changes the label $a_{ij}$, and hence changes the sign $(-1)^{\omega_2(a_{ij})}$ in $A_{jk}$. These two minus signs cancel each other. The triangle is on the other side of the link $\langle ik\rangle$, and hence $A_{ik}$ contains the other fermion operator of $c_{ijk}$. So there is no sign when we exchange it with $A_{ij}$ or $A_{jk}$.

\paragraph{Unique gapped ground state.}

Since all the terms are commuting projectors, the ground state should satisfy $P_{ijk}=1$ for all the triangles and $A_{ij}=1$ for all the links. The first condition means that the complex fermions are fixed by the labels $\{a_{ij}\}$, so there is only one state for each configuration of the labels. The second condition relates the coefficients of two configurations which differ by the label of one link. For the link $\langle13\rangle$, this relation is given by Eq.~\eqref{eq:21d-link-term-explicit}. We can connect any two configurations by changing the labels of the links one by one. So all the coefficients are determined by the coefficient of a single configuration, and there is at most one ground state. On the other hand, we can apply all the link terms to the state with $a_{ij}=0$ for all the links and no complex fermion. The result is not zero, because the original configuration can only be obtained if none of the labels is changed. And it satisfies all the conditions, because all the terms commute with each other. So the ground state exists and is unique. It is exactly the fixed-point wave function in Eq.~\eqref{eq:21d-fixed-point-state}, since the coefficients of the latter are related by the same $F$ moves. All the other eigenstates violate at least one of the projectors, and hence the energy gap is at least one. In Appendix~\ref{app:unique-ground-state}, we also calculate the ground state degeneracy directly.

\paragraph{Symmetry.}

We first show that the Hamiltonian is symmetric. The triangle term is invariant under $\mathcal U_R(h)$, since both $n_2(ijk)$ and the occupation number of $c_{ijk}$ are invariant. For the link term in Eq.~\eqref{eq:21d-link-term-explicit}, let us consider the region $R$ around one vertex of the quadrilateral. If $R$ contains the vertex $0$, the label $a_{01}$ is changed by $-h$, and $c_{013}$ acquires the sign $(-1)^{\omega_2(h)}$. If $R$ contains the vertex $1$, the label $a_{01}$ is changed by $h$, and $c_{123}$ acquires the sign $(-1)^{\omega_2(h)}$. In both cases, the two signs cancel. If $R$ contains the vertex $2$ or $3$, there is no sign at all. So the link term is symmetric, as expected from the symmetric $F$ moves.

Now let us consider the symmetry of the ground state $\ket{\Psi}$. Since the ground state is unique and the Hamiltonian is symmetric, $\mathcal U_R(h)$ can only change $\ket{\Psi}$ by a phase factor. We only need to consider the region $R$ around one vertex $j$ [see Eq.~\eqref{eq:21d-fusion}]. Because of the condition $A_{ij}=1$, we can use Eq.~\eqref{eq:21d-link-term-explicit} to change the labels of all the links around $j$ without changing $\ket{\Psi}$. This is the same change of labels as that of $\mathcal U_R(h)$. Now we compare the fermion operators of the two for $\omega_2(h)=1$. In each triangle, there are two links connected to $j$. If $j$ is the first or the last vertex of the triangle, the two link terms contain the two different fermion operators $c+c^\dagger$ and $c-c^\dagger$, and their product gives the fermion parity of this triangle up to a sign. If $j$ is the second vertex, the two link terms contain the same fermion operator, and only a sign remains. The fermion parities of the triangles with $j$ as the first vertex are exactly those in $\mathcal U_R(h)$. The fermion parity of a triangle $\langle ikj\rangle$ with $j$ as the last vertex is simply a sign $(-1)^{\omega_2(a_{ikj})}=(-1)^{\omega_2(a_{ik})+\omega_2(a_{kj})+\omega_2(a_{ij})}$, because the occupation is fixed by the decoration rule. We combine these signs with the signs in the link terms. The label $a_{ik}$ also appears in the link term of $\langle kj\rangle$, because $\langle kj\rangle$ is the last link of the triangle $\langle ikj\rangle$. For a link $\langle ij\rangle$ ending at $j$, each of the two triangles sharing this link contributes one sign $(-1)^{\omega_2(a_{ij})}$. So the label of each link appears twice, and hence all these signs cancel.

The remaining sign comes from reordering the fermion operators. We apply the link terms counterclockwise around $j$. Placing the operator of the next triangle on the left requires one exchange for each incoming link. The two operators on a triangle give $(c-c^\dagger)(c+c^\dagger)=1-2c^\dagger c$ if $j$ is the first vertex and its negative if $j$ is the last. If $j$ is the middle vertex of $\langle ijk\rangle$, the sign from $(c-c^\dagger)^2=-1$ is canceled by the change of $(-1)^{\omega_2(a_{ij})}$ in $A_{jk}$. The triangle between the last and first links contributes one extra minus sign from reversing the operator order or, for a middle vertex, from the change in $a_{ij}$.

Each pair of consecutive incoming links gives a triangle ending at $j$. Thus, modulo two, the number of links and triangles ending at $j$ counts the transitions from incoming to outgoing links. Since the reverse transitions are equally numerous, we can instead count the links and triangles with $j$ as the first vertex. If this number is odd, the ground state is invariant under $\mathcal U_R(h)$. If this number is even, the ground state acquires the sign $(-1)^{\omega_2(h)}$, and $j$ is called a singular vertex in Ref.~\cite{Wang2018}. If we apply the symmetry action to all the vertices, we obtain the total fermion parity [see Eq.~\eqref{eq:21d-fermionic-surface}], which is even for the ground state. So the number of singular vertices is even, and we can connect them in pairs by singular lines. For each link $\langle ij\rangle$ on the singular lines, we multiply the wave function by $(-1)^{\omega_2(a_{ij})}$, i.e., we add the sign $(-1)^{\omega_2(a'_{ij}-a_{ij})}$ to the link term $A_{ij}$. This cancels the sign $(-1)^{\omega_2(h)}$ at the two ends of each singular line, and does not affect the above proofs. So the ground state is now symmetric. Inequivalent choices of the singular lines correspond to different spin structures~\cite{Wang2018,tarantino2016discrete,EllisonFidkowski2019}.

For a closed shift $\lambda$ preserving the spin structure, $\omega_2(\lambda)$ is the coboundary of a vertex field (Sec.~\ref{subsec:21d-oneform-symmetry}). For $\omega_2\ne0$, we choose $h$ with $\omega_2(h)=1$ and take $R$ to contain exactly the vertices where the field equals one. After applying $\mathcal U_R(h)$, the remaining shift takes values in $\ker\omega_2$. It leaves the ground state invariant since it only changes the link labels and $A_{ij}=1$.

\paragraph{Boundary.}

Now let us consider the system with boundary. As discussed in Sec.~\ref{subsec:21d-aspt}, there is a Kitaev chain on the boundary of the bulk with $n_2=\omega_2$. For simplicity, we choose the branching such that every boundary link $\langle ij\rangle$ has the bulk on its left, and is the first link of its triangle $\langle ijk\rangle$ [Fig.~\ref{fig:21d-hamiltonian}(b)]. Here we only need the order of the vertices in each triangle. There are two Majorana fermions at the two ends of the link, $\gamma_{iB}$ near the vertex $i$ and $\gamma_{jA}$ near the vertex $j$. They are paired in the direction $\gamma_{iB}\to\gamma_{jA}$, with the sign $(-1)^{\omega_2(a_{ij})}$ in Eq.~\eqref{eq:21d-link-pairing}. If all the pairings of a closed Kitaev chain have the same direction, its fermion parity is odd~\cite{kitaev2000unpaired,Wang2018}. So we reverse the pairing direction of one link on each closed boundary, as we have done for the link $\langle02\rangle$ in Fig.~\ref{fig:21d-aspt}(a). The Hamiltonian is then
\begin{equation}
H=-\sum_{\langle ijk\rangle}P_{ijk}-\sum_{\langle ij\rangle}A_{ij}
-\sum_{\langle ij\rangle\in\partial}P^{ij}_{iB\to jA}\,,
\label{eq:21d-boundary-hamiltonian}
\end{equation}
where the last term enforces the Majorana pairing for each boundary link.

Now we consider the link term of a boundary link. Similar to the boundary $F$ move in Eq.~\eqref{eq:21d-aspt-fmove}, we can remove the triangle $\langle ijk\rangle$ from the bulk, and glue it back with the new label $a'_{ij}$. If $\omega_2(a'_{ij}-a_{ij})=1$, there are two changes of the fermions. The flux $a_{ijk}$ is changed, and hence the occupation of $c_{ijk}$ is changed. At the same time, the pairing direction of $\gamma_{iB}$ and $\gamma_{jA}$ is reversed. Each of them changes the fermion parity, and the total fermion parity is conserved. So the boundary link term is
\begin{equation}
\begin{aligned}
A_{ij}\ket{a_{ij}}=\frac{1}{|G|}\sum_{a'_{ij}\in G}
\big[(c_{ijk}+c_{ijk}^\dagger)\mathrm i\gamma_{iB}\big]^{\omega_2(a'_{ij}-a_{ij})}\ket{a'_{ij}}\,,
\end{aligned}
\label{eq:21d-boundary-link-term}
\end{equation}
where the Majorana fermion operator $\mathrm i\gamma_{iB}$ reverses the pairing direction. Compared with Eq.~\eqref{eq:21d-link-term-explicit} for a bulk link, there is only one triangle next to the boundary link, and the operator $c-c^\dagger$ of the missing triangle is replaced by $\mathrm i\gamma_{iB}$. In other words, the Majorana pair on the boundary link plays the role of the missing triangle.

The proofs for the bulk can be generalized to the system with boundary directly. The operator $\mathrm i\gamma_{iB}$ has the same algebra as $c-c^\dagger$, namely, its square is $-1$ and it anticommutes with all the other fermion operators. So the boundary link terms are also projectors, and commute with all the other link terms for the same reason as in the bulk. The boundary link term also commutes with $P^{ij}_{iB\to jA}$, because the label and the pairing direction are changed at the same time. All the Majorana fermions on the boundary are paired, and there is still only one state for each configuration of the labels. So the ground state is unique and gapped. The Hamiltonian is also symmetric. The occupation of $c_{ijk}$ only depends on the flux $a_{ijk}$, which is invariant under $\mathcal U_R(h)$. The Majorana pairing in Eq.~\eqref{eq:21d-link-pairing} is symmetric, and the two fermion operators in Eq.~\eqref{eq:21d-boundary-link-term} are both near the vertex $i$ and acquire the same sign. As in the bulk, there may be a sign $(-1)^{\omega_2(h)}$ at some of the vertices. The total fermion parity of the ground state is even, because it is even if all the labels are zero, and is not changed by the link terms. So the number of these vertices is again even, and we can remove the signs by connecting them with singular lines. Therefore, the $2+1$D bulk with $n_2=\omega_2$ has a symmetric gapped boundary.

\subsubsection{\texorpdfstring{$1+1$D}{1+1D} anomalous FSPT state}
\label{sec:11d-hamiltonian}

In the above Hamiltonian, the boundary Kitaev chain is always accompanied by the $2+1$D bulk. In this subsection, we try to write down a Hamiltonian for the Kitaev chain in $1+1$D without the bulk. We will see that this is possible, but the symmetry action becomes anomalous. We consider a closed chain with all the links in the same direction. As on the boundary of the bulk, the pairing direction of one link is reversed.

If we simply remove all the triangles, the link term in Eq.~\eqref{eq:21d-boundary-link-term} with $\omega_2(a'_{ij}-a_{ij})=1$ contains only one Majorana fermion operator $\gamma_{iB}$. It violates the fermion parity and is not allowed in the Hamiltonian. With the bulk, the fermion parity is compensated by the complex fermion on the triangle. Now there is no triangle, and we can only put the complex fermion on the link. So we decorate a complex fermion $c_{ij}$ on each link $\langle ij\rangle$ with
\begin{equation}
n_1(ij)=\omega_2(a_{ij})\,,
\label{eq:11d-link-decoration}
\end{equation}
as in the $1+1$D FSPT states~\cite{Wang2020}. This decoration indeed compensates for the fermion parity. For the $F$ move which changes the links $\langle01\rangle$ and $\langle12\rangle$ to $\langle02\rangle$, the complex fermion parity is changed by $\mathrm dn_1(012)=\omega_2(a_{012})$ (mod 2), which is exactly the same as the Majorana fermion parity change in Eq.~\eqref{eq:21d-loop-holonomy}. We note that $c_{ij}$ can be viewed as the complex fermion of the bulk moved to the boundary, similar to the construction of anomalous surface states in Ref.~\cite{ZhouGu2026}.

Now we can write down the Hamiltonian in $1+1$D:
\begin{equation}
H=-\sum_{\langle ij\rangle}\left(P_{ij}+A_{ij}\right)\,.
\label{eq:11d-hamiltonian}
\end{equation}
The first term $P_{ij}$ enforces both the Majorana pairing in Eq.~\eqref{eq:21d-link-pairing} and the complex fermion decoration in Eq.~\eqref{eq:11d-link-decoration}. So it is the product of two projectors:
\begin{equation}
\begin{aligned}
P_{ij}={}&\frac{1-(-1)^{\omega_2(a_{ij})}\,\mathrm i\gamma_{iB}\gamma_{jA}}{2}\\
&\times\frac{1+(-1)^{\omega_2(a_{ij})}(1-2c_{ij}^\dagger c_{ij})}{2}\,.
\end{aligned}
\label{eq:11d-pairing-term}
\end{equation}
For the link with the reversed pairing direction, there is an additional minus sign in front of $\mathrm i\gamma_{iB}\gamma_{jA}$. The total fermion parity is even, because every link with $\omega_2(a_{ij})=1$ has one complex fermion and one reversed Majorana pairing. The second term is the boundary link term in Eq.~\eqref{eq:21d-boundary-link-term} with $c_{ijk}$ replaced by $c_{ij}$:
\begin{equation}
\begin{aligned}
A_{ij}\ket{a_{ij}}={}&\frac{1}{|G|}\sum_{a'_{ij}\in G}
\bigl[(c_{ij}+c_{ij}^\dagger)\mathrm i\gamma_{iB}\bigr]^{\omega_2(a'_{ij}-a_{ij})}\ket{a'_{ij}}\,.
\end{aligned}
\label{eq:11d-link-term}
\end{equation}
The terms of different links contain different fermions, and each of them preserves the fermion parity. So they commute with each other, and we can solve the ground state of each link separately. The condition $P_{ij}=1$ leaves only one state for each label $a_{ij}$, and the condition $A_{ij}=1$ selects the equal-weight superposition of these $|G|$ states. Therefore, the ground state is unique, and the energy gap is one. For example, if $G=\Z_2$ with nontrivial $\omega_2$, the ground state of each link is an equal-weight superposition of two states. One has $a_{ij}=0$ and no complex fermion. The other has $a_{ij}=1$, one complex fermion, and the reversed Majorana pairing.

However, the decoration in Eq.~\eqref{eq:11d-link-decoration} is not symmetric. For 1-form symmetry, a symmetric decoration can only depend on the fluxes. There is no flux on a link, so a symmetric $n_1$ can only be a constant, as discussed in Sec.~\ref{subsec:11d-parity-violation}. But the decoration $n_1(ij)=\omega_2(a_{ij})$ depends on the label $a_{ij}$ itself, which is changed by the symmetry action. To be more precise, let us consider a region $R$ with only one vertex $j$ inside [Fig.~\ref{fig:21d-hamiltonian}(c)]. The symmetry action $\mathcal U_R(h)$ changes $a_{ij}$ by $h$ and $a_{jk}$ by $-h$. If $\omega_2(h)=1$, the occupations of $c_{ij}$ and $c_{jk}$ should also be changed according to Eq.~\eqref{eq:11d-link-decoration}. But $\mathcal U_R(h)$ only multiplies the fermions inside $R$ by a sign, and does not change their occupations. So the Hamiltonian is not invariant under $\mathcal U_R(h)$.

The only way out is to include the fermion operators in the symmetry action, such that the occupations of $c_{ij}$ and $c_{jk}$ are also changed:
\begin{equation}
\mathcal U_R(h)\ \to\ \mathcal U_R(h)
\left[(c_{jk}-c_{jk}^\dagger)(c_{ij}-c_{ij}^\dagger)\right]^{\omega_2(h)}\,.
\label{eq:11d-anomalous-symmetry}
\end{equation}
Here the complex fermion $c_{ij}$ is placed near its first vertex $i$ as before, and hence $\mathcal U_R(h)$ multiplies it by $(-1)^{\omega_2(h)}$ if $i$ is inside $R$. For $\omega_2(h)=1$, we include an extra minus sign in Eq.~\eqref{eq:11d-anomalous-symmetry} if $\langle ij\rangle$ is the link with the reversed reference pairing. On an interval, the fermion operators on the interior links cancel, leaving one at each end. Around the whole chain, the cyclic reordering of the fermion operators gives a minus sign, which cancels the sign from the reversed pairing. Thus, the product of the vertex actions gives the total fermion parity as in Eq.~\eqref{eq:21d-fermionic-surface}.

Now we can check that the Hamiltonian is symmetric. The term $P_{ij}$ is invariant, since the label, the occupation, and the pairing direction are all changed by the new symmetry action. For the link term in Eq.~\eqref{eq:11d-link-term}, $c_{jk}+c_{jk}^\dagger$ and $\gamma_{jB}$ of the link $\langle jk\rangle$ acquire the same sign $(-1)^{\omega_2(h)}$, while $c_{ij}+c_{ij}^\dagger$ and $\gamma_{iB}$ of the link $\langle ij\rangle$ are unchanged. So the link term is also invariant. On the states satisfying $P_{ij}=1$, the new symmetry action is the same as using the link terms to change the labels $a_{ij}$ and $a_{jk}$. Since $A_{ij}=1$ for the ground state, the ground state is invariant.

The new symmetry action has one fermion operator at each end of the region $R$. Although the total symmetry action preserves the fermion parity, the action at each end violates it. So the symmetry is no longer on-site, and this is the anomaly of the $1+1$D state.\footnote{The two fermion operators cannot be removed by FSLU transformations. An FSLU transformation has a finite depth, so we can choose the two ends of $R$ to be far away from each other. Away from the two ends, the original $\mathcal U_R(h)$ is either the fermion parity or the identity, and commutes with the FSLU transformation. So the FSLU transformation can only change $\mathcal U_R(h)$ by an operator with even fermion parity at each end.}

In summary, the $F$ move of the Kitaev chain violates the fermion parity by $\omega_2(a_{012})$, and it should be compensated by complex fermions. If the complex fermions come from the $2+1$D bulk, the decoration $n_2(ijk)=\omega_2(a_{ijk})$ only depends on the flux, and the symmetry action is on-site. If the complex fermions are on the links of the $1+1$D chain, the decoration $n_1(ij)=\omega_2(a_{ij})$ depends on the label itself, and the symmetry action is anomalous. So the Kitaev chain with the on-site symmetry action can only exist on the boundary of the $2+1$D bulk.

\subsubsection{\texorpdfstring{$2+1$D}{2+1D} anomalous FSPT state}
\label{sec:21d-anomalous-hamiltonian}

Similar to the Kitaev chain in $1+1$D, the complex fermion decoration in $2+1$D can also be anomalous. Let us consider the untwisted case $\omega_2=0$ with a nonzero decoration $n_2(ijk)=n_2(a_{ijk})$, where $n_2$ is a homomorphism from $G$ to $\Z_2$. As discussed in Secs.~\ref{subsec:31d-trivialization} and~\ref{sec:nogo-oneform}, this state lives on the boundary of the $3+1$D bosonic SPT state $\nu_4=(-1)^{n_2\cupp n_2}$, and the bulk is trivialized by this boundary state. The simplest example is $G=\Z_2$ with $n_2(ijk)=a_{ijk}$. In this case, the bosonic SPT states are classified by $H^4(B^2\Z_2,\Uone)=\Z_4$, and the trivialized bulk is the element of order two. In this subsection, we try to write down a Hamiltonian for the $2+1$D state without the bulk. We will see that this is possible, but the symmetry action again becomes anomalous. We will also show how the $3+1$D bulk restores the on-site symmetry action.

In $1+1$D, the problem of the Kitaev chain is the fermion parity. Here the fermion parity is conserved by the $F$ move, and the problem is the phase factor. The super pentagon equation requires $\mathrm d\nu_3=(-1)^{n_2\cupp n_2}$ [Eq.~\eqref{eq:21d-untwisted-dnu}], which has no solution if $\nu_3$ only depends on the fluxes. With the $3+1$D bulk, this sign is canceled by the phase factor $\nu_4(\ast0123)$ of the bulk, where $\ast$ is a vertex in the bulk (Sec.~\ref{subsec:31d-trivialization}). Now there is no bulk, and we have to use a phase factor $\nu_3$ which depends on the labels of the links. We choose
\begin{equation}
\nu_3(0123)=(-1)^{n_2(a_{01})\,n_2(123)}\,.
\label{eq:21d-anomalous-nu3}
\end{equation}
Since $n_2$ is a homomorphism, we have $n_2(012)=n_2(a_{01})+n_2(a_{12})+n_2(a_{02})$ (mod 2). Using this relation and $\mathrm dn_2=0$, we find
\begin{equation}
\begin{aligned}
\mathrm d\nu_3(01234)&=(-1)^{[n_2(a_{01})+n_2(a_{12})+n_2(a_{02})]\,n_2(234)}\\
&=(-1)^{n_2(012)\,n_2(234)}\,.
\end{aligned}
\label{eq:21d-anomalous-pentagon}
\end{equation}
So the super pentagon equation is satisfied. We note that $\nu_3$ can be viewed as the phase factor of the bulk moved to the boundary. If we drop the labels $a_{\ast0}$ and $a_{\ast1}$ of the bulk links in $\nu_4(\ast0123)=(-1)^{n_2(\ast01)n_2(123)}$, we obtain exactly Eq.~\eqref{eq:21d-anomalous-nu3}.

Now we can write down the Hamiltonian in $2+1$D. The $F$ move with the phase factor in Eq.~\eqref{eq:21d-anomalous-nu3} has the same form as the one in Sec.~\ref{sec:21d-hamiltonian}, if we replace $\omega_2$ by $n_2$. The only difference is that the sign $(-1)^{\omega_2(a_{01})n_2(123)}$ there comes from the symmetry action on the fermions, and the sign here comes from $\nu_3$. So the Hamiltonian is also the same:
\begin{equation}
H=-\sum_{\langle ijk\rangle}P_{ijk}-\sum_{\langle ij\rangle}A_{ij}\,,
\label{eq:21d-anomalous-hamiltonian}
\end{equation}
where the triangle term $P_{ijk}$ is given by Eq.~\eqref{eq:21d-triangle-term}. For the link $\langle13\rangle$ in Fig.~\ref{fig:21d-hamiltonian}(a), the link term is
\begin{align}
\label{eq:21d-anomalous-link-term}
&A_{13}\ket{a_{13}}=\frac{1}{|G|}\sum_{a'_{13}\in G}\\
&\bigl[(-1)^{n_2(a_{01})}(c_{013}+c_{013}^\dagger)(c_{123}-c_{123}^\dagger)\bigr]^{n_2(a'_{13}-a_{13})}\ket{a'_{13}}\,.\nonumber
\end{align}
The link terms of the other links and the signs on the singular lines are also the same as in Sec.~\ref{sec:21d-hamiltonian}. We did not use the symmetry action when we proved that the terms are commuting projectors and that the ground state is unique and gapped. So these results also hold here.

However, the phase factor in Eq.~\eqref{eq:21d-anomalous-nu3} is not symmetric. For $\omega_2=0$, the symmetry action $U_{\partial R}(h)$ only changes the labels of the links across $\partial R$, and does not act on the fermions. If the link $\langle01\rangle$ is across $\partial R$ and $n_2(h)=1$, the sign $(-1)^{n_2(a_{01})}$ in Eq.~\eqref{eq:21d-anomalous-link-term} is changed. In Sec.~\ref{sec:21d-hamiltonian}, this change is canceled by the sign of the fermions. But now the fermions do not acquire any sign. So the Hamiltonian is not invariant under $U_{\partial R}(h)$.

\begin{figure}[t]
\centering
\begin{tikzpicture}[x=33pt,y=33pt,panel/.style={font=\small,inner sep=1pt,text=fInk},
  lk/.style={fInk,line width=0.5pt,edge arrow},
  chg/.style={fGold,line width=1.5pt,edge arrow late},
  symline/.style={fGold,line width=0.8pt,dash pattern=on 2.4pt off 1.6pt}]
\newcommand{\signmark}[1]{\fill[white] (#1) circle (2.6pt); \fill[fSlate] (#1) circle (2pt);}
\node[panel] at (-0.95,1.14) {(a)};
\begin{scope}
  \coordinate (o) at (0,0);
  \coordinate (p1) at (1,0); \coordinate (p2) at (0.5,0.866); \coordinate (p3) at (-0.5,0.866);
  \coordinate (p4) at (-1,0); \coordinate (p5) at (-0.5,-0.866); \coordinate (p6) at (0.5,-0.866);
  \fill[fGoldLight,opacity=0.45] (o)--(p1)--(p2)--cycle (o)--(p2)--(p3)--cycle (o)--(p3)--(p4)--cycle (o)--(p6)--(p1)--cycle;
  \draw[lk] (p1)--(p2); \draw[lk] (p3)--(p2); \draw[lk] (p4)--(p3); \draw[lk] (p5)--(p4); \draw[lk] (p5)--(p6); \draw[lk] (p6)--(p1);
  \draw[chg] (o)--(p1); \draw[chg] (o)--(p2); \draw[chg] (o)--(p3);
  \draw[chg] (p4)--(o); \draw[chg] (p5)--(o); \draw[chg] (p6)--(o);
  \draw[symline] (o) circle (0.36);
  \foreach \k in {o,p1,p2,p3,p4,p5,p6} \fill[fInk] (\k) circle (1.3pt);
  \signmark{$(p1)!0.5!(p2)+(-0.10,-0.058)$} \signmark{$(p3)!0.5!(p2)+(0,-0.115)$}
  \signmark{$(o)!0.68!(p3)+(-0.10,-0.058)$} \signmark{$(o)!0.68!(p1)+(0,-0.115)$}
  \node[font=\footnotesize,text=fGold!80!black,inner sep=1pt] at (0.02,-0.52) {$\partial R$};
\end{scope}
\node[panel] at (1.55,1.14) {(b)};
\begin{scope}[shift={(1.42,-0.433)}]
  \fill[fGoldLight,opacity=0.45] (0,0)--(1,0)--(0.5,0.866)--cycle (2,0)--(1.5,0.866)--(2.5,0.866)--cycle;
  \foreach \i in {0,1} {\draw[lk] (\i,0)--(\i+1,0); \draw[lk] (\i+0.5,0.866)--(\i+1.5,0.866);}
  \draw[lk] (0,0)--(0.5,0.866); \draw[lk] (2,0)--(2.5,0.866);
  \draw[chg] (1,0)--(1.5,0.866);
  \foreach \i in {1,2} \draw[chg] (\i,0)--(\i-0.5,0.866);
  \draw[symline] (0.5,0.33)--(1,0.536)--(1.5,0.33)--(2,0.536);
  \foreach \i in {0,1,2} {\fill[fInk] (\i,0) circle (1.3pt); \fill[fInk] (\i+0.5,0.866) circle (1.3pt);}
  \shade[ball color=fInk!70] (0.5,0.33) circle (3pt); \shade[ball color=fInk!70] (2,0.536) circle (3pt);
\end{scope}
\node[panel] at (4.48,1.14) {(c)};
\begin{scope}[shift={(4.78,0)}]
  \coordinate (i) at (0,0); \coordinate (j) at (0.8,0); \coordinate (k) at (0.4,0.693);
  \coordinate (vij) at (0.4,-0.693); \coordinate (vjk) at (1.2,0.693); \coordinate (vik) at (-0.4,0.693);
  \fill[fGoldLight,opacity=0.45] (i)--(j)--(k)--cycle;
  \draw[fInk!55,line width=0.4pt] (i)--(vij)--(j) (j)--(vjk)--(k) (k)--(vik)--(i);
  \draw[chg] (i)--(j); \draw[chg] (j)--(k); \draw[chg] (i)--(k);
  \draw[symline] (0.4,0.231)--(0.4,-0.231) (0.4,0.231)--(0.8,0.462) (0.4,0.231)--(0,0.462);
  \foreach \k in {i,j,k,vij,vjk,vik} \fill[fInk] (\k) circle (1.3pt);
  \shade[ball color=fInk!70] (0.4,0.231) circle (3pt); \shade[ball color=fInk!70] (0,0.462) circle (3pt);
  \node[font=\footnotesize,text=fInk,inner sep=1pt] at (-0.12,-0.10) {$i$};
  \node[font=\footnotesize,text=fInk,inner sep=1pt] at (0.93,-0.10) {$j$};
  \node[font=\footnotesize,text=fInk,inner sep=1pt] at (0.4,0.85) {$k$};
\end{scope}
\end{tikzpicture}
\caption{The symmetry action of the $2+1$D anomalous FSPT state without the bulk. (a) The symmetry action on the closed line $\partial R$ (dashed) changes the labels of the gold links. Each shaded triangle $\langle ijk\rangle$ has its first link $\langle ij\rangle$ across $\partial R$, and contributes the sign $(-1)^{n_2(h)n_2(a_{jk})}$ of its last link $\langle jk\rangle$ (dot). (b) If the line is open, there is a complex fermion (gray ball) at each end. (c) The exchange of two ends. The three short lines across the links of the triangle $\langle ijk\rangle$ move the two ends (gray balls) to the triangles across $\langle ij\rangle$ and $\langle jk\rangle$.}
\label{fig:21d-anomalous}
\end{figure}
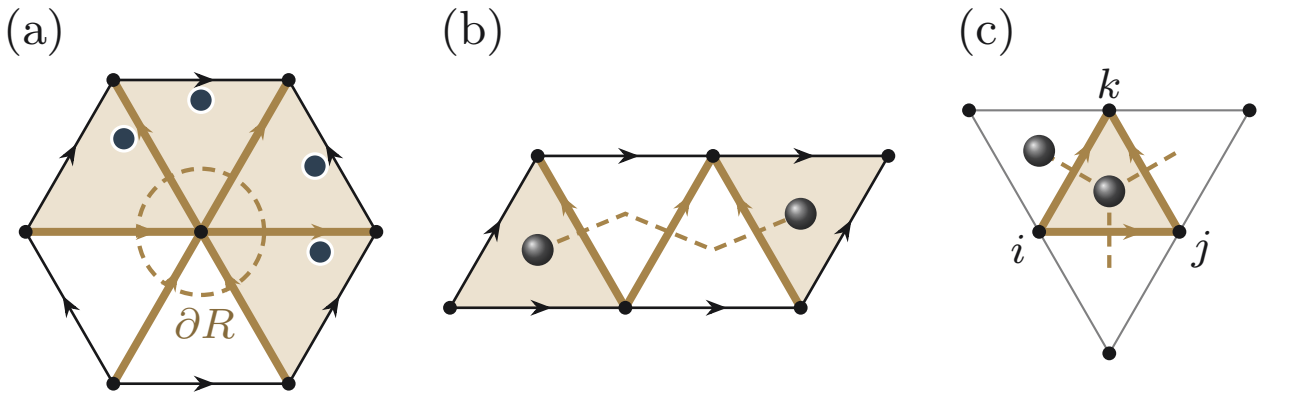

To cancel this change, we need to include a phase factor in the symmetry action:
\begin{equation}
U_{\partial R}(h)\ \to\ U_{\partial R}(h)\prod_{\langle ijk\rangle}(-1)^{n_2(h)\,n_2(a_{jk})}\,.
\label{eq:21d-anomalous-symmetry}
\end{equation}
Here the product is over all the triangles $\langle ijk\rangle$ whose first link $\langle ij\rangle$ is across $\partial R$, i.e., only one of the vertices $i$ and $j$ is inside $R$ [Fig.~\ref{fig:21d-anomalous}(a)].

Now we can check that the Hamiltonian is symmetric. The triangle term is invariant, since both the flux and the occupation are not changed. For the link term $A_{13}$ in Eq.~\eqref{eq:21d-anomalous-link-term}, the link $\langle13\rangle$ is the last link of the triangle $\langle013\rangle$. If the link $\langle01\rangle$ is across $\partial R$, the label $a_{13}$ appears in the new phase factor. When $A_{13}$ changes $a_{13}$ to $a'_{13}$, this phase factor is changed by $(-1)^{n_2(h)n_2(a'_{13}-a_{13})}$. On the other hand, the symmetry action changes $a_{01}$ by $\pm h$, and the sign in $A_{13}$ is changed by the same amount. So the two changes cancel each other, and the link term is invariant. If the link $\langle01\rangle$ is not across $\partial R$, neither of the two signs appears. The discussion for the other links is the same, because a triangle contributes a sign to the link term only if the link is the last link of this triangle.

To see that the ground state is also invariant, let us rewrite the new phase factor. For each triangle $\langle ijk\rangle$, we multiply it by the signs $(-1)^{n_2(h)n_2(a)}$ of the links whose first vertex is inside $R$, i.e., $\langle ij\rangle$ and $\langle ik\rangle$ if $i$ is inside $R$, and $\langle jk\rangle$ if $j$ is inside $R$. Every link is shared by two triangles, so each of these signs appears twice and the total phase factor is not changed. After this multiplication, only the triangles with the first vertex $i$ inside $R$ are left, and each of them contributes the signs of all its three links. Therefore, we have
\begin{equation}
\prod_{\langle ijk\rangle}(-1)^{n_2(h)\,n_2(a_{jk})}
=\prod_{i\in R}(-1)^{n_2(h)\,n_2(ijk)}\,,
\label{eq:21d-anomalous-phase}
\end{equation}
where the product on the right side is over all the triangles $\langle ijk\rangle$ with the first vertex $i$ inside $R$. According to the decoration rule, the right side is the parity of the complex fermions near the vertices inside $R$ for $n_2(h)=1$. In Sec.~\ref{sec:21d-hamiltonian}, we have shown that the ground state of the same Hamiltonian is invariant under the change of the labels combined with exactly this fermion parity. So the ground state is invariant under the new symmetry action. Eq.~\eqref{eq:21d-anomalous-phase} also shows that the phase factor on the boundary $\partial R$ of any region $R$ only depends on the fluxes, and hence is not changed by the other symmetry actions. Thus, the symmetry actions on boundaries satisfy the original multiplication rule.\footnote{A closed line with nonzero mod-two homology class does not bound a region. For two such lines with $n_2(h)=1$, each crossing gives a minus sign in either order, and hence the two actions commute. The spin structure gives a quadratic refinement of the intersection form, which fixes the signs of the line operators and restores the multiplication rule.}

In the original symmetry action $U_{\partial R}(h)$, each link across $\partial R$ is changed independently. In the new one, the sign of the link $\langle jk\rangle$ depends on whether the nearby link $\langle ij\rangle$ is across $\partial R$. So the symmetry is no longer on-site, and this is the anomaly of the $2+1$D state. This phase factor cannot be removed by a local redefinition of the phases of the basis states that preserves the form of the $F$ moves on each tetrahedron. This is because the $F$ moves are invariant under the new symmetry action, for the same reason as the link terms. If the phase factor could be removed, the $F$ moves after the redefinition would be invariant under the original $U_{\partial R}(h)$, and $\nu_3$ would only depend on the fluxes. But we know that the super pentagon equation has no such solution.

The physical understanding of this anomaly is as follows. Let us cut the closed line open, and only act on the links across the open line [Fig.~\ref{fig:21d-anomalous}(b)]. The symmetry action changes the labels of these links, but does not change the occupations of the complex fermions. For each triangle in the middle of the line, the labels of two links are changed. Its flux is not changed, and the decoration rule is still satisfied. But for each of the two triangles at the ends, the label of only one link is changed. If $n_2(h)=1$, the decoration rule is violated. On the decorated states, $A_{ij}$ averages unitary shifts of $a_{ij}$ with the corresponding fermion operators. Since $A_{ij}\ket{\Psi}=\ket{\Psi}$, each shift leaves the ground state invariant. We first apply the inverse shifts on the crossed links. The open line then restores the original labels. In the interior, the two fermion operators on each triangle reduce to the identity or the fermion parity up to a sign. By the decoration rule, the parity factors cancel the corresponding link signs. Thus, one fermion operator remains at each end up to a local sign. In other words, the symmetry action on the closed line $\partial R$ moves a complex fermion around this line.

We can also calculate the statistics of the ends directly. Let us denote by $U_{ij}(h)$ the symmetry action on a short open line which only crosses the link $\langle ij\rangle$. It moves an end of the line from one side of this link to the other side. For the three links of a triangle $\langle ijk\rangle$ [Fig.~\ref{fig:21d-anomalous}(c)], the first link is $\langle ij\rangle$. So $U_{ij}(h)$ contains the sign $(-1)^{n_2(h)n_2(a_{jk})}$, which is changed by $U_{jk}(h)$. There is no such sign for the other two pairs of links. Therefore, we have
\begin{equation}
\begin{aligned}
&U_{ij}(h)\,U_{ik}(h)\,U_{jk}(h)\\
={}&(-1)^{n_2(h)}\,U_{jk}(h)\,U_{ik}(h)\,U_{ij}(h)\,.
\end{aligned}
\label{eq:21d-anomalous-exchange}
\end{equation}
Let us consider two ends, one in the triangle $\langle ijk\rangle$ and the other in the triangle across $\langle ik\rangle$. Both sides of the above equation move them to the two triangles across $\langle ij\rangle$ and $\langle jk\rangle$. The only difference between the two final states is that the two ends are exchanged~\cite{LevinWen2003}. So the ends of the line are fermions if $n_2(h)=1$. This result does not depend on the signs we choose for the symmetry actions, because the same three symmetry actions appear on both sides of Eq.~\eqref{eq:21d-anomalous-exchange}. This is consistent with the bulk $\nu_4=(-1)^{n_2\cupp n_2}$, for which the symmetry line on the boundary has fermionic statistics~\cite{GaiottoKapustin2016,hsin2018comments}. In a bosonic system, such a fermion on a gapped boundary has to be an anyon of a topological order. In a fermion system, it is simply the complex fermion $c_{ijk}$, and the boundary does not need any topological order. This is why the bosonic SPT state in the bulk is trivialized.

Now let us put the phase factor back to the $3+1$D bulk, and see how the original symmetry action is restored. We consider a $3+1$D system with the above $2+1$D state on its boundary. We first choose the link term of every link in the bulk to be the simple superposition of all the labels with equal weight, such that the bulk is a trivial product state. Then we redefine the basis states by the phase factor
\begin{equation}
\prod_{\langle ijkl\rangle}(-1)^{n_2(a_{ij})\,n_2(jkl)}\,,
\label{eq:21d-anomalous-bulk}
\end{equation}
where the product is over all the tetrahedra in the bulk. For each tetrahedron, it has the same form as Eq.~\eqref{eq:21d-anomalous-nu3}. In fact, this is the fixed-point wave function of the bosonic SPT state $\nu_4=(-1)^{n_2\cupp n_2}$. Since we only redefine the phases of the basis states locally, the Hamiltonian still consists of commuting projectors with a unique gapped ground state.

Let us consider the original symmetry action $U_{\partial R}(h)$ for a region $R$ that extends to the boundary of the system. Here $\partial R$ denotes the surface separating $R$ from its complement in the bulk. This surface ends on the boundary along the symmetry line in Eq.~\eqref{eq:21d-anomalous-symmetry}. If the link $\langle ij\rangle$ is across $\partial R$, the phase factor of the tetrahedron $\langle ijkl\rangle$ is changed by $(-1)^{n_2(h)n_2(jkl)}$. Using $n_2(jkl)=n_2(a_{jk})+n_2(a_{kl})+n_2(a_{jl})$ (mod 2), we find that this sign is the product of the signs in Eq.~\eqref{eq:21d-anomalous-symmetry} for the four triangles of this tetrahedron. Every triangle inside the bulk is shared by two tetrahedra, and hence its sign appears twice and cancels. Only the signs of the triangles on the boundary are left, and they are exactly the phase factor in Eq.~\eqref{eq:21d-anomalous-symmetry}. So the additional phase factor in the symmetry action is canceled by the bulk, and the whole system is invariant under the original $U_{\partial R}(h)$. At the same time, the sign $(-1)^{n_2(a_{01})}$ in Eq.~\eqref{eq:21d-anomalous-link-term} is also canceled, and all the signs in the link terms only depend on the fluxes.

The above discussion can be generalized to the twisted case with $n_2\ne\omega_2$ directly. The bulk is now $\nu_4=(-1)^{n_2\cupp n_2+\omega_2\cupp n_2}$. The Hamiltonian is the same as Eq.~\eqref{eq:21d-anomalous-hamiltonian}, since it only depends on $n_2$. In the symmetry action, we replace $U_{\partial R}(h)$ by $\mathcal U_R(h)$, and replace $n_2(h)$ in the phase factor of Eq.~\eqref{eq:21d-anomalous-symmetry} by $n_2(h)+\omega_2(h)$. In the phase factor of the bulk in Eq.~\eqref{eq:21d-anomalous-bulk}, we also replace $n_2(a_{ij})$ by $n_2(a_{ij})+\omega_2(a_{ij})$. For $n_2=\omega_2$, there is no additional phase factor in the symmetry action, and we go back to the $2+1$D bulk state in Sec.~\ref{sec:21d-hamiltonian} with the on-site symmetry action.

In summary, for $n_2\notin\{0,\omega_2\}$, the super pentagon equation gives the obstruction $(-1)^{n_2\cupp n_2+\omega_2\cupp n_2}$. On the boundary of the $3+1$D bulk, this obstruction is canceled by the phase factor $\nu_4$, which depends only on the fluxes, and the symmetry action is on-site. Without the bulk, the phase factor $\nu_3$ depends on the link label $a_{01}$, and the symmetry action is anomalous.

\begin{figure*}[t]
\centering
\begin{tikzpicture}[x=1pt,y=1pt,panel/.style={font=\small,inner sep=1pt,text=fInk},
  vlab/.style={inner sep=2.2pt,font=\footnotesize,text=fGray},
  mlab/.style={inner sep=1.2pt,font=\scriptsize,text=fBordeaux},
  lk/.style={fInk,line width=0.6pt},
  hid/.style={fInk!75,line width=0.45pt,dash pattern=on 2.4pt off 1.6pt},
  chg/.style={fGold,line width=1.5pt},
  move/.style={fInk,line width=0.6pt,-{Stealth[length=5pt]}}]
\def\maj#1{\fill[white] (#1) circle (2.2pt); \fill[fBordeaux] (#1) circle (1.6pt);}
\node[panel] at (-44,122) {(a)};
\foreach \xx/\yy/\stage in {0/0/0,77/78/1,154/0/2}{
  \begin{scope}[shift={(\xx,\yy)}]
    \coordinate (v0) at (-34,5); \coordinate (v1) at (0,-35); \coordinate (v2) at (-13,-9);
    \coordinate (v3) at (0,35); \coordinate (v4) at (34,5);
    \ifnum\stage=1
      \fill[fGoldLight!55] (v0)--(v2)--(v4)--cycle;
      \draw[hid,edge arrow] (v0)--(v4);
    \else
      \fill[fGoldLight,opacity=0.22] (v0)--(v1)--(v3)--cycle;
      \fill[fGoldLight,opacity=0.22] (v4)--(v1)--(v3)--cycle;
      \fill[fGoldLight,opacity=0.38] (v2)--(v1)--(v3)--cycle;
      \draw[hid,edge arrow late] (v0)--(v4);
      \draw[chg] (v1)--(v3);
      \node[inner sep=1.5pt,font=\footnotesize,text=fGold,anchor=west] at (0.5,14) {\ifnum\stage=0 $a_{13}$\else $a'_{13}$\fi};
    \fi
    \draw[lk,edge arrow] (v0)--(v1); \draw[lk,edge arrow] (v0)--(v2); \draw[lk,edge arrow] (v0)--(v3);
    \draw[lk,edge arrow] (v1)--(v2); \draw[lk,edge arrow] (v1)--(v4);
    \draw[lk,edge arrow] (v2)--(v3); \draw[lk,edge arrow] (v2)--(v4); \draw[lk,edge arrow] (v3)--(v4);
    \foreach \k in {0,1,2,3,4} \fill[fInk] (v\k) circle (1.2pt);
    \node[vlab,anchor=east] at (v0) {0}; \node[vlab,anchor=north] at (v1) {1};
    \node[vlab,anchor=south east,inner sep=0.8pt] at ($(v2)+(-1.5,3)$) {2};
    \node[vlab,anchor=south] at (v3) {3}; \node[vlab,anchor=west] at (v4) {4};
  \end{scope}}
\draw[move] (24,27)--(50,54); \node[anchor=south east,font=\footnotesize,inner sep=1pt] at (35,48) {$F_{01234}(a_{13})$};
\draw[move] (104,54)--(130,27); \node[anchor=south west,font=\footnotesize,inner sep=1pt] at (119,48) {$F^{-1}_{01234}(a'_{13})$};
\draw[move] (48,-3)--(106,-3) node[midway,above=1pt,font=\footnotesize] {$A_{13}$};
\begin{scope}[x={(35pt,-4pt)},y={(12pt,13pt)},z={(0pt,38pt)},
  gb/.style={fInk!30,line width=0.4pt},gm/.style={fInk!45,line width=0.45pt},gf/.style={fInk!65,line width=0.5pt},
  dg/.style={fInk!24,line width=0.35pt},
  st/.style={fInk,line width=0.6pt,line join=round},sth/.style={fInk!70,line width=0.5pt},
  flux/.style={fGoldLight,opacity=0.7},body/.style={fIvory,opacity=0.45},
  lnk/.style={fGold,line width=2pt,line cap=round},
  chain/.style={fBordeaux,line width=1.5pt,line cap=round,line join=round}]
\coordinate (O) at (0,0,0);
\newcommand{\dotat}[1]{\fill[white] (#1) circle (1.9pt); \fill[fBordeaux] (#1) circle (1.4pt);}
\newcommand{\pts}{\coordinate (A) at (1,1,0); \coordinate (B) at (1,1,1); \coordinate (W) at (0,1,1); \coordinate (E) at (2,1,1);
  \coordinate (S) at (1,0,1); \coordinate (N) at (1,2,1);
  \coordinate (cS) at (1,0.52,0.56); \coordinate (cN) at (1,1.48,0.56); \coordinate (cW) at (0.52,1,0.56); \coordinate (cE) at (1.48,1,0.56);}
\newcommand{\latback}{\pts
  \draw[dg] (0,2,0)--(N) (2,2,0)--(N);
  \draw[dg] (0,2,0)--(W) (2,2,0)--(E);
  \foreach \w in {0,1} \draw[gb] (0,2,\w)--(2,2,\w); \foreach \u in {0,1,2} \draw[gb] (\u,2,0)--(\u,2,1);
  \foreach \u in {0,1,2} \foreach \w in {0,1} \draw[gb] (\u,1,\w)--(\u,2,\w);
  \foreach \w in {0,1} \draw[gm] (0,1,\w)--(2,1,\w); \foreach \u in {0,2} \draw[gm] (\u,1,0)--(\u,1,1);}
\newcommand{\latfront}{%
  \draw[dg] (0,0,0)--(W) (2,0,0)--(E) (0,0,0)--(S) (2,0,0)--(S);
  \foreach \u in {0,1,2} \foreach \w in {0,1} \draw[gm] (\u,0,\w)--(\u,1,\w);
  \foreach \w in {0,1} \draw[gf] (0,0,\w)--(2,0,\w); \foreach \u in {0,1,2} \draw[gf] (\u,0,0)--(\u,0,1);}
\newcommand{\starback}{\fill[body] (A)--(W)--(N)--cycle; \fill[body] (A)--(N)--(E)--cycle; \draw[sth] (A)--(N); \draw[st] (W)--(N)--(E);}
\newcommand{\starfront}{\draw[st] (A)--(W)--(S)--(E)--cycle (A)--(S); \foreach \k in {A,B,W,E,S,N} \fill[fInk] (\k) circle (1pt);}
\newcommand{\tri}[1]{\fill[flux] (A)--(B)--(#1)--cycle;}
\node[panel] at (208pt,122pt) {(b)};
\begin{scope}[shift={(222pt,58pt)}]
  \latback \starback \draw[lnk] (A)--(B); \latfront \starfront
  \node[font=\scriptsize,text=fGold,inner sep=1pt,anchor=north west] at (1.02,1,-0.01) {$\langle ij\rangle$};
\end{scope}
\begin{scope}[shift={(361pt,58pt)}]
  \latback \starback \tri{N}
  \draw[chain] (cW) to[bend left=35] (cN) (cN) to[bend left=35] (cE); \dotat{cN}
  \tri{W} \tri{E} \draw[lnk] (A)--(B); \dotat{cW} \dotat{cE} \tri{S}
  \draw[chain] (cE) to[bend left=35] (cS) (cS) to[bend left=35] (cW); \dotat{cS} \dotat{cW} \dotat{cE}
  \latfront \starfront
\end{scope}
\node[panel] at (208pt,26pt) {(c)};
\begin{scope}[shift={(222pt,-32pt)}]
  \latback \starback \draw[lnk] (A)--(B); \tri{S}
  \draw[chain] (-0.15,0.52,0.56)--(2.15,0.52,0.56); \dotat{cS}
  \latfront \starfront
\end{scope}
\begin{scope}[shift={(361pt,-32pt)}]
  \latback \starback \tri{N}
  \draw[chain] (cW) to[bend left=35] (cN) (cN) to[bend left=35] (cE); \dotat{cN}
  \tri{W} \tri{E} \draw[lnk] (A)--(B);
  \draw[chain] (-0.15,0.52,0.56)--(0.25,0.52,0.56) .. controls (0.42,0.52,0.56) and (0.52,0.72,0.56) .. (cW);
  \draw[chain] (2.15,0.52,0.56)--(1.75,0.52,0.56) .. controls (1.58,0.52,0.56) and (1.48,0.72,0.56) .. (cE);
  \dotat{cW} \dotat{cE}
  \latfront \starfront
\end{scope}
\end{scope}
\draw[move] (324,86)--(352,86) node[midway,above=1pt,font=\footnotesize] {$A_{ij}$};
\draw[move] (324,-4)--(352,-4) node[midway,above=1pt,font=\footnotesize] {$A_{ij}$};
\end{tikzpicture}
\caption{The link term of the $3+1$D Majorana root state. (a) The link $\langle13\rangle$ is shared by three tetrahedra. The first $F$ move removes this link, and the second one adds it back with a new label $a'_{13}$. (b),(c) The change of the Kitaev chain (red line) when the label of the link $\langle ij\rangle$ (gold) is changed. We show a cubic lattice, where each cube is divided into five tetrahedra by the diagonals of its faces. The link $\langle ij\rangle$ is shared by four tetrahedra (black lines), one in each of the four cubes around it. Among the four triangles sharing this link, those with $a_{ijk}=1$ are shaded, and the Kitaev chain goes through them. (b) If there is no Kitaev chain nearby, a small Kitaev chain around the link is created. (c) If there is a Kitaev chain passing in front of the link, it is moved to the back.}
\label{fig:31d-hamiltonian}
\end{figure*}
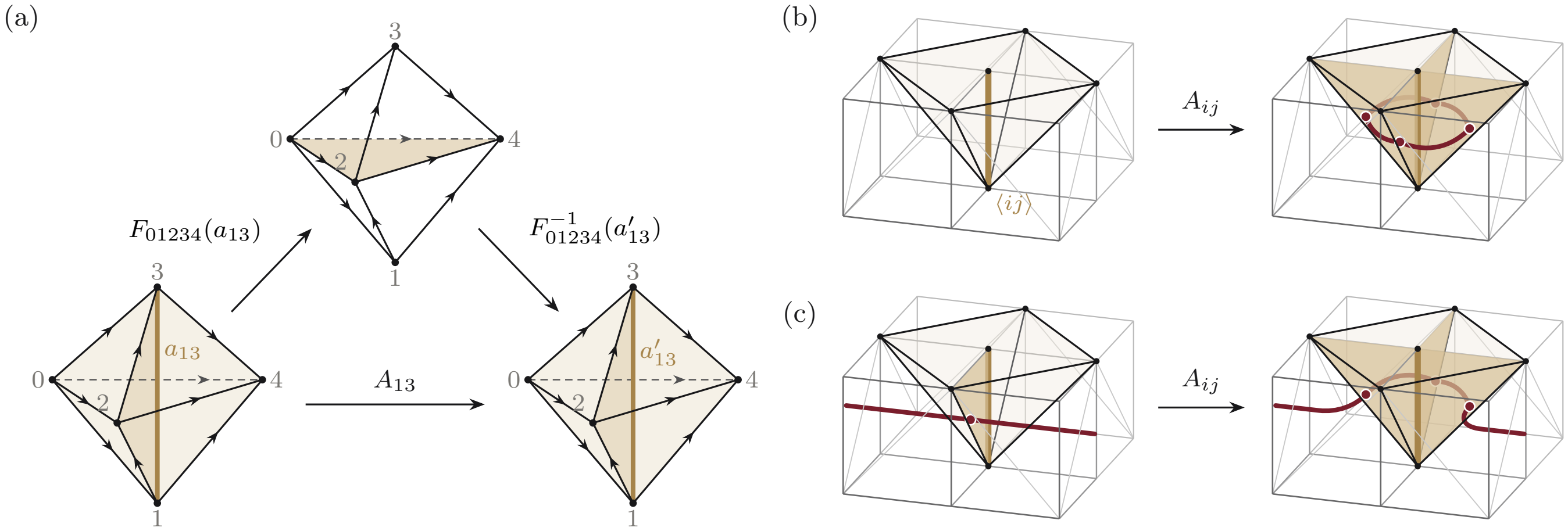

\subsubsection{\texorpdfstring{$3+1$D}{3+1D} Majorana root state}
\label{sec:31d-hamiltonian}

The parent Hamiltonian in $3+1$D is similar to that in $2+1$D. Let us consider the Majorana root state in Sec.~\ref{subsec:31d-z2-solution}, with $G=\Z_2$, $n_2=\omega_2=\iota_2$, and $n_3=0$. Since $n_3=0$, the complex fermions on the tetrahedra are never occupied, and we do not include them in the Hilbert space. The Kitaev chains go through all the triangles with $a_{ijk}=1$. The Hamiltonian is
\begin{equation}
H=-\sum_{\langle ijkl\rangle}P_{ijkl}-\sum_{\langle ij\rangle}A_{ij}\,.
\label{eq:31d-hamiltonian}
\end{equation}
The tetrahedron term $P_{ijkl}$ enforces the Kitaev chain decoration of the tetrahedron $\langle ijkl\rangle$. It is the product of the pairing projectors
\begin{equation}
P_{ijkl}=\prod_{\gamma_1\to\gamma_2}\frac{1-\mathrm i\gamma_1\gamma_2}{2}
\label{eq:31d-tetrahedron-term}
\end{equation}
for all the Majorana pairs $\gamma_1\to\gamma_2$ of this tetrahedron. The pairs for each configuration of $n_2$ are shown in Fig.~\ref{fig:majorana-configurations}, including the vacuum pairs $\gamma_{ijk,A}\to\gamma_{ijk,B}$ on the triangles with $n_2=0$. For a non-standard tetrahedron, the pairing directions are obtained by the symmetry action in Eq.~\eqref{eq:31d-projector-action}. For the decorated triangles on the surface $S$, the pairing directions are also reversed as in Sec.~\ref{subsec:31d-oneform-action}. This is important, because the link term can only change the Majorana pairs if the fermion parity is conserved. We show that the surface $S$ always exists in Appendix~\ref{app:majorana-hamiltonian}.

The link term $A_{ij}$ changes the label $a_{ij}$ and rearranges the Majorana pairs near this link accordingly. As in $2+1$D, it acts nontrivially only if all the tetrahedra sharing this link satisfy the decoration rule, and is zero otherwise. In $2+1$D, a link is shared by only two triangles. In $3+1$D, the triangles sharing the link $\langle ij\rangle$ form a small loop around this link on the dual lattice. If $a_{ij}$ is changed, $n_2$ is changed for all these triangles. So the new Kitaev chains are obtained by adding this small loop to the original ones (mod 2). For example, if there is no Kitaev chain near the link $\langle ij\rangle$, the link term creates a small Kitaev chain around it [Fig.~\ref{fig:31d-hamiltonian}(b)]. And if there is a Kitaev chain passing in front of the link, the link term moves it to the back [Fig.~\ref{fig:31d-hamiltonian}(c)].

The amplitude of this process can also be calculated from two $F$ moves. Let us consider the link $\langle13\rangle$ shared by the three tetrahedra $\langle0123\rangle$, $\langle0134\rangle$, and $\langle1234\rangle$ [Fig.~\ref{fig:31d-hamiltonian}(a)]. The first $F$ move $F_{01234}$ removes the link $\langle13\rangle$, and the inverse move adds it back with the new label $a'_{13}$. The link term is then
\begin{equation}
A_{13}\ket{a_{13}}=\frac12\sum_{a'_{13}}
F_{01234}^{-1}(a'_{13})\,F_{01234}(a_{13})\ket{a'_{13}}\,,
\label{eq:31d-link-term}
\end{equation}
which has the same form as Eq.~\eqref{eq:21d-link-term}.

Now we calculate the product of the two $F$ moves explicitly. Since $n_3=0$ and the Majorana fermion parity is conserved for $n_2=\omega_2$, there are no fermion operators other than the projectors in Eq.~\eqref{eq:31d-standard-fmove}. The first $F$ move is simply the phase factor $\nu_4(01234)$ times the projection to the Majorana pairings without the link $\langle13\rangle$. Similarly, the second $F$ move is the inverse of $\nu_4(01234)$ with the new label times the projection to the Majorana pairings with the new label $a'_{13}$. Since the state is completely fixed by the Majorana pairings, the two projections can be replaced by only one projection to the final pairings, up to a phase factor. Here the explicit expression of $\nu_4$ is given by Eq.~\eqref{eq:app31d-majorana-nu4} in Appendix~\ref{app:31d-representative}, such that the $F$ moves satisfy the superfusion hexagon equation exactly. Combining the phase from the projections with the ratio of the two values of $\nu_4$, we find that the total phase of this link term is always a sign. The result for $a'_{13}\ne a_{13}$ is
\begin{equation}
\begin{aligned}
&F_{01234}^{-1}(a'_{13})\,F_{01234}(a_{13})\\
={}&(-1)^{(a_{013}+a_{134})(a_{014}+a_{123}+a_{134})}\\
&\times2^{(L-1)/2}\prod_{\gamma_1\to\gamma_2}\frac{1-\mathrm i\gamma_1\gamma_2}{2}\,,
\end{aligned}
\label{eq:31d-link-term-sign}
\end{equation}
and the product is one for $a'_{13}=a_{13}$. This equation is the $3+1$D version of Eq.~\eqref{eq:21d-link-term-explicit}. The sign in the front does not depend on the label $a_{13}$, because both $a_{013}+a_{134}$ and $a_{123}+a_{134}$ do not depend on it. The product is over the $L$ new Majorana pairs which are different from the original ones, and $2^{(L-1)/2}$ is the normalization factor~\cite{Wang2018}. We have also checked this equation numerically by applying the two $F$ moves directly for all the label configurations.

For example, let us consider the case without any Kitaev chain in the three tetrahedra and with $a_{01}=0$, and assume that the three triangles sharing the link $\langle13\rangle$ are not on the surface $S$. If we change $a_{13}$, the three triangles $\langle013\rangle$, $\langle123\rangle$, and $\langle134\rangle$ are decorated by Kitaev chains. For positively oriented tetrahedra, Eq.~\eqref{eq:31d-link-term-sign} becomes
\begin{equation}
\begin{aligned}
2&\times\frac{1-\mathrm i\gamma_{013B}\gamma_{123B}}{2}\\
&\times\frac{1-\mathrm i\gamma_{123A}\gamma_{134A}}{2}\,
\frac{1-\mathrm i\gamma_{134B}\gamma_{013A}}{2}\,.
\end{aligned}
\label{eq:31d-link-term-example}
\end{equation}
These three Majorana pairs form a small Kitaev chain around the link $\langle13\rangle$, similar to that in Fig.~\ref{fig:31d-hamiltonian}(b). Conversely, if there is only a small Kitaev chain around the link $\langle13\rangle$, the link term changes the six Majorana fermions back to the vacuum pairings.

If a link is shared by more than three tetrahedra, one $F$ move is not enough to remove it. But we can always remove it by several $F$ moves, and then add it back with the new label. The Majorana pairs are changed in the same way as in Fig.~\ref{fig:31d-hamiltonian}, and the phase factor is a product of $\nu_4$, one for each tetrahedron sharing this link. For a general link, this phase factor is not always a sign. The details are given in Appendix~\ref{app:majorana-hamiltonian}, where we also show that this procedure works for any triangulation.

\paragraph{Commuting projectors and unique ground state.}

The proof is similar to that in $2+1$D. The tetrahedron terms commute with each other. This is because two tetrahedra can only share the two Majorana fermions of their common triangle. If $n_2=1$ for this triangle, the two Majorana fermions belong to the two tetrahedra separately. If $n_2=0$, the two tetrahedra have the same vacuum projector on this triangle. The link terms also commute with all the tetrahedron terms, because the label and the Majorana pairs are changed at the same time. If we apply $A_{ij}$ twice, the $F$ moves of the intermediate state cancel as in Eq.~\eqref{eq:21d-link-term-square}, and hence $A_{ij}^2=A_{ij}$. As in $2+1$D, $A_{ij}$ is also Hermitian.

Now we show that the link terms of different links commute with each other. We only need to consider two links of the same tetrahedron. For example, the links $\langle13\rangle$ and $\langle24\rangle$ of the tetrahedron $\langle1234\rangle$ are both inside the triangulation on the right of Fig.~\ref{fig:31d-hexagon}. As in Eq.~\eqref{eq:21d-two-links}, let us denote by $F(a_{13},a_{24})$ the total $F$ move from this triangulation to the one on the left, which removes the two links together with the link $\langle14\rangle$. The two ways in the superfusion hexagon equation give
\begin{equation}
\begin{aligned}
F(a_{13},a_{24})&=F_{02345}F_{01245}F_{01234}\\
&=F_{01235}F_{01345}F_{12345}\,.
\end{aligned}
\label{eq:31d-two-links}
\end{equation}
The label $a_{13}$ only appears in the first step $F_{01234}$ of the first way, and the label $a_{24}$ only appears in the first step $F_{12345}$ of the second way. So the link terms $A_{13}$ and $A_{24}$ have the same form as Eq.~\eqref{eq:21d-two-link-terms}, and hence commute with each other. For two links of the same triangle, such as $\langle13\rangle$ and $\langle14\rangle$, we can remove one link by $F$ moves while keeping the other. In Appendix~\ref{app:majorana-hamiltonian}, we use this argument to show that the link terms commute on the full Hilbert space.

Now let us consider the ground state, which satisfies $P_{ijkl}=1$ and $A_{ij}=1$. The proof is the same as in $2+1$D. The first condition means that all the Majorana fermions are paired according to the labels. So for a given spin structure, there is only one state for each configuration of the labels. The second condition relates the coefficients of any two configurations, so there is at most one ground state. On the other hand, we can apply all the link terms to the state with $a_{ij}=0$ for all the links and only vacuum pairs. The result is not zero, because the original configuration can only be obtained if none of the labels is changed. It satisfies all the conditions, because all the terms commute with each other. So the ground state exists and is unique. It is the fixed-point wave function, since the coefficients of the latter are related by the same $F$ moves. All the other eigenstates violate at least one of the projectors, and hence the energy gap is at least one. For a direct calculation of the ground state degeneracy, see Appendix~\ref{app:unique-ground-state}.

\paragraph{Symmetry.}

The Hamiltonian is symmetric. The symmetry action $\mathcal U_R(h)$ changes the labels of the links across $\partial R$, and reverses the Majorana pairings across $\partial R$ at the same time. These are exactly the pairings required by the new labels, so the tetrahedron term is invariant. The phase of the link term only depends on the fluxes, which are not changed by $\mathcal U_R(h)$. So the link term is also invariant.

Now let us consider the symmetry of the ground state. As in $2+1$D, the symmetry action $\mathcal U_R(h)$ can only change the ground state by a phase factor, and we only need to consider the region $R$ around one vertex $j$. To obtain this phase factor, we can compare two label configurations. In the first one, all the labels are zero. The second one is obtained from the first one by $\mathcal U_R(h)$, and only the links connected to $j$ have nonzero labels. There is no flux in both of them, so all the Majorana fermions are in the vacuum pairs, which are invariant under $\mathcal U_R(h)$. In Appendix~\ref{app:majorana-hamiltonian}, we use $F$ moves to replace the vertex $j$ by a new vertex, and show that these two configurations have the same coefficient in the ground state. So the phase factor is one, and the ground state is invariant. In $2+1$D, we have to add some signs on the singular lines. In $3+1$D, the similar signs are already included in the Majorana pairing directions on the surface $S$ in Sec.~\ref{subsec:31d-oneform-action}.

The above construction can be generalized to any finite Abelian group $G$ with nontrivial $\omega_2$. We only need to replace the labels $a_{ij}$ in the pairing directions by $\omega_2(a_{ij})$, replace the fluxes $a_{ijk}$ by $\omega_2(a_{ijk})$, and sum over all $a'_{13}\in G$ with the normalization factor $1/|G|$ in Eq.~\eqref{eq:31d-link-term}. The condition $a'_{13}\ne a_{13}$ in Eq.~\eqref{eq:31d-link-term-sign} is now replaced by $\omega_2(a'_{13})\ne\omega_2(a_{13})$. If $\omega_2(a'_{13})=\omega_2(a_{13})$, the Majorana pairs are not changed, and the product of the two $F$ moves is one. Thus, closed shifts with values in $\ker\omega_2$ leave the ground state invariant since $A_{ij}=1$. Together with $\mathcal U_R(h)$, they give all closed shifts preserving the spin structure, as in Sec.~\ref{sec:21d-hamiltonian}. Since all the $3+1$D FSPT phases with finite Abelian symmetry can be obtained by stacking this state and bosonic SPT states (Sec.~\ref{subsec:31d-finite-abelian}), the parent Hamiltonians of all these phases can be obtained by stacking the corresponding Hamiltonians. Here the Hamiltonian of a bosonic SPT state has the same link term as in Appendix~\ref{app:majorana-hamiltonian}, but without the Majorana pairs. Each state lives on its own copy of the lattice, and the symmetry acts on all the copies at the same time.

\section{No-Go Theorems for Untwisted Higher-Form FSPTs}
\label{sec:nogo-oneform}

We now apply the local consistency equations to untwisted higher-form symmetry, for which the spin structure is independent of the background gauge field. We first explain how a background gauge field on the lattice defines a map to the classifying space of the symmetry. We then use the decoration equations to show how obstructions and trivialization relations eliminate the fermionic layers through $4+1$D for finite Abelian symmetry. Finally, we use spin bordism to determine how far this exclusion extends.

\subsection{Classifying spaces}
\label{subsec:classifying-spaces}
The local labels introduced in Secs.~\ref{sec:review_zeroform} and \ref{sec:general_framework} define simplicial models of the symmetry classifying spaces. For a discrete 0-form group $G$, the edge labels describe $X=BG$. In the FSPT construction of Sec.~\ref{sec:review_zeroform}, $G$ is the bosonic quotient $G_b=G_f/\mathbb Z_2^f$, and $\mathcal H^q(G,A)=H^q(BG,A)$ with the coefficient action specified by $s_1$. For a discrete Abelian 1-form group $G$, the compatible triangle labels describe $X=B^2G=K(G,2)$. The local decoration functions of Secs.~\ref{sec:review_zeroform} and \ref{subsec:hf-decoration-cochains} are therefore cochains in $C^q(X,A)$. Their cocycles form $Z^q(X,A)$, and cocycles modulo coboundaries define $H^q(X,A)$. We use normalized cochains, with the repeated-vertex convention specified in Appendix~\ref{app:31d-cochain-conventions}.

Figure~\ref{fig:classifying-spaces} illustrates how the invariant lattice labels determine these simplicial models. We now describe their simplices and the corresponding classifying maps.

\begin{figure*}[tb]
\centering
\begin{tikzpicture}[x=1cm,y=1cm,every node/.style={font=\small}]
  \node[anchor=west] at (0.000,2.050) {(a) 0-form};
  \draw[fInk,line width=0.6pt,edge arrow] (0.45, 0.75)--(2.75, 0.75);
  \fill[fInk] (0.450,0.750) circle (1.3pt);
  \fill[fInk] (2.750,0.750) circle (1.3pt);
  \node[anchor=south,inner sep=4pt,text=fGold] at (0.45, 0.75) {$\ket{g_0}$};
  \node[anchor=south,inner sep=4pt,text=fGold] at (2.75, 0.75) {$\ket{g_1}$};
  \node at (1.6,-0.8) {$g_i\mapsto gg_i$};
  \draw[fInk,line width=0.6pt,-{Stealth[length=5pt]}] (3.750,0.750)--(7.050,0.750);
  \node[anchor=south,inner sep=3pt] at (5.400,0.750) {$g_{01}=g_0^{-1}g_1$};
  \node[anchor=west] at (7.600,2.050) {(b) $BG$};
  \draw[fInk,line width=0.6pt,edge arrow] (7.800,0.750)--(9.350,0.750);
  \node[anchor=south,inner sep=3pt] at (8.575,0.750) {$g_{01}$};
  \node[star,star points=5,star point ratio=2.4,fill=fInk,inner sep=0pt,minimum size=5.2pt] at (7.800,0.750) {};
  \node[star,star points=5,star point ratio=2.4,fill=fInk,inner sep=0pt,minimum size=5.2pt] at (9.350,0.750) {};
  \node[anchor=north,inner sep=3.3pt,text=fGray,font=\footnotesize] at (7.800,0.750) {$0$};
  \node[anchor=north,inner sep=3.3pt,text=fGray,font=\footnotesize] at (9.350,0.750) {$1$};
  \node at (9.900,0.750) {$=$};
  \draw[fInk,line width=0.6pt,edge arrow late] (10.800,0.700) arc[start angle=-90,end angle=270,radius=0.55];
  \node[star,star points=5,star point ratio=2.4,fill=fInk,inner sep=0pt,minimum size=5.2pt] at (10.800,0.700) {};
  \node[anchor=south,inner sep=2pt] at (10.800,1.800) {$g_{01}$};
  \node at (9.450,-0.8) {$\pi_1(BG)=G$};
  \node[anchor=west] at (13.400,2.050) {(c) $BG$};
  \fill[fIvory] (13.650,0.000)--(15.000,1.600)--(16.350,0.000)--cycle;
  \draw[fInk,line width=0.6pt,edge arrow] (13.650,0.000)--(15.000,1.600);
  \draw[fInk,line width=0.6pt,edge arrow] (15.000,1.600)--(16.350,0.000);
  \draw[fInk,line width=0.6pt,edge arrow] (13.650,0.000)--(16.350,0.000);
  \node[anchor=east,inner sep=3pt] at (14.325,0.800) {$g_{01}$};
  \node[anchor=west,inner sep=4pt] at (15.675,0.800) {$g_{12}$};
  \node[anchor=north,inner sep=2.5pt] at (15.000,0) {$g_{02}$};
  \node[star,star points=5,star point ratio=2.4,fill=fInk,inner sep=0pt,minimum size=5.2pt] at (13.650,0.000) {};
  \node[star,star points=5,star point ratio=2.4,fill=fInk,inner sep=0pt,minimum size=5.2pt] at (15.000,1.600) {};
  \node[star,star points=5,star point ratio=2.4,fill=fInk,inner sep=0pt,minimum size=5.2pt] at (16.350,0.000) {};
  \node[anchor=north east,inner sep=3.3pt,text=fGray,font=\footnotesize] at (13.650,0.000) {$0$};
  \node[anchor=south,inner sep=3.3pt,text=fGray,font=\footnotesize] at (15.000,1.600) {$1$};
  \node[anchor=north west,inner sep=3.3pt,text=fGray,font=\footnotesize] at (16.350,0.000) {$2$};
  \node at (15.000,-0.8) {$g_{02}=g_{01}g_{12}$};
\begin{scope}[yshift=-3.75cm]
  \node[anchor=west] at (0.000,2.050) {(d) 1-form};
  \fill[fIvory] (0.550,0.000)--(1.900,1.600)--(3.250,0.000)--cycle;
  \draw[fInk,line width=0.6pt,edge arrow] (0.550,0.000)--(1.900,1.600);
  \draw[fInk,line width=0.6pt,edge arrow] (1.900,1.600)--(3.250,0.000);
  \draw[fInk,line width=0.6pt,edge arrow] (0.550,0.000)--(3.250,0.000);
  \node[anchor=east,inner sep=3pt,text=fGold] at (1.225,0.800) {$\ket{a_{01}}$};
  \node[anchor=west,inner sep=4pt,text=fGold] at (2.575,0.800) {$\ket{a_{12}}$};
  \node[anchor=north,inner sep=2.5pt,text=fGold] at (1.900,0) {$\ket{a_{02}}$};
  \fill[fInk] (0.550,0.000) circle (1.3pt);
  \fill[fInk] (1.900,1.600) circle (1.3pt);
  \fill[fInk] (3.250,0.000) circle (1.3pt);
  \node[anchor=north east,inner sep=3.3pt,text=fGray,font=\footnotesize] at (0.550,0.000) {$0$};
  \node[anchor=south,inner sep=3.3pt,text=fGray,font=\footnotesize] at (1.900,1.600) {$1$};
  \node[anchor=north west,inner sep=3.3pt,text=fGray,font=\footnotesize] at (3.250,0.000) {$2$};
  \node at (1.9,-0.8) {$a_{ij}\mapsto a_{ij}+\langle\Sigma,ij\rangle h$};
  \draw[fInk,line width=0.6pt,-{Stealth[length=5pt]}] (4.150,0.750)--(7.350,0.750);
  \node[anchor=south,inner sep=3pt] at (5.750,0.750) {$a_{012}=a_{01}+a_{12}-a_{02}$};
  \node[anchor=west] at (7.600,2.050) {(e) $B^2G$};
  \fill[fIvory] (7.850,0.000)--(9.000,1.450)--(10.150,0.000)--cycle;
  \draw[fGray,line width=0.45pt] (7.850,0.000)--(9.000,1.450);
  \draw[fGray,line width=0.45pt] (9.000,1.450)--(10.150,0.000);
  \draw[fGray,line width=0.45pt] (7.850,0.000)--(10.150,0.000);
  \node at (9.000,0.55) {$a_{012}$};
  \node[star,star points=5,star point ratio=2.4,fill=fInk,inner sep=0pt,minimum size=5.2pt] at (7.850,0.000) {};
  \node[star,star points=5,star point ratio=2.4,fill=fInk,inner sep=0pt,minimum size=5.2pt] at (9.000,1.450) {};
  \node[star,star points=5,star point ratio=2.4,fill=fInk,inner sep=0pt,minimum size=5.2pt] at (10.150,0.000) {};
  \node[anchor=north east,inner sep=3.3pt,text=fGray,font=\footnotesize] at (7.850,0.000) {$0$};
  \node[anchor=south,inner sep=3.3pt,text=fGray,font=\footnotesize] at (9.000,1.450) {$1$};
  \node[anchor=north west,inner sep=3.3pt,text=fGray,font=\footnotesize] at (10.150,0.000) {$2$};
  \node at (10.550,0.620) {$=$};
  \shade[inner color=white,outer color=fIvory!80!fGoldLight] (11.450,0.62) circle (0.6);
  \draw[fInk,line width=0.6pt] (11.450,0.62) circle (0.6);
  \draw[fGray,line width=0.4pt] (10.850,0.62) arc[start angle=180,end angle=360,x radius=0.6,y radius=0.17];
  \draw[fGray,line width=0.4pt,dash pattern=on 1.6pt off 1.2pt] (12.050,0.62) arc[start angle=0,end angle=180,x radius=0.6,y radius=0.17];
  \node[font=\small] at (11.450,0.920) {$a_{012}$};
  \node[star,star points=5,star point ratio=2.4,fill=fInk,inner sep=0pt,minimum size=5.2pt] at (11.450,0.020) {};
  \node at (9.450,-0.8) {$\pi_2(B^2G)=G$};
  \node[anchor=west] at (13.400,2.050) {(f) $B^2G$};
  \fill[fIvory] (13.578, 0.425)--(14.98, 1.785)--(16.383, 0.425)--(14.98, -0.128)--cycle;
  \draw[fGray,line width=0.4pt,dash pattern=on 2.2pt off 1.5pt] (13.578, 0.425)--(16.383, 0.425);
  \draw[fGray,line width=0.45pt] (13.578, 0.425)--(14.98, -0.128);
  \draw[fGray,line width=0.45pt] (14.98, -0.128)--(16.383, 0.425);
  \draw[fGray,line width=0.45pt] (13.578, 0.425)--(14.98, 1.785);
  \draw[fGray,line width=0.45pt] (14.98, -0.128)--(14.98, 1.785);
  \draw[fGray,line width=0.45pt] (16.383, 0.425)--(14.98, 1.785);
  \node[fill=fIvory,inner sep=0.8pt,font=\small] at (14.491,0.892) {$a_{013}$};
  \node[fill=fIvory,inner sep=0.8pt,font=\small] at (15.703,0.892) {$a_{123}$};
  \node[fill=fIvory,inner sep=0.8pt,font=\small] at (14.980,1.466) {$a_{023}$};
  \node[fill=fIvory,inner sep=0.8pt,font=\small] at (14.980,0.319) {$a_{012}$};
  \node[star,star points=5,star point ratio=2.4,fill=fInk,inner sep=0pt,minimum size=5.2pt] at (13.578,0.425) {};
  \node[star,star points=5,star point ratio=2.4,fill=fInk,inner sep=0pt,minimum size=5.2pt] at (14.980,-0.128) {};
  \node[star,star points=5,star point ratio=2.4,fill=fInk,inner sep=0pt,minimum size=5.2pt] at (16.383,0.425) {};
  \node[star,star points=5,star point ratio=2.4,fill=fInk,inner sep=0pt,minimum size=5.2pt] at (14.980,1.785) {};
  \node[anchor=east,inner sep=3.3pt,text=fGray,font=\footnotesize] at (13.578,0.425) {$0$};
  \node[anchor=north,inner sep=3.3pt,text=fGray,font=\footnotesize] at (14.980,-0.128) {$1$};
  \node[anchor=west,inner sep=3.3pt,text=fGray,font=\footnotesize] at (16.383,0.425) {$2$};
  \node[anchor=south,inner sep=3.3pt,text=fGray,font=\footnotesize] at (14.980,1.785) {$3$};
  \node at (15.000,-0.8) {$a_{123}-a_{023}+a_{013}-a_{012}=0$};
\end{scope}
\end{tikzpicture}
\caption{From the lattice states to the classifying spaces. (a), (d) The bosonic states $\ket{g_i}$ on vertices and $\ket{a_{ij}}$ on links are homogeneous labels (gauge transformations), which the symmetry changes. The arrows give the inhomogeneous labels (background gauge fields), which the symmetry does not change. (b), (e) These labels are the simplices of $BG$ and $B^2G$. All their vertices are the single vertex $\star$, and the numerals specify their order. An edge of $BG$ is a loop. The edges of $B^2G$ carry no labels (gray), and a triangle is a sphere. (c), (f) A triangle of $BG$ multiplies the edge labels, and a tetrahedron of $B^2G$ imposes flatness.}
\label{fig:classifying-spaces}
\end{figure*}
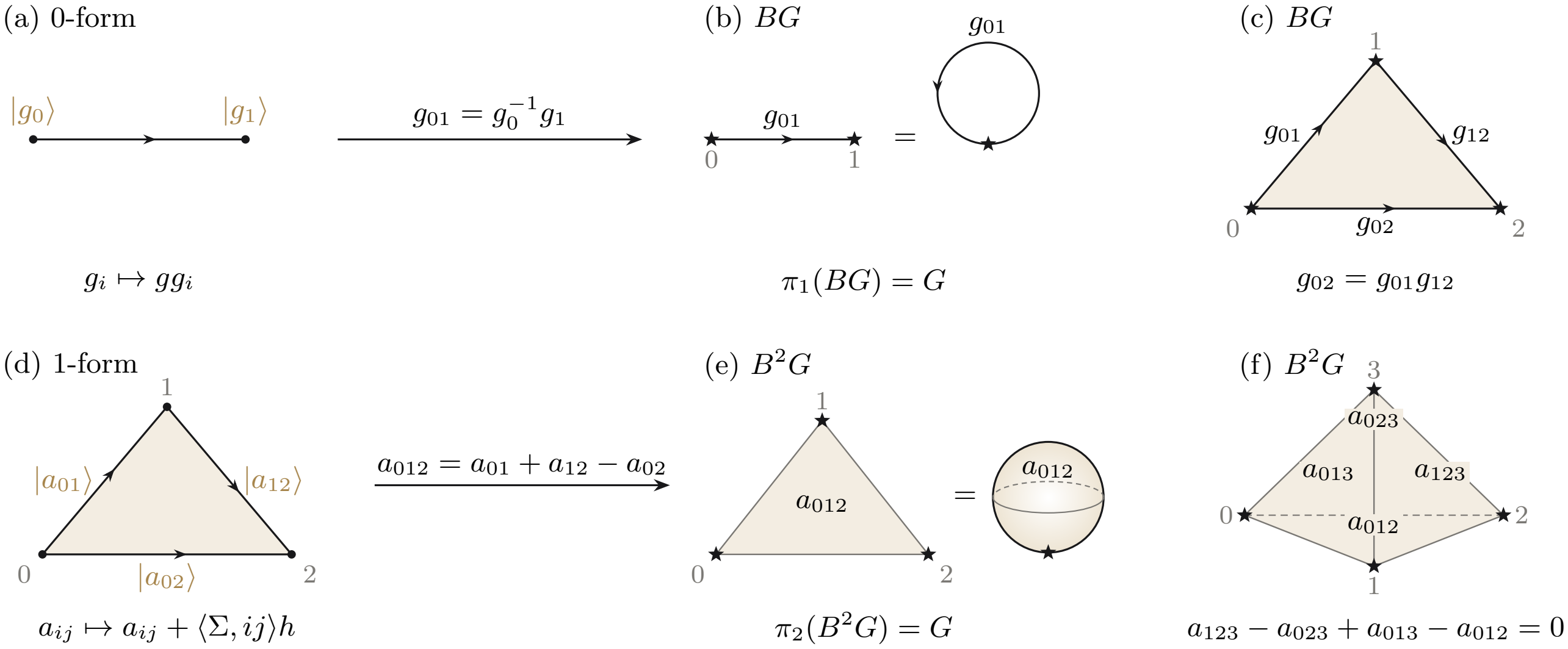

\subsubsection{Classifying space for 0-form symmetry}
\label{subsec:classifying-BG}

In the 0-form lattice model [see Fig.~\ref{fig:classifying-spaces}(a)], the bosonic states $\ket{g_i}$ on the vertices are homogeneous labels, and the symmetry changes them, $g_i\mapsto gg_i$. The edge labels $g_{ij}=g_i^{-1}g_j$ are inhomogeneous labels and do not change. They obey the flatness condition $g_{02}=g_{01}g_{12}$ on every triangle, which we also write as $\mathrm dg=0$. Physically, $g_{ij}$ is a flat background gauge field, and $g_i$ is the gauge transformation that produces it from the trivial background $g_{ij}=e$. For non-Abelian $G$, a constant gauge transformation conjugates the link variables, while the global symmetry leaves $g_i^{-1}g_j$ unchanged. Equivalently, $g_i$ is a matter field. Replacing the gauge field of a Dijkgraaf--Witten gauge theory by $g_i^{-1}g_j$ gives an SPT state with the same cocycle, and gauging the symmetry of the SPT state reverses this replacement~\cite{dijkgraaf1990topological,levin2012braiding}. The decoration cochains depend only on the inhomogeneous labels.

The vertex labels define a space $EG$ with one $q$-simplex for each ordered tuple $(g_0,\ldots,g_q)$. This space is contractible since every tuple extends to $(e,g_0,\ldots,g_q)$ with the identity as a common first vertex. The symmetry acts freely by common left multiplication. Multiplying by $g_0^{-1}$ sets the first label to $e$ without changing the edge labels. These then determine the remaining vertices by $g_{i+1}=g_i g_{i,i+1}$. Thus, the successive edge labels specify a simplex of $BG=EG/G$~\cite{Hatcher2002AT,Tachikawa2025Topology}. $BG$ keeps the gauge field $g_{ij}$ and forgets the gauge transformation $g_i$. Since this gauge field has values only on links, all vertices of $BG$ are the single vertex $\star$, and its simplices are
\begin{enumerate}\setlength{\itemsep}{0pt}\setlength{\parsep}{0pt}
\item one vertex $\star$;
\item one edge for each $g\in G$, which starts and ends at $\star$ [Fig.~\ref{fig:classifying-spaces}(b)];
\item one triangle for each pair $g_{01},g_{12}\in G$, bounded by the edges $g_{01}$, $g_{12}$, and $g_{02}=g_{01}g_{12}$ [Fig.~\ref{fig:classifying-spaces}(c)];
\item for $q\geqslant3$, one $q$-simplex whenever all its faces are present, i.e., for each $q$ consecutive edge labels $g_{01},\ldots,g_{q-1,q}$.
\end{enumerate}
Since both ends of an edge are the vertex $\star$, every edge is a loop. A triangle deforms the loop $g_{01}$ followed by $g_{12}$ into the loop $g_{02}$, and hence composing loops multiplies the group elements. The higher simplices are filled as soon as their faces are and create no further homotopy. Thus, $\pi_1(BG)=G$ is the only nontrivial homotopy group.

A flat background on $M$ therefore defines a map $M\to BG$ by sending each simplex to the one with the same edge labels, even when the vertex labels $g_i$ exist only locally. The fixed-point wave function evaluates the decoration cochains along this map.

\subsubsection{Classifying space for 1-form symmetry}
\label{subsec:classifying-B2G}

For 1-form symmetry, the invariant triangle labels of Sec.~\ref{subsec:hf-local-labels} are the local values of a flat 2-form background gauge field [Fig.~\ref{fig:classifying-spaces}(d)]. On a contractible patch, the link variables $a_{ij}$ give $a_{ijk}=a_{ij}+a_{jk}-a_{ik}$. They can be viewed as a 1-form gauge transformation producing this background from the trivial one, while a closed symmetry shift leaves the background unchanged. Equivalently, $a_{ij}$ is a matter field on the links, and gauging the 1-form symmetry gives a 2-form gauge theory~\cite{Delcamp_2018,kapustin2013higher}.

Likewise, $B^2G$ keeps only the 2-form gauge field $a_{ijk}$, which has values only on triangles. All vertices are the single vertex $\star$, all edges are a single edge, and its simplices are
\begin{enumerate}\setlength{\itemsep}{0pt}\setlength{\parsep}{0pt}
\item one vertex $\star$;
\item one edge, which starts and ends at $\star$ and carries no label;
\item one triangle for each $a\in G$, all three of whose edges are this edge [Fig.~\ref{fig:classifying-spaces}(e)];
\item one tetrahedron for each choice of four triangle labels obeying the flatness condition~\eqref{eq:hf-flux-conservation} [Fig.~\ref{fig:classifying-spaces}(f)];
\item for $q\geqslant4$, one $q$-simplex whenever all its faces are present, i.e., for each choice of the $q(q-1)/2$ labels $a_{0ij}$ in Eq.~\eqref{eq:hf-independent-triangle-labels}.
\end{enumerate}

The single edge can be shrunk to the vertex. The whole boundary of a triangle then sits at $\star$, and the triangle becomes a sphere labeled by $a$ [Fig.~\ref{fig:classifying-spaces}(e)]. A tetrahedron with $a_{123}=0$ deforms the spheres $a_{012}$ and $a_{023}$ together into the sphere $a_{013}=a_{012}+a_{023}$, and hence spheres add as elements of $G$. Thus, $\pi_2(B^2G)=G$ is the only nontrivial homotopy group. Since the second homotopy group of any space is Abelian, this construction requires $G$ to be Abelian.

A configuration of the lattice states defines a map from the lattice to $B^2G$. It sends every vertex to $\star$, every link to the single edge, and the triangle $\langle ijk\rangle$ to the triangle $a_{ijk}$. The decoration cochains are cochains on $B^2G$ evaluated along this map. For a general flat background, the triangle labels $a_{ijk}$ satisfy Eq.~\eqref{eq:hf-flux-conservation} but need not arise from globally defined edge labels $a_{ij}$ as in Eq.~\eqref{eq:hf-triangle-flux}.

In both cases, the inhomogeneous labels are defined on every simplex even when the background is topologically nontrivial, whereas the homogeneous labels exist only on contractible patches. The classifying spaces are therefore built from the inhomogeneous labels. More generally, for a pure $k$-form symmetry with discrete Abelian group $G$, the homogeneous labels lie on $k$-simplices and the inhomogeneous labels on $(k+1)$-simplices. In the classifying space, the boundary of each $(k+1)$-simplex collapses to the vertex, giving a $(k+1)$-sphere labeled by an element of $G$. This construction gives the higher classifying space
\begin{equation}
X=B^{k+1}G\,.
\label{eq:higherform-background-space}
\end{equation}
Its only nontrivial homotopy group is $\pi_{k+1}(X)=G$, and hence $X$ is an Eilenberg--Mac Lane space $K(G,k+1)$.

\begin{table}[tb]
\caption{The simplicial models of $BG$ and $B^2G$.}
\label{tab:classifying-spaces}
\setlength{\tabcolsep}{2pt}\renewcommand{\arraystretch}{1.2}
\begin{ruledtabular}
\begin{tabular}{lll}
 & $BG$ & $B^2G$ \\
\hline
Homogeneous & $g_i$ on vertices & $a_{ij}$ on links \\
Inhomogeneous & $g_{ij}$ on edges & $a_{ijk}$ on triangles \\
Flatness & $g_{ij}g_{jk}=g_{ik}$ & $a_{ijk}+a_{ikl}=a_{ijl}+a_{jkl}$ \\
Labels per $q$-simplex & $q$ & $q(q-1)/2$ \\
Homotopy & $\pi_1=G$ & $\pi_2=G$ \\
\end{tabular}
\end{ruledtabular}
\end{table}

Table~\ref{tab:classifying-spaces} summarizes the comparison. Since the labels move up from edges to triangles, $H^1(B^2G,\Ztwo)=0$, and there is no degree-one decoration (Sec.~\ref{sec:general_framework}). The twist $\omega_2\in H^2(B^2G,\Ztwo)$ is a homomorphism $G\to\Ztwo$, while for 0-form symmetry $\omega_2\in H^2(BG,\Ztwo)$ specifies the central extension $G_f$ of $G$ by fermion parity.

\subsection{Decoration obstructions and trivializations}
\label{subsec:nogo-cochain-proof}

We now consider the untwisted case $\omega_2=0$. Since any finite Abelian group is a direct product of cyclic groups, we write
\begin{equation}
G=\prod_{i=1}^s\Z_{N_i}\,.
\label{eq:nogo-G}
\end{equation}

We apply the local obstruction equations derived in Sec.~\ref{sec:oneform-lattice} and the FSLU equivalences reviewed in Sec.~\ref{sec:review_zeroform}. For each layer, we set the lower-degree bulk decorations to zero and impose the trivialization relations generated by lower-dimensional fermionic decorations.

\subsubsection{1-form symmetry}

Let $X=B^2G$. For each even cyclic factor, let $a_i$ be its degree-two $\mathbb Z_{N_i}$-valued symmetry cocycle, with its integer lift implicit. We write $[x]_N$ for reduction modulo $N$, with values in $\{0,\ldots,N-1\}$. The mod-two generators are
\begin{equation}
\iota_{2,i}=[a_i]_2\,,\qquad
\iota_{3,i}=\left[\frac{\mathrm da_i}{N_i}\right]_2\,.
\label{eq:nogo-generator-convention}
\end{equation}
Here $\iota_{3,i}$ is the mod-two reduction of the integral Bockstein $\beta_{N_i}[a_i]$. In general, $\beta_N[a]$ is represented by $\mathrm da/N$, with $\mathrm d$ evaluated on the integer lift of the mod-$N$ cocycle $a$. We write $\beta=\beta_2$. Since the first Steenrod square is the mod-two Bockstein, the definitions imply
\begin{equation}
\Sq^1\iota_{2,i}
=\left[\frac{\mathrm da_i}{2}\right]_2
=\frac{N_i}{2}\iota_{3,i}\,,
\end{equation}
where the equality holds in cohomology and the coefficient is reduced modulo two. Thus, $\iota_{3,i}=\Sq^1\iota_{2,i}$ for $N_i=2\pmod4$, whereas $\Sq^1\iota_{2,i}=0$ for $N_i=0\pmod4$. The universal class $\iota_{3,i}$ remains nonzero in both cases. For a single cyclic factor, we suppress the factor index and write $\iota_2$ and $\iota_3$. For the coefficient maps and the nonvanishing of this class, see Appendix~\ref{app:31d-cohomology}.

\paragraph{$2+1$D.}
There is no Majorana-chain decoration since $H^1(X;\Ztwo)=0$. The complex-fermion decoration obeys
\begin{equation}
\mathrm dn_2=0\,,\qquad
\mathrm d\nu_3=\frac12n_2\cupp n_2\pmod1\,.
\label{eq:21d-untwisted-obstruction}
\end{equation}
The coefficient map into $H^4(X;\RZ)$ is injective, and the mod-two cohomology ring has no zero divisors. Hence, $[n_2]=0$. Furthermore, $H^3(X;\RZ)=0$, and hence the full response classification is trivial. The integral groups and coefficient injection are given in Eqs.~\eqref{eq:app31d-product-integral-groups} and \eqref{eq:app31d-coefficient-injection}.

Every nonzero $[n_2]$ nevertheless gives a complex-fermion ASPT on the boundary of the $3+1$D bosonic state
\begin{equation}
 \nu_4=\frac12n_2\cupp n_2\,.
 \label{eq:21d-aspt-bulk}
\end{equation}
The minimal example is $G=\Z_2$ and $n_2=\iota_2$. Its obstruction $[\iota_2^2/2]$ is nonzero, and hence no $\nu_3$ makes the boundary an independent $2+1$D FSPT. The same boundary decoration trivializes the bulk phase through the trivialization relation in Eq.~\eqref{eq:31d-split-classification} below. Keeping the boundary gives the ASPT state. This is the $2+1$D instance of the higher-form $\Sq^2$ anomaly of the fermionization sign~\cite{GaiottoKapustin2016}.

\paragraph{$3+1$D.}
\label{subsec:31d-no-go}

The remaining decorations are the Majorana $n_2$ and complex fermion $n_3$. The polynomial algebra $H^*(B^2G,\Z_2)$ has no zero divisors~\cite{Cartan1955ModTwo,HatcherSpectralSequences}. With the twist $\omega_2=0$, the Majorana parity equation is $\mathrm dn_3=n_2\cupp n_2$. It forces $[n_2]^2=0$ and hence $[n_2]=0$. After trivializing this exact decoration with its compensating higher cochains, the complex-fermion obstruction is $\frac12\Sq^2[n_3]$. The Adem and instability identities give
\begin{equation}
 \bigl[\beta(\Sq^2[n_3])\bigr]_2
 =\Sq^1\Sq^2[n_3]=\Sq^3[n_3]=[n_3]^2\,.
 \label{eq:31d-no-go-bockstein}
\end{equation}
Thus, every nonzero $[n_3]$ is obstructed as well.
A lower-dimensional complex-fermion decoration $x\in H^2(X,\Z_2)$ trivializes the bosonic phase
\begin{equation}
 \tfrac12x^2\sim0\,,
 \label{eq:31d-split-classification}
\end{equation}
and the remaining bosonic phases form the stacking group $\mathcal F(G,0)$. For $G=\prod_i\Z_{N_i}$,
\begin{equation}
 \mathcal F(G,0)
 \cong\prod_i\Z_{N_i}\times
 \prod_{i<j}\Z_{\gcd(N_i,N_j)}\,.
 \label{eq:31d-split-product}
\end{equation}
Thus, the decoration equations eliminate the fermionic layers but leave these bosonic responses. The bordism calculation in the next subsection gives the same classification, as the Pontryagin dual of the group in Eq.~\eqref{eq:app-nogo-groups}.

The obstructed $3+1$D decorations likewise give ASPT boundaries of $4+1$D bulks. A Majorana boundary $n_2$ trivializes the complex-fermion decoration ${n_4=n_2\cupp n_2}$ together with the phase in Eq.~\eqref{eq:41d-oneform-full-coboundary}. A complex-fermion boundary $n_3$ trivializes the bosonic phase $\nu_5=\frac12\Sq^2n_3$, which gives the trivialization relation in Eq.~\eqref{eq:41d-untwisted-bosonic} below. Both obstructions are nonzero for every nonzero decoration class. For $G=\Z_2$, the minimal boundary decorations are $n_2=\iota_2$ and $n_3=\iota_3$, respectively.

\paragraph{$4+1$D.}
All four layers must be included, namely the integer $p+ip$ decoration $n_2$, the Majorana-chain decoration $n_3$, the complex-fermion decoration $n_4$, and the phase $\nu_5$~\cite{Ren4DFSPT2026,RenFSPTAHSS}. Since $H^2(X;\Z)=H^1(X;\Z)=0$, the integer decoration is removable and leaves no residual degree-one integer class. The next equation is $\mathrm dn_4=\Sq^2n_3$. The classes $\Sq^2\iota_{3,i}$ are nonzero and independent, and hence $[n_3]=0$. After trivializing this decoration, $n_4$ is closed and its obstruction is $\frac12\Sq^2[n_4]$.

The degree-six coefficient map into $\RZ$ kills products of the degree-three generators, while it is injective on cubic monomials in the degree-two generators, as shown in Eq.~\eqref{eq:app41d-degree-six-kernel}. Cartan's formula for $\Sq^2$, followed by this coefficient map, sends each mixed quadratic monomial to an independent nonzero sum of cubic monomials, while every square maps to zero. Thus, the obstruction-free degree-four classes are precisely the squares,
\begin{equation}
\begin{aligned}
&\ker\!\left[\tfrac12\Sq^2:H^4(X;\Ztwo)\to H^6(X;\RZ)\right]\\
&\qquad=\{x^2:x\in H^2(X;\Ztwo)\}\,.
\end{aligned}
\label{eq:41d-untwisted-kernel}
\end{equation}
The same kernel will also be recovered from the bordism exactness in Eq.~\eqref{eq:nogo-degree-five-sequence} below. Each square is trivialized by a degree-two boundary Majorana-chain decoration, together with its bosonic-phase correction. The full correction and its coboundary, valid also with a twist, are given in Appendix~\ref{app:41d-finite-oneform}. There is therefore no surviving fermionic layer. A degree-three complex-fermion decoration $c\in H^3(X;\Ztwo)$ trivializes the bosonic phase $\frac12\Sq^2c$,
\begin{equation}
\tfrac12\Sq^2c\sim0\,,
\label{eq:41d-untwisted-bosonic}
\end{equation}
and the remaining bosonic phases form the stacking group $\mathcal F_{4+1}(G,0)\cong\prod_{i<j}\Z_{\gcd(N_i,N_j)}$.
The bosonic relations are derived in Appendix~\ref{app:41d-finite-oneform}. In particular, a single cyclic group has no response in this dimension, whereas products can have nontrivial bosonic responses.

\subsubsection{Higher $k$-form symmetry}
\label{subsec:higherform-nogo}
\label{thm:higherform-nogo}

For a pure $k$-form symmetry with $k\geqslant2$, set $X=B^{k+1}G$. The space $X$ is $k$-connected, and hence $H^2(X,\Ztwo)=0$ forces the lift $\omega_2$ to vanish. In $3+1$D, connectivity removes the integer $p+ip$ and Majorana-chain decorations, leaving $(n_3,\nu_4)$. In $4+1$D we start with all four layers $(n_2,n_3,n_4,\nu_5)$. Here $H^2(X,\Z)=0$ removes the integer $n_2$ with the corresponding higher-degree cochain shifts, and $H^1(X,\Z)=0$ leaves no residual degree-one integer class. For a 2-form symmetry, the remaining decorations are the Majorana $n_3$ and complex fermion $n_4$. For a 3-form symmetry, $H^3(X,\Z_2)=0$ removes the Majorana layer as well.

\paragraph{$3+1$D 2-form symmetry.}
Write $G=\prod_i\Z_{N_i}$ and let $a_i$ be the degree-three symmetry cocycle for each factor. For each even $N_i$, define
\begin{equation}
 \iota_{3,i}=[a_i]_2\,,\qquad
 \iota_{4,i}=[\beta_{N_i}a_i]_2\,,\qquad
 \beta_{N_i}a_i=\frac{\mathrm da_i}{N_i}\,.
 \label{eq:higherform-nogo-generators}
\end{equation}
These give the complete degree-three and degree-four mod-two bases on $X=B^3G$~\cite{Cartan1955ModTwo,HatcherSpectralSequences}. The complex-fermion obstruction is $\frac12\Sq^2[n_3]$~\cite{Ren3DFSPT2026,RenFSPTAHSS}. The integral class detecting this obstruction has mod-two reduction
\begin{equation}
 \bigl[\beta\Sq^2[n_3]\bigr]_2
 =\Sq^1\Sq^2[n_3]=[n_3]^2\ne0
 \quad\text{if }[n_3]\ne0\,.
 \label{eq:higherform-nogo-degree-three-detection}
\end{equation}
The last step uses the polynomial mod-two cohomology ring.
Thus, every nonzero decoration is obstructed.
Since $H^4(X,\RZ)=0$, the bosonic layer is trivial.

Each nonzero $[n_3]$ instead defines a complex-fermion ASPT with $4+1$D bosonic bulk $\nu_5=\frac12\Sq^2n_3$. The minimal example is the 2-form group $\Z_2$ with $n_3=\iota_3$. These boundary decorations give the trivializations in Eq.~\eqref{eq:higherform-nogo-bosonic-quotient} below.

\paragraph{$4+1$D 2-form symmetry.}
The Majorana equation is $\mathrm dn_4=n_3\cupone n_3$~\cite{Ren4DFSPT2026,RenFSPTAHSS}.
Eq.~\eqref{eq:higherform-nogo-degree-three-detection} also proves that $\Sq^2[n_3]\ne0$ for nonzero $[n_3]$, and hence this layer is obstructed.
After its trivialization, $n_4$ is closed and its obstruction is $\frac12\Sq^2[n_4]$.
For each basis element in Eq.~\eqref{eq:higherform-nogo-generators},
\begin{equation}
 [\beta\Sq^2\iota_{4,i}]_2=\Sq^3\iota_{4,i}\ne0\,.
 \label{eq:higherform-nogo-degree-four-detection}
\end{equation}
The resulting classes are independent across cyclic factors, and hence every nonzero $n_4$ is obstructed. In particular, for $\Z_4$ the equation $\Sq^1\iota_3=0$ does not remove the Bockstein class $\iota_4=[\beta_4a]_2$, whose $\Sq^3\iota_4$ remains nonzero, as shown in Eq.~\eqref{eq:app-higherform-general-steenrod}.

Before imposing the fermionic trivializations, the bosonic responses are classified by $H^5(X;\RZ)\cong\Hom(G,\Z_2)$. However, a closed boundary complex-fermion decoration $v\in H^3(X,\Z_2)$ gives the trivialization~\cite{Ren4DFSPT2026,RenFSPTAHSS}
\begin{equation}
 \tfrac12\Sq^2v\sim0\,.
 \label{eq:higherform-nogo-bosonic-quotient}
\end{equation}
Eq.~\eqref{eq:higherform-nogo-degree-three-detection} shows that distinct boundary decoration classes produce distinct bosonic trivializations. The boundary decoration group has the same order as $H^5(X;\RZ)$, and hence these decorations trivialize the entire bosonic layer.

\paragraph{$4+1$D 3-form symmetry.}
Now $a_i$ has degree four, and the complex-fermion candidates are the fundamental classes $\iota_{4,i}=[a_i]_2$ on $X=B^4G$. Their $\Sq^3\iota_{4,i}$ are again nonzero and independent, and hence Eq.~\eqref{eq:higherform-nogo-degree-four-detection} rules out every nonzero decoration. Finally, $H^5(X,\RZ)=0$. For the bosonic cohomology groups used in the 2-form and 3-form calculations, see Eq.~\eqref{eq:app-higherform-nogo-bosonic}, which follows from the integral homology calculation~\cite{Cartan1955Integral}.

These calculations establish the finite-group no-go results through $4+1$D directly from the obstruction equations and trivialization relations. They also identify the obstructed decorations that remain as ASPT boundaries and determine which bosonic responses survive.

\subsection{Spin bordism and the no-go theorem}
\label{subsec:nogo-bordism-argument}
\label{subsec:higherform-response-convention}
The cochain calculations above explain how the fermionic layers disappear through $4+1$D. Using spin bordism, we now establish the general range of this exclusion.

\begin{theorem}[No-go theorem for untwisted higher-form symmetry]
\label{thm:higherform-low-dimensional-nogo}
A finite Abelian pure $k$-form symmetry with $k\geqslant1$ and $\omega_2=0$ supports no intrinsically fermionic SPT phase in spacetime dimensions $D\leqslant k+4$. Bosonic responses to the symmetry background may remain nontrivial.
\end{theorem}

The cochain responses discussed previously have a natural interpretation in terms of spin bordism~\cite{brumfiel2016pontrjagin,brumfiel2018pontrjagin}. We first introduce the geometric structures and the homological Atiyah--Hirzebruch spectral sequence (AHSS) used below and in the twisted analysis of Sec.~\ref{sec:31d-solutions}.

On a manifold $M$, the cohomology class of a flat discrete $k$-form background is equivalently a homotopy class of maps $f:M\to X$, with $X$ given in Eq.~\eqref{eq:higherform-background-space}. For discrete 1-form symmetry, the fermionic lift is specified by $\omega_2\in H^2(B^2G,\Ztwo)=\Hom(G,\Ztwo)$. This is the cohomological description of the homomorphism used in the local symmetry operators of Sec.~\ref{subsec:21d-oneform-symmetry}. We use the same symbol for this class and its cocycle representative.

Let $M$ be a closed oriented spacetime manifold of dimension $D=d+1$, and let $f:M\to X$ specify the topological class of the background gauge field.
For $\omega_2=0$, an ordinary spin structure exists precisely when the second Stiefel--Whitney class $w_2(TM)\in H^2(M;\Ztwo)$ vanishes.
A spin structure includes a choice of trivialization of this obstruction, rather than only the condition $w_2(TM)=0$.
Equipping $M$ with such a structure independently of $f$ gives the configurations classified by the spin bordism group $\Omega_D^{\Spin}(X)$.
Two such configurations are bordant if their disjoint union, with one orientation reversed, bounds a compact $(D+1)$-dimensional manifold over which both the map and spin structure extend.
Disjoint union defines the group operation.
For a nonzero lift $\omega_2$, the corresponding existence condition is
\begin{equation}
w_2(TM)+f^*\omega_2=0\quad\text{in }H^2(M;\Ztwo)\,.
\label{eq:higherform-twisted-spin-condition}
\end{equation}
An $\omega_2$-twisted spin structure is a choice of trivialization of this combined obstruction. Thus, $w_2(TM)$ need not vanish by itself as it can be canceled by the symmetry twist $f^*\omega_2$. For 1-form symmetry, let $a$ denote the background two-cocycle. The trivialization is a $\Z_2$-valued one-cochain with coboundary $w_2(TM)+\omega_2(a)$. Under $a\mapsto a+\mathrm d\lambda$, we add $\omega_2(\lambda)$ to this cochain. For closed $\lambda$, the background remains fixed and the spin structure is unchanged precisely when $\omega_2(\lambda)$ is exact. Bordisms must extend this chosen trivialization as well as the map $f$. We denote the resulting group by $\Omega_D^{\mathrm{twSpin}}(X)$, leaving the fixed lift implicit. When $\omega_2=0$, it reduces to $\Omega_D^{\Spin}(X)$.

To relate bordism to the classification of invertible phases, we identify phases connected by a continuous, symmetry-preserving deformation that keeps the bulk gap open. The deformation classification of invertible field theories is formulated using the Anderson dual of the corresponding bordism spectrum. Its universal coefficient sequence combines the torsion information in degree $D$ with integer-valued invariants arising from the free part of bordism in degree $D+1$~\cite{FreedHopkins2021}.

A bordism-invariant topological response assigns a $\Uone$ phase to each bordism class, with disjoint union corresponding to multiplication of phases. These assignments form the Pontryagin dual of the bordism group. To isolate symmetry-dependent responses, we normalize the response to be trivial on ordinary spin manifolds with the background gauge field turned off. We keep this normalization fixed throughout any deformation relating two such responses. We implement this condition by setting the bordism classes represented by these ordinary spin manifolds to zero. Throughout this paper, we call the resulting group reduced bordism. In the untwisted case, the ordinary spin contribution forms a direct summand, and this definition agrees with ordinary reduced spin bordism.

For the twisted case, equipping an ordinary spin manifold with the trivial background gauge field defines the map
\begin{equation}
\begin{aligned}
 i_D:\Omega_D^{\Spin}(\pt)&\longrightarrow\Omega_D^{\mathrm{twSpin}}(X)\,,\\
 [M]&\longmapsto[M,a=0]\,.
\end{aligned}
\label{eq:higherform-spin-image}
\end{equation}
We therefore define the reduced twisted spin bordism group $\widetilde\Omega_D^{\mathrm{twSpin}}(X)$ by imposing
\begin{equation}
 [M,a=0]\sim0
 \label{eq:higherform-reduced-quotient}
\end{equation}
in $\Omega_D^{\mathrm{twSpin}}(X)$ for every closed spin manifold $M$. A tilde on a bordism group will denote this removal of the ordinary spin contribution.

The AHSS organizes the calculation using the skeletal filtration of $X$, obtained by successively including cells of increasing dimension.
We use its homological version to compute bordism.
For the simply connected classifying spaces considered here, its $E^2$ page is ordinary homology with coefficients in $\Omega_q^{\Spin}(\pt)$,
\begin{equation}
E^2_{p,q}=H_p(X;\Omega_q^{\Spin}(\pt))
\ \Longrightarrow\ \Omega_{p+q}^{\mathrm{twSpin}}(X)\,,
\label{eq:higherform-bordism-ahss}
\end{equation}
with differentials
\begin{equation}
d^r:E^r_{p,q}\longrightarrow E^r_{p-r,q+r-1}\,.
\label{eq:higherform-bordism-differential}
\end{equation}
The untwisted and twisted calculations have the same coefficient groups on the $E^2$ page. The lift enters the differentials and can change the surviving groups and extensions. In the untwisted case, the map that forgets the background is the identity on the ordinary spin contribution, and hence all differentials into the $p=0$ column vanish. With a nonzero twist, these differentials can be nonzero. Each successive page is obtained by quotienting the kernel of the outgoing differential by the image of the incoming differential~\cite{HatcherSpectralSequences}.

These differentials encode the counterparts of the obstructions and trivializations in the cochain construction.
On the response side, the cohomological AHSS has outgoing differentials that obstruct candidate decorations and incoming differentials that identify decorations with the trivial state~\cite{Gaiotto2019}.
We write $E_r^{p,q},d_r$ for its pages and differentials, and $E^r_{p,q},d^r$ for the homological calculation above. The page index distinguishes these differentials from the cochain differential $\mathrm d$.
In finite torsion sectors, Pontryagin duality relates the two descriptions and reverses the arrows.
Thus, an incoming bordism differential is dual to a response obstruction, while an outgoing bordism differential is dual to a response trivialization.

After all differentials have been taken into account, the entries $E^\infty_{p,D-p}$ with $p>0$ are the successive quotients of a filtration of the reduced bordism group. For finite $G$, the integral homology of $B^{k+1}G$ is finite in every positive degree. Hence, the reduced bordism groups are finite, and there is no additional integer contribution from degree $D+1$. The Pontryagin duals of the surviving entries give the response layers. In particular, the $q=1$ and $q=2$ rows detect the complex-fermion and Majorana-chain layers, respectively, and $q=0$ gives the bosonic response layer. These layers need not be direct factors of the full stacking group. The remaining extensions are determined by geometric bordism arguments or by the explicit cochain stacking rules.

\subsubsection{1-form symmetry}
\label{subsec:nogo-ordinary}
We now apply this framework to untwisted 1-form symmetry (see Ref.~\cite{WanWang2019HigherAnomalies} for the $G=\Z_2$ case in the bordism formalism). With the decomposition in Eq.~\eqref{eq:nogo-G}, the classifying space is
\begin{equation}
X=B^2G\simeq\prod_i B^2\Z_{N_i}\,.
\label{eq:nogo-space}
\end{equation}
For each even cyclic factor, we use the generators $\iota_{2,i}$ and $\iota_{3,i}$ of Eq.~\eqref{eq:nogo-generator-convention}. Since the spin structure is independent of the background gauge field, the AHSS takes the form
\begin{equation}
E^2_{p,q}=H_p(X;\Omega_q^{\Spin}(\pt))
\ \Longrightarrow\ \Omega_{p+q}^{\Spin}(X)\,,
\label{eq:nogo-ahss}
\end{equation}
with differentials
\begin{equation}
d^r:E^r_{p,q}\longrightarrow
E^r_{p-r,q+r-1}\,.
\label{eq:nogo-homological-differential}
\end{equation}
To determine reduced bordism, we follow the $p>0$ entries of this untwisted AHSS to $E^\infty$.

To prove the no-go statement, it suffices to examine the $d^2$ maps starting on the $q=0$ and $q=1$ rows. In the untwisted case, these maps are dual to $\Sq^2$, with reduction of integral homology modulo two for maps starting on the $q=0$ row. We can therefore determine them by pairing the $\Sq^2$ images of the cohomology generators with the appropriate cycles. For the pairing formulas and integral cycles, see Appendix~\ref{app:cohomology-integral-pairings}.

Using these differentials, we will show that
\begin{equation}
E^\infty_{p,q}(B^2G)=0\,,
\qquad p,q>0\,,\quad p+q\leqslant5\,.
\label{eq:nogo-vanishing}
\end{equation}
We can also see why there is no integer $p+ip$ layer by examining the $q=4$ row in bordism degree $D+1$. For spacetime dimensions three through five, the relevant entries have $p=0,1,2$, respectively. The $p=0$ entry represents only the symmetry-independent spin contribution, while $E^2_{1,4}=H_1(B^2G;\Z)=0$ and $E^2_{2,4}=H_2(B^2G;\Z)\cong G$ has no free part.

\begin{proof}[Proof of Theorem~\ref{thm:higherform-low-dimensional-nogo} for 1-form symmetry]
We first identify the entries that could contribute a fermionic layer. The space $X$ is simply connected, and the coefficient groups $\Omega_q^{\Spin}(\pt)$ for $q=0,\ldots,5$ are $\Z,\Ztwo,\Ztwo,0,\Z,0$, respectively. Simple connectivity eliminates the $p=1$ column. Thus, through total degree four, only $E^2_{2,1}$, $E^2_{3,1}$, and $E^2_{2,2}$ can contribute to a fermionic layer of the reduced group. Each is the target of an incoming differential:
\begin{equation}
\begin{aligned}
d^2 &: H_4(X;\Z)\longrightarrow H_2(X;\Ztwo)\,,\\
d^2 &: H_5(X;\Z)\longrightarrow H_3(X;\Ztwo)\,,\\
d^2 &: H_4(X;\Ztwo)\longrightarrow H_2(X;\Ztwo)\,.
\end{aligned}
\label{eq:nogo-three-maps}
\end{equation}
To show that these entries disappear on the next page, we must check that the incoming maps reach every target class. The first and third maps are dual to the squares $\Sq^2\iota_{2,i}=\iota_{2,i}^2$. Each square pairs nontrivially with the reduction of an integral four-cycle on its cyclic factor, and hence both maps are surjective. For the second map, $\Sq^2$ of each degree-three generator pairs nontrivially with an integral five-cycle reduced modulo two. Under the inclusion of each cyclic factor into the product, the corresponding cycle pairs trivially with the classes from all other factors. Hence, the second map is also surjective. For the explicit cycles and pairings, see Appendix~\ref{app:nogo-bordism}.

In total degree five, simple connectivity and the vanishing of the $q=3,5$ coefficient groups leave only $E^2_{3,2}$ and $E^2_{4,1}$. The Majorana entry $E^2_{3,2}$ receives a differential dual to $\Sq^2:H^3(X;\Ztwo)\to H^5(X;\Ztwo)$. The nonzero images of the degree-three generators are independent under restriction to the factors. This makes $\Sq^2$ injective, its dual differential surjective, and $E^3_{3,2}=0$.

For the complex-fermion entry $E^2_{4,1}$, both an incoming and an outgoing differential matter. A surviving class would have to lie in the kernel of the outgoing map without belonging to the image of the incoming map. We therefore need exactness at the middle term of
\begin{equation}
H_6(X;\Z)\xrightarrow{d^2}H_4(X;\Ztwo)
\xrightarrow{d^2}H_2(X;\Ztwo)
\label{eq:nogo-degree-five-sequence}
\end{equation}
To establish this, we pull back to a product of $\mathbb{CP}^\infty$ factors using the reduction maps $\Z\to\Z_{N_i}$ for even $N_i$. This pullback preserves the degree-two and degree-four mod-two cohomology, while the test space has enough integral six-cycles to detect every mixed quadratic monomial after applying $\Sq^2$. The only degree-four classes that annihilate the incoming image are therefore the squares. These are exactly the image of the operation dual to the outgoing differential, which proves the required exactness. For the full pairing argument, see Appendix~\ref{app:nogo-degree-five}. Hence, $E^3_{4,1}=0$ as well. Since all candidate entries are already zero on the $E^3$ page, none can reappear on a later page, and Eq.~\eqref{eq:nogo-vanishing} follows.

Since the integer $p+ip$ contribution also vanishes, only the bosonic layer can survive through $4+1$D. For the identification of the surviving responses with bosonic cohomology classes, see Appendix~\ref{app:nogo-bosonic}.
\end{proof}

\subsubsection{Higher $k$-form symmetry}
\label{subsec:higherform-bordism}

For a pure $k$-form symmetry, $k\geqslant2$, the classifying space is
\begin{equation}
B^{k+1}G\simeq\prod_i B^{k+1}\Z_{N_i}\,.
\label{eq:nogo-higher-background}
\end{equation}
Each cyclic factor has a degree-$(k+1)$ background cocycle. The product is $k$-connected, and hence its reduced homology vanishes through degree $k$. The uniform result is
\begin{equation}
E^\infty_{p,q}(B^{k+1}G)=0\,,
\qquad p,q>0\,,\quad p+q\leqslant k+4\,.
\label{eq:nogo-general-range}
\end{equation}
This generalizes Eq.~\eqref{eq:nogo-vanishing} from the $k=1$ case to all $k\geqslant1$.

\begin{proof}[Proof of Theorem~\ref{thm:higherform-low-dimensional-nogo} for $k\geqslant2$]
Since the classifying space is $k$-connected, a nonzero entry with $p>0$ must have $p\geqslant k+1$. The $q=3$ coefficient group vanishes, and the rows with $q\geqslant4$ cannot contribute below total degree $k+5$. Thus, only the $q=1,2$ rows need to be examined through $D=k+4$, leaving the following five candidates:
\begin{equation}
\begin{array}{c|c}
D&\text{Candidates}\\ \hline
k+2&E^2_{k+1,1}\\
k+3&E^2_{k+2,1}\,,\ E^2_{k+1,2}\\
k+4&E^2_{k+3,1}\,,\ E^2_{k+2,2}
\end{array}
\label{eq:nogo-higher-candidates}
\end{equation}
The first three entries are removed by incoming $d^2$ maps, following the same pairing argument as in the 1-form case. For each even cyclic factor, the relevant generators are the mod-two reduction of the background cocycle in degree $k+1$ and the mod-two reduction of its integral Bockstein in degree $k+2$. Their $\Sq^2$ images have independent nonzero pairings with source cycles, including reductions of integral cycles for the two maps starting on the $q=0$ row. The images of these cycles under $d^2$ span each target, which proves surjectivity of all three maps. For the explicit cycles and pairings, see Appendix~\ref{app:higherform-nogo}.

In the last line of Eq.~\eqref{eq:nogo-higher-candidates}, the complex-fermion entry $E^2_{k+3,1}$ is removed by its outgoing differential, since every degree-$(k+3)$ mod-two cohomology class is the $\Sq^2$ image of a degree-$(k+1)$ class. Indeed, $\Sq^1$ vanishes on the degree-$(k+2)$ generators since they lift to integral classes. Mixed products cannot occur in degree $k+3$ since $2(k+1)>k+3$. Thus, $\Sq^2:H^{k+1}\to H^{k+3}$ is an isomorphism, and the dual outgoing $d^2$ is injective. Its target is an $E^2$ entry. The fact that this target also disappears on the next page does not prevent the differential from removing the source.

The remaining Majorana entry $E^2_{k+2,2}$ receives a differential dual to $\Sq^2$ on the degree-$(k+2)$ generators. Their independent nonzero images make this incoming differential surjective. All five candidates therefore vanish on the $E^3$ page, which proves Eq.~\eqref{eq:nogo-general-range}. Together with the 1-form case, this establishes that only the bosonic layer can survive for untwisted finite Abelian symmetry throughout $D\leqslant k+4$.
\end{proof}

At $D=k+5$, the $q=4$ row first becomes accessible, and hence the preceding argument does not establish vanishing beyond $D=k+4$. Nontrivial fermionic layers can indeed occur in higher dimensions. For an explicit example, we compute the spin bordism of the untwisted $\Z_2$ 1-form symmetry through degree nine in Appendix~\ref{app:ordinary-bordism} and identify its first surviving fermionic layer beyond the no-go range.

For $D\leqslant k+4$, we can further determine whether the bosonic layer survives. At the smallest allowed spacetime dimension $D=k+1$, this layer gives the full classification
\begin{equation}
H^D(B^{k+1}G;\RZ)=\Hom(G,\RZ)\,.
\label{eq:higherform-nogo-top-degree}
\end{equation}
Thus, a nontrivial bosonic layer can survive. For example, $G=\Z_N$ gives a $\Z_N$ classification. For $k\geqslant2$, however, the entire symmetry-dependent classification vanishes in the next two spacetime dimensions, $D=k+2$ and $D=k+3$, since
\begin{equation}
\begin{aligned}
\widetilde\Omega_{k+2}^{\Spin}(B^{k+1}G)&=0\,,\\
\widetilde\Omega_{k+3}^{\Spin}(B^{k+1}G)&=0\,.
\end{aligned}
\label{eq:higherform-nogo-bordism}
\end{equation}
For a proof of this stronger vanishing result, see Appendix~\ref{app:higherform-bosonic}. In particular, finite 2-form symmetry in $3+1$D and $4+1$D, and finite 3-form symmetry in $4+1$D, support no nontrivial symmetry-dependent SPT phase even in the bosonic layer, after accounting for trivializations by fermionic decorations. At $D=k+4$, the no-go theorem still excludes independent fermionic layers, but the bosonic layer may remain.

\section{Classification of Twisted 1-Form FSPTs in $3+1$D}
\label{sec:31d-solutions}

After considering untwisted higher-form symmetry in Sec.~\ref{sec:nogo-oneform}, we now turn to the twisted case. For pure $k$-form symmetry with $k\geqslant2$, connectivity gives $H^2(B^{k+1}G;\Ztwo)=0$, and hence only 1-form symmetry can admit a nonzero twist. For finite Abelian symmetry, the only surviving fermionic layers through $4+1$D occur in $3+1$D. In $2+1$D the candidate decoration is trivialized by local Majorana loops, while in $4+1$D all fermionic decorations, including the integer $p+ip$ layer, are obstructed or removable.

To construct the surviving phases, we return to the local symmetry actions and consistency equations derived in Sec.~\ref{sec:oneform-lattice}. We begin with the twisted $\Z_2$ Majorana root state and its stacking relations. The $\Z_4$ and $\Z_8$ examples then show how the surviving decorations and their stacking extensions change with the symmetry group. We extend these constructions to general finite Abelian symmetry and then use twisted spin bordism to establish the completeness of the response classification.

We write $X=B^2G$ and first take $G$ to be finite Abelian. We denote the stacking group by $\mathcal F(G,\omega_2)$, with the trivializations and response convention of Sec.~\ref{subsec:higherform-response-convention}.

\subsection{Cochain construction and stacking}
\label{subsec:31d-cochain-realization}

We specify the decoration data and phase amplitudes that, together with the local symmetry operators in Sec.~\ref{sec:31d-oneform}, define the lattice states. The lattice calculation reproduces the obstruction equations of Ref.~\cite{Ren3DFSPT2026} on $B^2G$, including the terms containing $\omega_2$. We use the stacking formulas of the same reference with $n_3$ the physical complex-fermion occupation and $\nu_4$ in the cochain convention of Eq.~\eqref{eq:31d-summary-phase}. We use the integer lifts, coefficient reductions, and explicit cochain operations specified in Appendix~\ref{app:31d-cochain-conventions}. The coefficient maps are summarized in Appendix~\ref{app:31d-cohomology}.

\label{subsec:31d-cochain-data}

The fermionic symmetry is specified by the 2-cocycle
\begin{equation}
 \omega_2\in H^2(X,\Z_2)=\Hom(G,\Z_2)\,.
 \label{eq:31d-parity-character-classification}
\end{equation}
There is no symmetry-dependent $p+ip$ decoration since $H^1(X,\Z)=0$. The remaining data are $(n_2,n_3,\nu_4)$, where $n_2$ decorates Majorana chains, $n_3$ decorates complex fermions, and $\nu_4$ is the bosonic phase. We use additive phases $\nu_4\in C^4(X,\RZ)$ below. The equations derived from the lattice construction are
\begin{align}
 \mathrm dn_2&=0\,,\label{eq:31d-solution-closed}\\
 \mathrm dn_3&=n_2\cupp n_2+\omega_2\cupp n_2\pmod2\,,
 \label{eq:31d-solution-parity}\\
 \mathrm d\nu_4&=\mathcal O_5[n_2,n_3;\omega_2]\pmod1\,.
 \label{eq:31d-solution-phase}
\end{align}
Changing a lower decoration representative requires a compensating change of the higher data, as in the $0$-form construction. For the cochain reductions that exclude independent fermionic layers in $2+1$D and $4+1$D, see Appendix~\ref{app:cochain-nogo}.

A root state represents a generator of a decoration layer. States that realize the same generator can differ by phases from layers of higher cochain degree. The stacking order of a state is the smallest positive number of copies needed to obtain the trivial phase. If no such number exists, the state has infinite order. Among states representing the same generator, we choose one of smallest stacking order.

\subsubsection{Twisted $\mathbb Z_2$ 1-form FSPT}
\label{subsec:31d-z2-solution}

We begin with the simplest Majorana lattice state. For twisted $\Z_2$ symmetry, stacking two copies gives a complex-fermion state, four copies give a bosonic state, and sixteen copies give the trivial phase. We construct the decoration data and phase amplitudes that realize these relations.

Take $G=\Z_2$ and $\omega_2=\iota_2$, where $\iota_2$ generates $H^2(B^2\Z_2,\Z_2)$.
We choose the simplicial representative $\iota_2(012)=a_{012}$, which reads the gauge-field value in $\Z_2$ on a triangle.
Every background class on a spacetime $M$ is the pullback of this generator along a classifying map $M\to B^2\Z_2$~\cite{Hatcher2002AT}.
The degree-three generator is $\iota_3=\Sq^1\iota_2$, for which we choose the explicit representative
\begin{equation}
 \iota_3=\iota_2\cupone \iota_2\,.
 \label{eq:31d-binary-carry}
\end{equation}
Thus, $\iota_2$ and $\iota_3$ are the possible Majorana-chain and complex-fermion decorations. Appendix~\ref{app:31d-cohomology} defines these generators for all cyclic groups, and Appendix~\ref{app:cohomology-operations} gives the operations relating them.

To write the phase amplitudes, we use the integer Pontryagin cochain
\begin{equation}
 \mathfrak P(a)=a\cupp a+a\cupone\mathrm da\,,
 \label{eq:app31d-pontryagin-cochain}
\end{equation}
where $a$ on the right-hand side is the canonical integer lift of the degree-two symmetry cocycle, taking values in $\{0,1\}$.
For $a=\iota_2$, reducing $\mathfrak P(a)$ modulo four gives the Pontryagin-square cocycle. When dividing by eight or sixteen below, we use the integer value of $\mathfrak P(a)$.

The Majorana, complex-fermion, and bosonic root states are
\begin{equation}
 \begin{array}{c|c|c|c|c}
 \text{root state}&n_2&n_3&\nu_4&\text{order}\\ \hline
 \text{Majorana}&\iota_2&0&\frac3{16}\mathfrak P(\iota_2)+\frac12\iota_3\cupone\iota_2&16\\
 \text{complex fermion}&0&\iota_3&-\frac18\mathfrak P(\iota_2)&8\\
 \text{bosonic}&0&0&-\frac14\mathfrak P(\iota_2)&4
 \end{array}
 \label{eq:31d-z2-roots}
\end{equation}
Each row is a complete solution and represents one root state, which we name by its leading layer. Two copies of the Majorana root state give the complex-fermion root state, two copies of the complex-fermion root state give the bosonic root state $\nu_4 = -\frac14\mathfrak P(\iota_2)$, and the bosonic root state has order four. We now verify the solutions and show why these relations give $\Z_{16}$.

\paragraph{Solving the obstruction.}
The complex-fermion obstruction is integrated by the Pontryagin cochain:
{\medmuskip=2mu \thickmuskip=3mu
\begin{equation}
 \begin{aligned}
 \mathcal O_5^c
 &=\frac12\bigl(\iota_2\cupp \iota_3+\iota_3\cupone \iota_3\bigr)=\mathrm d\!\left[-\frac18\mathfrak P(\iota_2)\right]\pmod1\,.
 \end{aligned}
 \label{eq:31d-C-obstruction}
\end{equation}
}
For the Majorana root state, $n_2=\omega_2=\iota_2$ cancels the two terms in the parity equation and allows $n_3=0$. Evaluating the 0-form obstruction of Ref.~\cite{Ren3DFSPT2026} on these data gives
\begin{equation}
 \mathcal O_5^\gamma
 =\frac3{16}\mathrm d\mathfrak P(\iota_2)
  +\frac12(\iota_2^2)\cupthree(\iota_2^2)\pmod1\,.
 \label{eq:31d-current-M-obstruction}
\end{equation}
The cochain Cartan identity gives
\begin{equation}
 \mathrm d(\iota_3\cupone \iota_2)=(\iota_2^2)\cupthree(\iota_2^2)\pmod2\,,
 \label{eq:31d-y-transgression}
\end{equation}
which proves the displayed Majorana solution. The bosonic root state is closed since $\mathrm d\mathfrak P(\iota_2)$ is divisible by four. For the derivation with signed integer cups and the factor $3/16$ in the chosen Adem convention, see Appendix~\ref{app:31d-representative}.

\paragraph{Stacking and nontriviality.}
The lower stacking coordinates are
\begin{equation}
 N_2=n_2+n'_2\,,\qquad
 N_3=n_3+n'_3+n_2\cupone n'_2\pmod2\,.
 \label{eq:31d-stacking-lower-new}
\end{equation}
Two copies of the Majorana root state therefore have the complex-fermion decoration $\iota_3$. Their bosonic stacking twister is $-\mathfrak P(\iota_2)/2$ up to a coboundary, giving
 {\medmuskip=2mu \thickmuskip=3mu
\begin{align}
 2\bigg[\frac3{16}\mathfrak P(\iota_2)+\frac12\iota_3\cupone \iota_2\bigg]-\frac12\mathfrak P(\iota_2)=-\frac18\mathfrak P(\iota_2)\pmod1\,.
 \label{eq:31d-M-stack-correction}
\end{align}
}
This is the complex-fermion root state. For two copies of the complex-fermion root state, the correction is $\iota_3\cuptwo\nobreak \iota_3/2$, which is a coboundary here, and hence they give the bosonic root state. Appendix~\ref{app:31d-stacking-new} gives the local cochain determining both coboundary corrections.

The bosonic phases are classified by $H^4(B^2\Z_2,\Uone)=\Z_4$. The only possible trivialization by fermions is $\frac12(\iota_2^2+\iota_2^2)=0$, and hence the bosonic root state has order four. The Majorana layer is the highest coefficient row included here, and $H^1(B^2\Z_2,\Z_2)=0$ leaves no trivialization of the complex-fermion layer. These stacking relations show that the Majorana root state generates the full stacking~group
\begin{equation}
 \mathcal F(\Z_2,\iota_2)=\Z_{16}\,.
\end{equation}

Both fermionic decorations are therefore realized as $3+1$D FSPTs, with no remaining obstruction. Neither gives an anomalous boundary for this twist.

\subsubsection{Twisted $\mathbb Z_4$ 1-form FSPT}
\label{subsec:31d-z4-solution}

The $\Z_4$ example has another $\Z_{16}$ stacking group, now with a bosonic $\Z_8$ subgroup and a single Majorana layer. The complex-fermion layer vanishes since $\Sq^1\omega_2=0$. We derive this distinction explicitly.

Take $G=\Z_4$, represent its symmetry cocycle $a$ by the integers $0,1,2,3$ when needed, and set $\omega_2=\iota_2=[a]_2$. The degree-three generator now comes from the carry of this $\Z_4$ cocycle:
\begin{equation}
 \iota_3=\left[\frac{\mathrm da}{4}\right]_2\,,
 \qquad \Sq^1\iota_2=0\,.
 \label{eq:31d-z4-generators}
\end{equation}
Thus, $\iota_3$ is the reduction of the integral Bockstein $\beta_4a$ and is distinct from $\Sq^1\iota_2$.

The Majorana root state is given by the $\Z_2$ formula with $\iota_2=[a]_2$. This formula contains the cochain $\iota_2\cupone \iota_2$; on $B^2\Z_4$, this cochain is exact and must not be replaced by the generator $\iota_3$. For the bosonic root state, we apply Eq.~\eqref{eq:app31d-pontryagin-cochain} to the $\Z_4$ cocycle. The two root states are
\begin{equation}
 \begin{array}{c|c|c|c|c}
 \text{root state}&n_2&n_3&\nu_4&\text{order}\\ \hline
 \text{Majorana}&\iota_2&0&\frac3{16}\mathfrak P(\iota_2)+\frac12(\iota_2\cupone\iota_2)\cupone\iota_2&16\\
 \text{bosonic}&0&0&-\frac18\mathfrak P(a)&8
 \end{array}
 \label{eq:31d-z4-roots}
\end{equation}
Here $\mathfrak P(a)$ is closed modulo eight, and the bosonic root state $\nu_4=-\frac18\mathfrak P(a)$ has order eight.

To check which other decorations can survive, compare the operations with those for $\Z_2$,
\begin{equation}
\begin{array}{c|cc}
 &B^2\Z_2&B^2\Z_4\\\hline
 \Sq^1\iota_2&\iota_3&0\\
 \Sq^1\iota_3&0&0\\
 \Sq^2\iota_3&\iota_5&\iota_5\,.
\end{array}
 \label{eq:31d-z2-z4-operations}
\end{equation}
Here $\iota_5$ denotes the degree-five generator. The generator degrees agree, while the action of $\Sq^1$ distinguishes the two groups~\cite{HatcherSpectralSequences}.

For the complex candidate $n_3=\iota_3$, the obstruction is $\frac12(\Sq^2\iota_3+\iota_2\iota_3)$. To detect its $\Uone$ class, apply $\Sq^1$ to the mod-two expression in parentheses. This is the mod-two reduction of its integral Bockstein, and hence a nonzero result rules out a $\Uone$ coboundary (Appendix~\ref{app:cohomology-operations}). Here
\begin{equation}
 \Sq^1\bigl(\Sq^2\iota_3+\iota_2\iota_3\bigr)=\iota_3^2\ne0\,.
 \label{eq:31d-z4-complex-obstructed}
\end{equation}
Thus, no choice of $\nu_4$ cancels this obstruction, and there is no independent complex-fermion root state.

The obstructed $n_3=\iota_3$ does define an ASPT boundary of the $4+1$D bosonic state
\begin{equation}
 \nu_5=\frac12\bigl(\Sq^2\iota_3+\iota_2\cupp\iota_3\bigr)\,.
 \label{eq:31d-z4-aspt-bulk}
\end{equation}
As shown in Eq.~\eqref{eq:41d-oneform-bosonic-quotient}, this boundary decoration trivializes the bulk phase. Thus, the Bockstein class $\iota_3$ gives an obstruction-free FSPT for twisted $\Z_2$, but an anomalous boundary state for twisted $\Z_4$.

As for $\Z_2$, two copies of the Majorana root state first give the decoration $n_3=\iota_2\cupone\iota_2$ and the bosonic phase $-\mathfrak P(\iota_2)/8$.
This decoration is exact since
\begin{equation}
 \mathrm d[\lfloor a/2\rfloor]_2
 =\iota_2\cupone\iota_2\pmod2\,.
 \label{eq:31d-z4-upper-bit}
\end{equation}
Trivializing it shifts the bosonic phase to
\begin{equation}
 \begin{aligned}
 &-\frac18\mathfrak P(\iota_2)
 +\frac12\Bigl([\lfloor a/2\rfloor]_2\cupp[\lfloor a/2\rfloor]_2
 +\iota_2\cupp[\lfloor a/2\rfloor]_2\\
 &\quad+[\lfloor a/2\rfloor]_2\cupone\mathrm d[\lfloor a/2\rfloor]_2\Bigr)
 \simeq-\frac18\mathfrak P(a)\,,
 \end{aligned}
 \label{eq:31d-z4-top-reduction}
\end{equation}
where $\simeq$ denotes equality up to a coboundary. Appendix~\ref{app:31d-z4-reduction} gives the explicit cochain whose coboundary equals the difference, including the integer lifts needed for larger cyclic groups. Hence, two copies of the Majorana root state give the bosonic root state $\nu_4=-\frac18\mathfrak P(a)$, and
\begin{equation}
 \mathcal F(\Z_4,\iota_2)=\Z_{16}\,.
 \label{eq:31d-z4-stacking}
\end{equation}
The two examples have the same stacking group, but their layers differ: $\Z_2$ has a complex-fermion layer and a bosonic $\Z_4$, whereas $\Z_4$ has no complex-fermion layer and a bosonic $\Z_8$.

\subsubsection{Twisted $\mathbb Z_8$ 1-form FSPT}
\label{subsec:31d-z8-solution}

The $\Z_8$ example is the first cyclic case where the Majorana extension splits, giving $\mathcal F(\Z_8,\iota_2)=\Z_{16}\times\Z_2$. Let $a$ be a $\Z_8$-valued two-cocycle and set $\omega_2=\iota_2=[a]_2$. As for $\Z_4$, $\Sq^1\iota_2=0$ and there is no independent complex-fermion root state. The two root states are
\begin{equation}
 \begin{array}{c|c|c|c|c}
 \text{root state}&n_2&n_3&\nu_4&\text{order}\\ \hline
 \text{Majorana}&\iota_2&0&
 \begin{array}{@{}l@{}}
 \frac1{16}\bigl(3\mathfrak P(\iota_2)+\mathfrak P(a)\bigr)\\
 +\frac12(\iota_2\cupone\iota_2)\cupone\iota_2
 \end{array}&2\\
 \text{bosonic}&0&0&-\frac1{16}\mathfrak P(a)&16
 \end{array}
 \label{eq:31d-z8-roots}
\end{equation}
Here $\mathfrak P(a)$ uses the integer lift $a\in\{0,\ldots,7\}$ in Eq.~\eqref{eq:app31d-pontryagin-cochain}; its reduction modulo sixteen is closed. The cochain $\iota_2\cupone\nobreak\iota_2$ is exact and is distinct from the degree-three generator $[\beta_8a]_2$.

The Majorana root state differs from the Majorana root state of Eq.~\eqref{eq:31d-z4-roots} only by the closed term $\frac1{16}\mathfrak P(a)$, and hence it solves the same obstruction equation. Its other terms depend on $a$ only through its reduction $[a]_4$ modulo four. Thus, for two copies, Eq.~\eqref{eq:31d-z4-top-reduction} with $a$ replaced by $[a]_4$ gives, after the exact complex-fermion decoration is removed, the bosonic phase
\begin{equation}
 \left[-\frac18\mathfrak P([a]_4)\right]
 =\left[-\frac18\mathfrak P(a)\right]\,.
 \label{eq:31d-z8-square}
\end{equation}
The two copies of $\frac1{16}\mathfrak P(a)$ cancel it. Hence, the Majorana root state has order two.
The brackets here denote bosonic phase classes in $H^4(X,\RZ)$. The equality of the two phases follows from the naturality of $\mathfrak P$ under reduction modulo four; it does not require equality of their chosen integer lifts. Equivalently, the trivialization of the exact decoration in Appendix~\ref{app:31d-z4-reduction} gives the same relation directly. As in the $\Z_2$ example, the possible trivialization $\frac12(\iota_2^2+\iota_2^2)$ vanishes, and hence the bosonic root state has order sixteen.

The nonzero Majorana-chain decoration prevents the Majorana root state from belonging to the bosonic subgroup. Thus, the bosonic and Majorana root states generate the two factors of
\begin{equation}
 \mathcal F(\Z_8,\iota_2)\cong\Z_{16}\times\Z_2\,.
 \label{eq:31d-z8-stacking}
\end{equation}

For both $\Z_4$ and $\Z_8$, the stacking group is an extension of the Majorana layer $\Z_2$ by the bosonic subgroup.  For $\Z_4$, two copies of the Majorana root state give the bosonic root state, and this extension does not split. For $\Z_8$, the term $\frac1{16}\mathfrak P(a)$ in the Majorana root state cancels the bosonic phase of two copies, and the extension splits. Consequently $\Z_8$ is the smallest cyclic symmetry admitting an order-two intrinsically fermionic phase in this classification. It introduces a new stacking extension, while its fermion decoration is still obtained from the $\Z_2$ Majorana root state.

\subsubsection{General finite Abelian solutions}
\label{subsec:31d-finite-abelian}

The $\Z_2$ and $\Z_4$ root states also supply the fermionic decorations for arbitrary finite Abelian $G$. We determine the allowed decorations and the trivializations of bosonic responses from the cochain equations, then pull back these root states to obtain their stacking relations. Work on $X=B^2G$ with degree-two $G$-valued symmetry cocycle $a$.

We require the bosonic response to be trivial at zero background on every closed oriented manifold. For $n_2=n_3=0$, such responses are classified by
\begin{equation}
 [\nu_4]\in H^4(B^2G,\Uone)\,.
 \label{eq:31d-quadratic-group}
\end{equation}
These are the quadratic responses of the 1-form symmetry~\cite{Cartan1955Integral,KapustinThorngren2014DiscreteTheta}. A lower-dimensional complex-fermion decoration $x\in H^2(X,\Z_2)$ gives the trivialization
\begin{equation}
 \frac12\bigl(x\cupp x+\omega_2\cupp x\bigr)\sim0\,.
 \label{eq:31d-bosonic-quotient}
\end{equation}
Thus, bosonic SPT phases can become trivial when fermions are allowed. The bosonic phases in $H^4(B^2G,\Uone)$ that remain distinct after these trivializations form the bosonic subgroup $\mathcal F_{\mathrm{bos}}(G,\omega_2)$ of the stacking group. These trivializations apply even when $n_2=n_3=0$. For finite $G$, $H^1(X,\Z_2)=0$ leaves no further trivialization from the Majorana-chain layer in this dimension.

The fermionic decorations are fixed by the obstruction equations. The Majorana condition in cohomology factors as
\begin{equation}
 [n_2]\bigl([n_2]+\omega_2\bigr)=0\,.
 \label{eq:31d-general-majorana-kernel}
\end{equation}
The polynomial cohomology ring has no zero divisors, and hence $[n_2]=0$ or $\omega_2$. For the pure complex layer, $n_2=0$ and $[n_3]\in H^3(X,\Z_2)$. Its obstruction is $\frac12(\Sq^2n_3+\omega_2n_3)$. Writing $n_3$ for this cohomology class gives
\begin{align}
 [\beta(\Sq^2n_3+\omega_2n_3)]_2
 &=n_3^2+(\Sq^1\omega_2)n_3\nonumber\\
 &=n_3\bigl(n_3+\Sq^1\omega_2\bigr)\,.
 \label{eq:31d-general-complex-kernel}
\end{align}
Here we used $[\beta x]_2=\Sq^1x$ and $\Sq^1n_3=0$, since every degree-three generator is the reduction of an integral class.
Thus, $n_3=0$ or $\Sq^1\omega_2$.
The nonzero candidate, when present, is realized by pulling back the complex-fermion root state of Eq.~\eqref{eq:31d-z2-roots}.
Likewise $n_2=\omega_2$ is realized by pulling back the Majorana root state.
For these remaining candidates, the explicit pullbacks prove existence; coefficient reduction alone need not detect every integral obstruction.

The other decoration classes give the $3+1$D ASPT boundaries: Majorana classes with $[n_2]\notin\{0,\omega_2\}$, and complex classes with $[n_3]\notin\{0,\Sq^1\omega_2\}$ at $n_2=0$. Their bulk trivializations are listed in Table~\ref{tab:aspt-boundaries}. The explicit Majorana solution at $n_2=\omega_2$ also shows that the remaining phase obstruction vanishes. In particular, the complex candidate for twisted $\Z_8$ has the same ASPT interpretation as for twisted $\Z_4$.

It remains to determine how the layers combine under stacking. Replacing $\iota_2$ with $\omega_2$ and the cochain $\iota_3$ with $\omega_2\cupone\omega_2$ in the Majorana root state of Eq.~\eqref{eq:31d-z2-roots} gives a solution with $n_2=\omega_2$, which we call the Majorana solution. By the explicit stacking calculation in Sec.~\ref{subsec:31d-z2-solution}, four copies of the Majorana solution give the bosonic phase $[-\mathfrak P(\omega_2)/4]$. If $\Sq^1\omega_2=0$, the coefficient sequence $0\to\Z_2\to\Z_4\to\Z_2\to0$ permits a homomorphism $\lambda:G\to\Z_4$ lifting $\omega_2$, and the trivialization of the exact decoration in Sec.~\ref{subsec:31d-z4-solution} shows that two copies of it already give the bosonic phase $[-\mathfrak P(\lambda(a))/8]$. Changing the lift from $\lambda$ to $\lambda+2x$ changes this class by $\frac12(x^2+\omega_2\cupp x)$, which is trivial by Eq.~\eqref{eq:31d-bosonic-quotient}. Its class in $\mathcal F_{\mathrm{bos}}(G,\omega_2)$ is therefore independent of the lift.

The full stacking group is $\mathcal F(G,0)=\mathcal F_{\mathrm{bos}}(G,0)$ for $\omega_2=0$. For $\omega_2\ne0$, it is generated by $\mathcal F_{\mathrm{bos}}(G,\omega_2)$ and the Majorana solution, with the relation
\begin{equation}
 \begin{cases}
  \text{four copies give }[-\mathfrak P(\omega_2)/4]\,,&\Sq^1\omega_2\ne0\,,\\[1mm]
  \text{two copies give }[-\mathfrak P(\lambda(a))/8]\,,&\Sq^1\omega_2=0\,.
 \end{cases}
 \label{eq:31d-general-classification}
\end{equation}
The group is Abelian, and its other relations are those in $\mathcal F_{\mathrm{bos}}(G,\omega_2)$. In the second case, $\lambda:G\to\Z_4$ is any homomorphism whose reduction modulo two is $\omega_2$. For every nonzero $\omega_2$, the Majorana solution has order sixteen, and every phase is a stack of copies of it and a bosonic phase. It is the Majorana root state unless a bosonic phase can lower its order, as in the $\Z_8$ example.

These relations describe the stacking of the constructed states. Sections~\ref{subsec:31d-bordism} and~\ref{subsec:31d-bordism-stacking} will determine the same layers and extensions independently by bordism.

The cochain completeness argument, including the allowed trivializations and the order-sixteen property of the Majorana solution, is given in Appendix~\ref{app:31d-classification-proof}. It uses the explicit root states to establish existence and evaluates the resulting bosonic responses to fix their orders.

A cyclic decomposition of $G$ turns this presentation into a finite calculation of the stacking group. For $G=\prod_i\Z_{N_i}$, we write $d_{ij}=\gcd(N_i,N_j)$ and $\ell_i=N_i$ for odd $N_i$, $\ell_i=2N_i$ for even $N_i$. The generators $\nu_4^{(i)}$ and $\nu_4^{(ij)}$ of the bosonic cohomology group represent, respectively, the bosonic response of the $i$th factor and the mixed response coupling factors $i$ and $j$. The bosonic cohomology group is
\begin{equation}
 H^4(B^2G,\Uone)
 =\prod_i\Z_{\ell_i}\langle\nu_4^{(i)}\rangle
 \times\prod_{i<j}\Z_{d_{ij}}\langle\nu_4^{(ij)}\rangle\,.
 \label{eq:31d-quadratic-cyclic-decomposition}
\end{equation}
The diagonal generators are $-\mathfrak P(a_i)/\ell_i$ and the mixed generators are $-a_i\cupp a_j/d_{ij}$, with both cocycles reduced modulo $d_{ij}$ in the latter expression. For odd $N_i$, $\mathfrak P(a_i)/N_i$ agrees with $a_i\cupp a_i/N_i$ modulo one, since its higher-cup term is integral. We set $\nu_4^{(ij)}=\nu_4^{(ji)}$ when using unordered pairs. Writing $\omega_2=\sum_i\epsilon_i \iota_{2,i}$ with $\iota_{2,i}=[a_i]_2$ over the even-order factors, each such factor supplies the relation
\begin{equation}
 (1+\epsilon_i)N_i\nu_4^{(i)}
 +\sum_{j\ne i}\epsilon_j\frac{d_{ij}}2\nu_4^{(ij)}=0\,.
 \label{eq:31d-explicit-bosonic-relations}
\end{equation}
Only even-order indices contribute to the sum. Together with the appropriate Majorana relation in Eq.~\eqref{eq:31d-general-classification}, these bosonic relations determine the full stacking group. The Smith normal form of their integer relation matrix gives its cyclic factors. Appendix~\ref{app:31d-product-examples} gives examples with more than one cyclic factor.

\paragraph{All cyclic 1-form symmetries.}
\label{subsec:31d-cyclic-general}

The stacking relations of the $\Z_2$ and $\Z_4$ root states determine every cyclic case. Let $a$ be the $\Z_N$-valued symmetry cocycle. For odd $N$, the fermionic twist vanishes and $\mathcal F(\Z_N,0)=\Z_N$ by Eq.~\eqref{eq:31d-split-product}. For even $N$, the nonzero twist is $\omega_2=\iota_2=[a]_2$. The degree-three generator and the operation that distinguishes the cases are
\begin{equation}
 \iota_3=\left[\frac{\mathrm da}{N}\right]_2\,,
 \qquad
 \Sq^1\iota_2=\left[\frac N2\right]_2\iota_3\,.
 \label{eq:31d-cyclic-Sq1}
\end{equation}
This follows from $[\beta\iota_2]=(N/2)[\beta_Na]$ in integral cohomology, where $\beta_Na$ is represented by $\mathrm da/N$. In every case $\Sq^1\iota_3=0$.

For even $N$ with $N\ne0\pmod8$, the Majorana and bosonic root states are
\begin{equation}
 \begin{array}{c|c|c|c|c}
 \text{root state}&n_2&n_3&\nu_4&\text{order}\\ \hline
 \text{Majorana}&\iota_2&0&\frac3{16}\mathfrak P(\iota_2)+\frac12(\iota_2\cupone\iota_2)\cupone\iota_2&16\\
 \text{bosonic}&0&0&-\frac1{2N}\mathfrak P(a)&2N
 \end{array}
 \label{eq:31d-cyclic-bosonic}
\end{equation}
For $N=0\pmod8$, the bosonic root state is the same, while the Majorana root state is that of Eq.~\eqref{eq:31d-z8-roots}, now with $\Z_N$-valued $a$; it has order two.
Here $\mathfrak P(a)$ uses the integer expression in Eq.~\eqref{eq:app31d-pontryagin-cochain}, with $a\in\{0,\ldots,N-1\}$.
The trivialization in Eq.~\eqref{eq:31d-bosonic-quotient} vanishes for $x=\iota_2=\omega_2$, and hence the bosonic root state keeps its order $2N$.

For $N=2\pmod4$, $\Sq^1\iota_2=\iota_3$ supplies the complex layer, and as for $\Z_2$ its root state is two copies of the Majorana root state. Pulling back the two $\Z_2$ stacking relations, four copies of the Majorana root state give $\nu_4=-\frac14\mathfrak P(a)$, which is $N/2$ copies of the bosonic root state.
For $N=0\pmod4$, $\Sq^1\iota_2=0$ and the independent complex candidate is obstructed, as for $\Z_4$. As in Eq.~\eqref{eq:31d-z8-square}, Eq.~\eqref{eq:31d-z4-top-reduction} with $a$ replaced by $[a]_4$ shows that two copies of the $\Z_4$ Majorana root state give $[-\mathfrak P(a)/8]$. For $N=4\pmod8$, this class is $N/4$ copies of the bosonic root state. For $N=0\pmod8$, the Majorana root state also contains $\mathfrak P(a)/16$, whose two copies cancel this class, and hence it has order two.
Together with the order $2N$ of the bosonic root state, these relations determine the stacking group. Their cyclic factors are those in Eq.~\eqref{eq:31d-cyclic-classification}, which we will also derive by bordism in Sec.~\ref{subsec:31d-bordism-stacking}. Thus, $N=2,4,6,8$ give $\Z_{16}$, $\Z_{16}$, $\Z_{48}$, and $\Z_{16}\times\Z_2$. Larger groups can have additional bosonic phases.

\paragraph{Odd-order factors.}
Odd-order cyclic factors add bosonic responses without a new fermion decoration or extension mechanism.  For $N=2^s m$ with $m$ odd and $s\geqslant1$, the Chinese remainder decomposition gives
\begin{equation}
 \mathcal F(\Z_N,\iota_2)
 \cong\mathcal F(\Z_{2^s},\iota_2)\times\Z_m\,.
 \label{eq:31d-cyclic-odd-factor}
\end{equation}
The twist is supported entirely on the $\Z_{2^s}$ factor, and mixed quadratic responses between this factor and $\Z_m$ vanish since their orders are coprime. For example, $\Z_6$ gives $\Z_{16}\times\Z_3\cong\Z_{48}$; its fermionic sector is the same as that of $\Z_2$.

\paragraph{Products of two cyclic groups.}
To obtain the product cases in Table~\ref{tab:classification-product}, consider $G=\Z_N\times\Z_M$ with a nonzero twist and write $d=\gcd(N,M)$. After a possible change of generators, we can take $\omega_2=[a_1]_2$ with $N$ even. To see this when the twist is nonzero on both factors, we order the factors such that $N/d$ is odd. This is always possible since $N/d$ and $M/d$ are coprime. Replacing $a_1$ by $a_1+(N/d)a_2$ modulo $N$ is an invertible change of coordinates, and the parity of the new first coordinate is precisely the original twist.

The Majorana stacking relation then involves only the first factor. The additional bosonic phases are generated by $\nu_4^{(2)}$ and $\nu_4^{(12)}$. For odd $M$, they are independent and have orders $M$ and $d$, respectively. For even $M$, their original orders are $2M$ and $d$, and Eq.~\eqref{eq:31d-explicit-bosonic-relations} identifies $M\nu_4^{(2)}+(d/2)\nu_4^{(12)}$ with zero. We can therefore replace the mixed generator by $\nu_4^{(12)}+(2M/d)\nu_4^{(2)}$. The original mixed generator still has order $d$ since eliminating the diagonal term requires an even multiple of the relation. The new mixed generator has order $d/2$ and is independent of $\nu_4^{(2)}$, which has order $2M$. Thus, the additional bosonic factor is $\Z_{2M}\times\Z_{d/2}$.

\paragraph{The smallest product with inequivalent twists.}
\label{subsec:31d-minimal-product}

Consider $G=\Z_4\times\Z_2$ with background gauge field $a=(a_1,a_2)$. Write $\iota_{2,1}=[a_1]_2$ and $\iota_{2,2}=a_2$. Before imposing the trivialization relations, the bosonic cohomology group has three generators, with $n_2=n_3=0$ and
\begin{equation}
 \begin{array}{c|c|c}
 \text{generator}&\nu_4&\text{order}\\ \hline
 \nu_4^{(1)}&-\frac18\mathfrak P(a_1)&8\\
 \nu_4^{(2)}&-\frac14\mathfrak P(a_2)&4\\
 \nu_4^{(12)}&-\frac12\iota_{2,1}\cupp\iota_{2,2}&2
 \end{array}
 \label{eq:31d-minimal-product-bosonic}
\end{equation}
The superscripts here label the two cyclic factors. The mixed generator is essential for the trivializations of bosonic responses even though it can be eliminated from the final presentation.

First take $\omega_2=\iota_{2,1}$, the parity of the $\Z_4$ factor. Taking $x=\iota_{2,2}$ in Eq.~\eqref{eq:31d-bosonic-quotient} gives the only nonzero trivialization of a bosonic response,
\begin{equation}
 2\nu_4^{(2)}+\nu_4^{(12)}=0\,.
 \label{eq:31d-minimal-product-first-relation}
\end{equation}
Eliminating $\nu_4^{(12)}$ leaves $\mathcal F_{\mathrm{bos}}(G,\iota_{2,1}) =\Z_8\langle\nu_4^{(1)}\rangle \times\Z_4\langle\nu_4^{(2)}\rangle$, and thus the bosonic root states are $\nu_4^{(1)}$ and $\nu_4^{(2)}$. The Majorana root state is pulled back from the first factor, and two copies of it give $\nu_4^{(1)}$. Hence,
\begin{equation}
 \mathcal F(\Z_4\times\Z_2,\iota_{2,1})
 =\Z_{16}\times\Z_4\langle\nu_4^{(2)}\rangle\,,
 \label{eq:31d-minimal-product-first-group}
\end{equation}
where the $\Z_{16}$ factor is generated by the Majorana root state. There is no complex-fermion layer since $\Sq^1\iota_{2,1}=0$.

Now take $\omega_2=\iota_{2,2}$, supported on the $\Z_2$ factor. Taking $x=\iota_{2,1}$ instead gives
\begin{equation}
 4\nu_4^{(1)}+\nu_4^{(12)}=0\,.
 \label{eq:31d-minimal-product-second-relation}
\end{equation}
The bosonic subgroup again has abstract group $\Z_8\times\Z_4$, with bosonic root states $\nu_4^{(1)}$ and $\nu_4^{(2)}$. Here $\Sq^1\iota_{2,2}\ne0$, and hence the complex-fermion layer survives, and four copies of the Majorana root state, now pulled back from the second factor, give $\nu_4^{(2)}$.  Therefore,
\begin{equation}
 \mathcal F(\Z_4\times\Z_2,\iota_{2,2})
 =\Z_{16}\times\Z_8\langle\nu_4^{(1)}\rangle\,,
 \label{eq:31d-minimal-product-second-group}
\end{equation}
where the $\Z_{16}$ factor is generated by the Majorana root state. Thus, the same symmetry group and the same abstract bosonic subgroup give different fermionic classifications for inequivalent twists. The distinction is intrinsic: a group automorphism preserves whether $\Sq^1\omega_2$ vanishes. The remaining nonzero twist $\iota_{2,1}+\iota_{2,2}$ is equivalent to $\iota_{2,2}$ under $(a_1,a_2)\mapsto(a_1,a_2+[a_1]_2)$.

The smaller product $\Z_2\times\Z_2$ already illustrates a mixed bosonic relation: for $\omega_2=\iota_{2,1}$ it is $2\nu_4^{(2)}+\nu_4^{(12)}=0$, and four copies of the Majorana root state give $\nu_4^{(1)}$, so that $\mathcal F=\Z_{16}\times\Z_4$. All its nonzero twists are related by automorphisms. Thus, $\Z_4\times\Z_2$ is the smallest product that distinguishes inequivalent nonzero twists.

\subsection{Twisted spin AHSS and fermionic layers}
\label{subsec:classification-twisted}
\label{subsec:31d-bordism}
\label{subsec:31d-twisted-layers}

Having constructed the finite-symmetry states and their stacking relations, we now determine the possible fermionic layers directly from twisted spin bordism. We continue to take $G$ finite Abelian and $X=B^2G$. A twisted-spin cycle consists of an oriented manifold $M$, a map $f:M\to X$, and a trivialization of
\begin{equation}
 w_2(TM)+f^*\omega_2\,.
 \label{eq:31d-twisted-tangent-condition}
\end{equation}
The background gauge field and the spin obstruction are therefore linked. The homological AHSS converges to the twisted spin bordism group:
\begin{equation}
 E^2_{p,q}=H_p(X;\Omega_q^{\Spin}(\pt))
 \Longrightarrow\Omega_{p+q}^{\mathrm{twSpin}}(X)\,.
 \label{eq:31d-twisted-ahss}
\end{equation}
The $d^2$ differentials starting on the $q=0$ and $q=1$ rows are dual to $\mathrm{Sq}^2+\omega_2\cupp(-)$. For maps starting on the $q=0$ row, the pairing uses the reduction $[\,\cdot\,]_2$ of integral homology modulo two. The only potentially nonzero entries with $p>0$ and $q>0$ in total degree four are $E^2_{2,2}$ and $E^2_{3,1}$, corresponding to the Majorana and complex-fermion layers, respectively. Since twisted differentials can reach the $p=0$ column, we will keep it until the bordism group is computed and then pass to reduced bordism.

Recall that the fermion-parity twist is a class $\omega_2\in H^2(X;\Z_2)$. We first consider $G=\Z_2$ with the nonzero twist $\omega_2=\iota_2$, where $\iota_2$ is the canonical generator of $H^2(B^2\Z_2;\Z_2)$. Its classifying map is the identity on $B^2\Z_2$. The twisted spin condition therefore identifies the background class $f^*\iota_2$ with $w_2(TM)$. When the background and the trivialization of $w_2(TM)+f^*\iota_2$ are included together as part of the structure, they carry no additional independent data beyond the orientation of $M$. Thus, the total classifying space and the corresponding Thom spectrum are equivalent to those of oriented bordism:
\begin{equation}
 \begin{aligned}
 B\mathrm{twSpin}(B^2\Z_2)&\simeq BSO\,,\\
 M\mathrm{twSpin}(B^2\Z_2)&\simeq MSO\,.
 \end{aligned}
\end{equation}
The absolute degree-four group is $\Z$, generated by $\mathbb{CP}^2$ with its complex orientation and measured by the signature $\sigma(\mathbb{CP}^2)=1$. Ordinary spin manifolds have signature divisible by sixteen, and a K3 surface has signature $-16$, and hence the image of $i_4$ is exactly $16\Z$~\cite{Rokhlin1952,Stong1968}. Consequently
\begin{align}
 \Omega_4^{\mathrm{twSpin}}(B^2\Z_2)&\cong\Z\,,\nonumber\\
 \widetilde\Omega_4^{\mathrm{twSpin}}(B^2\Z_2)&\cong\Z_{16}\,.
 \label{eq:31d-bordism-reduced}
\end{align}
This gives an independent bordism derivation of the $\Z_{16}$ stacking group constructed in Sec.~\ref{subsec:31d-z2-solution} and agrees with Ref.~\cite{KobayashiPremYu2026}. The three potentially nonzero $E^2$ entries with $p>0$ in total degree four are $E^2_{2,2}\cong\Z_2$, $E^2_{3,1}\cong\Z_2$, and $E^2_{4,0}\cong\Z_4$. Differentials can only reduce their orders. Since the surviving filtration quotients must account for the order-sixteen group obtained above, all three survive with their full orders on the $E^\infty$ page. In signature coordinates, the filtration of the absolute bordism group is
\begin{equation}
 16\Z\subset8\Z\subset4\Z\subset\Z\,.
 \label{eq:31d-bordism-filtration}
\end{equation}
Here $16\Z$ is the ordinary spin contribution. The successive quotients $8\Z/16\Z\cong\Z_2$, $4\Z/8\Z\cong\Z_2$, and $\Z/4\Z\cong\Z_4$ correspond to the Majorana, complex-fermion, and bosonic layers, respectively. These layers combine through nontrivial stacking extensions to give $\Z/16\Z\cong\Z_{16}$.

For a general nonzero twist, the dual Majorana candidates lie in the kernel of $\Sq^2+\omega_2\cupp(-)$ on $H^2(X,\Z_2)$. For a degree-two class $x$, this operation is $x(x+\omega_2)$. Independence of the quadratic monomials leaves only $x=0$ or $x=\omega_2$. The single nonzero candidate therefore obeys
\begin{equation}
 \Sq^2\omega_2+\omega_2\cupp\omega_2=0\,.
 \label{eq:31d-twisted-operation}
\end{equation}
The only remaining incoming differential that could remove the Majorana entry is $d^3:E^3_{5,0}\to E^3_{2,2}$. The decoration represented by $\iota_2$ survives in the twisted $\Z_2$ example, and hence its obstruction associated with $d^3$ vanishes. Pulling back along the map classifying the twist gives the decoration represented by $\omega_2$. Since this obstruction commutes with pullback, it also vanishes for $\omega_2$.

For the complex-fermion layer, the obstruction of $c\in H^3(X,\Z_2)$ is $\tfrac12(\Sq^2c+\omega_2c)$. Every degree-three class lifts to integral cohomology, and hence $\Sq^1c=0$. Moreover, $\Sq^1\Sq^2c=\Sq^3c=c^2$, where the last equality follows since $c$ has degree three. The Cartan formula therefore gives
 \begin{align}
 \Sq^1(\Sq^2c+\omega_2c)
 &=c^2+(\Sq^1\omega_2)c=c(c+\Sq^1\omega_2)\,.
  \label{eq:31d-bordism-complex-test}
 \end{align}
If the obstruction $\tfrac12(\Sq^2c+\omega_2c)$ vanishes, the integral Bockstein of $\Sq^2c+\omega_2c$ must also vanish. Its reduction modulo two is the left-hand side of Eq.~\eqref{eq:31d-bordism-complex-test}, and hence $c(c+\Sq^1\omega_2)=0$. Independence of the degree-six monomials then leaves only $c=0$ or $c=\Sq^1\omega_2$. The latter candidate is realized by pulling back the surviving complex-fermion decoration represented by $\Sq^1\iota_2$ in the twisted $\Z_2$ example. It therefore survives whenever $\Sq^1\omega_2\ne0$. Hence,
\begin{equation}
 \begin{aligned}
 E^\infty_{2,2}&=\Z_2\,,\\
 E^\infty_{3,1}&=
 \begin{cases}
 \Z_2\,,&\Sq^1\omega_2\ne0\,,\\
 0\,,&\Sq^1\omega_2=0\,.
 \end{cases}
 \end{aligned}
 \label{eq:31d-bordism-general-layers}
\end{equation}
Both entries vanish for $\omega_2=0$. These are the same Majorana and complex-fermion layers obtained from the obstruction equations in Sec.~\ref{subsec:31d-finite-abelian}. For the detailed bordism argument, including the vanishing of the fermionic layers in $2+1$D and $4+1$D, see Appendix~\ref{app:twisted-low-degree-layers}.

\subsection{Bordism groups and the complete classification}
\label{subsec:31d-bordism-stacking}
\label{subsec:31d-classification-convention}

We now resolve the bordism extensions to determine the full response group and compare it with the cochain stacking relations. With the reduced twisted spin bordism group defined in Sec.~\ref{subsec:higherform-response-convention}, the stacking group has the bordism description
\begin{align}
 \mathcal F(G,\omega_2)&=\Hom\!\left(
\widetilde{\Omega}_4^{\mathrm{twSpin}}(X),\Uone
\right)\,,
 \label{eq:31d-response-classification}
\end{align}
where the tilde imposes the relation in Eq.~\eqref{eq:higherform-reduced-quotient}. For the nonzero twist of $G=\Z_2$, this gives $\mathcal F(\Z_2,\iota_2)\cong\Z_{16}$, as shown in Sec.~\ref{subsec:31d-bordism}. Without requiring the response to remain trivial at zero background throughout a deformation, the deformation group vanishes~\cite{Stong1968,FreedHopkins2021}. For example, the interpolation $-t\sigma/16$ violates this requirement on a K3 surface for $0<t<1$.

For cyclic symmetry $\Z_N$ with $N$ even and nonzero twist, the bosonic layer has order $2N$. The layer groups are successive filtration quotients, and hence the order of the full response group is the product of their orders, namely $8N$ for $N=2\pmod4$ and $4N$ for $N=0\pmod4$. This determines the number of phases, but the group structure still depends on the stacking extensions.

To determine these extensions, let $M$ be a closed oriented four-manifold with background class $a\in H^2(M,\Z_N)$ satisfying the twisted spin condition. Consider the pair of bordism invariants
\begin{align}
(\sigma(M)\bmod16,\langle\mathfrak P(a),[M]\rangle\bmod2N)\in\Z_{16}\times\Z_{2N}\,.
 \label{eq:31d-bordism-cyclic-invariants}
\end{align}
Here $\mathfrak P:H^2(M,\Z_N)\to H^4(M,\Z_{2N})$ is the Pontryagin square, and
\begin{align}
\langle\mathfrak P(a),[M]\rangle\equiv\int_M\mathfrak P(a)\in\mathbb Z_{2N}\,.
\end{align}
For an ordinary spin manifold with trivial background $a=0$, the signature is divisible by sixteen and $\mathfrak P(a)=0$. Thus, every ordinary spin manifold with trivial background maps to $(0,0)$. The invariant map therefore descends to the reduced group in Eq.~\eqref{eq:31d-response-classification}.

To determine which pairs of invariants are realized, we evaluate them on $\mathbb{CP}^2$ and $S^2\times S^2$ with chosen backgrounds. On $\mathbb{CP}^2$, the generator $h\in H^2(\mathbb{CP}^2,\Z)$ satisfies $\int_{\mathbb{CP}^2}h^2=1$ and $a=h\bmod N$ obeys the twisted spin condition. Since $\sigma(\mathbb{CP}^2)=1$ and $\mathfrak P(a)=h^2\bmod2N$, this configuration gives the pair $(1,1)$. On $S^2\times S^2$, $x,y\in H^2(S^2\times S^2,\Z)$ satisfy $x^2=y^2=0$ and $\langle xy,[S^2\times S^2]\rangle=1$. This manifold is spin and has signature zero. The even background $a=2x+2y\bmod N$ obeys the twisted spin condition and its Pontryagin-square evaluation is $\langle(2x+2y)^2,[S^2\times S^2]\rangle=8$, while the signature is zero. Thus,
\begin{align}
 (\mathbb{CP}^2,h\bmod N)&\longmapsto(1,1)\,,\nonumber\\
 (S^2\times S^2,2x+2y\bmod N)&\longmapsto(0,8)\,.
 \label{eq:31d-bordism-detecting-cycles}
\end{align}

These pairs generate all elements of the form $(m,m+8n)$ in $\Z_{16}\times\Z_{2N}$. Equivalently, they generate the subgroup whose two coordinates agree modulo $\gcd(8,2N)$. Its order is
\begin{equation}
 \frac{32N}{\gcd(8,2N)}
 =
 \begin{cases}
 8N\,,&N=2\pmod4\,,\\
 4N\,,&N=0\pmod4\,,
 \end{cases}
\end{equation}
which agrees with the order determined by the AHSS. Since the generated subgroup has the same order as the reduced bordism group, the invariant map is an isomorphism onto it. Therefore, the pair completely determines the reduced bordism class and resolves the stacking extensions. Taking the Pontryagin dual gives the full stacking group for the nonzero twist $\omega_2=\iota_2$:
\begin{equation}
 \mathcal F(\Z_N,\iota_2)=
 \begin{cases}
  \Z_{8N}\,,&N=2\pmod4\,,\\
  \Z_{4N}\,,&N=4\pmod8\,,\\
  \Z_{2N}\times\Z_2\,,&N=0\pmod8\,.
 \end{cases}
 \label{eq:31d-cyclic-classification}
\end{equation}
This gives the cyclic stacking groups in Table~\ref{tab:classification-cyclic} and agrees with the explicit $\Z_2$, $\Z_4$, and $\Z_8$ constructions in Sec.~\ref{subsec:31d-cochain-realization}. For the detailed invariant argument and the resulting stacking relations, see Appendix~\ref{app:twisted-cyclic-bordism}.

For a general finite Abelian group $G$ with $\omega_2\ne0$, the bosonic subgroup is given in Eq.~\eqref{eq:31d-bosonic-quotient}. The $d^2$ differential identifies the bosonic response $\frac12(x^2+\omega_2x)$ with zero for every $x\in H^2(X,\Z_2)$. A Majorana generator is represented by the additive response $-\sigma/16$. The chosen cochain root can differ from this generator by a bosonic response. The stacking relations of this signature generator follow by pulling back the cyclic results. When $\Sq^1\omega_2\ne0$, four copies give the bosonic class $[-\mathfrak P(\omega_2)/4]$. When $\Sq^1\omega_2=0$, two copies give $[-\mathfrak P(\lambda)/8]$, where $\lambda\in H^2(X,\Z_4)$ lifts $\omega_2$. Together with the bosonic relations, these stacking relations give a group whose order agrees with the AHSS, which establishes completeness of the response classification. The order comparison is detailed in Appendix~\ref{app:twisted-general-bordism}.

Therefore, the cochain roots of Sec.~\ref{subsec:31d-cochain-realization} realize the full stacking group in Eq.~\eqref{eq:31d-general-classification} for twisted 1-form symmetry in $3+1$D. Together with Theorem~\ref{thm:higherform-low-dimensional-nogo} for untwisted symmetry, the bordism calculation of Sec.~\ref{subsec:31d-bordism} shows that these constructions realize every intrinsically fermionic response through $4+1$D for finite Abelian pure higher-form symmetry under the normalization of Sec.~\ref{subsec:higherform-response-convention}.

\subsection{Extension beyond finite symmetry}
\label{subsec:31d-beyond-finite}

We now consider how the $3+1$D cochain classification changes when the 1-form symmetry is no longer finite. For $G=\Uone$, the integral characteristic class of the background gauge field has degree three. There is no degree-two twist, and hence neither fermionic layer survives. The bosonic layer is also trivial since $H^4(B^2\Uone;\RZ)=0$. More generally, adding $\Uone$ factors to a finite Abelian 1-form symmetry leaves its $3+1$D stacking group unchanged, as we show in Appendices~\ref{subsec:31d-general-group} and~\ref{app:31d-oneform}.

For $G=\Z$, the background gauge field is an integral two-cocycle $a$. We can therefore form the bosonic phase $\theta a^2$ with $\theta\in\RZ$. We distinguish different values of $\theta$ unless they are related by a cochain equivalence. In the untwisted case, a boundary complex-fermion decoration identifies $\theta$ with $\theta+1/2$. The stacking group is still isomorphic to $\RZ$.

For the nonzero twist $\omega_2=[a]_2$, this identification is absent. The Majorana layer survives, but there is no independent complex-fermion layer since the integral lift of $\omega_2$ implies $\Sq^1\omega_2=0$. Evaluating the twisted $\Z_2$ Majorana solution on $[a]_2$ gives a state of order sixteen. As we show in Appendix~\ref{subsec:31d-general-group}, two copies give the bosonic phase $-a^2/8$. By adding the bosonic phase $a^2/16$ to a single copy, we obtain a Majorana root state of order two. Thus, the cochain stacking groups for the two twists are
\begin{equation}
 \mathcal F(\Z,0)\cong\RZ\,,\qquad
 \mathcal F(\Z,[a]_2)\cong\RZ\times\Z_2\,.
 \label{eq:app-free-31d-z-stacking}
\end{equation}
In this example, the continuous choice of bosonic phase allows us to change the stacking order without changing the Majorana decoration.

\section{Summary and Discussion}
\label{sec:summary}

We have constructed FSPT phases and classified their symmetry-dependent responses for finite Abelian pure higher-form symmetry through $4+1$ spacetime dimensions. Table~\ref{tab:higherform-nogo-overview} summarizes these results by spacetime dimension and form degree. Intrinsically fermionic phases occur only for twisted 1-form symmetry in $3+1$D. For untwisted symmetry, only the bosonic layer can remain. Coupling an extended symmetry defect to fermion parity permits a Majorana-chain layer, while a complex-fermion layer survives precisely when $\Sq^1\omega_2\ne0$. Tables~\ref{tab:classification-cyclic} and~\ref{tab:classification-product} give the decoration layers and full stacking groups for $\Z_N$ and $\Z_N\times\Z_M$, respectively. Thus, both the existence of fermionic states and their relation to bosonic SPT phases under stacking are controlled by how fermion parity enters the symmetry defects.

The obstruction equations, trivialization relations, and stacking formulas for 0-form FSPTs~\cite{GuWen2014,Wang2018,Wang2020,ren2023stacking,ning2025classification,Ren3DFSPT2026,Ren4DFSPT2026,WangQiGu2019ASPT} retain their form for the higher-form symmetries considered here. For a $k$-form symmetry $G$, the essential modification is to replace the group cochains on $BG_b$ by simplicial cochains on $B^{k+1}G$ and interpret the symmetry data $s_1$ and $\omega_2$ accordingly.

In the 1-form lattice models, we show how the twisted symmetry action on complex fermions and Majorana pairings reproduces the $\omega_2$-dependent terms in the 0-form obstruction equations. The bordism calculation establishes which layers survive and how they combine under stacking, while the cochain construction gives explicit representatives. For the twisted $\Z_2$ Majorana root state, these representatives and local symmetry operators specify a decorated lattice state and realize its stacking relations. On a closed three-manifold with a fixed spin structure, this state is the unique ground state of the commuting-projector parent Hamiltonian in Eq.~\eqref{eq:31d-hamiltonian}.

In Appendix~\ref{app:free-integer-cochains}, we extend the cochain calculation beyond finite symmetry and summarize the results in Table~\ref{tab:higherform-general-overview}. In $3+1$D, adding continuous $\Uone$ factors leaves the 1-form classification unchanged, while discrete $\Z$ factors allow additional bosonic phases that can change the stacking order of a Majorana state. In $4+1$D, a discrete $\Z$ 1-form symmetry supports an integer $p+ip$ layer. For $G=\Z$, the smallest occupations allowed by the cochain equations are twelve sheets per unit flux without a twist and twenty-four with the nonzero twist. Stacking four copies of the untwisted root state or two copies of the twisted root state gives three bosonic $E_8$ sheets per unit flux. Constructing a local parent Hamiltonian for these fluctuating $p+ip$ sheets remains an open problem.

The explicit cochains also provide data for studying anomalous boundaries. Bulk SPT responses constrain the boundary symmetry action and the possible symmetry-preserving gapped boundaries~\cite{wen2013classifying,else2014classifying,chen2014anomalous,witten2015fermion,wang2017symmetric,crdova2019anomaly,vishwanath2012physics,cordova2019anomaly}. In fermionic systems, these constraints involve Majorana modes and fermion parity at defect junctions~\cite{manjunath2022non,cordova2019decorated}, as illustrated by surface topological orders and symmetry-fractionalization theories~\cite{fidkowski2013non,metlitski2014interaction,bulmash2021fermionic,bulmash2021anomaly,TataKobayashiBulmashBarkeshli2022,fidkowski2018surface,chen2013symmetry,metlitski2013symmetry,wang2013gapped,bonderson2013time}. For finite symmetry, our stacking relations determine how many copies of a bulk response, and hence its boundary anomaly, cancel. The cochains identify the fermionic decorations involved in that cancellation. Constructing symmetry-preserving gapped boundaries of the general twisted 1-form root states would turn these data into explicit boundary excitation and symmetry-defect theories.

The ASPT relations in Table~\ref{tab:aspt-boundaries} also distinguish decorations with different boundary realizations~\cite{WangQiGu2019ASPT}. For example, the complex-fermion decoration given by the Bockstein class is an obstruction-free $3+1$D FSPT for twisted $\Z_2$, but becomes an anomalous boundary state for twisted $\Z_4$. These examples allow a direct comparison between the obstructions in the lattice construction and their continuum anomaly descriptions~\cite{thorngren2018anomalies,chavda2026fermionic,feng2025higher,kapustin2025higher,hsieh2018discrete,ye2022anomaly}.

Beyond pure higher-form symmetries, it is natural to consider systems in which 0-form and 1-form symmetries combine into a 2-group. Previous studies have explored bosonic SPT phases with 2-group symmetry~\cite{thorngren2015higher,Delcamp_2018,ChenEllisonTantivasadakarn2021} and the associated anomalies~\cite{BeniniCordovaHsin2019,FengChen2026}. Both oriented and spin bordism have also been computed for a 2-group combining a $\Z_2$ 0-form symmetry with a $\Z_2$ 1-form symmetry~\cite{Gu:2026trc}. It would be interesting to extend our fermionic lattice construction to this setting and determine the allowed fermionic decorations and their stacking relations.

Gauging the explicit states is another direction for future work. The connection between symmetry defects, gauge fluxes, and topological order underlies both the classification of symmetry-enriched phases and constructions of higher gauge theories~\cite{levin2012braiding,barkeshli2014symmetry,kapustin2013higher,zhu2018topological,hsin2018comments,wan2014twisted,huxford2024twisted}. In $3+1$D, bosonic topological orders, including those with emergent fermionic particles, have been related to phases obtained by gauging bosonic and fermionic SPT phases~\cite{tian2017classification,lan2018classification}. Loop braiding probes bosonic and fermionic SPT phases after gauging ordinary symmetry~\cite{wang2014braiding,cheng2017loop,chienhung2015loop,wang2014topological,wang2018topological,zhou2019non,putrov2016braiding,zhang2023continuum}. The higher-form cochains obtained here can be used to construct gauged lattice models. For a twisted symmetry, the gauging must include its coupling to fermion parity. Computing the resulting particle and string excitations, their braiding, and their boundary realizations would reveal which properties distinguish the Majorana root states from their complex-fermion and bosonic stacks. Partial gauging can also change the symmetry itself, producing higher-group or more general noninvertible structures~\cite{tachikawa2017gauging,barkeshli2022higher,choi2021noninvertible,choi2022non}.

These models also connect to broader descriptions of generalized symmetry through gauging and the study of boundary conditions. Categorical symmetry and the symmetry/topological-order correspondence encode symmetry in a topological order in one higher dimension, whose boundaries describe compatible phases~\cite{ji2019categorical,kong2020algebraic,chatterjee2022symmetry,kong2020classification,ji2021unified,chatterjee2022emergent}. Symmetry topological field theory (SymTFT) gives a related description through topological defects and boundary conditions~\cite{apruzzi2021symmetry,freed2022topological,freed2012relative,kaidi2022symmetry,kaidi2023symmetry}. These frameworks accommodate higher-form and noninvertible symmetries~\cite{schfernameki2023ictp,shao2023what,choi2021noninvertible,choi2022non} and describe gapped phases and phase transitions~\cite{chatterjee2022holographic,bhardwaj2023gapped,bhardwaj2024illustrating,rui2025topological}, with fermionic extensions developed in $1+1$ dimensions~\cite{bhardwaj2024fermionic,huang2024fermionic}. Matching their boundary descriptions with our microscopic defect operators would clarify how the fermionic lift and stacking extensions are encoded in the topological theory in one higher dimension.

The lattice models can also be used to study transitions between higher-form SPT phases. Their bulk responses and boundary anomalies constrain possible interfaces and critical theories~\cite{lake2018higher,mcgreevy2022generalized,chatterjee2022holographic,crdova2019anomaly}, while the explicit lattice operators allow these questions to be studied beyond the classification of the endpoints. Bosonic lattice models of higher-form SPT phases already connect such symmetry constraints to quantum-information tasks and thermal protection~\cite{yoshida2015topological,roberts2016symmetry}. It would be interesting to use these fermionic models to investigate the role of Majorana defects in the context of quantum information and thermal~protection.

\begin{acknowledgments}
We thank Yu-An Chen, Yi-Nan Wang, Weicheng Ye and Yi Zhang for helpful discussions. Large language models were used to assist with language editing, checking calculations, and streamlining some proofs, under the authors’ instruction and review. Q.-R.W. is supported by the National Natural Science Foundation of China (Grant No.~12274250). This work is supported by funding from Hong Kong’s Research Grants Council (GRF No. 14308223, RFS2324-4S02, CRF C7015-24G).
\end{acknowledgments}

\appendix
\section{Cohomology and Homology of Higher-Form Symmetries}
\label{app:cohomology}

In this appendix, we collect the cohomology generators and operations used in the decoration equations and the homology pairings needed for the bordism calculations. For fixed $G$, the ordinary cohomology groups are independent of $\omega_2$, while the obstruction operations depend on the fermionic lift.

\subsection{Cohomology generators and coefficient maps}
\label{app:31d-cohomology}

\paragraph{A cyclic 1-form symmetry.}

Let $a\in Z^2(Y,\Z_N)$ represent a background gauge field on a triangulated space $Y$, with the integer-lift convention of Appendix~\ref{app:31d-cochain-conventions}.
Since $a$ is closed modulo $N$, $\mathrm da/N$ is an integer-valued cocycle.
It represents the integral Bockstein
\begin{equation}
\beta_N[a]=\left[\frac{\mathrm da}{N}\right]\,,
\qquad
\beta_N:H^d(Y,\Z_N)\longrightarrow H^{d+1}(Y,\Z)\,,
\label{eq:app31d-integral-bockstein}
\end{equation}
associated with $0\to\Z\xrightarrow{N}\Z\to\Z_N\to0$.
Changing the integer lift changes this representative by a coboundary.

To compute the symmetry cohomology and its operations, we work on $X_N=B^2\Z_N=K(\Z_N,2)$ and take $[a]$ to be its degree-two generator.
Background classes are classified by the natural correspondence~\cite{Hatcher2002AT}
\begin{equation}
[Y,X_N]\cong H^2(Y,\Z_N)\,,\qquad [f]\longmapsto f^*[a]\,,
\label{eq:app31d-background-representability}
\end{equation}
where $[Y,X_N]$ denotes homotopy classes of maps from $Y$ to $X_N$. Every background class is obtained by pulling back $[a]$, which is therefore called a \emph{universal class}. We choose a cocycle representative $a$ and use the same symbol for its pullbacks, as in the lattice construction.

For a space $Y$, the Steenrod square $\Sq^j$ is a natural cohomology operation
\begin{equation}
\Sq^j:H^d(Y;\Z_2)\longrightarrow H^{d+j}(Y;\Z_2)\,.
\end{equation}
Given a degree-$d$ mod-two cocycle $c$, $\Sq^j[c]$ is represented by $c\cupp_{d-j}c$ for $0\leqslant j\leqslant d$ and vanishes for $j>d$~\cite{Steenrod_1947}. For even $N$, define the mod-two classes
\begin{equation}
\iota_2=[a]_2\,,\qquad
\iota_3=\left[\frac{\mathrm da}{N}\right]_2\,,
\qquad \iota_5=\Sq^2\iota_3\,.
\label{eq:app31d-generators}
\end{equation}
The cocycle $a$ has values in $\Z_N$; $\iota_2$ records its parity, while $\iota_3$ records the parity of the integral carry $\beta_Na$.
These symbols denote cohomology classes in the identities and tables below.
In cochain formulas, we use the displayed representatives for $\iota_2$ and $\iota_3$; the cocycle $\iota_3\cupone\iota_3$ represents $\iota_5$.
An identity between cohomology classes therefore need not be an equality of the chosen cocycles.

The coefficient identities in cohomology are
\begin{align}
\beta\iota_2&=\frac N2\beta_Na\,,
&\beta\iota_3&=0\,,\nonumber\\
\Sq^1\iota_2&=\frac N2\iota_3\,,
&\Sq^1\iota_3&=0\,.
\label{eq:app31d-generator-bocksteins}
\end{align}
The first line follows from Eq.~\eqref{eq:app31d-integral-bockstein}; the second uses $\Sq^1x=[\beta x]_2$ for a mod-two class $x$.
Coefficients multiplying mod-two classes are reduced modulo two.
Thus, $\iota_3=\Sq^1\iota_2$ for $N=2\pmod4$, whereas $\Sq^1\iota_2=0$ for $N=0\pmod4$.
In both cases $\iota_3$ is nonzero.
The integral class $\beta_Na$ has order $N$, and $\beta\iota_2=(N/2)\beta_Na$ has order two, including when its mod-two reduction vanishes.

For even $N$, the mod-two cohomology ring is a polynomial algebra~\cite{Cartan1955ModTwo,HatcherSpectralSequences},
\begin{equation}
H^*(X_N,\Z_2)=\Z_2[\iota_2,\iota_3,\iota_5,\iota_9,\ldots]\,,
\label{eq:app31d-cyclic-polynomial-ring}
\end{equation}
where $\iota_{2^r+1}=\Sq^{2^{r-1}}\iota_{2^{r-1}+1}$ for $r\geqslant2$. In particular, $\iota_9=\Sq^4\iota_5$ enters the higher-dimensional calculation in Appendix~\ref{app:ordinary-bordism}. The monomials of total degree $d$ form a basis of $H^d(X_N,\Z_2)$. For example, the degree-five basis consists of $\iota_5$ and $\iota_2\iota_3$. For odd $N$, all positive-degree mod-two cohomology vanishes.

\paragraph{Integral and phase coefficients.}

The integral groups for arbitrary $N$ are~\cite{Cartan1955Integral,AntieauWilliams2014SixComplexes,Gu2020EightComplexesII}
\begin{equation}
\begin{array}{c|ccccc}
d&2&3&4&5&6\\\hline
H^d(X_N,\Z)&0&\Z_N&0&\Z_{N\gcd(2,N)}&\Z_{\gcd(2,N)}\,.
\end{array}
\label{eq:app31d-cyclic-integral-groups}
\end{equation}
The degree-three generator is $\beta_Na$, and its square generates degree six.
The degree-five generators are given in Appendix~\ref{app:cohomology-operations}.

Since $N$ is finite, positive-degree real cohomology of $X_N$ vanishes. The exponential coefficient sequence therefore identifies $H^d(X_N,\RZ)$ with $H^{d+1}(X_N,\Z)$ for $d>0$. Let $j_2:\Z_2\to\RZ$ be the coefficient map sending $1$ to $1/2$. Under this identification, $j_2z=z/2$ corresponds to $\beta z$. In the degrees used here,
\begin{equation}
\begin{array}{c|cccc}
d&2&3&4&5\\\hline
H^d(X_N,\RZ)&\Z_N&0&\Z_{N\gcd(2,N)}&\Z_{\gcd(2,N)}\,.
\end{array}
\label{eq:app31d-cyclic-phase-groups}
\end{equation}
Thus, a nonzero mod-two class can become exact after inclusion in $\RZ$: $j_2\iota_3=0$, since its cocycle representative is $\mathrm d(a/(2N))$ modulo one.

\paragraph{Products of cyclic factors.}

For a finite Abelian symmetry group $G$, we use the cyclic decomposition in Eq.~\eqref{eq:nogo-G} and write $X=B^2G$. Let $a_i$ be the degree-two cocycle on the $i$th factor, pulled back to $X$, and use $\iota_{2,i},\iota_{3,i},\iota_{5,i}$ for the generators in Eq.~\eqref{eq:app31d-generators}. Put $d_{ij}=\gcd(N_i,N_j)$, and let $\ell_i=N_i$ for odd $N_i$ and $\ell_i=2N_i$ for even $N_i$.

By the K\"unneth theorem, the mod-two cohomology ring is the graded polynomial algebra
\begin{equation}
H^*(X,\Z_2)=
\Z_2[\iota_{2,i},\iota_{3,i},\iota_{5,i},\iota_{9,i},\ldots]\,,
\label{eq:app31d-polynomial-ring}
\end{equation}
where $i$ runs over the cyclic factors with even $N_i$, since odd-order factors contribute no positive-degree mod-two cohomology. Its complete low-degree bases are
\begin{equation}
\begin{array}{c|l}
d&H^d(X,\Z_2)\text{ basis}\\\hline
1&\varnothing\\
2&\iota_{2,i}\\
3&\iota_{3,i}\\
4&\iota_{2,i}\iota_{2,j}\quad(i\leqslant j)\\
5&\iota_{5,i}\,,\quad \iota_{2,i}\iota_{3,j}\\
6&\iota_{2,i}\iota_{2,j}\iota_{2,k}\quad(i\leqslant j\leqslant k)\,,\\[-1mm]
 &\iota_{3,i}\iota_{3,j}\quad(i\leqslant j)\,.
\end{array}
\label{eq:app31d-low-degree-bases}
\end{equation}
The degree-five products include every ordered pair $(i,j)$. There are no relations among these monomials. In particular, the ring has no zero divisors, and every degree-three class is an integral reduction. The integral groups are
\begin{align}
H^2(X,\Z)&=H^4(X,\Z)=0\,,\nonumber\\
H^3(X,\Z)&=\bigoplus_i\Z_{N_i}\langle\beta_{N_i}a_i\rangle\,,\nonumber\\
H^5(X,\Z)&\cong\bigoplus_i\Z_{\ell_i}
\oplus\bigoplus_{i<j}\Z_{d_{ij}}\,,\nonumber\\
H^6(X,\Z)&\cong
\bigoplus_{N_i\text{ even}}\Z_2\langle(\beta_{N_i}a_i)^2\rangle\nonumber\\
&\quad\oplus\bigoplus_{i<j}\Z_{d_{ij}}
\langle(\beta_{N_i}a_i)(\beta_{N_j}a_j)\rangle\,.
\label{eq:app31d-product-integral-groups}
\end{align}
Unless otherwise indicated, the indices in these integral groups run over all factors. The mixed degree-five summands are K\"unneth torsion terms, while the degree-six mixed products have order $d_{ij}$.

For the finite product $X=B^2G$, positive-degree real cohomology still vanishes, and hence the exponential sequence gives
\begin{equation}
j_2z=0\Longleftrightarrow\beta z=0\,,
\quad z\in H^d(X,\Z_2)\,,\quad d>0\,.
\label{eq:app31d-coefficient-injection}
\end{equation}
Since $H^4(X,\Z)=0$, the degree-four Bockstein and hence $j_2$ are injective.
These conclusions use the finiteness of $G$.

Lifting the twist $\omega_2:G\to\Z_2$ to a homomorphism into $\Z_4$ uses the coefficient sequence
\begin{equation}
0\longrightarrow\Z_2\xrightarrow{\,2\,}\Z_4
\longrightarrow\Z_2\longrightarrow0\,,
\label{eq:app31d-mod-four-lift-sequence}
\end{equation}
whose connecting map is $\Sq^1$.
Since $H^2(X,\Z_4)=\Hom(G,\Z_4)$, a homomorphism $\lambda:G\to\Z_4$ reducing to $\omega_2$ exists precisely when $\Sq^1\omega_2=0$.

\paragraph{Discrete free and continuous symmetries.}

For a discrete $\Z$ factor, the background gauge field is represented by an integral two-cocycle $a$ on $K(\Z,2)=\mathbb{CP}^{\infty}$.
We write $\iota_2=[a]_2$.
For a continuous $\Uone$ factor, the classifying space is $K(\Z,3)$; write $a_3$ for its integral degree-three generator and $\iota_3=[a_3]_2$.
The subscript on $a_3$ distinguishes its degree from the discrete symmetry cocycle $a$.
The relevant operations are
\begin{equation}
\begin{array}{c|cc}
 &K(\Z,2)&K(\Z,3)\\ \hline
\text{Integral generator}&a&a_3\\
\text{Mod-two generator}&\iota_2&\iota_3\\
\Sq^1&\Sq^1\iota_2=0&\Sq^1\iota_3=0\\
\Sq^2&\Sq^2\iota_2=\iota_2^2&\Sq^2\iota_3=\iota_5\ne0
\end{array}
\label{eq:app-free-continuous-generators}
\end{equation}
Here $H^*(K(\Z,2);\Z)=\Z[a]$.
In particular, the free discrete factor has no degree-three mod-two class.
The continuous factor has no degree-two class with either coefficient group, and thus it contributes neither a 1-form twist nor an integer $n_2$.
For a product of symmetry groups, we use factor indices as for the finite cyclic generators above.

For a compact Abelian symmetry $G=\Uone^r\times\prod_i\Z_{N_i}$, the classifying space is
\begin{equation}
X=B^2G=K(\Z,3)^r\times\prod_iK(\Z_{N_i},2)\,.
\label{eq:app-compact-oneform-space}
\end{equation}
Use the factor index $i$ for finite factors and $\alpha$ for continuous factors. The degree-two generators are $\iota_{2,i}$ for even $N_i$; the degree-three generators are $\iota_{3,i}$ and $\iota_{3,\alpha}$. There are no mixed classes in either degree. The finite-factor degree-four basis in Eq.~\eqref{eq:app31d-low-degree-bases} is unchanged. The same degree subscript labels a degree-three generator on either type of factor; its integral lift is torsion on a finite factor and free on a continuous factor.

\subsection{Steenrod operations and quadratic classes}
\label{app:cohomology-operations}

\paragraph{Steenrod operations.}

For homogeneous mod-two classes $x,y$, we use
\begin{equation}
\begin{aligned}
\Sq^0x&=x\,,\qquad \Sq^{|x|}x=x^2\,,\\
\Sq^j(xy)&=\sum_{a+b=j}\Sq^a x\,\Sq^b y\,,
\end{aligned}
\label{eq:app31d-cartan-formula}
\end{equation}
where $|x|$ denotes the degree of $x$, and the second line is the Cartan formula. Together with the Adem relation below, it determines the operations on the low-degree bases. For even $N$, the complete basis and operations through degree six are
\begin{equation}
\begin{array}{c|c|c|c}
d& H^d(X_N,\Z_2)\text{ basis}&\Sq^1&\Sq^2\\\hline
1&\varnothing&&\\
2&\iota_2&\frac N2\iota_3&\iota_2^2\\
3&\iota_3&0&\iota_5\\
4&\iota_2^2&0&\frac N2\iota_3^2\\
5&\iota_5&\iota_3^2&--\\
 &\iota_2\iota_3&\frac N2\iota_3^2&--\\
6&\iota_2^3\,,\ \iota_3^2&--&--
\end{array}
\label{eq:app31d-cyclic-modtwo-table}
\end{equation}
A dash means that the operation leaves the displayed degree range. The nontrivial relation needed to obtain this table is
\begin{equation}
\Sq^1\iota_5=\Sq^1\Sq^2\iota_3=\Sq^3\iota_3=\iota_3^2\,,
\qquad \Sq^2\iota_2=\iota_2^2\,.
\label{eq:app31d-steenrod-identities}
\end{equation}
The first equality uses the Adem relation, and the last two use instability. The remaining entries follow from the Cartan formula.

Operations on mixed products follow from the Cartan formula; for example,
\begin{align}
\Sq^1(\iota_{2,i}\iota_{2,j})
&=\frac{N_i}{2}\iota_{3,i}\iota_{2,j}
+\frac{N_j}{2}\iota_{2,i}\iota_{3,j}\,,\nonumber\\
\Sq^2(\iota_{2,i}\iota_{2,j})
&=\iota_{2,i}^2\iota_{2,j}+\iota_{2,i}\iota_{2,j}^2+\frac{N_iN_j}{4}\iota_{3,i}\iota_{3,j}\,.
\label{eq:app31d-product-squares}
\end{align}

For a continuous factor, $\iota_3=[a_3]_2$ has an integral lift, and we have~\cite{HatcherSpectralSequences}
\begin{equation}
\Sq^1\iota_3=0\,,\qquad
H^5(K(\Z,3);\Z_2)=\Z_2\{\Sq^2\iota_3\}\,.
\label{eq:app-continuous-oneform-operations}
\end{equation}
For the compact product in Eq.~\eqref{eq:app-compact-oneform-space}, the additional independent degree-five classes are
\begin{equation}
\Sq^2\iota_{3,\alpha}\,,\qquad
\iota_{2,i}\iota_{3,\alpha}\,,
\label{eq:app-compact-oneform-degree-five}
\end{equation}
with $\alpha$ labeling the continuous factors. In particular, each $\Sq^2\iota_3$ is independent of the products $\iota_2\iota_3$. The squares and pairwise products of the degree-three generators are likewise linearly independent in degree-six mod-two cohomology. These statements follow from the factor cohomology and the K\"unneth theorem.

\paragraph{The Pontryagin cochain.}

For a finite cyclic symmetry cocycle on $X_N=B^2\Z_N$, we use the integer Pontryagin cochain of Eq.~\eqref{eq:app31d-pontryagin-cochain}.
For even $N$ its reduction modulo $2N$ is a cocycle; the integer cochain itself need not be closed. The integral group $H^5(X_N,\Z)$ is generated by $\beta_{2N}[\mathfrak P(a)]_{2N}$ for even $N$, and by $\beta_N(a\cupp a)$ for odd $N$.

The coefficient maps contain information that is not visible in the dimensions of the mod-two groups. For even $N$,
\begin{align}
[\beta_Na]_2&=\iota_3\,,\nonumber\\
\bigl[\beta_{2N}[\mathfrak P(a)]_{2N}\bigr]_2
&=\iota_2\iota_3+\frac N2\iota_5\,,\nonumber\\
\beta(\iota_2^2)&=N\beta_{2N}[\mathfrak P(a)]_{2N}\,,\nonumber\\
\beta\iota_5&=(\beta_Na)^2\,,\nonumber\\
\beta(\iota_2\iota_3)&=\frac N2(\beta_Na)^2\,.
\label{eq:app31d-cyclic-coefficient-maps}
\end{align}
For example, the second identity follows by dividing the cochain identity
\begin{equation}
\begin{aligned}
\mathrm d\mathfrak P(a)
={}&2Na\cupp\frac{\mathrm da}{N}+N^2\frac{\mathrm da}{N}
\cupone\frac{\mathrm da}{N}
\end{aligned}
\end{equation}
by $2N$ and reducing modulo two~\cite{KapustinThorngren2014DiscreteTheta}.
For the fourth identity, both sides reduce to $\iota_3^2$, and reduction is injective on $H^6(X_N,\Z)=\Z_2$.
The last identity follows by multiplying the integral lift of $\iota_3$ into the Bockstein formula.

In degree five,
\begin{equation}
j_2\left(\iota_2\iota_3+\frac N2\iota_5\right)=0\,,
\qquad j_2\iota_5\ne0\,.
\label{eq:app31d-cyclic-half-kernel}
\end{equation}
For $N=2$, the vanishing combination is $\iota_2\iota_3+\iota_5$; for $N=4$, it is $\iota_2\iota_3$.

\paragraph{Quadratic responses.}

Return to a finite Abelian group $G$ and write $X=B^2G$.
The degree-four bosonic response group is
\begin{equation}
H^4(X,\RZ)
=\Hom(\Gamma(G),\RZ)\,,
\label{eq:app31d-universal-quadratic-group}
\end{equation}
where $\Gamma(G)=H_4(B^2G,\Z)$ is the universal quadratic group: every homogeneous quadratic function on $G$ factors through it~\cite{KapustinThorngren2014DiscreteTheta}.
For a response $q:G\to\RZ$, this means $q(0)=0$, $q(-a)=q(a)$, and that the cross term $q(a+b)-q(a)-q(b)$ is bilinear~\cite{brunling2019braided}.
Thus, $\Gamma(G)$ records exactly the possible quadratic responses.
For the chosen coordinates,
\begin{align}
\Gamma(\Z_N)&=\Z_{N\gcd(2,N)}\,,\nonumber\\
\Gamma(G\oplus G')
&\cong\Gamma(G)\oplus\Gamma(G')
\oplus(G\otimes G')\,.
\label{eq:app31d-quadratic-direct-sum}
\end{align}
This gives Eq.~\eqref{eq:31d-quadratic-cyclic-decomposition}. With the sign convention of the main text, generators are
\begin{align}
\nu_4^{(i)}&=
\begin{cases}
[-\mathfrak P(a_i)/(2N_i)]\,,&N_i\text{ even}\,,\\
[-a_i\cupp a_i/N_i]\,,&N_i\text{ odd}\,,
\end{cases}\nonumber\\
\nu_4^{(ij)}&=[-a_i\cupp a_j/d_{ij}]\,,
\qquad i<j\,.
\label{eq:app31d-quadratic-generators}
\end{align}
For odd $N$, the Pontryagin operation is the cup square modulo $N$; the $a\cupone\mathrm da$ term in Eq.~\eqref{eq:app31d-pontryagin-cochain} is an integer after division by $N$ and does not change the response.
The diagonal generator has order $N_i$ for odd $N_i$ and $2N_i$ for even $N_i$, detected on $\mathbb{CP}^2$ by choosing the background class as the reduction modulo $N_i$ of its integral degree-two generator. The mixed generator has order $d_{ij}$, detected on $S^2\times S^2$ by choosing the two background classes as the reductions modulo $N_i$ and $N_j$ of the integral generators from the respective sphere factors. For odd $N$, the diagonal generator also has order $N$ on spin manifolds. Choosing the background class on $S^2\times S^2$ as the sum of the two sphere generators modulo $N$ gives additive response $-2/N$, which has order $N$ modulo one.

On the basis above,
\begin{align}
j_2(\iota_{2,i}^2)&=N_i\nu_4^{(i)}\,,\nonumber\\
j_2(\iota_{2,i}\iota_{2,j})&=\frac{d_{ij}}2\nu_4^{(ij)}\,,\qquad i<j\,,
\label{eq:app31d-bosonic-half-classes}
\end{align}
where $N_i$ and $N_j$ are even. The signs of the generators do not affect these order-two classes.

\paragraph{Degree-five coefficient identifications.}

For even $N_i$ and $N_j$, the integral Bockstein acts on the degree-five basis in Eq.~\eqref{eq:app31d-low-degree-bases} as follows.
\begin{align}
\beta\iota_{5,i}&=(\beta_{N_i}a_i)^2\,,\nonumber\\
\beta(\iota_{2,i}\iota_{3,j})
&=\frac{N_i}{2}(\beta_{N_i}a_i)(\beta_{N_j}a_j)\,.
\label{eq:app31d-degree-five-bocksteins}
\end{align}
For these finite groups, $j_2z$ vanishes precisely when $\beta z=0$. Thus, a nonzero $\Sq^1z=[\beta z]_2$ implies a nonzero obstruction. However, $\beta z$ can still be nonzero when $\Sq^1z=0$. For example, on $B^2(\Z_4\times\Z_4)$, the class $\iota_{2,1}\iota_{3,2}$ has vanishing $\Sq^1$, although its integral Bockstein is twice a generator of the mixed $\Z_4$ factor.

\subsection{Integral homology and pairings}
\label{app:cohomology-integral-pairings}

\paragraph{Integral homology.}

For a finite cyclic factor $X_N=K(\Z_N,2)$, the required integral homology is~\cite{Cartan1955Integral,Gu2020EightComplexesII}
\begin{equation}
\begin{aligned}
H_2(X_N;\Z)&=\Z_N\,,&H_3(X_N;\Z)&=0\,,\\
H_4(X_N;\Z)&=\Gamma(\Z_N)\,,&
H_5(X_N;\Z)&=\begin{cases}0&N\text{ odd}\,,\\\Ztwo&N\text{ even}\,.
\end{cases}
\end{aligned}
\label{eq:app-nogo-cyclic-homology}
\end{equation}
The quadratic group $\Gamma(\Z_N)$ is $\Z_N$ for odd $N$ and $\Z_{2N}$ for even $N$, as in Eq.~\eqref{eq:app31d-quadratic-direct-sum}. For a continuous factor $K(\Z,3)$, the corresponding groups are
\begin{equation}
\begin{aligned}
H_2(K(\Z,3);\Z)&=H_4(K(\Z,3);\Z)=0\,,\\
H_3(K(\Z,3);\Z)&=\Z\,,\qquad
H_5(K(\Z,3);\Z)=\Z_2\,.
\end{aligned}
\label{eq:app-continuous-oneform-homology}
\end{equation}
For their product $X=B^2G$ in Eq.~\eqref{eq:app-compact-oneform-space}, $H_3(X;\Z)=\Z^r$. The homology universal coefficient theorem therefore implies that the coefficient reduction map modulo two
\begin{equation}
[\,\cdot\,]_2:H_4(X;\Z)\rightarrow H_4(X;\Z_2)
\label{eq:app-compact-degree-four-reduction}
\end{equation}
is surjective.
 
\paragraph{Pairings for the spin AHSS.}

For $c\in H^{p-2}(X;\Ztwo)$, the two $d^2$ differentials of the untwisted homological spin AHSS obey
\begin{equation}
\begin{aligned}
\langle c,d^2x\rangle&=\langle\Sq^2c,[x]_2\rangle\,,
&&x\in H_p(X;\Z)\,,\\
\langle c,d^2y\rangle&=\langle\Sq^2c,y\rangle\,,
&&y\in H_p(X;\Ztwo)\,.
\end{aligned}
\label{eq:app-nogo-pairing}
\end{equation}
The first formula applies on the $q=0$ row and the second on the $q=1$ row.
The first formula tests the operation only on reductions of integral cycles; a nonzero mod-two operation need not pair nontrivially with any such cycle.

\begin{lemma}[Detecting integral cycles]
\label{lem:cohomology-integral-detection}
Suppose $H_{m-1}(Y;\Z)$ is finitely generated. If $c\in H^m(Y;\Z_2)$ satisfies $\Sq^1c\ne0$, then some $z\in H_m(Y;\Z)$ obeys
\begin{equation}
\langle c,[z]_2\rangle=1\,.
\label{eq:app-integral-cycle-detection}
\end{equation}
\end{lemma}

\begin{proof}
The universal coefficient theorem gives
\begin{equation}
\begin{split}
0\longrightarrow\operatorname{Ext}_{\Z}(H_{m-1}(Y;\Z),\Z_2)
\longrightarrow H^m(Y;\Z_2)\\
\longrightarrow\operatorname{Hom}(H_m(Y;\Z),\Z_2)
\longrightarrow0\,.
\end{split}
\label{eq:app-integral-cycle-uct}
\end{equation}
The last map evaluates on reduced integral cycles. For a finitely generated Abelian group, coefficient reduction from $\Z$ to $\Z_2$ is surjective on the displayed Ext term: a free summand has zero Ext, and the assertion follows directly on each finite cyclic summand. By naturality of the universal coefficient sequence, a class annihilating all reduced integral cycles therefore lifts to integral cohomology. Its integral Bockstein, and hence its $\Sq^1$, vanishes. The contrapositive proves the claim.
\end{proof}

For a finite even cyclic 1-form factor, Eq.~\eqref{eq:app31d-steenrod-identities} gives $\Sq^1\Sq^2\iota_3=\iota_3^2\ne0$. The lemma therefore detects $\Sq^2\iota_3$ on the generator of $H_5(K(\Z_N,2);\Z)=\Z_2$. This proves the integral pairing also when $N=0\pmod4$, where $\iota_3$ is not $\Sq^1\iota_2$.

For $K(\Z,3)$, the class $\Sq^2\iota_3$ in Eq.~\eqref{eq:app-continuous-oneform-operations} is nonzero. Coefficient reduction is an isomorphism in homological degree five, and hence $\Sq^2\iota_3$ pairs nontrivially with the integral five-cycle.

Finally, a factor inclusion followed by its projection is the identity. Thus, an integral cycle on one factor detects that factor's generator independently of the others. This transfers the integral pairings above to arbitrary products.

\subsection{Higher-form symmetries with $k\geqslant2$}
\label{app:higherform-cohomology}

For a pure $k$-form symmetry with $k\geqslant2$ and finite Abelian group $G$, the classifying space is $X=B^{k+1}G\simeq K(G,n)$, where $n=k+1$.

For $n\geqslant3$, we have the following integral homology groups (see Theorem~2 in Sec.~6 of Ref.~\cite{Cartan1955Integral} and Corollary~2.1.23 of Ref.~\cite{Baues1996})
\begin{equation}
\begin{aligned}
H_n\bigl(K(G,n);\Z\bigr)&=G\,,\\
H_{n+1}\bigl(K(G,n);\Z\bigr)&=0\,,\\
H_{n+2}\bigl(K(G,n);\Z\bigr)&=G/2G\,.
\end{aligned}
\label{eq:app-higherform-nogo-integral}
\end{equation}
Since $\RZ$ is an injective coefficient group, the bosonic cohomology groups, before accounting for trivializations by fermionic decorations, are
\begin{equation}
\begin{aligned}
H^4\bigl(K(G,3),\RZ\bigr)&=0\,,\\
H^5\bigl(K(G,3),\RZ\bigr)
&=\Hom(G/2G,\RZ)\,,\\
H^5\bigl(K(G,4),\RZ\bigr)&=0\,.
\end{aligned}
\label{eq:app-higherform-nogo-bosonic}
\end{equation}
These integral results include odd torsion and arbitrary products; no mixed term occurs in the displayed degrees.

For each even cyclic factor $\Z_N$, let $a$ be its degree-$n$ symmetry cocycle and write
\begin{equation}
\begin{aligned}
\iota_n=[a]_2\,,\qquad \iota_{n+1}=[\beta_Na]_2\,,\qquad\Sq^1\iota_n=\left[\frac N2\right]_2\iota_{n+1}\,.
\end{aligned}
\label{eq:app-higherform-nogo-generators}
\end{equation}
Here $\beta_Na=[\mathrm da/N]$ is the integral Bockstein, and $[\beta_Na]_2$ is its reduction modulo two.
In particular, $\iota_{n+1}$ remains nonzero when $N=0\pmod4$, even though $\Sq^1\iota_n=0$.
Since $\iota_{n+1}=[\beta_N a]_2$ is the mod-two reduction of an integral class, $\Sq^1\iota_{n+1}=0$.

These conventions extend to $G=\Uone^r\times\prod_i\Z_{N_i}$. For a pure $k$-form symmetry with $n=k+1\geqslant3$, set
\begin{equation}
X=B^{k+1}G=K(\Z,n+1)^r\times\prod_iK(\Z_{N_i},n)\,.
\label{eq:app-higherform-compact-space}
\end{equation}
On each continuous factor, labeled by $\alpha=1,\ldots,r$, write $\iota_{n+1,\alpha}$ for the mod-two reduction of its integral fundamental class. The factor index distinguishes it from the finite-factor carry $\iota_{n+1,i}$. The low-degree bases are
\begin{equation}
\begin{array}{c|l}
m&H^m(X;\Z_2)\text{ basis}\\\hline
n&\iota_{n,i}\\
n+1&\iota_{n+1,i}\,,\ \iota_{n+1,\alpha}\\
n+2&\Sq^2\iota_{n,i}\,.
\end{array}
\label{eq:app-higherform-low-bases}
\end{equation}
Here $i$ runs over the even-order cyclic factors. Odd-order cyclic factors contribute no positive-degree mod-two cohomology. No mixed product enters these degrees, since $2n>n+2$. In particular, $\Sq^2:H^n(X;\Z_2)\to H^{n+2}(X;\Z_2)$ is an isomorphism.

For the generators in degrees $n$ and $n+1$, we have~\cite{Cartan1955ModTwo,HatcherSpectralSequences}
\begin{equation}
\begin{aligned}
\Sq^1\Sq^2\iota_{n,i}
 &=\Sq^3\iota_{n,i}\ne0\,,\\
\Sq^1\Sq^2\iota_{n+1,i}
 &=\Sq^3\iota_{n+1,i}\ne0\,,\\
\Sq^1\Sq^2\iota_{n+1,\alpha}
 &=\Sq^3\iota_{n+1,\alpha}\ne0\,.
\end{aligned}
\label{eq:app-higherform-general-steenrod}
\end{equation}
Here we used the Adem relation $\Sq^1\Sq^2=\Sq^3$~\cite{HatcherSpectralSequences}. For $n=3$, we have $\Sq^3\iota_{3,i}=\iota_{3,i}^2\ne0$. In all other cases, the resulting classes are nonzero Cartan--Serre generators.

Each Eilenberg--Mac Lane factor has finitely generated integral homology in every degree. Lemma~\ref{lem:cohomology-integral-detection} therefore supplies integral cycles with the pairings
\begin{equation}
\begin{aligned}
\langle\Sq^2\iota_{n,i},[z_{n+2,i}]_2\rangle&=1\,,\\
\langle\Sq^2\iota_{n+1,i},[z_{n+3,i}]_2\rangle&=1\,,\\
\langle\Sq^2\iota_{n+1,\alpha},[z_{n+3,\alpha}]_2\rangle&=1\,.
\end{aligned}
\label{eq:app-higherform-integral-pairings}
\end{equation}
Each $z_{m,i}$ or $z_{m,\alpha}$ is a degree-$m$ integral cycle on the indicated factor. Factor inclusions and projections give independent pairings on the product. Possible mixed products in degree $n+3$ when $n=3$ do not affect this independence, since they restrict to zero on a single factor. These are the integral pairings used in Sec.~\ref{subsec:higherform-bordism} to prove the no-go theorem for $k\geqslant2$.

The same operations determine the obstructions for finite 2-form and 3-form symmetries in Sec.~\ref{subsec:higherform-nogo}. For even $N$, the degree-four generator on $K(\Z_N,3)$ is $\iota_4=[\beta_Na]_2$, while on $K(\Z_N,4)$ it is $\iota_4=[a]_2$. Eq.~\eqref{eq:app-higherform-general-steenrod} gives $\Sq^1\Sq^2\iota_4\ne0$ in both cases, including when $N=0\pmod4$. Since $\Sq^1$ is the mod-two reduction of the integral Bockstein, $j_2\Sq^2\iota_4$ is also nonzero. The same argument applies to $\iota_3$ on $K(\Z_N,3)$. Restriction to the individual factors then proves injectivity of $j_2\Sq^2$ on the corresponding groups for finite products.

\section{Cochain Calculations for the No-Go Theorems}
\label{app:cochain-nogo}

In this appendix, we show how the decoration equations eliminate the fermionic layers for pure 1-form symmetry in $2+1$D and $4+1$D. We take the symmetry group $G$ to be finite Abelian and allow an arbitrary lift $\omega_2$. We use the cohomology generators and coefficient maps of Appendix~\ref{app:cohomology}. The corresponding bordism calculations are given in Appendices~\ref{app:nogo-proof} and~\ref{app:31d-oneform}.

\subsection{$2+1$D 1-form symmetry}
\label{subsec:21d-complete-solution}
\label{thm:21d-oneform-nogo}

Let $X=B^2G$. Since $H^1(X,\Ztwo)=0$, there is no Majorana-chain decoration $n_1$. The complex-fermion decoration $n_2$ is closed, and the super pentagon equation of Sec.~\ref{subsec:21d-pentagon} gives
\begin{equation}
\mathrm d\nu_3=\frac12(n_2\cupp n_2+\omega_2\cupp n_2)\pmod1\,.
\label{eq:21d-classification-obstruction}
\end{equation}
To determine which decorations satisfy this equation, recall from Appendix~\ref{app:31d-cohomology} that
\begin{equation}
H^2(X,\Ztwo)=\Hom(G,\Ztwo)\,,\qquad
H^3(X,\Uone)=0\,.
\label{eq:21d-low-groups}
\end{equation}
Since the coefficient map $j_2$ is injective in degree four by Eq.~\eqref{eq:app31d-coefficient-injection}, Eq.~\eqref{eq:21d-classification-obstruction} requires
\begin{equation}
[n_2]([n_2]+\omega_2)=0\quad\text{in }H^4(X,\Ztwo)\,.
\label{eq:21d-occupation-kernel}
\end{equation}
The mod-two cohomology ring has no zero divisors, and hence $[n_2]$ is either zero or $\omega_2$. We can choose $\nu_3=0$ for both representatives. Since $H^3(X,\Uone)=0$, any two solutions for $\nu_3$ at fixed $n_2$ differ by a coboundary.

As we showed in Sec.~\ref{subsec:21d-loop-equivalence}, the FSLU transformations trivialize the decoration $n_2=\omega_2$ and leave a Kitaev-chain ASPT on the boundary. In the cohomological AHSS, this trivialization is the incoming differential~\cite{JohnsonFreyd2020Z2}
\begin{equation}
\begin{aligned}
d_2:H^0(X,\Ztwo)&\longrightarrow H^2(X,\Ztwo)\,,\\
1&\longmapsto(\Sq^2+\omega_2\cupp)1=\omega_2\,.
\end{aligned}
\label{eq:21d-incoming-equivalence}
\end{equation}
The degree-zero class $1$ represents the boundary Kitaev chain. Including the accompanying change of the bosonic phase, we can write the cochain equivalence as
\begin{equation}
(n_2,\nu_3)\sim
\left(n_2+\omega_2,\nu_3+
\frac12 n_2\cupone\omega_2\right)\,.
\label{eq:21d-loop-cochain-equivalence}
\end{equation}
The shift in $\nu_3$ accounts for the change in the obstruction since $\mathrm d(n_2\cupone\omega_2)=n_2\cupp\omega_2+\omega_2\cupp n_2$ modulo two. For $n_2=\omega_2$, the integer lift satisfies $\omega_2\cupone\omega_2=\mathrm d\omega_2/2\pmod2$, which gives
\begin{equation}
(\omega_2,0)\sim
\left(0,\frac14\mathrm d\omega_2\right)
\sim(0,0)\,.
\label{eq:21d-explicit-trivialization}
\end{equation}
Thus, for every lift $\omega_2$ the stacking group is trivial,
\begin{equation}
\mathcal F_{2+1}(G,\omega_2)=0\,.
\label{eq:21d-finite-classification}
\end{equation}

The classes $[n_2]$ other than $0$ and $\omega_2$ have a nonzero obstruction and describe complex-fermion ASPT boundaries of the $3+1$D bosonic bulk $\nu_4=\frac12(n_2\cupp n_2+\omega_2\cupp n_2)$. Thus, a cyclic group with a nonzero twist has no such boundary decoration, while for untwisted symmetry every nonzero class $[n_2]$ gives one.

\subsection{$4+1$D 1-form symmetry}
\label{app:41d-finite-oneform}
\label{sec:41d-oneform}
\label{thm:41d-oneform-nogo}

In $4+1$D, consider a finite Abelian 1-form symmetry $G$, with classifying space $X=B^2G$ and fermionic lift $\omega_2\in H^2(X,\Z_2)$.
The full decoration data are
\begin{equation}
 (n_2,n_3,n_4,\nu_5)\,,
 \label{eq:41d-oneform-full-data}
\end{equation}
where $n_2$ is the integer $p+ip$ decoration, $n_3$ the Majorana-chain decoration, and $n_4$ the complex-fermion decoration. As before, $\nu_5$ is the bosonic phase, written additively modulo one below. The four-layer construction and its fermionic coboundaries are those of the $4+1$D $0$-form theory~\cite{Ren4DFSPT2026,RenFSPTAHSS}, evaluated on the 1-form classifying space.

For every finite Abelian 1-form symmetry $G$ and every $\omega_2$, all fermionic decorations can be removed: $n_2=n_3=n_4=0$.
This gives the cochain form of the degree-five vanishing in Appendix~\ref{app:twisted-low-degree-layers}, for both zero and nonzero twist.

\subsubsection{Removing fermionic decorations}
\label{subsec:41d-oneform-obstructions}

The $p+ip$ layer satisfies $\mathrm dn_2=0$ over $\Z$.
Since $X$ is simply connected and $H_2(X,\Z)=G$ is finite, the universal coefficient theorem gives
\begin{align}
 H^2(X,\Z)&=\Hom(G,\Z)=0\,,
 \label{eq:41d-oneform-integer-layer}\\
 H^1(X,\Z)&=0\,.
 \label{eq:app41d-integral-decoration}
\end{align}
The first equality allows us to remove $n_2$ with the corresponding changes of the higher cochains. This follows from homotopy lifting in the obstruction tower, which lifts a nullhomotopy of the integral layer to an equivalence of the full solution. The first ambiguity between choices of this equivalence is measured by $H^1(X,\Z)$ and vanishes by the second equality, leaving no residual degree-one $p+ip$ class generating further trivializations. Equivalently, the gravitational entry $H_1(X,\Omega_4^{\Spin})$ in the bordism filtration vanishes. Thus, the explicit terms involving a nonzero exact $n_2$ are unnecessary for determining the classification. Any further trivializations are included in the bordism calculation in Appendix~\ref{app:41d-bordism-details}, which uses the free $\Omega_4^{\Spin}(\pt)$ coefficient row and all differentials that can affect degree five.

With $n_2=0$, the Majorana equations are
\begin{equation}
 \mathrm dn_3=0\,,\qquad
 \mathrm dn_4=n_3\cupone n_3+\omega_2\cupp n_3\,.
 \label{eq:41d-oneform-majorana-equation}
\end{equation}
For each even-order cyclic factor, the cohomology generators obey $\Sq^2\iota_{3,i}=\iota_{5,i}$. These degree-five generators are independent of all products $\iota_{2,j}\iota_{3,i}$; hence $\Sq^2n_3+\omega_2n_3=0$ forces $[n_3]=0$. Removing this exact decoration leaves a closed $n_4$ and the phase equation
\begin{equation}
 \mathrm d\nu_5
 =\frac12\bigl(n_4\cuptwo n_4+\omega_2\cupp n_4\bigr)\pmod1\,.
 \label{eq:41d-oneform-phase-equation}
\end{equation}

\paragraph{The degree-six coefficient map.}
The mod-two degree-six basis consists of the cubic monomials in $\iota_{2,i}$ and the products $\iota_{3,i}\iota_{3,j}$, with all indices restricted to even-order cyclic factors. By Eq.~\eqref{eq:app31d-product-integral-groups}, the reductions of the integral degree-six generators are precisely these latter products. The coefficient exact sequence therefore gives
\begin{equation}
\begin{aligned}
&\ker\!\left[j_2:H^6(X,\Ztwo)\to H^6(X,\RZ)\right]\\
&=\operatorname{span}\{\iota_{3,i}\iota_{3,j}:i\leqslant j\}\,.
\end{aligned}
\label{eq:app41d-degree-six-kernel}
\end{equation}
Here we used $j_2z=0$ if and only if $\beta z=0$. Thus, $j_2$ is injective on the entire cubic polynomial subspace, even when $\Sq^1$ vanishes there.

We now evaluate $T=\Sq^2+\omega_2\cupp(-)$ on a quadratic polynomial $q\in H^4(X,\Ztwo)$. Eq.~\eqref{eq:app41d-degree-six-kernel} allows us to discard the $\iota_{3,i}\iota_{3,j}$ terms in $T(q)$, leaving
\begin{align}
\iota_{2,i}^2&\longmapsto\omega_2\iota_{2,i}^2\,,\nonumber\\
\iota_{2,i}\iota_{2,j}&\longmapsto
\iota_{2,i}^2\iota_{2,j}+\iota_{2,i}\iota_{2,j}^2
+\omega_2\iota_{2,i}\iota_{2,j}\,,\quad i<j\,.
 \label{eq:41d-oneform-quadratic-obstruction}
\end{align}
Comparison of cubic coefficients proves the exactness statement
\begin{equation}
\begin{aligned}
&\ker\!\left[j_2T:H^4(X,\Ztwo)\to H^6(X,\RZ)\right]\\
&\hspace{12mm}=\{x^2+\omega_2x:x\in H^2(X,\Ztwo)\}\,.
\end{aligned}
\label{eq:app41d-quadratic-exactness}
\end{equation}
For $\omega_2=0$, the kernel consists of the squares. For $\omega_2\ne0$, we choose a basis starting with $\omega_2$. The kernel is then spanned by $x^2+\omega_2x$ for the remaining basis elements $x$, as shown below Eq.~\eqref{eq:app-twisted-polynomial-kernel}. This change of basis concerns only the polynomial calculation and does not require a change of cyclic decomposition of $G$.

Each class on the right-hand side of Eq.~\eqref{eq:app41d-quadratic-exactness} is trivialized by a boundary Majorana-chain decoration $x$. Including the change in the bosonic phase, the full relation is
\begin{equation}
 \bigl(0,0,x\cupp x+\omega_2\cupp x,
       \mathcal O_5^\gamma[x;\omega_2]\bigr)\sim0\,,
 \label{eq:41d-oneform-full-coboundary}
\end{equation}
where the last entry is written additively. Here $\mathcal O_5^\gamma$ is the $3+1$D Majorana phase in the same cochain convention used in Sec.~\ref{sec:31d-solutions}~\cite{Ren3DFSPT2026,Ren4DFSPT2026,RenFSPTAHSS}. Its coboundary is precisely the right-hand side of Eq.~\eqref{eq:41d-oneform-phase-equation} for the displayed $n_4$. Thus, removing $n_4$ includes a definite correction of the bosonic phase. Any other solution with this decoration differs by a closed bosonic phase. Eq.~\eqref{eq:app41d-quadratic-exactness} completes this part of the no-go argument: every obstruction-free complex-fermion decoration is trivialized by this equivalence.

\paragraph{The compensating Majorana phase.}
For a closed $\Z_2$-valued two-cochain $x$, the compensating phase $\mathcal O_5^\gamma[x;\omega_2]$ is given by Eq.~\eqref{eq:31d-summary-O5} with $n_2=x$. The term with coefficient $1/4$ contributes $\tfrac12(\beta\omega_2\cupp\beta x-(\beta x)^2)$ to the coboundary by Eq.~\eqref{eq:app31d-integral-cup-boundary}. Using the Cartan and Adem cochain identities in Eq.~\eqref{eq:app31d-cartan-adem-coboundary}, we obtain
\begin{equation}
\begin{aligned}
\mathrm d\mathcal O_5^\gamma[x;\omega_2]
&=\frac12(n_4\cuptwo n_4+\omega_2\cupp n_4)\,,\\
n_4&=x\cupp x+\omega_2\cupp x\,.
\end{aligned}
\label{eq:app41d-majorana-phase-check}
\end{equation}
This is the full boundary-Majorana coboundary of Ref.~\cite{Ren4DFSPT2026}, with the same Majorana phase as the $3+1$D root state of Sec.~\ref{sec:31d-solutions}. For $x=\omega_2$ the displayed $n_4$ vanishes, and the phase is the coboundary of the $3+1$D Majorana root state pulled back along $\omega_2$.

\subsubsection{The surviving bosonic group}
\label{subsec:41d-oneform-bosonic}

After the fermionic decorations have been trivialized, a degree-three boundary complex-fermion decoration $v\in H^3(X,\Z_2)$ trivializes the bosonic phase
\begin{equation}
 \tfrac12(\Sq^2v+\omega_2v)\sim0\,.
 \label{eq:41d-oneform-bosonic-quotient}
\end{equation}
The remaining bosonic phases form the stacking group $\mathcal F_{4+1}(G,\omega_2)$. There is no further trivialization of bosonic phases from boundary Majorana decorations. The only possible Majorana source is $x=\omega_2$, and the $3+1$D solution of Sec.~\ref{subsec:31d-z2-solution}, pulled back along $\omega_2$, already integrates its phase. The bordism calculation in Appendix~\ref{app:41d-bordism-details} proves the absence of higher differentials. The ordinary spin sector contributes no degree-five class, and hence the same answer applies to symmetry-dependent responses relative to that sector.

For $G=\prod_i\Z_{N_i}$, the result as an abstract Abelian group is
\begin{equation}
 \mathcal F_{4+1}(G,\omega_2)\cong
 \left(\prod_{i<j}\Z_{\gcd(N_i,N_j)}\right)\times
 \begin{cases}
 \Z_2\,,&\Sq^1\omega_2\ne0\,,\\
 \{0\}\,,&\Sq^1\omega_2=0\,.
 \end{cases}
 \label{eq:41d-oneform-stacking-group}
\end{equation}
The splitting need not coincide with the original cyclic coordinates. Before imposing the trivializations by fermions, the integral classes corresponding to bosonic phases are
\begin{align}
 H^5(X,\RZ)&\cong H^6(X,\Z)\,,
 \label{eq:41d-oneform-raw-bosonic}\\
 H^6(X,\Z)&\cong
 \bigoplus_{N_i\text{ even}}\Z_2\langle(\beta_{N_i}a_i)^2\rangle\nonumber\\
 &\quad\oplus\bigoplus_{i<j}\Z_{\gcd(N_i,N_j)}
 \langle(\beta_{N_i}a_i)(\beta_{N_j}a_j)\rangle\,.
 \label{eq:app41d-bosonic-generators}
\end{align}
Here $\beta_{N_i}a_i=\mathrm da_i/N_i$ is the integral Bockstein. For example, the latter generator is represented by the additive phase $(a_i/N_i)\cupp\beta_{N_j}a_j$. We now derive the relations and reduce them to Eq.~\eqref{eq:41d-oneform-stacking-group}. Stacking the remaining representatives simply adds their bosonic phases.

We write $\omega_2=\sum_j\epsilon_j\iota_{2,j}$, where $j$ runs over the even-order cyclic factors. For each even-order cyclic factor $i$, we obtain the relation
\begin{equation}
(\beta_{N_i}a_i)^2+
\sum_j\epsilon_j\frac{N_j}{2}
(\beta_{N_j}a_j)(\beta_{N_i}a_i)=0\,.
\label{eq:app41d-bosonic-relations}
\end{equation}
These relations follow by applying the integral Bockstein to $\Sq^2\iota_{3,i}+\omega_2\iota_{3,i}$ using Eq.~\eqref{eq:app31d-degree-five-bocksteins}. The $\Z_4\times\Z_4$ example below that equation shows why reducing the Bockstein modulo two can miss a mixed term. Each term has order at most two, and hence interchanging the two degree-three factors leaves the relation unchanged.

To simplify these relations, we first separate the odd-order subgroup of $G$ and decompose the remaining subgroup into cyclic factors whose orders are powers of two. For $\omega_2\ne0$, we choose a cyclic factor $\Z_{2^s}$ of smallest order among those on which the twist is nonzero and denote its coordinate by $a_0$. Since the other factors on which the twist is nonzero have order at least $2^s$, we can add their coordinates to $a_0$ modulo $2^s$. In the new coordinates, $\omega_2=[a_0]_2$. For each other even-order factor $i$, the relation becomes
\begin{equation}
(\beta_{N_i}a_i)^2+
2^{s-1}(\beta_{2^s}a_0)(\beta_{N_i}a_i)=0\,.
\end{equation}
This eliminates the diagonal generator without imposing any further relation on the mixed generator, since the latter has order $\gcd(2^s,N_i)$ and is annihilated by $2^s$. For the chosen factor, the relation is $(1+2^{s-1})(\beta_{2^s}a_0)^2=0$. This leaves one diagonal $\Ztwo$ precisely when $s=1$, equivalently $\Sq^1\omega_2\ne0$. If $\omega_2=0$, all diagonal generators are eliminated directly. The odd-order factors contribute only their original mixed generators. This proves Eq.~\eqref{eq:41d-oneform-stacking-group}. The product decomposition is not canonical; the coefficient quotient in Eq.~\eqref{eq:41d-oneform-bosonic-quotient} specifies its naturality under homomorphisms of the symmetry group.

For one cyclic factor, the untwisted group is zero, while a nontrivial twist gives $\Ztwo$ when $N=2\pmod4$ and zero when $N=0\pmod4$. The surviving response is the pullback of $j_2(\iota_2\Sq^1\iota_2)$, which becomes $\tfrac12w_2w_3$ on manifolds satisfying the twisted-spin condition. For example, when $G=\Z_2$ and $\omega_2=\iota_2$, a nontrivial bosonic representative is
\begin{equation}
 (n_2,n_3,n_4,\nu_5)
 =\left(0,0,0,\frac12\iota_2\cupp \iota_3\right)\,.
 \label{eq:41d-oneform-wu-response}
\end{equation}
On manifolds satisfying the twisted-spin condition, this is the response $(-1)^{\int w_2w_3}$, detected by the Wu manifold $SU(3)/SO(3)$~\cite{JohnsonFreyd2020Z2,DebrayYu2024Anomaly}. It has no fermionic decoration. For the twisted $\Z_4$ or $\Z_8$ symmetry, $\Sq^1\omega_2=0$ and the entire group is trivial.

\section{Cochain and Lattice Realizations of Twisted 1-Form FSPTs in $3+1$D}
\label{app:cochain-twisted}
\label{app:twisted-degree-four-cochains}

We give the cochain representatives and stacking calculations used in Sec.~\ref{subsec:31d-cochain-data}. We first fix the ordered-cochain convention, derive the obstruction representative and stacking relations, and then prove completeness for arbitrary finite Abelian $G$. The cohomology input is in Appendix~\ref{app:cohomology}.

\subsection{Ordered cochains and integer lifts}
\label{app:31d-cochain-conventions}

We use the local cochains of Sec.~\ref{subsec:hf-decoration-cochains}, identified with cochains on $B^2G$ in Sec.~\ref{subsec:classifying-B2G}. The independent triangle labels and alternating-face differential are given in Eqs.~\eqref{eq:hf-independent-triangle-labels} and~\eqref{eq:framework-cochain-coboundary}. We write additive phases modulo one.

We use normalized cochains. Repeating a vertex copies its labels, inserting an identity edge for $BG$ and assigning zero to every triangle containing both copies for $B^2G$~\cite{Goerss_2009}. A normalized cochain vanishes on these degenerate configurations in additive notation, or equals one in multiplicative notation.

Unless otherwise specified, we use the same symbol for a $\mathbb Z_N$-valued cochain and its integer lift with values $0,\ldots,N-1$. The reduction $[x]_N$ also takes values in this range. In expressions involving integer lifts, operations are performed over the integers before the indicated reductions. For example, if $x=y=1$, then $\frac14[x+y]_2=0$, while $\frac14(x+y)=\frac12$. We also use $[\cdot]_N$ for the induced coefficient reduction on homology and cohomology.

Products of cochains are ordered cup products, $xy=x\cupp y$. We write $\cupp_i$ for the higher cup products, with $\cupp_0=\cupp$.

\paragraph{Word products.}
The cup and higher cup products, as well as the cochains $\zeta_{2,2}$ and $\mathcal X_5$ below, are word products, also called May--Steenrod products~\cite{berger2001combinatorial,kaufmann2020cochain}. A word $w=w_1\cdots w_L$ is a sequence of labels $w_\ell\in\{1,\ldots,k\}$ specifying which input cochain is assigned to each interval of the simplex. It defines a product $\mathop{\smile}\nolimits_w(u_1,\ldots,u_k)$ of $k$ cochains of degrees $q_1,\ldots,q_k$. Its degree is $D=\sum_jq_j-L+k$, and hence each repeated label lowers the degree by one. On an ordered simplex $0\cdots D$, the product is evaluated by a cutting rule. We cut the vertex list into $L$ consecutive intervals,
\begin{equation}
 0=i_0\leqslant i_1\leqslant\cdots\leqslant i_L=D\,,
 \label{eq:app31d-word-cuts}
\end{equation}
where the $\ell$th interval $(i_{\ell-1},\ldots,i_\ell)$ shares its endpoints with its neighbors and may consist of a single vertex. The $\ell$th interval is given to the input $u_{w_\ell}$, and each input is evaluated on its intervals joined in order. A cut contributes only if every input $u_j$ receives $q_j+1$ distinct vertices, and the contributions are summed modulo two. The labels refer to input slots, not to vertices, and equal cochains in different slots count as different inputs.

The word $12$ gives the cup product, $(u\cupp v)(0\cdots p+q)=u(0\cdots p)\,v(p\cdots p+q)$. The word $121$ gives the cup-1 product. For two 2-cochains, the only cuts of $0123$ are $0\,|\,012\,|\,23$ and $01\,|\,123\,|\,3$, and thus
\begin{equation}
 (u\cupone v)(0123)=u(023)\,v(012)+u(013)\,v(123)\,.
 \label{eq:app31d-cup1-example}
\end{equation}
More generally, the alternating word $1212\cdots$ with $i+2$ letters gives $\cupp_i$, and
\begin{equation}
 \begin{aligned}
 \mathrm d(v\cupp_i v')={}&\mathrm dv\cupp_i v'+v\cupp_i\mathrm dv'\\
 &+v\cupp_{i-1}v'+v'\cupp_{i-1}v\pmod2\,.
 \end{aligned}
 \label{eq:app31d-binary-cup-boundary}
\end{equation}
A negative cup index gives zero.

\paragraph{Cartan and Adem cochains.}
For a $q$-cocycle $u$, the Steenrod squares are $\Sq^ku=u\cupp_{q-k}u$. The Cartan formula $\Sq^2(xy)=\Sq^2x\,y+\Sq^1x\,\Sq^1y+x\,\Sq^2y$ and the Adem relation $\Sq^2\Sq^2=\Sq^3\Sq^1$ hold in cohomology, but not for cochains. For closed $\Z_2$-valued two-cochains $x$ and $y$, we use the degree-five cochains of Ref.~\cite{Ren4DFSPT2026}
\begin{equation}
 \begin{aligned}
 \zeta_{2,2}(x,y)&=\mathop{\smile}\nolimits_{1231343}(x,x,y,y)\,,\\
 \mathcal X_5(x)&=\bigl(\mathop{\smile}\nolimits_{1213243}+\mathop{\smile}\nolimits_{1213431}\\
 &\qquad+\mathop{\smile}\nolimits_{1232141}+\mathop{\smile}\nolimits_{1234321}\bigr)(x,x,x,x)\,,
 \end{aligned}
 \label{eq:app31d-cartan-adem}
\end{equation}
which we call the Cartan and Adem cochains. Their coboundaries are the cochain-level discrepancies of these two identities~\cite{medinamardones2019effective,brumfiel2020cochain}:
\begin{equation}
 \begin{aligned}
 \mathrm d\zeta_{2,2}(x,y)&=\Sq^2(xy)+\Sq^2x\,y+\Sq^1x\,\Sq^1y+x\,\Sq^2y\,,\\
 \mathrm d\mathcal X_5(x)&=(xx)\cuptwo(xx)+\Sq^1x\,\Sq^1x\pmod2\,.
 \end{aligned}
 \label{eq:app31d-cartan-adem-coboundary}
\end{equation}
For example, only the cut $0\,|\,012\,|\,2\,|\,23\,|\,3\,|\,345\,|\,5$ of the word $1231343$ gives distinct vertices to every input, and hence
\begin{equation}
 \zeta_{2,2}(x,y)(012345)=x(023)\,x(012)\,y(235)\,y(345)\,.
 \label{eq:app31d-zeta-value}
\end{equation}
These cochains fix the local phase convention of the obstruction; they are not additional cohomology generators.

For integral higher cups, we use the signed interval cuts of Ref.~\cite{RenFSPTAHSS}. An interval is \emph{inner} when its label occurs again later in the word. With inputs of degrees $r,q$ and $\ell_a=i_a-i_{a-1}+\mathbf1_{a\,\mathrm{inner}}$, the contribution from each cut is multiplied by the sign $ (-1)^\eta$, with
\begin{equation}
 \begin{aligned}
 \eta={}&i(r+q)+\binom i2+\sum_{a\,\mathrm{inner}}i_a\\
 &+\sum_{a<b,\,w_a>w_b}\ell_a\ell_b\pmod2\,.
 \end{aligned}
 \label{eq:app31d-integral-cut-sign}
\end{equation}
For inputs of degrees $r,q$, the resulting identity is
\begin{equation}
 \begin{aligned}
 \mathrm d(v\cupp_i v')={}&\mathrm dv\cupp_i v'+(-1)^r v\cupp_i\mathrm dv'\\
 &+(-1)^{r+q-i}v\cupp_{i-1}v'\\
 &+(-1)^{rq+r+q}v'\cupp_{i-1}v\,.
 \end{aligned}
 \label{eq:app31d-integral-cup-boundary}
\end{equation}
For degree-two inputs, the formula reads
\begin{equation}
 (V\cupone W)_{0123}=V_{023}W_{012}-V_{013}W_{123}\,.
 \label{eq:app31d-integral-anchor}
\end{equation}

\subsection{The analytic obstruction representative}
\label{app:31d-representative}

We use the obstruction and stacking formulas of Ref.~\cite{Ren3DFSPT2026} and the cochain operations of Ref.~\cite{RenFSPTAHSS}. The lattice symmetry transformations in Sec.~\ref{sec:31d-oneform} reproduce the $\omega_2$-dependent terms of the 0-form construction. Since a local rephasing changes the obstruction and stacking formulas together, we use the phase convention of Eq.~\eqref{eq:31d-summary-O5} for both. For pure 1-form symmetry, $s_1=n_1=0$, and hence $\widetilde n_2=n_2$ and $n_3$ is unshifted. In this subsection and the next, we work on $B^2\Z_2$ with degree-two generator $\iota_2$ and choose
\begin{equation}
 \iota_3=\iota_2\cupone \iota_2
     =[\beta\iota_2]_2\,,
 \qquad \beta\iota_2=\frac{\mathrm d\iota_2}{2}\,.
 \label{eq:app31d-binary-representatives}
\end{equation}
Here $\beta\iota_2$ is the integral Bockstein cocycle. The degree-three generator $[\iota_3]=\Sq^1[\iota_2]$ on $B^2\Z_2$ pulls back to zero on $B^2\Z_4$. For terms with coefficient $1/2$, we evaluate the brackets modulo two. For those with coefficient $1/4$, we use signed integer cups.

For $x=y=\iota_2$, the Cartan and Adem cochains of Eq.~\eqref{eq:app31d-cartan-adem} differ at the cochain level by
\begin{equation}
 \mathcal X_5(\iota_2)+\zeta_{2,2}(\iota_2,\iota_2)
 =\iota_2\cupp \iota_3+\iota_3\cupone \iota_3\pmod2\,.
 \label{eq:app31d-adem-difference}
\end{equation}
Thus, replacing $\mathcal X_5$ by $\zeta_{2,2}$ requires a compensating change of the bosonic phase $\nu_4$.
Using Eq.~\eqref{eq:app31d-pontryagin-cochain} with $a=\iota_2$ and $\mathrm d\iota_2=2\beta\iota_2$, the corresponding change follows from
\begin{equation}
 \mathrm d\left(\frac18\mathfrak P(\iota_2)\right)
 =\frac12\left(\iota_2\cupp \iota_3+\iota_3\cupone \iota_3\right)\pmod1\,.
 \label{eq:app31d-adem-coordinate-change}
\end{equation}
Changing the Adem representative changes the stacking phase by the polarization of this same cochain.

For $n_2=\omega_2=\iota_2$ and $n_3=0$, the Majorana obstruction specializes to
 \begin{align}
 \mathcal O_5^\gamma
 ={}&\frac12\left[\mathcal X_5(\iota_2)+\zeta_{2,2}(\iota_2,\iota_2)
                   +(\iota_2^2)\cupthree(\iota_2^2)\right]\nonumber\\
 &+\frac14\left[\iota_2\cupp\beta\iota_2
                     +\beta\iota_2\cupone\beta\iota_2\right]\\
 ={}&-\frac14\left[\iota_2\cupp\beta\iota_2
                     +\beta\iota_2\cupone\beta\iota_2\right]\nonumber\\
 &+\frac12(\iota_2^2)\cupthree(\iota_2^2)\pmod1\,.\nonumber
 \label{eq:app31d-specialized-obstruction}
\end{align}
The coefficient $-1/4\equiv1/2+1/4$ follows from Eq.~\eqref{eq:app31d-adem-difference}. It fixes the phase of the Majorana root state in this representative convention.

Since $\mathrm d\beta\iota_2=0$, the signed integral higher cups give
\begin{align}
 \mathrm d(\iota_2\!\cupp\!\iota_2)
 &=2\beta\iota_2\!\cupp\!\iota_2
   +2\iota_2\!\cupp\!\beta\iota_2\,,\\
 \mathrm d(\iota_2\!\cupone\!\beta\iota_2)
 &=2\beta\iota_2\!\cupone\!\beta\iota_2
   +\iota_2\!\cupp\!\beta\iota_2-\beta\iota_2\!\cupp\!\iota_2\,.
\end{align}
Consequently
\begin{equation}
 \mathrm d\mathfrak P(\iota_2)
 =4\left(\iota_2\cupp\beta\iota_2
              +\beta\iota_2\cupone\beta\iota_2\right)\,.
 \label{eq:app31d-pontryagin-transgression}
\end{equation}
For the remaining mod-two term, the higher cup product of the two generators satisfies
\begin{equation}
 \begin{aligned}
 \mathrm d(\iota_3\cupone \iota_2)
 &=\iota_3\cupp \iota_2+\iota_2\cupp \iota_3\\
 &=(\iota_2^2)\cupthree(\iota_2^2)\pmod2\,.
 \end{aligned}
 \label{eq:app31d-cartan-transgression}
\end{equation}
The last equality is the degree-two Cartan identity in the cutting rule of Eq.~\eqref{eq:app31d-word-cuts}; it holds pointwise on closed two-cochains. Its coordinate expression is
 \begin{align}
 (\iota_3\cupone \iota_2)(01234)&=\iota_2(034)\iota_2(023)\iota_2(012)\\
 &\quad+\iota_2(034)\iota_2(013)\iota_2(123)\nonumber\\
 &\quad+\iota_2(014)\iota_2(134)\iota_2(123)\nonumber\\
 &\quad+\iota_2(014)\iota_2(124)\iota_2(234)\pmod2\,.\nonumber
 \label{eq:app31d-y-coordinate}
\end{align}
Using Eqs.~\eqref{eq:app31d-pontryagin-transgression} and~\eqref{eq:app31d-cartan-transgression}, we verify the Majorana and complex-fermion solutions in Eq.~\eqref{eq:31d-z2-roots} and show that the bosonic phase is closed modulo one.

The phase factor $\nu_4$ in Eq.~\eqref{eq:31d-z2-roots} is convenient for the classification and stacking. To write down the $F$ moves of the Majorana root state explicitly, we also need to know the phase factors from the projections of the Majorana pairs. In Eq.~\eqref{eq:31d-standard-fmove}, all the projections have the positive normalization. However, the product of several projections can still have a nontrivial phase factor. For example, let us consider four Majorana fermions with the pairs $\gamma_1\to\gamma_2$ and $\gamma_3\to\gamma_4$. We first project them to the pairs $\gamma_1\to\gamma_3$ and $\gamma_4\to\gamma_2$, then to the pairs $\gamma_1\to\gamma_4$ and $\gamma_2\to\gamma_3$, and finally back to the original pairs. The state is multiplied by the phase factor $e^{-\mathrm i\pi/4}$. The same thing happens in the superfusion hexagon equation, and $\nu_4$ should cancel these phase factors. By solving the superfusion hexagon equation with the positive normalization, we obtain
\begin{equation}
\begin{aligned}
&\nu_4(01234)=(-1)^{(\iota_3\cupone\iota_2)(01234)}\\
&\quad\times
\begin{cases}
1\,,&a_{012}a_{234}=0\,,\\
e^{3\pi\mathrm i/8}\,,&a_{012}a_{234}=1\,,\ \text{connected}\,,\\
e^{5\pi\mathrm i/8}\,,&a_{012}a_{234}=1\,,\ \text{not connected}\,.
\end{cases}
\end{aligned}
\label{eq:app31d-majorana-nu4}
\end{equation}
For any $F$ move, ``connected'' means that the two triangles $\langle012\rangle$ and $\langle234\rangle$ are connected by a Kitaev chain inside the four-simplex, either before or after the standard (3-2) move in Eq.~\eqref{eq:31d-standard-fmove}. This can be read off from Fig.~\ref{fig:majorana-configurations}. They are connected after the $F$ move if $a_{024}=1$, and the Kitaev chain goes through the triangle $\langle024\rangle$. If $a_{024}=0$, they are connected before the $F$ move precisely when $a_{014}=a_{034}=a_{123}=1$, and the Kitaev chain goes through the triangle $\langle123\rangle$.

The sign in the first line is the same as the last term of $\nu_4$ in Eq.~\eqref{eq:31d-z2-roots}. The second factor comes from the projections of the Majorana pairs. It is nontrivial only if $a_{012}=a_{234}=1$. As discussed in Sec.~\ref{subsec:31d-oneform-action}, the $F$ move can exchange the partners of two Kitaev chains in this case (Fig.~\ref{fig:31d-swap}). We have checked that Eq.~\eqref{eq:app31d-majorana-nu4} satisfies the superfusion hexagon equation exactly for all the label configurations.

With the integer lift of Appendix~\ref{app:31d-cochain-conventions}, the additive shift $\rho$ from Eq.~\eqref{eq:31d-z2-roots} to Eq.~\eqref{eq:app31d-majorana-nu4} is $-\tfrac38\iota_2\cupone\beta\iota_2$ modulo one, with an additional $1/8$ in the last case of Eq.~\eqref{eq:app31d-majorana-nu4}. We compensate this shift by multiplying the Majorana operator by $e^{-2\pi\mathrm i\rho}$, leaving the $F$ move unchanged. The obstructions in Eqs.~\eqref{eq:31d-Majorana-hexagon} and~\eqref{eq:31d-summary-O5} differ by $\mathrm d\rho$. We use Eq.~\eqref{eq:app31d-majorana-nu4} for the Hamiltonian in Sec.~\ref{sec:31d-hamiltonian} and Appendix~\ref{app:majorana-hamiltonian}, and Eq.~\eqref{eq:31d-z2-roots} for stacking.

\subsection{The two stacking relations}
\label{app:31d-stacking-new}

For identical Majorana inputs $n_2=n'_2=\omega_2=\iota_2$ and $n_3=n'_3=0$, the lower output is $N_2=0$, $N_3=\iota_3$. In this convention, the stacking formula of Refs.~\cite{Ren3DFSPT2026,RenFSPTAHSS} gives
\begin{equation}
 \mathcal E_4^\gamma
 =\frac12\iota_2^2
  +\frac14(\beta\iota_2)\cuptwo(\beta\iota_2)\pmod1\,.
 \label{eq:app31d-diagonal-current}
\end{equation}
The complex and mixed corrections vanish on these inputs. The term $-[n_2^2+\omega_2\cupp n_2]_2/4$ also vanishes since we reduce the sum modulo two before lifting it. For fixed output, using Eq.~\eqref{eq:app31d-majorana-nu4} for both inputs shifts Eq.~\eqref{eq:app31d-diagonal-current} by $-2\rho$.

Both stacking relations use coboundary corrections determined by the tetrahedral cochain
\begin{equation}
 \lambda_3(0123)
 =\iota_2(012)\iota_2(023)[1-\iota_2(013)]\,.
 \label{eq:app31d-complex-primitive}
\end{equation}
Its values are zero or one. Substitution of $\beta\iota_2=\mathrm d\iota_2/2$ in the signed interval cuts gives
\begin{equation}
 (\beta\iota_2)\cuptwo(\beta\iota_2)=-\mathrm d\lambda_3
 \qquad\text{in }C^4(B^2\Z_2,\Z)\,.
 \label{eq:app31d-Y-boundary}
\end{equation}
The integer Pontryagin cochain obeys $\mathfrak P(\iota_2)=\iota_2^2+2\iota_2\cupone\nobreak\beta\iota_2$. The stacking correction for two copies of the Majorana root state therefore becomes
\begin{equation}
 \mathcal E_4
 =-\frac12\mathfrak P(\iota_2)
       -\mathrm d\left(\frac{\lambda_3}{4}\right)\pmod1\,.
 \label{eq:app31d-M-double-phase}
\end{equation}
Two copies of the half-valued term $(\iota_3\cupone\iota_2)/2$ add to an integer. Hence, two copies of the Majorana root state give $n_2=0$, $n_3=\iota_3$, and
\begin{equation}
 \nu_4=-\frac18\mathfrak P(\iota_2)-\mathrm d\frac{\lambda_3}{4}\,,
 \label{eq:app31d-M-double-data}
\end{equation}
which is the complex-fermion root state of Eq.~\eqref{eq:31d-z2-roots} up to a coboundary.

For two copies of the complex-fermion root state, the only correction is $\mathcal E_4^c=\iota_3\cuptwo\iota_3/2$. Reducing Eq.~\eqref{eq:app31d-Y-boundary} modulo two gives $\iota_3\cuptwo\iota_3=\mathrm d\lambda_3$. Hence, stacking the two copies gives $n_2=n_3=0$ and
\begin{equation}
 \nu_4=-\frac14\mathfrak P(\iota_2)+\mathrm d\frac{\lambda_3}{2}\,,
 \label{eq:app31d-C-double-data}
\end{equation}
which is the bosonic root state up to a coboundary.
Thus, the canonical formulas give both stacking relations using the same local cochain $\lambda_3$.

\subsection{Removing the exact complex decoration}
\label{app:31d-z4-reduction}

Let $a\in Z^2(B^2\Z_N,\Z_N)$ with $N=0\pmod4$, and set $\iota_2=[a]_2$.
Here the degree-three generator $\iota_3=[\beta_Na]_2$ is independent of the exact cocycle $\iota_2\cupone \iota_2$ obtained by pulling back the preceding calculation.
For the integer calculation choose
\begin{equation}
 t=\frac{a-\iota_2}{2}\,.
 \label{eq:app31d-integer-upper-digit}
\end{equation}
Its reduction $[t]_2=[\lfloor a/2\rfloor]_2$ is the two-cochain in Eq.~\eqref{eq:31d-z4-upper-bit}.
We also write $t$ for this reduction inside half-valued expressions, which are unchanged by even integer shifts.
For $N=4$ the displayed integer lift already takes values in $\{0,1\}$; for larger $N$ it need not.
The integral and mod-two differentials are
\begin{equation}
 \mathrm dt=\frac N2\beta_Na-\beta\iota_2\,,
 \qquad \mathrm dt=\iota_2\cupone \iota_2\pmod2\,.
 \label{eq:app31d-digit-differential}
\end{equation}
Here $\beta_Na=\mathrm da/N$, and the second equality uses that $N/2$ is even.

Trivializing the exact decoration $n_3=\mathrm dt$ gives the bosonic phase
\begin{equation}
 \mathcal V_4=-\frac18\mathfrak P(\iota_2)
       +\frac12\left(t\cupp t+t\cupone\mathrm dt+\iota_2\cupp t\right)\,.
 \label{eq:app31d-exact-complex-H}
\end{equation}
The higher cup is required since $t$ is not closed. Using $\mathrm d^2t=\mathrm d\iota_2=0$ modulo two gives
\begin{equation}
 \begin{aligned}
 &\mathrm d\left[\frac12\left(t\cupp t+t\cupone\mathrm dt
                                     +\iota_2\cupp t\right)\right]\\
 ={}&\frac12\left(\mathrm dt\cupone\mathrm dt
                                     +\iota_2\cupp\mathrm dt\right)\pmod1\,.
 \end{aligned}
 \label{eq:app31d-exact-complex-H-boundary}
\end{equation}
This is the complex-fermion obstruction, and hence $\mathcal V_4$ is closed modulo one.

To identify its bosonic class, substitute $\iota_2=a-2t$ in the integer Pontryagin cochain:
 \begin{align}
 \mathfrak P(\iota_2)={}&\mathfrak P(a)
       -2\left(a\cupp t+t\cupp a\right)\\
 &-2\left(a\cupone\mathrm dt
                       +t\cupone\mathrm da\right)+4\left(t\cupp t+t\cupone\mathrm dt\right)\,.\nonumber
 \label{eq:app31d-pontryagin-digit-expansion}
\end{align}
The signed higher-cup identity is
\begin{equation}
 \begin{aligned}
 \mathrm d(a\cupone t)
 ={}&\mathrm da\cupone t
          +a\cupone\mathrm dt-a\cupp t+t\cupp a\,.
 \end{aligned}
 \label{eq:app31d-digit-cup-boundary}
\end{equation}
Combining the two identities yields the exact reduction
\begin{equation}
 \begin{aligned}
 &-\frac18\mathfrak P(\iota_2)
       +\frac12\left(t\cupp t+t\cupone\mathrm dt+\iota_2\cupp t\right)\\
 &\quad=-\frac18\mathfrak P(a)
       +\mathrm d\left[
          \frac{a\cupone(a-\iota_2)}8
                    \right]\pmod1\,.
 \end{aligned}
 \label{eq:app31d-exact-bosonic-reduction}
\end{equation}
Indeed, the difference between the two sides is represented by
\begin{equation}
 a\cupp t-t\cupp t
       +\frac14\left(t\cupone\mathrm da
                         -\mathrm da\cupone t\right)\,,
\end{equation}
which is integral since $\mathrm da$ is divisible by four.
For $N=4$, $t=\lfloor a/2\rfloor$ already has values zero or one, and thus the boundary in Eq.~\eqref{eq:app31d-exact-bosonic-reduction} is $\mathrm d(a\cupone t/4)$.
For general $N=0\pmod4$, we use its displayed integer difference since replacing it by twice the canonical $0,1$ lift changes the literal boundary.
Hence, two copies of the Majorana solution with $\nu_4=\frac3{16}\mathfrak P(\iota_2)+\frac12(\iota_2\cupone\iota_2)\cupone\iota_2$ give the bosonic phase $\nu_4=-\frac18\mathfrak P(a)$, which is $N/4$ copies of the bosonic root state $\nu_4=-\frac1{2N}\mathfrak P(a)$.

The same calculation proves lift independence for a finite Abelian symmetry. Let $\lambda:G\to\Z_4$ be a homomorphism lifting $\omega_2$, and let $x$ be a $\Z_2$-valued two-cocycle. We take the canonical integer lift of the symmetry cocycle $\lambda(a)$ with values $0,1,2,3$. For the shifted cocycle, we use the integer sum $\lambda(a)+2x$, which need not take values between zero and three. Changing such a lift by a multiple of four changes $\mathfrak P/8$ only by a coboundary. Expanding with these lifts gives
\begin{equation}
 \begin{aligned}
 &-\frac18\left[\mathfrak P(\lambda(a)+2x)-\mathfrak P(\lambda(a))\right]-\frac12\left(x\cupp x+\omega_2\cupp x\right)\\
 =&-\mathrm d\left(\frac{\lambda(a)\cupone x}{4}\right)
       \pmod1\,.
 \end{aligned}
 \label{eq:app31d-lift-independence}
\end{equation}
The terms containing $\mathrm d\lambda(a)/4$ or $\mathrm dx/2$ are integral, while the others give the displayed boundary. Thus, changing the lift changes the bosonic class by precisely $\frac12(x^2+\omega_2x)$. Its image in the bosonic quotient is therefore independent of the chosen lift.

\subsection{Completeness of the finite Abelian classification}
\label{app:31d-classification-proof}

We now show that Eq.~\eqref{eq:31d-general-classification} gives the full stacking group of the cochain solutions for a finite Abelian group $G$. Recall that $X=B^2G$ is simply connected. Thus, $H^1(X,\Z)=0$ excludes a $p+ip$ decoration, and we are left with the Majorana, complex-fermion, and bosonic layers of Sec.~\ref{subsec:31d-finite-abelian}.

\paragraph{The bosonic subgroup.}
We keep the boundary theory fixed at trivial background, in accordance with Sec.~\ref{subsec:higherform-response-convention}. This excludes adding a chiral $p+ip$ layer independently of the background. For $n_2=n_3=0$, the only possible trivializations of a bosonic phase in the cochain construction come from boundary complex fermions, since the boundary Majorana decorations lie in $H^1(X,\Z_2)=0$. In the cohomological AHSS~\cite{JohnsonFreyd2020Z2}, they are given by the differential
\begin{equation}
 \begin{aligned}
 d_2:H^2(X,\Z_2)&\longrightarrow H^4(X,\Uone)\,,\\
 x&\longmapsto\frac12(x^2+\omega_2 x)\,.
 \end{aligned}
 \label{eq:app31d-incoming-bosonic}
\end{equation}
By Eq.~\eqref{eq:app31d-bosonic-half-classes}, the squares and pairwise products of the degree-two generators remain linearly independent under the coefficient map $j_2$. Hence, $d_2(x)=0$ precisely when $x(x+\omega_2)=0$. Since the mod-two cohomology ring has no zero divisors, the kernel consists of $0$ and $\omega_2$. If $G$ has $m$ even cyclic factors, the image therefore has order $2^m$ for $\omega_2=0$ and $2^{m-1}$ for $\omega_2\ne0$. Quotienting $H^4(X,\Uone)$ by this image gives $\mathcal F_{\mathrm{bos}}(G,\omega_2)$. In the untwisted case, the relations $N_i\nu_4^{(i)}=0$ for even $N_i$ leave all mixed generators unchanged and reproduce Eq.~\eqref{eq:31d-split-product}.

\paragraph{The fermionic quotients.}
By Eqs.~\eqref{eq:31d-general-majorana-kernel} and~\eqref{eq:31d-general-complex-kernel}, the only possible nonzero Majorana decoration is $[n_2]=\omega_2$, and with $n_2=0$ the only possible nonzero complex-fermion decoration is $[n_3]=\Sq^1\omega_2$. Pulling back the explicit solutions in Eq.~\eqref{eq:31d-z2-roots} along $\omega_2$ realizes each of these classes whenever it is nonzero. Within these three decoration layers, there is no incoming trivialization of the Majorana class. The complex-fermion class cannot be trivialized by a boundary Majorana decoration either, since $H^1(X,\Z_2)=0$. Counting the choices in the successive layers gives
\begin{equation}
 \medmuskip=2mu \thickmuskip=3mu
 \begin{aligned}
 |\mathcal F(G,\omega_2)|
 &=|\mathcal F_{\mathrm{bos}}(G,\omega_2)|\times
 \begin{cases}
  1\,,&\omega_2=0\,,\\
  4\,,&\Sq^1\omega_2\ne0\,,\\
  2\,,&\omega_2\ne0\,,\ \Sq^1\omega_2=0\,.
 \end{cases}
 \end{aligned}
 \label{eq:app31d-filtration-order}
\end{equation}

\paragraph{The extensions.}
For $\omega_2\ne0$, two copies of the Majorana solution cancel the Majorana decoration and give the complex-fermion decoration $\Sq^1\omega_2$. If this class is nonzero, the stacking calculation in Appendix~\ref{app:31d-stacking-new} gives the bosonic phase $[-\mathfrak P(\omega_2)/4]$ for four copies. If $\Sq^1\omega_2=0$, we can lift $\omega_2$ to a homomorphism $\lambda:G\to\Z_4$. In this case, the calculation in Appendix~\ref{app:31d-z4-reduction} gives $[-\mathfrak P(\lambda(a))/8]$ for two copies, independently of the choice of lift by Eq.~\eqref{eq:app31d-lift-independence}.

To determine the orders of these bosonic classes after imposing the trivializations, we choose $g\in G$ with $\omega_2(g)=1$ and evaluate the responses on $\mathbb{CP}^2$ with background $a=gh$, where $h$ is the integral degree-two generator with $\int_{\mathbb{CP}^2}h^2=1$. This background satisfies the twisted spin condition since $\omega_2(a)=[h]_2=w_2(T\mathbb{CP}^2)$. For every homomorphism $x:G\to\Z_2$, the trivialization $d_2(x)$ evaluates to
\begin{equation}
 \frac12\bigl(x(g)^2+x(g)\bigr)=0\pmod1\,.
 \label{eq:app31d-CP2-Wu}
\end{equation}
Thus, the evaluation is well defined on $\mathcal F_{\mathrm{bos}}$. The first bosonic class evaluates to $-1/4$. In the second case, $\lambda(g)$ is odd, and hence the class evaluates to $-\lambda(g)^2/8=-1/8$ modulo one. The two classes therefore have orders four and eight, respectively. In either case, the Majorana solution has order sixteen.

For a nonzero twist, we can cancel the Majorana decoration of any state by stacking with the inverse of the Majorana solution if needed. If a complex-fermion decoration remains, we can cancel it with two more copies. Thus, every state is generated by the Majorana solution and the bosonic subgroup. Modulo this subgroup, Eq.~\eqref{eq:31d-general-classification} leaves at most four choices when $\Sq^1\omega_2\ne0$ and at most two otherwise. Both bounds are attained by the count in Eq.~\eqref{eq:app31d-filtration-order}. Hence, there are no further independent stacking relations.

\subsection{Product groups and explicit invariant factors}
\label{app:31d-product-examples}

The basis-free presentation also gives a closed product formula after decomposing $G$ into a subgroup of odd order and a subgroup whose order is a power of two,
\begin{equation}
 G=G_{\mathrm{odd}}\times G_2\,,
 \qquad
 G_2=\prod_{i=0}^{m-1}\Z_{2^{s_i}}\,.
 \label{eq:app31d-primary-decomposition}
\end{equation}
The twist vanishes on the odd part, and mixed quadratic terms between the two parts vanish since their orders are coprime. The odd part therefore contributes an independent factor $H^4(B^2G_{\mathrm{odd}},\Uone)$, with its ordinary quadratic-group decomposition in Eq.~\eqref{eq:31d-quadratic-cyclic-decomposition}.

For $\omega_2\ne0$, we can choose cyclic coordinates in which the twist is supported on a single factor. Among the factors on which $\omega_2$ is nonzero, we label one of smallest exponent by $i=0$. For each other active factor, reduction to $\Z_{2^{s_0}}$ exists since $s_i\geqslant s_0$. Adding that reduction to the zeroth coordinate is an invertible change of coordinates on $G_2$. After these changes, the twist becomes
\begin{equation}
 \omega_2=\iota_{2,0}
 \label{eq:app31d-adapted-character}
\end{equation}
without changing the abstract symmetry group. Spectator factors with $s_j<s_0$ can occur, but they necessarily had zero coefficient in the original twist.

In this adapted decomposition, the distinguished diagonal generator $\nu_4^{(0)}$ is not trivialized. It combines with the Majorana solution into the cyclic stacking group of Eq.~\eqref{eq:31d-cyclic-classification},
\begin{equation}
 \mathcal F(\Z_{2^{s_0}},\iota_2)=
 \begin{cases}
  \Z_{16}\,,&s_0=1\,,2\,,\\
  \Z_{2^{s_0+1}}\times\Z_2\,,&s_0\geqslant3\,.
 \end{cases}
 \label{eq:app31d-distinguished-factor}
\end{equation}
For each spectator $j>0$, write $m_j=\min(s_0,s_j)$. Its diagonal and mixed generators have the three relations
\begin{align}
 2^{s_j+1}\nu_4^{(j)}&=0\,,\nonumber\\
 2^{m_j}\nu_4^{(0j)}&=0\,,\nonumber\\
 2^{s_j}\nu_4^{(j)}+2^{m_j-1}\nu_4^{(0j)}&=0\,.
 \label{eq:app31d-spectator-relations}
\end{align}
The gcd of the entries of this two-generator relation matrix is $2^{m_j-1}$, and the gcd of its maximal minors is $2^{s_j+m_j}$. The resulting stacking group is therefore
\begin{equation}
 \Z_{2^{s_j+1}}\times\Z_{2^{m_j-1}}\,.
 \label{eq:app31d-spectator-Smith}
\end{equation}
All mixed generators between two spectators remain independent. Combining these independent contributions gives
\begin{align}
 \mathcal F(G,\omega_2)\cong{}&
 H^4(B^2G_{\mathrm{odd}},\Uone)
 \nonumber\\
 &\times\mathcal F(\Z_{2^{s_0}},\iota_2)\times\prod_{j=1}^{m-1}
 \left(\Z_{2^{s_j+1}}\times
       \Z_{2^{\min(s_0,s_j)-1}}\right)
 \nonumber\\
 &\times\prod_{1\leqslant i<j\leqslant m-1}
 \Z_{2^{\min(s_i,s_j)}}\,.
 \label{eq:app31d-general-product-formula}
\end{align}
Factors $\Z_1$ and empty products are omitted.
This decomposition is not canonical, since it depends on the choice of adapted coordinates. Eq.~\eqref{eq:31d-general-classification} expresses the natural dependence on $(G,\omega_2)$.

For use in arbitrary coordinates, the bosonic extension classes themselves are
\begin{align}
 [-\mathfrak P(\omega_2)/4]={}&\sum_i\epsilon_i\frac{N_i}{2}\nu_4^{(i)}
 +\sum_{i<j}\epsilon_i\epsilon_j\frac{d_{ij}}2
       \nu_4^{(ij)}\,,
 \label{eq:app31d-q-coordinate}\\
 [-\mathfrak P(\lambda(a))/8]={}&\sum_i\epsilon_i\frac{N_i}{4}\nu_4^{(i)}
 +\sum_{i<j}\epsilon_i\epsilon_j\frac{d_{ij}}4
       \nu_4^{(ij)}\,,
 \label{eq:app31d-r-coordinate}
\end{align}
where the sums run over active even-order factors. The second formula applies only when $\Sq^1\omega_2=0$; every active $N_i$ and every active pairwise gcd is then divisible by four. It uses the lift $\lambda=\sum_i\epsilon_i a_i$ modulo four. Together with Eq.~\eqref{eq:31d-explicit-bosonic-relations}, these formulas give the coefficients of the integer relation matrix.

Some examples illustrate why the twist must be specified as well as the group:
\begin{equation}
 \begin{array}{c|c|c}
 G&\omega_2&\mathcal F(G,\omega_2)\\ \hline
 \Z_2\times\Z_2&\iota_{2,1}&\Z_{16}\times\Z_4\\
 \Z_4\times\Z_2&\iota_{2,1}&\Z_{16}\times\Z_4\\
 \Z_4\times\Z_2&\iota_{2,2}&\Z_{16}\times\Z_8\\
 \Z_4\times\Z_4&\iota_{2,1}&\Z_{16}\times\Z_8\times\Z_2\\
 \Z_8\times\Z_2&\iota_{2,1}&\Z_{16}\times\Z_4\times\Z_2\\
 \Z_8\times\Z_2&\iota_{2,2}&\Z_{16}\times\Z_{16}
 \end{array}
 \label{eq:app31d-product-examples-table}
\end{equation}
Here the twist $\iota_{2,i}$ is the parity of the $i$th factor in the displayed group.

\subsection{Parent Hamiltonian of the Majorana root state}
\label{app:majorana-hamiltonian}

In Sec.~\ref{sec:31d-hamiltonian}, we calculated the link term for a link shared by three tetrahedra. In this subsection, we construct the link terms on a general triangulation of a closed oriented three-manifold and show that they commute. We also show that the surface $S$ in Sec.~\ref{subsec:31d-oneform-action} always exists, and give more details about the symmetry of the ground state.

\begin{figure*}[t]
\centering
\begin{tikzpicture}[x=1pt,y=1pt,panel/.style={font=\small,inner sep=1pt,text=fInk},
  vlab/.style={inner sep=2pt,font=\footnotesize,text=fGray},
  nlab/.style={inner sep=1.5pt,font=\footnotesize,text=fSlate},
  lk/.style={fInk,line width=0.6pt,line join=round},
  hid/.style={fInk!75,line width=0.45pt,dash pattern=on 2.4pt off 1.6pt},
  axis link/.style={fGold,line width=1.5pt},
  new/.style={fSlate,line width=0.7pt},
  newest/.style={fSlate,line width=1.5pt},
  gone/.style={fill=fGoldLight,opacity=0.62},
  body/.style={fill=fGoldLight,opacity=0.3},
  move/.style={fInk,line width=0.6pt,-{Stealth[length=5pt]}}]
\newcommand{\octpts}{\coordinate (i) at (0,-51); \coordinate (j) at (0,51);
  \coordinate (n1) at (-36,-7); \coordinate (n2) at (15,-19); \coordinate (n3) at (36,7); \coordinate (n4) at (-15,19);
  \coordinate (w) at (-13.9,-7.1);}
\newcommand{\octback}{\draw[hid] (n1)--(n4)--(n3) (i)--(n4)--(j);}
\newcommand{\octfront}{\draw[lk] (n1)--(n2)--(n3) (i)--(n1)--(j) (i)--(n2)--(j) (i)--(n3)--(j);
  \foreach \k in {i,j,n1,n2,n3,n4} \fill[fInk] (\k) circle (1.2pt);
  \node[vlab,anchor=north] at (i) {$i$}; \node[vlab,anchor=south] at (j) {$j$};
  \node[vlab,anchor=east] at (n1) {1}; \node[vlab,anchor=north west,inner sep=0.5pt] at ($(n2)+(1.2,-0.2)$) {2};
  \node[vlab,anchor=west] at (n3) {3}; \node[vlab,inner sep=0pt] at ($(n4)+(-4.4,-7.6)$) {4};}
\newcommand{\newvertex}{\fill[white] (w) circle (2.5pt); \fill[fSlate] (w) circle (1.8pt);
  \node[nlab,anchor=south east,inner sep=0.8pt] at ($(w)+(-1.6,0.6)$) {$i'$};}
\begin{scope}[shift={(0,0)}] \octpts \node[panel] at (-34,56) {(a)};
  \octback \fill[body] (i)--(n1)--(j)--(n2)--cycle; \draw[axis link] (i)--(j); \octfront
\end{scope}
\begin{scope}[shift={(104,0)}] \octpts \node[panel] at (-34,56) {(b)};
  \octback \fill[gone] (i)--(j)--(n2)--cycle; \draw[axis link] (i)--(j);
  \draw[newest] (w)--(i) (w)--(j) (w)--(n1) (w)--(n2); \octfront \newvertex
\end{scope}
\begin{scope}[shift={(208,0)}] \octpts \node[panel] at (-34,56) {(c)};
  \octback \fill[gone] (i)--(j)--(n1)--cycle; \draw[axis link] (i)--(j);
  \draw[new] (w)--(i) (w)--(j) (w)--(n1) (w)--(n2); \draw[white,line width=3pt] (w)--(n3); \draw[newest] (w)--(n3); \octfront \newvertex
\end{scope}
\begin{scope}[shift={(312,0)}] \octpts \node[panel] at (-34,56) {(d)};
  \octback \fill[gone] (i)--(j)--(n3)--cycle; \fill[gone] (i)--(j)--(n4)--cycle; \fill[gone] (i)--(j)--(w)--cycle;
  \draw[newest] (w)--(n4); \draw[axis link] (i)--(j);
  \draw[new] (w)--(i) (w)--(j) (w)--(n1) (w)--(n2); \draw[white,line width=2.2pt] (w)--(n3); \draw[new] (w)--(n3); \octfront \newvertex
\end{scope}
\begin{scope}[shift={(416,0)}] \octpts \node[panel] at (-34,56) {(e)};
  \octback \fill[fSlate,opacity=0.2] (w)--(n3)--(n4)--cycle;
  \draw[new] (w)--(i) (w)--(j) (w)--(n1) (w)--(n2) (w)--(n3) (w)--(n4); \octfront \newvertex
\end{scope}
\foreach \x/\t in {52/(1-4),156/(2-3),260/(2-3),364/(3-2)}
  \draw[move] (\x-9,32)--(\x+9,32) node[midway,above=1pt,font=\scriptsize] {\t};
\end{tikzpicture}
\caption{Removing a general link by $F$ moves. (a) The link $\langle ij\rangle$ (gold) is shared by four tetrahedra. The numbers are only the names of the vertices, not their order. (b) The (1-4) move adds a new vertex $i'$ inside the tetrahedron $\langle ij12\rangle$ [shaded in (a)], and connects it to $i$, $j$, 1, and 2. (c) The (2-3) move removes the triangle $\langle ij2\rangle$ [shaded in (b)], and adds the link $\langle i'3\rangle$. (d) Similarly, the second (2-3) move removes the triangle $\langle ij1\rangle$ [shaded in (c)], and adds the link $\langle i'4\rangle$. Now the link $\langle ij\rangle$ is shared by only three tetrahedra. (e) The (3-2) move removes the link $\langle ij\rangle$ together with the three triangles sharing it [shaded in (d)], and adds the triangle $\langle i'34\rangle$. The links connected to the new vertex $i'$ are shown in blue, and the thick ones are added in this step.}
\label{fig:remove-link}
\end{figure*}
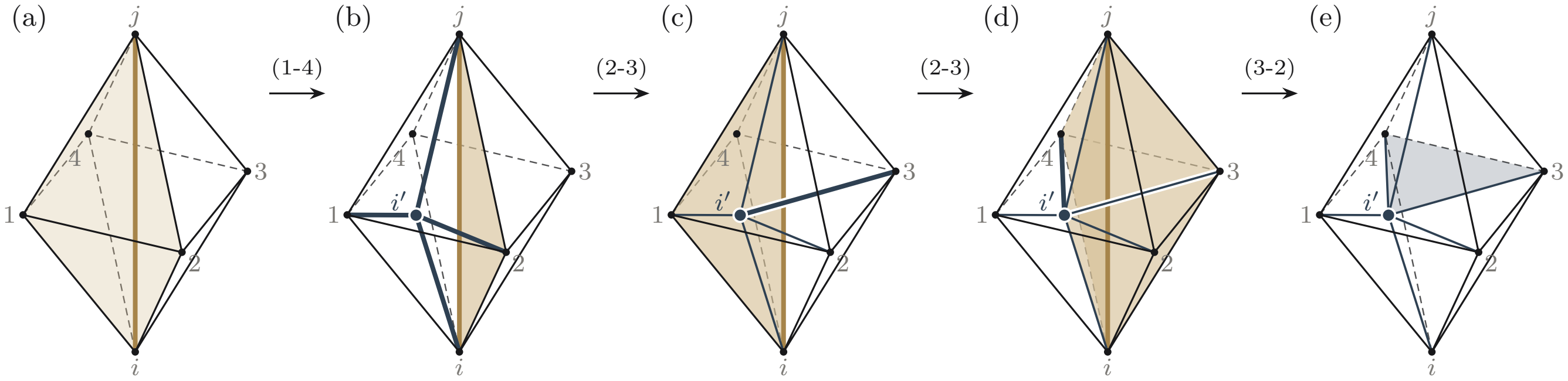

\paragraph{Link term of a general link.}

Let us consider a link $\langle ij\rangle$ with $i<j$. To remove this link, we first add a new vertex $i'$ near the link, and then use the $F$ moves in Fig.~\ref{fig:remove-link}. Here an ($m$-$n$) move changes $m$ tetrahedra to $n$ tetrahedra. For the example of four tetrahedra, there is one (1-4) move, two (2-3) moves, and one (3-2) move. Only the link $\langle ij\rangle$ is removed, and all the other links of the original triangulation are still there. All the new links are connected to the new vertex $i'$, so they never coincide with the existing links, and we can use this procedure for any triangulation. Similar to Eq.~\eqref{eq:31d-link-term}, let us denote by $F(a_{ij})$ the total $F$ move, where we only write the label of the link to be removed. The link term is then
\begin{equation}
A_{ij}\ket{a_{ij}}=\frac12\sum_{a'_{ij}}F^{-1}(a'_{ij})\,F(a_{ij})\ket{a'_{ij}}\,.
\label{eq:31d-general-link-term}
\end{equation}
Here $F^{-1}$ is the adjoint of the normalized $F$ move between pairing states at fixed labels. All the labels of the new links connected to $i'$ are the same in $F$ and $F^{-1}$. The link term does not depend on them, because the $F$ moves satisfy the superfusion hexagon equation, as shown below. At each step we use the same surface $S$ for both label configurations. We explain below how to adjust $S$ locally. After the inverse moves, we go back to the original surface $S$.

Now we calculate the phase factor of this link term. In Fig.~\ref{fig:remove-link}, there is one $F$ move for each tetrahedron $\langle ijkl\rangle$ sharing the link, and the phase factor of this $F$ move is $\nu_4$ of the four-simplex with the vertices $i$, $i'$, $j$, $k$, and $l$, or its inverse for the opposite orientation. The $F$ moves with the other branching structures can again be derived from the standard one~\cite{Wang2020}, and have the same form of phase factors. Since we can choose the labels of $i'$ freely, the simplest choice is to take $i'$ as a copy of the vertex $i$. We put $i'$ right after $i$ in the order of the vertices, and choose
\begin{equation}
a_{ii'}=0\,,\qquad a_{i'j}=a_{ij}\,,\qquad a_{i'k}=a_{ik}
\label{eq:31d-copy-labels}
\end{equation}
for all the vertices $k$ around the link. Here $a_{ij}$ is the original label of the link $\langle ij\rangle$. For this choice, there is no flux on the triangles containing both $i$ and $i'$, and all the phase factors in $F(a_{ij})$ are one. After the label of the link $\langle ij\rangle$ is changed to $a'_{ij}$, there is a flux on the triangle $\langle ii'j\rangle$, and the phase factors in $F^{-1}(a'_{ij})$ are nontrivial. So the link term is
\begin{equation}
\begin{aligned}
A_{ij}\ket{a_{ij}}=\frac12\sum_{a'_{ij}}&\prod_{\langle ijkl\rangle}\nu_4(ii'jkl)^{\pm1}\\
&\times2^{(L-1)/2}\prod_{\gamma_1\to\gamma_2}\frac{1-\mathrm i\gamma_1\gamma_2}{2}\ket{a'_{ij}}\,.
\end{aligned}
\label{eq:31d-general-link-term-explicit}
\end{equation}
Here the first product is over all the tetrahedra sharing the link $\langle ij\rangle$. The exponent is $+1$ for a positively oriented tetrahedron, and $-1$ for a negatively oriented one.\footnote{If $i$ is the second vertex of the tetrahedron, the orientation of the $F$ move is reversed and we must reverse the exponent for a general bosonic phase. For the Majorana root state this makes no difference since the first triangle has zero flux and $\nu_4=\pm1$ by Eq.~\eqref{eq:app31d-majorana-nu4}.} The vertices of $\nu_4$ should be arranged according to their order, e.g., it is $\nu_4(kii'jl)$ if $k$ is the first vertex. In $\nu_4(ii'jkl)$, the link $\langle ij\rangle$ has the new label $a'_{ij}$, and the link $\langle i'j\rangle$ has the original label $a_{ij}$. The second product is the same as in Eq.~\eqref{eq:31d-link-term-sign}. It is over the $L$ new Majorana pairs, and this factor is one if $a'_{ij}=a_{ij}$. The projections to the Majorana pairs do not give any other phase factor, as we will check below.

The physical understanding of Eq.~\eqref{eq:31d-general-link-term-explicit} is simple. In the 0-form case, the label of a vertex is changed from $g_*$ to $g'_*$, and the amplitude is the product of all the phase factors containing both $g_*$ and $g'_*$~\cite{Wang2020}. Here $i$ and $i'$ play the same role. The only difference is that they have different labels only on the link connected to $j$.

As an example, let us consider the link $\langle13\rangle$ in Fig.~\ref{fig:31d-hamiltonian}(a). It is shared by the three tetrahedra $\langle0123\rangle$, $\langle0134\rangle$, and $\langle1234\rangle$, and we add a copy $1'$ of the vertex $1$. From the explicit expression of $\nu_4$ in Eq.~\eqref{eq:app31d-majorana-nu4}, we have
\begin{equation}
\begin{aligned}
\nu_4(011'23)&=(-1)^{(a_{013}+1)a_{123}}\,,\\
\nu_4(011'34)&=(-1)^{(a_{013}+a_{134})(a_{014}+a_{134})}\,,\\
\nu_4(11'234)&=(-1)^{(a_{134}+1)a_{123}}\,,
\end{aligned}
\label{eq:31d-three-nu4}
\end{equation}
where all the fluxes on the right-hand side are the original ones. Multiplying the three phase factors, we obtain exactly the sign in Eq.~\eqref{eq:31d-link-term-sign}.

\paragraph{Changing the surface \texorpdfstring{$S$}{S}.}

An $F$ move must preserve the pairings outside the tetrahedra involved. For example, the inverse of $F_{01234}$ removes $\langle024\rangle$. If this triangle lies on $S$, preserving the boundary of $S$ at $\langle02\rangle$ requires changing $S$ on $\langle012\rangle$ or $\langle023\rangle$. This would affect exterior pairings since both $\gamma_{012B}$ and $\gamma_{023B}$ lie outside the two positively oriented tetrahedra.

Adding the boundary of a tetrahedron to $S$ modulo two is a gauge transformation that preserves the spin structure~\cite{Wang2018}. In this example we first add the boundary of $\langle0124\rangle$ to remove $\langle024\rangle$ from $S$. We have checked that such changes allow all (2-3) and (1-4) moves and their inverses for any branching.

For $\langle ijkl\rangle$, we reverse the affected pairings by taking the product of the $\gamma_B$ operators on the decorated faces in lexicographic order. This preserves fermion parity since the number of decorated faces is even. To fix the phase, we apply $P_{ijkl}$ to the vacuum on the four faces. The projection is nonzero since each inner pairing joins two different vacuum pairs. We choose the phase such that the product maps the normalized projected state for the original $S$ to that for the new $S$. If no face is decorated, this operation is the identity.

For each of the six link flips, we have checked that this operation preserves the overlap between any states satisfying the initial and final tetrahedron projectors. The check covers both orientations, all $2^6$ link configurations and all $2^4$ choices of $S$ on the four faces. Since $\nu_4$ in Eq.~\eqref{eq:31d-general-link-term-explicit} is independent of $S$, we can change $S$ before or after the link flip.

\paragraph{Consistency with the \texorpdfstring{$F$}{F} moves.}

Now we check that the link term in Eq.~\eqref{eq:31d-general-link-term-explicit} is consistent with the $F$ moves. Let us consider an $F$ move $F_{01234}$ and a link $\langle ij\rangle$ of the four-simplex $\langle01234\rangle$. On the decorated states, we can change the label of this link either before or after the $F$ move, and the results should be the same,
\begin{equation}
F_{01234}(a'_{ij})\,A_{ij}=A_{ij}\,F_{01234}(a_{ij})\,.
\label{eq:31d-link-term-consistency}
\end{equation}
Here $A_{ij}$ represents the term from $a_{ij}$ to $a'_{ij}$ in the link term, without the normalization factor $1/2$. The two $A_{ij}$ are given by Eq.~\eqref{eq:31d-general-link-term-explicit} for the triangulations before and after the $F$ move. If there is no link $\langle ij\rangle$ on one side, $A_{ij}$ is replaced by one on this side.

Eq.~\eqref{eq:31d-link-term-consistency} is nothing but the superfusion hexagon equation. To see this, we add the copy $i'$ of the vertex $i$ to the four-simplex $\langle01234\rangle$, and obtain a five-simplex. If we remove $i$ or $i'$ from the five-simplex, we obtain $\nu_4(01234)$ with the original or the new label. If we remove $j$, there is no flux on the triangles containing both $i$ and $i'$, and $\nu_4$ is one. If we remove one of the other three vertices, we obtain the phase factor $\nu_4(ii'jkl)$ in the link terms. These are all the phase factors in Eq.~\eqref{eq:31d-link-term-consistency}.

The Majorana pairs outside the four-simplex do not affect this equation, because they are not changed by the $F$ move. For a link present on both sides of the move, they connect the two triangles which share the link $\langle ij\rangle$ on the surface of the tetrahedra in the $F$ move. We can shorten this path by projecting two consecutive pairs $\gamma_1\to\gamma_2$ and $\gamma_3\to\gamma_4$ onto the pair $\gamma_2\to\gamma_3$ present at the other value of $a_{ij}$. This leaves $\gamma_1\to\gamma_4$ and changes the overlap for the link flip only by a positive factor. For the $F$ move, the normalized projection leaves the overlap unchanged since $\mathrm i\gamma_2\gamma_3$ anticommutes with $\mathrm i\gamma_1\gamma_2$, whose eigenvalue is unchanged by the move. So we only need to check the label configurations of one four-simplex. We have checked Eq.~\eqref{eq:31d-link-term-consistency} directly for all the label configurations, all the links, and all the (2-3) and (1-4) moves and their inverses with any branching, including the pairing directions on the surface $S$.

Now we can go back from the last triangulation in Fig.~\ref{fig:remove-link}(e) to the first one. There is no link $\langle ij\rangle$ in the last triangulation. Since Eq.~\eqref{eq:31d-link-term-consistency} holds for every step, the link term defined by the $F$ moves in Eq.~\eqref{eq:31d-general-link-term} is exactly the one in Eq.~\eqref{eq:31d-general-link-term-explicit}.

\paragraph{Commuting projectors.}

If we apply $A_{ij}$ in Eq.~\eqref{eq:31d-general-link-term} twice, the two $F$ moves of the intermediate state cancel as in Eq.~\eqref{eq:21d-link-term-square}, and the summation over the intermediate label gives a factor of two. So we have $A_{ij}^2=A_{ij}$. Since $F^{-1}$ is the adjoint of $F$, the link term is also Hermitian.

Now let us consider the link terms of two different links $\langle ij\rangle$ and $\langle kl\rangle$. We use the $F$ moves in Fig.~\ref{fig:remove-link} to remove the link $\langle ij\rangle$. The other link $\langle kl\rangle$ is still there after these $F$ moves. We fix the new link labels independently of $a_{ij}$ and $a_{kl}$ and use the same choice for both orders. Let us denote the total $F$ move by $F(a_{ij},a_{kl})$, and write $A_{ij}$ as in Eq.~\eqref{eq:31d-general-link-term}. No matter which link term acts first, we can use Eq.~\eqref{eq:31d-link-term-consistency} to move $A_{kl}$ to the middle of the two $F$ moves. So in both cases we have
\begin{equation}
\begin{aligned}
&A_{ij}A_{kl}\ket{a_{ij},a_{kl}}=A_{kl}A_{ij}\ket{a_{ij},a_{kl}}\\
={}&\frac14\sum_{a'_{ij},a'_{kl}}F^{-1}(a'_{ij},a'_{kl})\,A_{kl}\,F(a_{ij},a_{kl})\ket{a'_{ij},a'_{kl}}\,,
\end{aligned}
\label{eq:31d-general-commute}
\end{equation}
where $A_{kl}$ in the second line is the term from $a_{kl}$ to $a'_{kl}$ as in Eq.~\eqref{eq:31d-link-term-consistency}, on the triangulation without the link $\langle ij\rangle$. It does not depend on the label of the link $\langle ij\rangle$, so the two orders give the same result. This proof works for any two links, including two links of the same triangle.

If the decoration rule is violated near either link, both orders give zero since the link terms preserve the pairing constraints. Otherwise, these constraints fix all the Majorana pairs that change in either order, and the other modes are unaffected. Thus, Eq.~\eqref{eq:31d-general-commute} holds on the full Hilbert space.

\paragraph{Fermion parity and the surface \texorpdfstring{$S$}{S}.}

The link terms should preserve the fermion parity of the Majorana fermions. This is ensured by the surface $S$ in Sec.~\ref{subsec:31d-oneform-action}. Now we show that this surface always exists.

Let us first consider the Majorana pairs without the surface $S$, and change the label of only one link. The initial and final Majorana pairs form a closed loop around this link, which goes through all the triangles and tetrahedra sharing this link. As discussed in Sec.~\ref{subsec:31d-oneform-action}, we should go along this loop and count the pairs with the direction opposite to our direction. If the total number is odd, the fermion parity is not changed. If it is even, the fermion parity is changed. We choose our direction such that we go through a triangle $\langle ijk\rangle$ from the $A$ side to the $B$ side if the link is $\langle ik\rangle$, and from the $B$ side to the $A$ side if the link is $\langle ij\rangle$ or $\langle jk\rangle$.

Let us count the pairs inside one tetrahedron $\langle0123\rangle$ sharing this link. By checking all the label configurations, we find that the number of the pairs opposite to our direction is (mod 2)
\begin{equation}
\begin{aligned}
&1\,, && \text{for the links $\langle01\rangle$ and $\langle02\rangle$}\,,\\
&0\,, && \text{for the link $\langle03\rangle$}\,,\\
&1+a_{01}\,, && \text{for the links $\langle12\rangle$ and $\langle13\rangle$}\,,\\
&1+a_{02}+a_{12}\,, && \text{for the link $\langle23\rangle$}\,.
\end{aligned}
\label{eq:31d-opposite-pairs}
\end{equation}
For example, let us consider the link $\langle23\rangle$ of a positively oriented tetrahedron. We go from the triangle $\langle023\rangle$ to the triangle $\langle123\rangle$. If all the other labels are zero, there is only one pair $\gamma_{123B}\to\gamma_{023A}$, which is opposite to our direction. If there is a flux $a_{012}=1$, the Majorana fermion on the triangle $\langle012\rangle$ is also in this loop, and the number is changed by one. If $a_{01}=1$, the pair connected to $\gamma_{123B}$ is reversed by the symmetry action, and the number is also changed by one. So the total number is $1+a_{012}+a_{01}=1+a_{02}+a_{12}$. For a negatively oriented tetrahedron, both the directions of the pairs and our direction are reversed, so the number is the same.

From Eq.~\eqref{eq:31d-opposite-pairs}, we see that the number depends on the labels only if the link is the last link $\langle jk\rangle$ of a triangle $\langle ijk\rangle$, and the contribution of this triangle is $a_{ij}$. Since every triangle is shared by two tetrahedra, these contributions always cancel each other. The vacuum pair on each triangle sharing the link is also in this loop. It is along our direction if the link is $\langle ik\rangle$, and opposite to our direction otherwise. This does not depend on the labels either.

So if we change the label of a link, whether the fermion parity is changed only depends on this link, not on the other labels. Now we put all the numbers together. The number of triangles sharing the link is the same as the number of tetrahedra sharing it. So we only need to count the triangles and tetrahedra whose first and last vertices are the two vertices of this link. If there are an even number of them, the fermion parity is changed, and we call this link a singular link. This is the same as the singular links in the 0-form case~\cite{Wang2018}.

Since every oriented three-manifold admits spin structures, the singular links are always the boundary of a surface $S$~\cite{Wang2018}. This can also be seen from the fermion parity directly. Let us consider the label configurations without flux. There are only vacuum pairs, so the fermion parity is the same as that of the zero labels. On the other hand, if we start from the zero labels and change the labels one by one, the fermion parity is changed once for each singular link with a nonzero label. So the number of singular links with nonzero labels is always even if there is no flux. For example, if the nonzero labels are on all the links connected to one vertex, we see that there are an even number of singular links connected to this vertex. So the singular links form closed loops. Now suppose that the singular links together represent a nonzero mod-two homology class. Then we can find a closed surface on the dual lattice, such that the singular links cross it an odd number of times. If we choose nonzero labels on all the links across this surface, there is no flux, but the number of singular links with nonzero labels is odd. This is not possible, so the singular links are always the boundary of a surface $S$.

If we reverse the pairing directions on $S$ as in Sec.~\ref{subsec:31d-oneform-action}, every triangle of $S$ sharing the link changes the number of opposite pairs by one. On any other decorated triangle of $S$, if $\gamma_B$ lies on the loop, both the initial and final pairs containing it are reversed, leaving the count unchanged modulo two. A singular link is shared by an odd number of triangles of $S$, and any other link is shared by an even number of them. So the fermion parity is not changed for all the links now. Since there are only vacuum pairs for the zero labels, the fermion parity is even for all the label configurations.

\paragraph{Symmetry of the ground state.}

Let us consider the symmetry action $\mathcal U_R(h)$ in the region $R$ around one vertex $j$. As discussed in Sec.~\ref{sec:31d-hamiltonian}, we only need to compare the coefficients of two label configurations in the ground state. All the labels are zero in the first one, and the second one is obtained from the first one by $\mathcal U_R(h)$. We will use $F$ moves to show that the two coefficients are the same.

Similar to Fig.~\ref{fig:remove-link}, we add a new vertex $j'$ near $j$, and then replace $j$ by $j'$. The triangles $\langle klm\rangle$ opposite to $j$ in the tetrahedra around $j$ form a sphere. For each tetrahedron $\langle jklm\rangle$ around $j$, there is one $F$ move on the four-simplex with the vertices $j$, $j'$, $k$, $l$, and $m$. The first one is a (1-4) move, which adds the vertex $j'$ inside one of the tetrahedra. Then we consider the other tetrahedra one by one. If the triangle $\langle klm\rangle$ shares one link with the previous triangles on the sphere, we use a (2-3) move, which adds a link between $j'$ and one vertex on the sphere. If it shares two links with the previous triangles, we use a (3-2) move, which removes a link connected to $j$. We can always order the triangles so that their union at each step before the last is a disk.\footnote{Such an order is called a shelling, and it exists for any triangulation of a two-sphere~\cite{DanarajKlee1978}.} The final (4-1) move removes $j$. Each new link or triangle contains $j'$ and hence was absent from the original triangulation. The disk condition ensures that none is added twice. Therefore, we can use these $F$ moves for any triangulation. In the end, we obtain the original triangulation with $j$ replaced by $j'$.

Now we calculate the amplitude of these $F$ moves. We start from the label configuration with all the labels zero. We put $j'$ right after $j$ in the order of the vertices, and choose the label of the link $\langle jj'\rangle$ to be $a_{jj'}=0$ or $a_{jj'}=h$. The labels of the other links connected to $j'$ are chosen such that there is no flux on all the triangles containing both $j$ and $j'$. If $a_{jj'}=0$, all the labels are still zero. If $a_{jj'}=h$, the labels of the links connected to $j'$ are exactly those obtained from the zero labels by the symmetry action around $j'$. In both cases, there is no flux at all in these $F$ moves. So the phase factor $\nu_4$ is one, and all the Majorana fermions are in the vacuum pairs.

Since $A_{ij}=1$ on the ground state, the ratio of the two coefficients is determined by the link flips relating the two configurations. By Eq.~\eqref{eq:31d-link-term-consistency}, we can perform these flips before or after each $F$ move. Since the two configurations acquire the same amplitude under each $F$ move, their coefficient ratio is unchanged. They start from the same configuration, and hence their coefficients are equal at the end of the sequence.

After we identify $j'$ with $j$, the two surfaces have the same boundary and differ only inside the ball around $j$. Their difference therefore bounds a collection of tetrahedra in this ball. The corresponding gauge transformations restore the original $S$ without changing either coefficient since no triangle is decorated. Since the vacuum pairs are invariant under the symmetry action, the ground state is invariant.

\subsection{Unique ground state on any closed manifold}
\label{app:unique-ground-state}

We now calculate the ground state degeneracy of the parent Hamiltonians in Sec.~\ref{sec:parent-hamiltonian} on a closed oriented spatial manifold with a fixed spin structure. Since the terms are commuting projectors, their product projects onto the ground state subspace, and its trace gives the degeneracy.

\paragraph{\texorpdfstring{$2+1$D}{2+1D}.}

Let us first consider the Hamiltonian in Eq.~\eqref{eq:21d-hamiltonian} on a closed oriented surface. We evaluate the trace in the basis of fixed link labels and complex-fermion occupations. If the decoration rule is violated on any triangle $\langle ijk\rangle$, the state is annihilated by $P_{ijk}$. For each label configuration $\{a_{ij}\}$, the decoration rule fixes all the occupations, and hence only one state $\ket{\{a_{ij}\}}$ contributes to the trace.

Now we apply all the link terms to this state. If $A_{ij}$ changes $a_{ij}$, none of the other link terms can change it back, and the final state is orthogonal to the original one. Thus, a diagonal matrix element requires $a'_{ij}=a_{ij}$ on every link. In this case, the two $F$ moves in Eq.~\eqref{eq:21d-link-term} cancel each other, and each link contributes a factor $1/|G|$. Hence, the ground state degeneracy is
\begin{equation}
\sum_{\{a_{ij}\}}\langle\{a_{ij}\}|\prod_{\langle ij\rangle}A_{ij}|\{a_{ij}\}\rangle
=\sum_{\{a_{ij}\}}\prod_{\langle ij\rangle}\frac{1}{|G|}=1\,,
\label{eq:ground-state-degeneracy}
\end{equation}
where the last equality follows since each link has $|G|$ possible labels.

To see why the topology of the surface does not affect the result, let us consider a torus. In the toric code, the $\Z_2$ holonomies around the two noncontractible cycles distinguish the four ground states. For a configuration without flux in our model, the holonomy is the oriented sum of the link labels along the loop. The symmetry action $\mathcal U_R(h)$ leaves this sum unchanged. However, the link labels are physical degrees of freedom, and the link terms can change them one at a time. Starting from a configuration without flux, we can reach another one with a different holonomy through intermediate configurations with nonzero flux and the corresponding complex-fermion decorations. Thus, configurations with different holonomies appear in the same ground state.

The signs on the singular lines in Sec.~\ref{sec:21d-hamiltonian} appear only for $a'_{ij}\ne a_{ij}$ and hence do not affect the trace. Inequivalent choices of the singular lines correspond to different spin structures~\cite{Wang2018}, each with a unique ground state. The same calculation applies to the $2+1$D anomalous FSPT state in Sec.~\ref{sec:21d-anomalous-hamiltonian}, since its Hamiltonian is obtained by replacing $\omega_2$ by $n_2$.

\paragraph{\texorpdfstring{$3+1$D}{3+1D}.}

For the Majorana root state in Eq.~\eqref{eq:31d-hamiltonian}, the tetrahedron projectors fix the Majorana pairings. On a closed three-manifold, every triangle $\langle ijk\rangle$ is shared by two tetrahedra. If $n_2(ijk)=0$, the two Majorana fermions on this triangle are paired with each other. If $n_2(ijk)=1$, the two Majorana fermions are paired with fermions on other faces, one in each of the two tetrahedra. Thus, every Majorana fermion belongs to exactly one pair. Since the labels and the surface $S$ also fix the pairing directions, there is again only one state for each label configuration.

As shown in Sec.~\ref{sec:31d-hamiltonian} and Appendix~\ref{app:majorana-hamiltonian}, the surface $S$ ensures that the link terms preserve fermion parity, and all the terms are commuting projectors. For $a'_{ij}=a_{ij}$, the $F$ moves in Eq.~\eqref{eq:31d-general-link-term} cancel in pairs, and each link contributes a factor $1/2$. The trace in Eq.~\eqref{eq:ground-state-degeneracy} with $|G|=2$ is again one.

Different choices of $S$ with the same boundary can reverse the directions of the Majorana pairs without affecting the trace. Choices related by the gauge transformations in Appendix~\ref{app:majorana-hamiltonian} give equivalent Hamiltonians, while inequivalent choices correspond to different spin structures~\cite{Wang2018}. For example, on the three-dimensional torus the ground state is unique for each of the eight spin structures.

For a general finite Abelian group $G$, the factor $1/2$ for each link becomes $1/|G|$ as discussed in Sec.~\ref{sec:31d-hamiltonian}. The same calculation applies to the bosonic SPT states, for which there are no fermion decorations. The ground state of the stacked system is the tensor product of the individual ground states. Thus, all the $3+1$D phases constructed in Sec.~\ref{sec:31d-hamiltonian} have a unique ground state for each spin structure.

\section{Classification beyond finite symmetry}
\label{app:free-integer-cochains}

Here we derive the cochain stacking groups summarized in Table~\ref{tab:higherform-general-overview}. We consider pure higher-form symmetry and write the symmetry group as
\begin{equation}
 G=\Uone^r\times\Z^t\times G_{\mathrm{fin}}\,,
 \qquad G_{\mathrm{fin}}=\prod_{i=1}^s\Z_{N_i}\,,
 \label{eq:41d-free-general-symmetry}
\end{equation}
where $G_{\mathrm{fin}}$ is finite Abelian. As in the finite case, we classify solutions up to cochain equivalence and remove phases that are independent of the symmetry background. Continuous phase parameters are kept, and hence distinct cochain classes can belong to the same deformation class in the sense of Sec.~\ref{subsec:higherform-response-convention}.

For 1-form symmetry, the distinction between the continuous and discrete factors can be seen directly from the classifying space
\begin{equation}
\begin{aligned}
 X=B^2G&\simeq (B^2\Uone)^r\times (B^2\Z)^t\times B^2G_{\mathrm{fin}}\\
 &\simeq K(\Z,3)^r\times K(\Z,2)^t\times B^2G_{\mathrm{fin}}\,.
\end{aligned}
 \label{eq:app-free-background}
\end{equation}
It follows that the twist $\omega_2$ can be nonzero only on the discrete factors. We denote its restriction to the finite subgroup by $\omega_2|_{G_{\mathrm{fin}}}$.

\begin{table*}[t]
\caption{Cochain classification through $4+1$D for pure higher-form symmetry, extending Table~\ref{tab:higherform-nogo-overview} to products of finite Abelian groups, continuous $\Uone$ factors, and discrete $\Z$ factors. We keep continuous phase parameters. In $4+1$D, the cochain equations fix the coefficient of the cubic term in the obstruction. Here $r$ is the number of $\Uone$ factors. We omit the cases $k=D-1$, which admit only the bosonic responses given in Eqs.~\eqref{eq:app-free-11d-phase} and~\eqref{eq:app-free-top-form}.}
\label{tab:higherform-general-overview}
\setlength{\tabcolsep}{5pt}\renewcommand{\arraystretch}{1.2}
\begin{ruledtabular}
\begin{tabular}{llll}
Spacetime & Symmetry and twist & Classification & Stacking group \\
\hline
$2+1$D & 1-form, any $\omega_2$ & Bosonic only & $(\RZ)^r$, Eq.~\eqref{eq:app-free-21d-phase} \\
\hline
\multirow{3}{*}{$3+1$D}
 & 1-form, $\omega_2=0$ & Bosonic only & Eq.~\eqref{eq:app-free-31d-untwisted} \\
 & 1-form, $\omega_2\ne0$ & \textbf{Fermionic} & Eqs.~\eqref{eq:31d-bosonic-quotient}, \eqref{eq:31d-general-classification}, \eqref{eq:31d-general-quadratic-group} \\
 & 2-form & Bosonic only & $(\RZ)^r$, Eq.~\eqref{eq:app-free-next-form} \\
\hline
\multirow{4}{*}{$4+1$D}
 & 1-form, with a $\Z$ factor and no twist on finite factors & \textbf{Fermionic} & Eq.~\eqref{eq:41d-free-stacking} \\
 & 1-form, all other cases & Bosonic only & Eq.~\eqref{eq:41d-free-stacking} \\
 & 2-form & Trivial & $\{0\}$ \\
 & 3-form & Bosonic only & $(\RZ)^r$, Eq.~\eqref{eq:app-free-next-form} \\
\end{tabular}
\end{ruledtabular}
\end{table*}

\subsection{\texorpdfstring{1-form symmetry through $3+1$D}{1-form symmetry through 3+1D}}
\label{app:free-integer-lower-dimensions}
\label{app:free-integer-input}

We use the generators of Appendix~\ref{app:31d-cohomology} and Eq.~\eqref{eq:app-free-continuous-generators}. Denote the integral degree-two cocycles by $a_1,\ldots,a_t$, the $\Z_{N_i}$-valued cocycles by $a_{t+i}$, and the integral degree-three characteristic cocycle of the $\alpha$th continuous factor by $a_{3,\alpha}$. Then we have
\begin{equation}
 H^1(X,\Z)=0\,,\qquad H^2(X,\Z)=\Z^t\,,\qquad H_3(X,\Z)=\Z^r\,.
 \label{eq:app-free-low-groups}
\end{equation}
The mod-two degree-two generators $\iota_{2,j}$ come from the free and even-order finite factors. The degree-three generators come from the continuous and even-order finite factors. Every degree-three generator lifts to an integral class and has its own independent image under $\Sq^2$ in degree five. The low-degree mod-two algebra is polynomial.

\subsubsection{\texorpdfstring{Phases in $1+1$D and $2+1$D}{Phases in 1+1D and 2+1D}}

In $1+1$D, the equations of Ref.~\cite{RenFSPTAHSS} reduce to
\begin{equation}
 \mathrm dn_0=0\,,\qquad
 \mathrm dn_1=n_0\omega_2\,,\qquad
 \mathrm d\nu_2=\tfrac12n_1\omega_2\,.
 \label{eq:app-free-11d-equations}
\end{equation}
The constant Majorana-chain decoration $n_0=1$ is obstructed when $\omega_2\ne0$. For $\omega_2=0$, it is the symmetry-independent Arf phase, which we remove. Since $H^1(X;\Z_2)=0$, the complex-fermion decoration $n_1$ can then be set to zero. The phase is a cocycle, and all stacking corrections vanish. Thus, the stacking group consists of the bosonic phases
\begin{equation}
\begin{gathered}
 \nu_2\in H^2(X;\RZ)
 \cong(\RZ)^t\times\Hom(G_{\mathrm{fin}},\RZ)\,,\\
 \nu_2\sim\nu_2+\omega_2/2\,,
\end{gathered}
\label{eq:app-free-11d-phase}
\end{equation}
where the identification follows from the residual fermion-parity gauge equivalence. Here $\omega_2/2$ denotes the homomorphism from $\Z^t\times G_{\mathrm{fin}}$ to $\RZ$ taking values zero or $1/2$. The $\Uone$ factors contribute no degree-two class. On a closed oriented surface, the twisted spin condition in Eq.~\eqref{eq:higherform-twisted-spin-condition} restricts the background flux to $\ker\omega_2$. Every such flux is realized on $S^2$, and two responses agree on all these fluxes precisely when they differ by a multiple of $\omega_2/2$. For $G=\Z_N$, the group is $\Z_N$ without a twist and $\Z_{N/2}$ with a nonzero twist ($N$ even). In particular, twisted $\Z_2$ is trivial, while twisted $\Z_4$ has a bosonic $\Z_2$ state.

For $\omega_2\ne0$, the obstructed decoration $n_0=1$ gives a $1+1$D Majorana ASPT. Its $2+1$D bulk has $(n_2,\nu_3)=(\omega_2,0)$ and is trivialized by Eq.~\eqref{eq:21d-explicit-trivialization}. This is the boundary origin of the trivialization that removes the apparently allowed bulk decoration $n_2=\omega_2$.

In $2+1$D, the universal coefficient theorem implies that $j_2:H^4(X,\Z_2)\to H^4(X,\RZ)$ is injective since $H_3(X,\Z)=\Z^r$ is free. Thus, the complex-fermion decoration satisfies $[n_2]([n_2]+\omega_2)=0$ and is either zero or $\omega_2$. The trivialization by a boundary Majorana-chain decoration in Eq.~\eqref{eq:21d-explicit-trivialization} removes the latter. The remaining phases form the full $2+1$D cochain stacking group
\begin{equation}
 H^3(X,\RZ)=(\RZ)^r\,.
 \label{eq:app-free-21d-phase}
\end{equation}

\subsubsection{\texorpdfstring{Stacking in $3+1$D}{Stacking in 3+1D}}
\label{subsec:31d-general-group}

In $3+1$D, the argument leading to Eqs.~\eqref{eq:31d-general-majorana-kernel} and~\eqref{eq:31d-general-complex-kernel} still applies since the mod-two cohomology ring is polynomial in the relevant degrees and every degree-three class is the reduction of an integral class. Pulling back the twisted $\Z_2$ root states along $\omega_2$ again realizes the allowed decorations. Thus, the Majorana and complex-fermion layers are $\langle\omega_2\rangle$ and $\langle\Sq^1\omega_2\rangle$, respectively. The corresponding anomalous boundary decorations give the same bulk trivializations as in Table~\ref{tab:aspt-boundaries}, with the allowed classes now determined by the cohomology of $X$ in Eq.~\eqref{eq:app-free-background}.

The discrete $\Z$ factors allow additional bosonic phases. By the quadratic group decomposition in Eq.~\eqref{eq:app31d-quadratic-direct-sum}, we have
\begin{equation}
\begin{aligned}
 H_4(X;\Z)&=\Gamma(\Z^t\oplus G_{\mathrm{fin}})\\
 &\cong\Z^{t(t+1)/2}\oplus G_{\mathrm{fin}}^t\oplus\Gamma(G_{\mathrm{fin}})\,.
\end{aligned}
 \label{eq:app-free-31d-quadratic-homology}
\end{equation}
The continuous factors contribute neither to this group nor to the twist. In particular, for $t=0$ we recover the classification for $G_{\mathrm{fin}}$, in agreement with the bordism calculation in Appendix~\ref{app:31d-oneform}. Taking the Pontryagin dual gives
\begin{equation}
 \begin{aligned}
 H^4(X;\RZ)\cong{}&(\RZ)^{t(t+1)/2}\times G_{\mathrm{fin}}^t\\
 &\times H^4(B^2G_{\mathrm{fin}};\RZ)\,.
 \end{aligned}
 \label{eq:31d-general-quadratic-group}
\end{equation}
The first factor consists of quadratic phases of the integral cocycles and the second of their mixed phases with finite symmetry backgrounds. By the cyclic decomposition of $G_{\mathrm{fin}}$, the last factor contains one diagonal $\Z_{N_i\gcd(2,N_i)}$ for each finite cyclic factor and the mixed factors $\Z_{\gcd(N_i,N_j)}$. To obtain the bosonic subgroup, we impose the trivializations $\tfrac12(x^2+\omega_2x)\sim0$ of Eq.~\eqref{eq:31d-bosonic-quotient}.

For $\omega_2=0$, these trivializations remove the order-two subgroup on each even finite diagonal and identify $\theta$ with $\theta+1/2$ on each free diagonal, giving $(\RZ)/\langle1/2\rangle\cong\RZ$. The mixed terms are unchanged since $(x+y)^2=x^2+y^2$ over $\Ztwo$. Both fermionic layers vanish, and hence the full stacking group is
\begin{equation}
 \mathcal F(G,0)\cong
 (\RZ)^{t(t+1)/2}\times G_{\mathrm{fin}}^{t+1}
 \times\prod_{i<j}\Z_{\gcd(N_i,N_j)}\,.
 \label{eq:app-free-31d-untwisted}
\end{equation}
All these states are bosonic. Setting $r=t=0$ recovers Eq.~\eqref{eq:31d-split-product}.

For $\omega_2\ne0$, the same stacking relations as in Eq.~\eqref{eq:31d-general-classification} determine the full group. Indeed, twice the Majorana solution has complex-fermion decoration $\Sq^1\omega_2$. Thus, we can remove both fermionic decorations of any state by subtracting a suitable multiple of this solution. Its first bosonic multiple obeys the same relation obtained by pullback in Sec.~\ref{subsec:31d-finite-abelian}. Since $H^1(X;\Z_2)=0$, there are no degree-one boundary classes that could impose further trivialization relations.

For $G=\Z$ and $\omega_2=[a]_2$ as in Sec.~\ref{subsec:31d-beyond-finite}, the trivialization $\tfrac12(x^2+\omega_2x)$ vanishes for both choices of $x$, and hence every phase $\theta a^2$ survives. Since $\mathrm da=0$, we have $\mathfrak P(a)=a^2$ and hence Eq.~\eqref{eq:app31d-exact-bosonic-reduction} gives the bosonic phase $[-a^2/8]$ for two copies of the Majorana solution.

\subsection{\texorpdfstring{Integer $p+ip$ decorations in $4+1$D}{Integer p+ip decorations in 4+1D}}
\label{app:free-integer-derivation}

In $3+1$D, the integral background $a$ of a discrete $\Z$ 1-form symmetry gives the bosonic phase $\theta a^2$. In $4+1$D, the same background allows us to decorate the symmetry defects with $p+ip$ superconductors. On a four-dimensional spatial lattice, each triangle is dual to a two-dimensional cell that can carry $p+ip$ sheets. The integer occupation $n_2$ counts the sheets on this cell, with opposite signs corresponding to opposite chiralities. The condition $\mathrm dn_2=0$ ensures that the sheets join along their common edges. By Eq.~\eqref{eq:app-free-low-groups}, only the discrete $\Z$ factors can contribute to $[n_2]$.

We now determine how many $p+ip$ sheets we can consistently assign per unit of background flux. In addition to $n_2$, the decoration data consist of the Majorana-chain occupation $n_3$, the complex-fermion occupation $n_4$, and the phase $\nu_5$, which we write additively modulo one. The four cochain equations are
\begin{align}
 \mathrm dn_2&=0\quad\text{over }\Z\,,\nonumber\\
 \mathrm dn_3&=[n_2]_2\cupp[n_2]_2+\omega_2\cupp[n_2]_2
                         \quad\bmod2\,,\nonumber\\
 \mathrm dn_4&{}=\mathcal O_5[n_2,n_3]\quad\bmod2\,,\nonumber\\
 \mathrm d\nu_5
   &=\mathcal O_6[n_2,n_3,n_4]\quad\bmod1\,.
 \label{eq:41d-free-integer-tower}
\end{align}
We use the obstruction and stacking formulas of Ref.~\cite{RenFSPTAHSS} and the phase convention of Ref.~\cite{Ren4DFSPT2026}. The cubic term $n_2^3/12$ in $\mathcal O_6$ contributes when $n_2$ has a nonzero free integral class.

We first simplify the bosonic obstruction for $n_2=2ma$ without a twist and $n_2=4ma$ for any twist, where $a$ is an integral two-cocycle. With the integer lifts of Appendix~\ref{app:31d-cochain-conventions}, the cochain $-(n_2^2+\omega_2 n_2)/2$ is even in both cases, and hence its higher cup terms are integral. Since $\omega_2 n_2^2/8$ is also integral, the cup product of $\omega_2/4$ with this cochain gives $-\omega_2^2 n_2/8$ modulo one. Thus,
\begin{equation}
 \begin{aligned}
 \mathcal O_6[n_2,0,0]=\frac{y_6}{2}-\frac{\omega_2^2 n_2}{8}+\frac{\mathfrak P(\omega_2)n_2}{16}+\frac{n_2^3}{12}\pmod1\,,
 \end{aligned}
 \label{eq:app-free-restricted-obstruction}
\end{equation}
where the $\Z_2$-valued cochain $y_6$ is the polynomial of Ref.~\cite{RenFSPTAHSS} in $\omega_2$ and the three lowest binary digits of $n_2$ on the triangles $0ij$ of an ordered six-simplex.

\subsubsection{\texorpdfstring{A single discrete $\Z$ factor}{A single discrete Z factor}}
\label{app:free-single-z}

For $G=\Z$, we write $a$ for the integral generator and $\iota_2=[a]_2$ for its mod-two reduction. The cohomology rings are
\begin{equation}
 H^*(B^2\Z;\Z)=\Z[a]\,,\qquad
 H^*(B^2\Z;\Ztwo)=\Ztwo[\iota_2]\,.
 \label{eq:41d-free-z-cohomology}
\end{equation}
For $\omega_2=0$, a single sheet per unit flux is obstructed since $\iota_2^2$ is nonzero in cohomology. Thus, $n_2=2ma$ for some integer $m$. Since $H^3(B^2\Z;\Ztwo)=0$, we can choose $n_3=0$. Each term in $\mathcal O_5[2ma,0]$ vanishes since it contains $[n_2]_2$ or $\omega_2$. With $n_4=0$, Eq.~\eqref{eq:app-free-restricted-obstruction} gives
\begin{equation}
 \left[\mathcal O_6[2m a,0,0]\right]
   =\frac{m^3}{6}[a^3]
   =\frac{m}{6}[a^3]\quad\bmod1\,.
 \label{eq:41d-free-z-source}
\end{equation}
To obtain the first equality, we substitute $n_2=2ma$ into the polynomial for $y_6$, which gives $y_6=[m]_2\iota_2^3$. The mod-two cubic term then contributes $m^3a^3/2$ and the integer cubic term contributes $(2ma)^3/12$. Their sum is $m^3a^3/6$ modulo one. The last equality follows from $m^3-m\in6\Z$. A closed complex-fermion decoration cannot change this obstruction since $\Sq^2(\iota_2^2)=0$. Since $a^3$ generates $H^6(B^2\Z;\Z)$, the obstruction vanishes precisely when $m=0\pmod6$. In this case it vanishes already at the cochain level. We can choose
\begin{equation}
 (n_2,n_3,n_4,\nu_5)=(12k a,0,0,0)\,,
 \qquad k\in\Z\,.
 \label{eq:41d-free-z-untwisted}
\end{equation}

For $\omega_2=\iota_2$, the two terms in the equation for $\mathrm dn_3$ cancel even for a single sheet. To study the remaining obstructions, we first consider $n_2=4ma$, for which the lower obstructions from the integer decoration vanish since $[n_2]_2=[n_2/2]_2=0$. We can again take $n_3=0$, but we now allow $[n_4]=\epsilon\iota_2^2$ with $\epsilon\in\{0,1\}$. For this choice of $n_2$, the polynomial for $y_6$ reduces to $y_6=[m]_2\iota_2\cupp(\iota_2^2+\mathrm d\lambda_3)$ modulo two, with $\lambda_3$ as in Eq.~\eqref{eq:app31d-complex-primitive}. Thus, the combination $y_6/2-\omega_2^2 n_2/8$ in Eq.~\eqref{eq:app-free-restricted-obstruction} is the coboundary of $[m]_2\iota_2\cupp\lambda_3/2$ modulo one.

The universal cohomology class $[\mathcal O_6]$ is determined by its evaluation on $\mathbb{CP}^3$ with hyperplane class $a$. Note that this background does not admit a twisted spin structure since $w_2(T\mathbb{CP}^3)=[4a]_2=0$ while $[a]_2\ne0$. We obtain
\begin{equation}
 \left\langle\mathcal O_6,[\mathbb{CP}^3]\right\rangle
 =\frac m4+\frac{16m^3}{3}+\frac\epsilon2\pmod1\,.
 \label{eq:app-free-twisted-period}
\end{equation}
The term $m\mathfrak P(\iota_2)a/4$ gives the first contribution since the Pontryagin square of $\iota_2=[a]_2$ is represented by $a^2$ modulo four. The other two contributions come from $(4ma)^3/12$ and $j_2(\omega_2[n_4])$, respectively. A suitable choice of $\epsilon$ cancels the obstruction precisely when
{\medmuskip=2mu \thickmuskip=3mu
\begin{align}
 3m+64m^3=0\mkern-8mu\pmod6\;\Longleftrightarrow\; m=0\mkern-8mu\pmod6\,.
 \label{eq:app-free-twisted-divisibility}
\end{align}
}
To see why this excludes all occupations $n_2=ka$ with $k$ nonzero modulo four, recall that the integer occupations add under stacking. For odd $k$, four copies give $4ka$. For $k=2\bmod4$, two copies give $2ka$. Both have the form $4ma$ with odd $m$, in contradiction with Eq.~\eqref{eq:app-free-twisted-divisibility}. Substituting $m=6k$ in Eq.~\eqref{eq:app-free-twisted-period} then fixes $\epsilon=[k]_2$. Thus, the twisted solutions have
\begin{align}
 n_2=24k a\,,\quad n_3=0\,,\quad n_4=[k]_2\,\iota_2^2\,,\quad k\in\Z\,.
 \label{eq:41d-free-z-twisted}
\end{align}
For the root state with $k=1$, the integer decoration contributes $a^3/2$ modulo one to the obstruction. The complex-fermion decoration $n_4=\iota_2^2$ cancels this contribution through $\omega_2\cupp n_4/2$ and hence is fixed by the integer occupation. We give an explicit $\nu_5$ in Eq.~\eqref{eq:app-free-twisted-phase} below.

To see that these representatives exhaust the possibilities, consider the difference between two solutions with the same integer occupation. At $n_2=0$, the Majorana class vanishes since $H^3(B^2\Z;\Ztwo)=0$. In the untwisted case, the complex-fermion class $\iota_2^2$ is trivialized by a boundary Majorana-chain decoration through $\Sq^2\iota_2=\iota_2^2$. In the twisted case, it has the nonzero obstruction $[a^3]/2$. Finally, $H^5(B^2\Z;\RZ)=0$ leaves no independent bosonic phase. Thus, for either twist the integer $k$ determines the cochain solution up to equivalence. Since the occupations add under stacking, the full cochain stacking groups are
\begin{equation}
 \mathcal F_{4+1}(\Z,0)\cong\Z\,,\qquad
 \mathcal F_{4+1}(\Z,\iota_2)\cong\Z\,.
 \label{eq:41d-free-z-stacking}
\end{equation}

\subsubsection{Integer decorations for product groups}
\label{app:free-integer-lattice}
\label{subsec:41d-free-general}

For the general symmetry group in Eq.~\eqref{eq:41d-free-general-symmetry}, the classes $[a_1],\ldots,[a_t]$ generate $H^2(X;\Z)\cong\Z^t$ by Eq.~\eqref{eq:app-free-low-groups}. For $\omega_2=0$, restricting to each $\Z$ factor shows that the coefficient of $[a_j]$ must be divisible by twelve, as in Eq.~\eqref{eq:41d-free-z-untwisted}. Conversely, pulling back the single-factor solution along the map $X\to B^2\Z$ specified by an integral degree-two cocycle $a$ gives a solution with $n_2=12a$. Thus, the allowed untwisted occupations form $12\Z^t$.

For nonzero twist, the obstruction can also involve products of classes from different factors. We will use two properties of the coefficient map $j_2$.

First, $j_2$ is injective on all cubic polynomials in the $\iota_{2,j}$. For each free or even finite cyclic coordinate, map $\Z$ to that coordinate by sending $1$ to its generator. The resulting map from a product of $\mathbb{CP}^{\infty}$ spaces to $X$ pulls the $\iota_{2,j}$ back to independent degree-two generators. Their cubic monomials remain independent, and $j_2$ sends each integral monomial to its nonzero half-valued class. This detects every coefficient of the original cubic polynomial. Second, $j_2$ annihilates the reduction of an integral torsion class since the coefficient map $\Z\to\RZ$, $1\mapsto1/2$, factors through $\mathbb R$. In particular,
\begin{equation}
 j_2\bigl[(\Sq^1\iota_{2,i})(\Sq^1\iota_{2,j})\bigr]=0\,.
 \label{eq:app-free-torsion-products}
\end{equation}
Indeed, $\Sq^1$ vanishes on the free generators and is the reduction of a torsion integral Bockstein on the finite generators. Products of two continuous degree-three classes can lift to free integral classes; they do not occur in Eq.~\eqref{eq:app-free-torsion-products}.

Motivated by the twisted root state for a single $\Z$ factor, we first consider $n_2=24a$. The integer-layer contributions to the lower obstruction functions vanish, and removal of the exact Majorana cochain leaves
\begin{equation}
 \left[\mathcal O_6(24a,0,n_4;\omega_2)\right]
 =j_2\left[\omega_2^2[a]_2+
            (\Sq^2+\omega_2\cupp)[n_4]\right]\,.
 \label{eq:app-free-24-source}
\end{equation}
The contribution from the complex-fermion decoration $n_4$ takes the same form as in Eq.~\eqref{eq:41d-oneform-phase-equation}. For $n_2=24a$, $y_6=0$ since $n_2$ vanishes modulo eight. Thus, Eq.~\eqref{eq:app-free-restricted-obstruction} reduces to the Pontryagin square term $\tfrac32\mathfrak P(\omega_2)a$, which represents $j_2(\omega_2^2[a]_2)$. For $n_2=48a$, this term is also integral, and hence $(48a,0,0,0)$ is a solution for any twist.

To decide when the first term in Eq.~\eqref{eq:app-free-24-source} can be removed, choose a linear cohomology basis with $\iota_{2,0}=\omega_2$. Modulo the terms annihilated in Eq.~\eqref{eq:app-free-torsion-products}, Cartan's formula gives
\begin{align}
 \label{eq:app-free-quadratic-map}
 (\Sq^2+\omega_2\cupp)\iota_{2,0}^2&=\iota_{2,0}^3\,,\\
 (\Sq^2+\omega_2\cupp)(\iota_{2,0}\iota_{2,j})
 &=\iota_{2,0}\iota_{2,j}^2\,,\quad j>0\,,\nonumber\\
 (\Sq^2+\omega_2\cupp)\iota_{2,j}^2
 &=\iota_{2,0}\iota_{2,j}^2\,,\quad j>0\,,\nonumber\\
 (\Sq^2+\omega_2\cupp)(\iota_{2,i}\iota_{2,j})
 &=\iota_{2,i}^2\iota_{2,j}+\iota_{2,i}\iota_{2,j}^2\nonumber\\
 &\quad+\iota_{2,0}\iota_{2,i}\iota_{2,j}\,,\quad 0<i<j\,.\nonumber
\end{align}
None of these images contains $\iota_{2,0}^2\iota_{2,j}$ for $j>0$. Injectivity of $j_2$ on cubics therefore proves
\begin{equation}
 n_2=24a\text{ is allowed}\Longleftrightarrow
 [a]_2\in\langle\omega_2\rangle\,,\quad\omega_2\ne0\,.
 \label{eq:app-free-24-criterion}
\end{equation}
The basis change here is only a linear change of mod-two cohomology coordinates; it does not assume an automorphism of the symmetry group.

Suppose first that $\omega_2|_{G_{\mathrm{fin}}}\ne0$. After decomposing $G_{\mathrm{fin}}$ into cyclic factors of prime power order, we choose a factor of smallest order among those on which $\omega_2$ is nonzero. Adding suitable reductions of the free coordinates to this finite coordinate removes the free part of $\omega_2$. This change is a group automorphism. Restriction to the free subgroup is then untwisted, and hence any decoration has the form $12a$. Two copies have decoration $24a$, for which Eq.~\eqref{eq:app-free-24-criterion} forces $a$ even, since a purely free class cannot equal a twist with a nonzero finite component. The original decoration is consequently $24a'$ for an integral $a'$, and applying the same criterion forces $a'$ even. Thus, the allowed decoration is exactly $48\Z^t$.

If $\omega_2|_{G_{\mathrm{fin}}}=0$ but $\omega_2\ne0$, an integral free basis can be chosen with $\omega_2=[a_1]_2$. Restriction to the first factor gives a coefficient in $24\Z$, while each other free coefficient lies in $12\Z$. Stacking twice and applying Eq.~\eqref{eq:app-free-24-criterion} first forces these other coefficients into $24\Z$. Applying the criterion once more to the original decoration forces them into $48\Z$. The first coefficient remains in $24\Z$. The $48a_j$ solutions above and the explicit $24a_1$ solution below prove sufficiency.

Combining these cases, we obtain the integer decoration layer
\begin{equation}
 E_\infty^{2,3}=
 \begin{cases}
  12\displaystyle\bigoplus_{j=1}^{t}\Z\cdot[a_j]\,,&\omega_2=0\,,\\[1mm]
  24\Z\cdot[a_1]\oplus48\displaystyle\bigoplus_{j=2}^{t}\Z\cdot[a_j]\,,
    &\omega_2=[a_1]_2\ne0\,,\\[1mm]
  48\displaystyle\bigoplus_{j=1}^{t}\Z\cdot[a_j]\,,
    &\omega_2|_{G_{\mathrm{fin}}}\ne0\,.
 \end{cases}
 \label{eq:41d-free-integer-lattice}
\end{equation}
Here $\Z\cdot[a_j]$ denotes the integer multiples of $[a_j]$. In the second line, the twist vanishes on $G_{\mathrm{fin}}$ and we have chosen the basis as above. Although the twist vanishes on each of the remaining $\Z$ factors separately, the mixed obstruction requires a multiple of forty-eight sheets per unit flux on each of them.

In $E_\infty^{p,q}$, $p$ denotes the cochain degree and $q$ is the spacetime dimension of the decorating phase. In the homological AHSS, the corresponding integer contribution comes from degree-six bordism, starting with the filtration piece $E^\infty_{2,4}$. This explains why the integer layer is compatible with the vanishing of the untwisted fermionic entries in total degree five in Appendix~\ref{app:nogo-discrete-free}.

The cochain equations~\eqref{eq:41d-free-integer-tower} fix the coefficient of the cubic term in $\mathcal O_6$, while the Anderson-dual classification allows independent cubic responses that can lower the minimum occupations in Eq.~\eqref{eq:41d-free-integer-lattice} \cite{PutrovWang2024}.

\subsubsection{An explicit twisted integer root state}
\label{app:free-integer-phase}

Let $a$ be an integral closed two-cochain and set $\omega_2=\iota_2=[a]_2$. Its second bit obeys
\begin{equation}
 \mathrm d[\lfloor a/2\rfloor]_2=\iota_2\cupone\iota_2\pmod2\,.
 \label{eq:app-free-upper-digit}
\end{equation}
A complete solution is $n_2=24a$, $n_3=0$, $n_4=\iota_2^2$, with
\begin{align}
 &\nu_5(012345)\nonumber\\
 \label{eq:app-free-twisted-phase}
 ={}&\frac12\big[\iota_2(012)\iota_2(023)\iota_2(235)\iota_2(345)\\
 &\quad+[\lfloor a(012)/2\rfloor]_2\bigl(\mathrm d[\lfloor a/2\rfloor]_2\bigr)(2345)\big]\pmod1\,.\nonumber
\end{align}
The four-triangle product is the Cartan cochain $\zeta_{2,2}(\iota_2,\iota_2)$ of Eq.~\eqref{eq:app31d-zeta-value}. Its coboundary is $\Sq^2(\iota_2^2)+(\iota_2\cupone\iota_2)^2$. The second term in Eq.~\eqref{eq:app-free-twisted-phase} has coboundary $\bigl(\mathrm d[\lfloor a/2\rfloor]_2\bigr)^2$, which cancels the second square by Eq.~\eqref{eq:app-free-upper-digit}. Hence, we have $\mathrm d\nu_5=\tfrac12\Sq^2(\iota_2^2)$. The integer-layer contribution to the obstruction is $\iota_2^3/2$, which cancels the term $\omega_2n_4/2$ in the complex-fermion obstruction. Its remaining term is exactly $\tfrac12\Sq^2(\iota_2^2)$. Since $n_3=0$, this verifies the bosonic equation in Eq.~\eqref{eq:41d-free-integer-tower}.

\subsubsection{The remaining layers and the full stacking group}
\label{app:free-integer-kernel}
\label{app:free-integer-stacking}

To complete the classification, we determine which phases have zero integer decoration. In this case, we can remove the exact integer cochain while making the corresponding shifts of the higher cochains. There is no residual degree-one integer class by Eq.~\eqref{eq:app-free-low-groups}. The remaining equations are those of Eq.~\eqref{eq:41d-oneform-majorana-equation}. Injectivity of $\Sq^2+\omega_2\cupp$ on $H^3(X,\Z_2)$ removes $[n_3]$. For the resulting closed $n_4$, the untwisted quadratic kernel consists of squares. For nonzero twist, Eq.~\eqref{eq:app-free-quadratic-map} shows that it is spanned by $\iota_{2,j}^2+\omega_2\iota_{2,j}$, $j>0$. On $H^4(X,\Z_2)$, with target $H^6(X,\RZ)$, both statements give
{\medmuskip=2mu \thickmuskip=3mu
\begin{equation}
 \begin{aligned}
 &\ker\big[j_2(\Sq^2+\omega_2\cupp)\big]=\{x^2+\omega_2\cupp x:x\in H^2(X;\Ztwo)\}\,.
 \end{aligned}
 \label{eq:app-free-complex-kernel}
\end{equation}
}
These are precisely the trivializations by boundary Majorana-chain decorations, including their phase correction in Eq.~\eqref{eq:41d-oneform-full-coboundary}. Thus, the independent Majorana and complex-fermion layers both vanish,
\begin{equation}
 E_\infty^{3,2}=E_\infty^{4,1}=0\,.
 \label{eq:41d-free-binary-layers}
\end{equation}
The remaining layer $E_\infty^{5,0}$ consists of bosonic phases in $H^5(X;\RZ)$ subject to the same trivialization as in Eq.~\eqref{eq:41d-oneform-bosonic-quotient},
\begin{equation}
 \tfrac12(\Sq^2c+\omega_2\cupp c)\sim0\,,\qquad c\in H^3(X;\Ztwo)\,.
 \label{eq:app-free-phase-quotient}
\end{equation}
A further trivialization by a Majorana decoration would have to come from a class in $\langle\omega_2\rangle$. The explicit $3+1$D Majorana solution pulled back along $\omega_2$ gives a phase cochain whose coboundary equals the associated obstruction. The integer source would lie in $H^1(X,\Z)=0$.

The K\"unneth theorem and the finite groups in Eq.~\eqref{eq:app41d-bosonic-generators} give
\begin{equation}
 \begin{aligned}
 H^5(X,\RZ)\cong{}& (\RZ)^{rt}\times G_{\mathrm{fin}}^r\times(\Z_2)^r\\
 &\times\prod_{N_i\text{ even}}\Z_2
 \times\prod_{i<j}\Z_{\gcd(N_i,N_j)}\,.
 \end{aligned}
 \label{eq:app-free-phase-input}
\end{equation}
Each continuous degree-three generator has a $\Sq^2$ image on its own pure $\Z_2$ factor. Its incoming relation identifies this pure factor with the half-valued mixed phase $j_2(\omega_2\iota_{3,\alpha})$. Eliminating the pure factor imposes no additional mixed relation, since twice the mixed phase is already zero. The factors $(\RZ)^{rt}\times G_{\mathrm{fin}}^r$ therefore survive unchanged.

For a finite degree-three generator, the free part of the twist makes no contribution. Indeed, $j_2([a_j]_2\iota_{3,t+i})=0$ since $a_j\beta_{N_i}a_{t+i}$ is integral torsion. The remaining relations are exactly Eq.~\eqref{eq:app41d-bosonic-relations}, with twist $\omega_2|_{G_{\mathrm{fin}}}$. In primary cyclic coordinates adapted to that twist, each spectator relation eliminates its diagonal $\Z_2$ using a mixed term of order at most two. The active diagonal survives precisely when its cyclic order is two, or equivalently when $\Sq^1\omega_2\ne0$. After imposing the relation in Eq.~\eqref{eq:app-free-phase-quotient}, the remaining phases form
\begin{equation}
 \begin{aligned}
 E_\infty^{5,0}\cong{}&(\RZ)^{rt}\times G_{\mathrm{fin}}^r\times\prod_{i<j}\Z_{\gcd(N_i,N_j)}\\
 &\times\begin{cases}\Z_2\,,&\Sq^1\omega_2\ne0\,,\\
 \{0\}\,,&\Sq^1\omega_2=0\,.
 \end{cases}
 \end{aligned}
 \label{eq:app-free-phase-group}
\end{equation}
For representatives, first choose finite primary coordinates adapted to $\omega_2|_{G_{\mathrm{fin}}}$ as in Appendix~\ref{app:31d-product-examples}. The mixed phases are represented by
\begin{equation}
 \theta\,a_j\cupp a_{3,\alpha}\,,\qquad
 \frac{a_{t+i}}{N_i}\cupp a_{3,\alpha}\,,\qquad
 \frac{a_{t+i}}{N_i}\cupp\beta_{N_j}a_{t+j}\,,
 \label{eq:app-free-phase-representatives}
\end{equation}
with $\theta\in\RZ$ and $i<j$ in the last expression. When present, the extra order-two phase is $\tfrac12\omega_2\cupp\Sq^1\omega_2$. The finite coordinate choice matters: the factors in Eq.~\eqref{eq:app-free-phase-group} need not be represented by the corresponding mixed monomials in the original cyclic basis.

When we stack two states, the resulting $n_2$ is the sum of their integer occupations. We can choose a complete solution for each basis vector of the free Abelian group in Eq.~\eqref{eq:41d-free-integer-lattice}. Stacking integer powers of these solutions realizes every allowed integer decoration and splits the extension by $E_\infty^{5,0}$. Thus, the full cochain stacking group is
\begin{align}
 \mathcal F_{4+1}(G,\omega_2)
 &\cong\Z^t\times(\RZ)^{rt}\times G_{\mathrm{fin}}^r\times\prod_{i<j}\Z_{\gcd(N_i,N_j)}\nonumber\\
 &\quad\times
 \begin{cases}
  \Z_2\,,&\Sq^1\omega_2\ne0\,,\\
  \{0\}\,,&\Sq^1\omega_2=0\,.
 \end{cases}
 \label{eq:41d-free-stacking}
\end{align}
In particular, for $G=\Uone\times\Z$ we obtain $\Z\times\RZ$ for either twist. The continuous parameter is the coefficient of the mixed bosonic phase $a_1\cupp a_{3,1}$ in Eq.~\eqref{eq:app-free-phase-representatives}.

The factor $\Z^t$ in Eq.~\eqref{eq:41d-free-stacking} counts the $p+ip$ decorations. The cubic products of the $a_j$ and the products $a_{3,\alpha}\cupp a_{3,\beta}$ with $\alpha<\beta$ give additional degree-six characteristic numbers in the Anderson-dual classification.

\paragraph{Bosonic integer decorations.}
A $p+ip$ sheet has chiral central charge $1/2$, while a bosonic invertible sheet has chiral central charge in $8\Z$~\cite{LanKongWen2016,SaitoTachikawaZhang2026}. Thus, the number of $p+ip$ sheets in a bosonic decoration must be divisible by sixteen. By Eq.~\eqref{eq:41d-free-integer-lattice}, this is equivalent to
\begin{equation}
 [n_2]\in48H^2(X;\Z)\,.
 \label{eq:app-free-bosonic-integer}
\end{equation}
Conversely, $(48a,0,0,0)$ is a solution for every twist and consists of three bosonic $E_8$ sheets per unit of $a$. Any other state with the same integer decoration differs from it by a bosonic phase in Eq.~\eqref{eq:app-free-phase-group}. For $G=\Z$, we first obtain three $E_8$ sheets by stacking four copies of the untwisted root state or two copies of the twisted root state. These bosonic states generate the subgroups $4\Z$ and $2\Z$ of the respective stacking groups in Eq.~\eqref{eq:41d-free-z-stacking}.

For a general product group, the integer layer contains intrinsically fermionic states precisely when
\begin{equation}
 t>0\,,\qquad \omega_2|_{G_{\mathrm{fin}}}=0\,.
 \label{eq:41d-free-intrinsic-criterion}
\end{equation}
As an example, consider $G=\Z\times\Z_2$. With the twist on $\Z_2$, the stacking group is $\Z\times\Z_2$ and both generators are bosonic. Moving the twist to $\Z$ reduces the smallest occupation from forty-eight to twenty-four sheets per unit flux, and the stacking group becomes $\Z$ with an intrinsically fermionic root state.

\subsection{\texorpdfstring{Higher-form symmetry with $k\geqslant2$}{Higher-form symmetry with k at least 2}}
\label{app:free-integer-exhaustion}

Finally, we consider the group in Eq.~\eqref{eq:41d-free-general-symmetry} as a $k$-form symmetry with $k\geqslant2$. Its classifying space is
\begin{equation}
 X=B^{k+1}G
 =K(\Z,k+2)^r\times K(\Z^t\times G_{\mathrm{fin}},k+1)\,.
 \label{eq:app-free-higher-background}
\end{equation}
It is $k$-connected, and hence $\omega_2=0$ and the symmetry-dependent integer $p+ip$ decoration is absent through $4+1$D. Each discrete free factor adds the reduction of an integral degree-$(k+1)$ generator to the bases in Eq.~\eqref{eq:app-higherform-low-bases}, with no degree-$(k+2)$ Bockstein class. Its Steenrod operations obey the same nonzero degree-three and degree-four tests as the other factors.

In $3+1$D, only a 2-form complex-fermion decoration $n_3$ remains as a candidate. Its obstruction $j_2\Sq^2[n_3]$ is nonzero for every nonzero class: on each degree-three generator, $\Sq^1\Sq^2\iota_3=\Sq^3\iota_3=\iota_3^2\ne0$. The integral Bockstein therefore detects $j_2\Sq^2\iota_3$. Factor inclusions make these obstructions independent.

In $4+1$D, a 2-form Majorana-chain decoration is obstructed by the injective map $\Sq^2:H^3(X;\Z_2)\to H^5(X;\Z_2)$. After it is removed, every nonzero complex-fermion class in $H^4(X;\Z_2)$ has nonzero $j_2\Sq^2$, detected by $\Sq^1\Sq^2\iota_4=\Sq^3\iota_4\ne0$. This includes the continuous $K(\Z,4)$ factors; a discrete $K(\Z,3)$ factor adds no degree-four class. The same degree-four test excludes the complex-fermion decoration for 3-form symmetry in $4+1$D. Connectivity removes all other fermionic candidates in the dimensions considered here. Together with the 1-form calculations, this exhausts the symmetry-dependent fermionic decoration layers for $G$ through $4+1$D. We now determine the remaining bosonic groups, including the trivializations generated by lower-dimensional fermionic decorations.

\paragraph{Top-form symmetries.}
For $D=k+1$, the space in Eq.~\eqref{eq:app-free-higher-background} is $(D-1)$-connected. The Hurewicz theorem gives $H_D(X;\Z)=\Z^t\oplus G_{\mathrm{fin}}$. By the universal coefficient theorem, the full stacking group is
\begin{equation}
 H^D(X;\RZ)\cong
 (\RZ)^t\times\Hom(G_{\mathrm{fin}},\RZ)\,,\quad D=k+1\,.
 \label{eq:app-free-top-form}
\end{equation}
Every phase has a representative
\begin{equation}
 \nu_D=
 \sum_{j=1}^t\theta_j a_j+
 \sum_i\frac{\ell_i}{N_i}a_{t+i}\pmod1\,,
 \label{eq:app-free-top-form-response}
\end{equation}
where the symmetry cocycles now have degree $D$, $\theta_j\in\RZ$, and $\ell_i\in\Z_{N_i}$. The coefficients add under stacking. Since every element of $\pi_D(X)=\Z^t\oplus G_{\mathrm{fin}}$ defines a background gauge field on the spin sphere $S^D$, evaluating these phases on $S^D$ distinguishes all the responses in Eq.~\eqref{eq:app-free-top-form}. Thus, none of the nonzero responses can be trivialized by a fermionic decoration.

\paragraph{The remaining higher-form cases.}
For $D=k+2$, the integral homology of the discrete factors vanishes in degree $D$, while each continuous factor contributes its first integral generator. Thus,
\begin{equation}
 H^{k+2}(X;\RZ)=(\RZ)^r\,.
 \label{eq:app-free-next-form}
\end{equation}
Its representatives are $\sum_\alpha\theta_\alpha a_\alpha$, where $a_\alpha$ is the degree-$(k+2)$ integral characteristic cocycle for a continuous symmetry factor. The fermionic decorations are obstructed as above, and connectivity excludes any trivialization of these phases. This accounts for the $(\RZ)^r$ entries in Table~\ref{tab:higherform-general-overview} for 2-form symmetry in $3+1$D and 3-form symmetry in $4+1$D.

The remaining case is 2-form symmetry in $4+1$D. The stable integral calculation used in Appendix~\ref{app:higherform-cohomology} applies also to $\Z^t\oplus G_{\mathrm{fin}}$ and gives $H_5(X;\Z)=(\Z^t\oplus G_{\mathrm{fin}})/2(\Z^t\oplus G_{\mathrm{fin}})$~\cite{Cartan1955Integral}. Its Pontryagin dual is the bosonic cohomology group $H^5(X;\RZ)$, before accounting for trivializations by fermionic decorations. The incoming complex-fermion map $j_2\Sq^2$ from $H^3(X;\Ztwo)=\Hom(\Z^t\oplus G_{\mathrm{fin}},\Ztwo)$ is an isomorphism onto this group: the fundamental class of each free or even finite factor has a nonzero image detected on that factor, and these images exhaust the independent order-two responses. Thus, boundary complex-fermion decorations trivialize the bosonic layer as well, leaving only the trivial cochain class for 2-form symmetry in $4+1$D. As for the continuous 1-form factors, products of distinct integral degree-three classes from discrete $\Z$ 2-form factors give separate degree-six invariants.

\section{Bordism Calculations for the No-Go Theorems}
\label{app:nogo-proof}
\label{app:untwisted-bordism}

In this appendix we give the details of the untwisted bordism calculation of Sec.~\ref{sec:nogo-oneform}, allowing for continuous $\Uone$ factors. We first consider $G=\Uone^r\times G_{\mathrm{fin}}$, where $G_{\mathrm{fin}}=\prod_{i=1}^s\Z_{N_i}$ is finite Abelian. For $k$-form symmetry, we determine the surviving layers and the reduced bordism groups through $D=k+4$. In Appendix~\ref{app:nogo-discrete-free}, we also allow discrete $\Z$ factors for 1-form symmetry through $D=5$.

\subsection{1-form bordism calculation}
\label{app:nogo-bordism}

\subsubsection{\texorpdfstring{Bordism through degree four}{Bordism through degree four}}
For 1-form symmetry, we write $X=B^2G$ as the product in Eq.~\eqref{eq:app-compact-oneform-space}. Through total degree four, the only possible entries with $p,q>0$ are $E^2_{2,1}$, $E^2_{3,1}$, and $E^2_{2,2}$. To see how the incoming differentials in Eq.~\eqref{eq:nogo-three-maps} remove these entries, we use the integral pairings established in Appendix~\ref{app:cohomology-integral-pairings} for the cyclic and continuous factors~\cite{Jia:2026jhj,Gu2020EightComplexesII}.

Recall that the generators $\iota_{2,i}$ of $H^2(X;\Ztwo)$ come from the even cyclic factors. For each such factor, we choose an integral four-cycle $\gamma_i$ pairing to one modulo two with $\Sq^2\iota_{2,i}=\iota_{2,i}^2$. Writing $\gamma_i$ also for its image in $X$, we obtain from Eq.~\eqref{eq:app-nogo-pairing}
\begin{equation}
\langle\iota_{2,j},d^2\gamma_i\rangle
=\langle\iota_{2,j}^2,[\gamma_i]_2\rangle=\delta_{ij}\,.
\label{eq:app-nogo-product-four-pairing}
\end{equation}
This proves surjectivity onto $E^2_{2,1}$. Reducing the same cycles modulo two gives surjectivity onto $E^2_{2,2}$.

In degree three, we have generators $\iota_{3,i}$ from the even cyclic factors and $\iota_{3,\alpha}$ from the continuous factors. On each factor, we choose an integral five-cycle pairing to one modulo two with the $\Sq^2$ image of its generator. Denoting these cycles by $z_i$ and $z_\alpha$, respectively, we obtain
\begin{equation}
\begin{aligned}
\langle\iota_{3,j},d^2z_i\rangle&=\delta_{ij}\,,\qquad
\langle\iota_{3,\beta},d^2z_\alpha\rangle&=\delta_{\alpha\beta}\,,
\end{aligned}
\label{eq:app-nogo-product-five-pairing}
\end{equation}
and all pairings between different factors vanish. This proves surjectivity of all three incoming maps and hence $E^3_{2,1}=E^3_{3,1}=E^3_{2,2}=0$.

\subsubsection{Total degree five}
\label{app:nogo-degree-five}

Since $H_1(X;\Z)=0$ and $\Omega_3^{\Spin}=\Omega_5^{\Spin}=0$, the only remaining positive-$q$ entries are $E^2_{3,2}=H_3(X;\Ztwo)$ and $E^2_{4,1}=H_4(X;\Ztwo)$. For the Majorana entry $E^2_{3,2}$, the incoming differential
\begin{equation}
d^2:H_5(X;\Ztwo)\longrightarrow H_3(X;\Ztwo)
\label{eq:app-nogo-five-majorana}
\end{equation}
is dual to $\Sq^2:H^3(X;\Ztwo)\to H^5(X;\Ztwo)$. The latter is injective since the $\Sq^2$ images of the finite-factor classes $\iota_{3,i}$ and continuous-factor classes $\iota_{3,\alpha}$ are nonzero and independent under restriction to factors, as in Eq.~\eqref{eq:app-compact-oneform-degree-five}. Thus, we have $E^3_{3,2}=0$.

For the complex-fermion entry $E^2_{4,1}$, we prove exactness of Eq.~\eqref{eq:nogo-degree-five-sequence}. To show that every class in the kernel of the outgoing differential lies in the image of the incoming differential, we construct integral six-cycles using products of $K(\Z,2)=\mathbb{CP}^\infty$. Relabel the even cyclic factors by $i=1,\ldots,m$. The reduction maps $\Z\to\Z_{N_i}$ induce
\begin{equation}
g:P=(\mathbb{CP}^\infty)^m\longrightarrow X\,,
\qquad g^*\iota_{2,i}=x_i\,,
\label{eq:app-nogo-integral-test-space}
\end{equation}
with all other factors constant. Here $H^*(P;\Ztwo)=\Ztwo[x_1,\ldots,x_m]$, with each $|x_i|=2$. The pullback $g^*:H^d(X;\Ztwo)\to H^d(P;\Ztwo)$ is an isomorphism for $d=2,4$. Moreover, $P$ has free integral homology in even degrees and none in odd degrees. The homology universal coefficient theorem therefore implies that the coefficient reduction map $[\,\cdot\,]_2:H_6(P;\Z)\to H_6(P;\Ztwo)$ is surjective.

Suppose that $c\in H^4(X;\Ztwo)$ annihilates the image of the incoming differential. For every $z\in H_6(P;\Z)$,
\begin{equation}
0=\langle c,d^2g_*z\rangle
 =\langle g^*\Sq^2c,[z]_2\rangle\,.
\label{eq:app-nogo-integral-annihilator}
\end{equation}
The perfect mod-two pairing and coefficient surjectivity imply $\Sq^2g^*c=0$. On $P$, we have $\Sq^1x_i=0$, and Cartan's formula gives
\begin{equation}
\Sq^2x_i^2=0\,,\qquad
\Sq^2(x_ix_j)=x_i^2x_j+x_ix_j^2\,,\quad i<j\,.
\label{eq:app-nogo-quadratic-test}
\end{equation}
Every mixed monomial has a distinct nonzero image. Hence, the kernel on quadratic polynomials is exactly the span of the squares $x_i^2=\Sq^2x_i$. Since $g^*$ is an isomorphism in degrees two and four, $c=\Sq^2b$ for some $b\in H^2(X;\Ztwo)$. Conversely, every such class annihilates the incoming image since
\begin{equation}
\langle\Sq^2b,d^2z\rangle=\langle b,d^2d^2z\rangle=0\,.
\label{eq:app-nogo-differential-square}
\end{equation}
Thus, the cohomology classes that pair to zero with the incoming image are exactly those that pair to zero with the outgoing kernel, namely the span of the squares. Since the mod-two pairing is nondegenerate, the incoming image equals the outgoing kernel and hence $E^3_{4,1}=0$. Notice that we used $\Sq^1x_i=0$ only after pulling back to $P$, since $\Sq^1\iota_{2,i}$ can be nonzero on $X$.

\subsubsection{Bosonic responses and reduced bordism groups}
\label{app:nogo-bosonic}

Through degree five, only the bosonic row can contribute to reduced bordism. Thus, for $1\leqslant D\leqslant5$, we have $\widetilde\Omega_D^{\Spin}(X)\cong E^\infty_{D,0}\subseteq H_D(X;\Z)$, with no extension to determine. Since multiplication by every positive integer is surjective on $\RZ$, every $\RZ$-valued homomorphism on this subgroup extends to $H_D(X;\Z)$. By the universal coefficient theorem, the extension defines a class in $H^D(X;\RZ)$. Hence, every surviving response is the restriction of a bosonic response to spin manifolds, although distinct bosonic responses can agree on all spin manifolds.

The reduced groups up to degree four are
\begin{equation}
\begin{aligned}
\widetilde\Omega^{\Spin}_0(X)&=\widetilde\Omega^{\Spin}_1(X)=0\,,\\
\widetilde\Omega^{\Spin}_2(X)&=G_{\mathrm{fin}}\,,\qquad
\widetilde\Omega^{\Spin}_3(X)=\Z^r\,,\\
\widetilde\Omega^{\Spin}_4(X)&\cong
\bigoplus_i\Z_{N_i}\oplus\bigoplus_{i<j}\Z_{\gcd(N_i,N_j)}\,.
\end{aligned}
\label{eq:app-nogo-groups}
\end{equation}
The continuous factors do not contribute to degree-four homology, and hence $H_4(X;\Z)\cong\Gamma(G_{\mathrm{fin}})$. We use Eq.~\eqref{eq:app31d-quadratic-direct-sum} to separate the diagonal and mixed contributions. On each even cyclic factor, $d^2$ has kernel $2\Z_{2N_i}\cong\Z_{N_i}$, while it vanishes on the odd cyclic factors. It also vanishes on mixed cycles since each $\Sq^2\iota_{2,i}=\iota_{2,i}^2$ comes from a single factor. The remaining targets $E^3_{1,2}$ and $E^4_{0,3}$ vanish, which gives the degree-four group in Eq.~\eqref{eq:app-nogo-groups}. For example, $\widetilde\Omega_4^{\Spin}(B^2\Z_2)\cong\Z_2$ and $\widetilde\Omega_4^{\Spin}(B^2(\Z_2\times\Z_2))\cong\Z_2^3$, with two diagonal contributions and one mixed contribution in the latter case. For purely continuous symmetry, we have $\widetilde\Omega_4^{\Spin}(B^2\Uone^r)=0$.

In degree five, we similarly obtain
\begin{equation}
\widetilde\Omega_5^{\Spin}(X)
\cong\ker\!\left[d^2:H_5(X;\Z)\to H_3(X;\Ztwo)\right]\,.
\label{eq:app-nogo-degree-five-bosonic}
\end{equation}
The possible $d^3$ target $E^3_{2,2}$ is zero and the $d^4$ target has coefficient $\Omega_3^{\Spin}=0$. The $d^5$ target lies in the $p=0$ column, which receives no nonzero differentials in the untwisted theory. For a single finite cyclic factor or a single continuous $\Uone$ factor, this gives
\begin{equation}
\widetilde\Omega_5^{\Spin}(K(\Z_N,2))=0\,,
\qquad
\widetilde\Omega_5^{\Spin}(K(\Z,3))=0\,.
\label{eq:app-nogo-degree-five-one-factor}
\end{equation}
For a product of symmetry groups, mixed contributions can survive. In degree five, the K\"unneth theorem gives
\begin{equation}
H_5(X;\Z)\cong H_5(B^2G_{\mathrm{fin}};\Z)\oplus(\Z_2)^r\oplus G_{\mathrm{fin}}^r\,.
\label{eq:app-nogo-compact-five-homology}
\end{equation}
Each continuous factor contributes $\Z_2$, while the mixed contribution between the finite and continuous factors is $H_2(B^2G_{\mathrm{fin}};\Z)\otimes H_3(K(\Z,3)^r;\Z)=G_{\mathrm{fin}}^r$. Pairs of finite cyclic factors also contribute through the K\"unneth torsion terms $\operatorname{Tor}(\Z_{N_i},\Z_{N_j})\cong\Z_{\gcd(N_i,N_j)}$. The calculation for individual factors shows that $d^2$ removes their degree-five contributions. It vanishes on the mixed contributions since the cohomology classes determining $d^2$ and their $\Sq^2$ images are pulled back from individual factors, while the mixed homology classes project to zero on each factor. Thus, precisely the mixed contributions survive, which gives
\begin{equation}
\widetilde\Omega_5^{\Spin}(B^2G)
\cong G_{\mathrm{fin}}^r\oplus\bigoplus_{i<j}\Z_{\gcd(N_i,N_j)}\,.
\label{eq:app-nogo-compact-five-group}
\end{equation}
For $r=0$, the Pontryagin dual of this group agrees with the untwisted cochain result in Appendix~\ref{app:41d-finite-oneform}.

\subsection{Higher $k$-form bordism calculation}
\label{app:higherform-nogo}

Set $n=k+1\geqslant3$ and
\begin{equation}
X=B^{k+1}G\simeq K(\Z,n+1)^r\times\prod_iK(\Z_{N_i},n)\,.
\label{eq:app-nogo-general-background}
\end{equation}
Since $X$ is $(n-1)$-connected, the reduced homology vanishes below degree $n$. Through $D=n+3$, this leaves only the five fermionic entries in Eq.~\eqref{eq:nogo-higher-candidates}, since $\Omega_3^{\Spin}(\pt)=0$.

\subsubsection{The first two fermionic degrees}

As in the 1-form case, we use integral cycles supported on individual factors. By Eq.~\eqref{eq:app-higherform-integral-pairings}, the cycle of degree $n+2$ on the $i$th even cyclic factor pairs to one modulo two with $\Sq^2\iota_{n,i}$ and to zero with the corresponding classes from all other factors. Since the $\iota_{n,i}$ form a basis in degree $n$, this proves that $d^2:H_{n+2}(X;\Z)\to H_n(X;\Ztwo)$ is surjective and hence $E^3_{n,1}=0$. Reducing the same cycles modulo two gives surjectivity on the $q=1$ row and hence $E^3_{n,2}=0$.

In degree $n+1$, the basis includes generators from both finite and continuous factors. The integral cycles of degree $n+3$ pair independently with $\Sq^2\iota_{n+1,i}$ and $\Sq^2\iota_{n+1,\alpha}$. Hence, $d^2:H_{n+3}(X;\Z)\to H_{n+1}(X;\Ztwo)$ is again surjective, which gives $E^3_{n+1,1}=0$.

\subsubsection{The third fermionic degree}

In degree $D=n+3$, the remaining candidates are $E^2_{n+2,1}$ and $E^2_{n+1,2}$. By Eq.~\eqref{eq:app-higherform-low-bases}, the classes $\Sq^2\iota_{n,i}$ form a basis in degree $n+2$. Thus,
\begin{equation}
\Sq^2:H^n(X;\Ztwo)\xrightarrow{\ \cong\ }H^{n+2}(X;\Ztwo)\,.
\label{eq:app-nogo-general-outgoing-square}
\end{equation}
The dual differential $d^2:E^2_{n+2,1}\to E^2_{n,2}$ is also an isomorphism, and hence $E^3_{n+2,1}=0$. For the last entry $E^2_{n+1,2}$, reducing the integral cycles of degree $n+3$ modulo two again gives a surjective incoming differential. Thus, we have $E^3_{n+1,2}=0$. This accounts for all five entries and extends Eq.~\eqref{eq:nogo-general-range} to include continuous factors.

\subsubsection{The bosonic row}
\label{app:higherform-bosonic}

The low-degree homology in Eq.~\eqref{eq:app-higherform-nogo-integral} and the K\"unneth theorem give
\begin{equation}
\begin{aligned}
H_n(X;\Z)&=G_{\mathrm{fin}}\,,& H_{n+1}(X;\Z)&=\Z^r\,,\\
H_{n+2}(X;\Z)&=\bigoplus_{N_i\text{ even}}\Ztwo\,.
\end{aligned}
\label{eq:app-nogo-general-homology}
\end{equation}
By connectivity, reduced bordism vanishes below degree $n$. In degrees $n$ and $n+1$, the only possible targets from the bosonic row lie in the $p=0$ column, and hence all outgoing differentials vanish. In degree $n+2$, we have shown that $d^2:H_{n+2}(X;\Z)\to H_n(X;\Ztwo)$ is surjective. The two groups have the same finite order, and hence the kernel vanishes. Since only the bosonic row can contribute, we obtain
\begin{equation}
\widetilde\Omega_D^{\Spin}(X)\cong
\begin{cases}
0\,,&D<n\,,\\
G_{\mathrm{fin}}\,,&D=n\,,\\
\Z^r\,,&D=n+1\,,\\
0\,,&D=n+2\,.
\end{cases}
\label{eq:app-nogo-general-bosonic-groups}
\end{equation}

For finite 2-form symmetry in $4+1$D, we can also see directly why the bosonic layer vanishes. Recall from Sec.~\ref{subsec:higherform-nogo} that every class in $H^5(X;\RZ)$ has the form $\tfrac12\Sq^2v$ with $v\in H^3(X;\Ztwo)$. On a closed spin five-manifold $M$ with background gauge field $f:M\to X$, the Wu formula gives
\begin{equation}
 \int_M\Sq^2 f^*v=\int_M w_2(TM)\cupp f^*v=0\pmod2\,,
 \label{eq:app-higherform-nogo-wu}
\end{equation}
since $w_2(TM)=0$. Since every candidate bosonic response has this form, all of them give the trivial phase on closed spin five-manifolds for any background gauge field. Hence, the bosonic layer vanishes.

Finally, in degree $n+3$, the result is the surviving subgroup of the bosonic row
\begin{equation}
\begin{aligned}
\widetilde\Omega_{n+3}^{\Spin}(X)
\cong\ker\big[d^2:H_{n+3}(X;\Z)\rightarrow H_{n+1}(X;\Ztwo)\big]\,.
\end{aligned}
\label{eq:app-nogo-general-bosonic-kernel}
\end{equation}
The possible $d^3$ target $E^3_{n,2}$ is zero. For later outgoing differentials, connectivity rules out positive-$p$ targets, and the $p=0$ column receives no nonzero differentials. There are no incoming differentials to the $q=0$ row, and hence the kernel above equals $E^\infty_{n+3,0}$. Its Pontryagin dual gives the surviving bosonic layer. As in Appendix~\ref{app:nogo-bosonic}, every response on this subgroup is the restriction of a bosonic response in $H^{n+3}(X;\RZ)$. In this dual description, $d^2$ imposes the trivializations associated with ASPT boundary decorations, as discussed in Sec.~\ref{subsec:nogo-cochain-proof} and summarized in Table~\ref{tab:aspt-boundaries}.

\subsection{Extension to discrete $\Z$ factors}
\label{app:nogo-discrete-free}
We now return to 1-form symmetry and include the discrete $\Z$ factors in Eqs.~\eqref{eq:41d-free-general-symmetry} and \eqref{eq:app-free-background}. Each such factor contributes a copy of $B^2\Z=\mathbb{CP}^\infty$ to $X$.

On each discrete $\Z$ factor, $\iota_2$ is the reduction of the integral degree-two generator and $\Sq^2\iota_2=\iota_2^2\ne0$. There are no nonzero degree-three mod-two cohomology classes on these factors. The $\Z$ factors therefore contribute to the same surjective maps removing $E^2_{2,1}$ and $E^2_{2,2}$, and supply no new $E^2_{3,1}$ target. In degree five, we extend the construction in Eq.~\eqref{eq:app-nogo-integral-test-space} by adding one $\mathbb{CP}^\infty$ factor for each discrete $\Z$ factor, mapped identically to the corresponding factor of $X$. The degree-five proof in Appendix~\ref{app:nogo-degree-five} then applies to the enlarged space, including mixed classes involving these additional factors. Hence, all reduced positive-$q$ entries still vanish for $D\leqslant5$.

The reduced groups in degrees zero and one vanish. In degrees two and three they are
\begin{equation}
\begin{aligned}
\widetilde\Omega_2^{\Spin}(X)&=\Z^t\oplus G_{\mathrm{fin}}\,,\qquad
\widetilde\Omega_3^{\Spin}(X)=\Z^r\,.
\end{aligned}
\label{eq:app-nogo-discrete-low-groups}
\end{equation}
The continuous factors have no degree-four homology, and their first mixed product with a degree-two class occurs in degree five. Thus, we obtain
\begin{align}
\widetilde\Omega_4^{\Spin}(X)
\cong{}\Z^{t(t+1)/2}\oplus\bigoplus_i(\Z_{N_i})^{t+1}\oplus\bigoplus_{i<j}\Z_{\gcd(N_i,N_j)}\,.
\label{eq:app-nogo-discrete-four-group}
\end{align}
Each free diagonal contribution to $H_4(X;\Z)$ survives as the subgroup $2\Z\subset\Z$, which is written as $\Z$ in the above decomposition. The free mixed generators and finite mixed generators are unaffected by the diagonal $d^2$ map.

In degree five, the only new contributions to Eq.~\eqref{eq:app-nogo-compact-five-homology} are the mixed products of a degree-two cycle from a discrete $\Z$ factor with a degree-three cycle from a continuous factor. These generate $\Z^{rt}$ and survive for the same reason as the mixed cycles in Eq.~\eqref{eq:app-nogo-compact-five-group}. Thus,
\begin{equation}
\widetilde\Omega_5^{\Spin}(X)
\cong\Z^{rt}\oplus G_{\mathrm{fin}}^r\oplus
\bigoplus_{i<j}\Z_{\gcd(N_i,N_j)}\,.
\label{eq:app-nogo-discrete-five-group}
\end{equation}

We can now see why the vanishing of the fermionic entries in total degree five is consistent with the integer $p+ip$ layer in $4+1$D. Recall from Sec.~\ref{subsec:higherform-response-convention} that the Anderson-dual classification also includes integer-valued invariants of bordism in degree $D+1$~\cite{FreedHopkins2021}. In degree six, we have $E^2_{2,4}=H_2(X;\Z)=\Z^t\oplus G_{\mathrm{fin}}$. The free part survives to $E^\infty_{2,4}$. Indeed, for a single discrete $\Z$ factor, each possible incoming differential maps a finite group to $\Z$ and hence vanishes. The possible outgoing differential has zero target. Inclusion of each factor followed by projection back to that factor gives the identity, and hence these $t$ contributions survive independently on the product. These $t$ independent contributions correspond to the integer $p+ip$ decorations in Appendix~\ref{app:free-integer-derivation}.

\section{Twisted 1-Form Bordism through Degree Five}
\label{app:31d-oneform}
\label{app:twisted-bordism-details}

We now give the details of the twisted 1-form bordism calculation of Secs.~\ref{subsec:31d-bordism} and~\ref{subsec:31d-bordism-stacking}, again allowing for continuous $\Uone$ factors. As in Appendix~\ref{app:nogo-bordism}, we take $G=\Uone^r\times G_{\mathrm{fin}}$ and $X=B^2G$, with $G_{\mathrm{fin}}$ finite Abelian. Since $B^2\Uone=K(\Z,3)$ has no degree-two cohomology, every twist $\omega_2\in H^2(X;\Z_2)$ is pulled back from $B^2G_{\mathrm{fin}}$. We first determine the surviving fermionic layers through degree five. We then compute the degree-four response group $\mathcal F(G,\omega_2)$ and its stacking extensions, followed by the bosonic responses in the remaining degrees. The cohomology and integral pairings are collected in Appendix~\ref{app:cohomology}. The corresponding cochain calculations are given in Appendices~\ref{app:cochain-nogo}, \ref{app:cochain-twisted}, and \ref{app:free-integer-cochains}.

\subsection{Fermionic layers}
\label{app:twisted-low-degree-layers}

We use the absolute twisted-spin AHSS
\begin{equation}
 E^2_{p,q}=H_p(X;\Omega_q^{\Spin}(\pt))
 \Longrightarrow\Omega_{p+q}^{\mathrm{twSpin}}(X)\,.
 \label{eq:app-twisted-general-ahss}
\end{equation}
The $d^2$ differentials starting on the $q=0$ and $q=1$ rows are dual to $\Sq^2+\omega_2\cupp(-)$, as follows from the twisted Thom identity~\cite{HebestreitJoachim2020}. For maps starting on the $q=0$ row, the pairing uses the reduction of integral homology modulo two, as in Eq.~\eqref{eq:app-nogo-pairing}. The coefficient groups in degrees zero through five are $\Z,\Z_2,\Z_2,0,\Z,0$. Since $X$ is simply connected, the only possible entries with $p,q>0$ and $D=p+q\leqslant5$ are
\begin{equation}
\begin{array}{c|l}
D & \text{Candidates}\\ \hline
3 & E^2_{2,1}\\
4 & E^2_{3,1}\,,\ E^2_{2,2}\\
5 & E^2_{4,1}\,,\ E^2_{3,2}
\end{array}
\label{eq:app-twisted-candidate-layers}
\end{equation}

\subsubsection{Vanishing outside degree four}

In total degree three, the two $d^2$ maps are
\begin{equation}
 H_4(X;\Z)\xrightarrow{d^2}H_2(X;\Z_2)
 \xrightarrow{d^2}H_0(X;\Z_2)\,.
 \label{eq:app-twisted-degree-three-sequence}
\end{equation}
Integral reduction is onto in degree four, by the integral homology and coefficient reduction in Appendix~\ref{app:cohomology-integral-pairings}. The annihilator of the incoming image is therefore the kernel of $\Sq^2+\omega_2\cupp$ on $H^2(X;\Z_2)$. For a degree-two class $x$, its image is $x(x+\omega_2)$. Independence of the quadratic monomials gives
\begin{equation}
 \ker(\Sq^2+\omega_2\cupp)
 =\begin{cases}
 0\,,&\omega_2=0\,,\\
 \Z_2\{\omega_2\}\,,&\omega_2\ne0\,.
 \end{cases}
 \label{eq:app-twisted-degree-two-kernel}
\end{equation}
The outgoing map is dual to $1\mapsto\omega_2$, whose image is exactly this annihilator. Hence, the sequence is exact at its middle term and $E^3_{2,1}=0$.

For the degree-five Majorana layer, the incoming map to $E^2_{3,2}=H_3(X;\Z_2)$ is dual to
\begin{equation}
 \Sq^2+\omega_2\cupp:
 H^3(X;\Z_2)\longrightarrow H^5(X;\Z_2)\,.
\end{equation}
By Appendix~\ref{app:cohomology-operations}, the Steenrod squares of the degree-three generators are linearly independent, both of one another and of all products of degree-two and degree-three classes, including for the $K(\Z,3)$ factors. Since $\omega_2c$ is such a product, it cannot cancel the Steenrod-square contribution for any nonzero $c\in H^3(X;\Z_2)$. Thus, $\Sq^2+\omega_2\cupp(-)$ is injective and $E^3_{3,2}=0$.

For the complex-fermion layer we need exactness of
\begin{equation}
 H_6(X;\Z)\xrightarrow{d^2}H_4(X;\Z_2)
 \xrightarrow{d^2}H_2(X;\Z_2)\,.
 \label{eq:app-twisted-degree-five-sequence}
\end{equation}
Let $m$ be the number of even cyclic factors of $G_{\mathrm{fin}}$. If $m=0$, then $H_4(X;\Z_2)=0$ and the sequence is exact. For $m\geqslant1$, we use the same map $g:P=(\mathbb{CP}^{\infty})^m\to X$ as in Eq.~\eqref{eq:app-nogo-integral-test-space}, with $g^*\iota_{2,i}=x_i$. As shown in Appendix~\ref{app:nogo-degree-five}, $g^*$ is an isomorphism on mod-two cohomology in degrees two and four, and reduction modulo two maps $H_6(P;\Z)$ onto $H_6(P;\Z_2)$. Thus, if $c\in H^4(X;\Z_2)$ annihilates the incoming image in Eq.~\eqref{eq:app-twisted-degree-five-sequence}, pairing with the images of these integral cycles under $g_*$ gives
\begin{equation}
 (\Sq^2+t)g^*c=0\,,
 \qquad t=g^*\omega_2\,.
 \label{eq:app-twisted-polynomial-kernel}
\end{equation}
On $P$, we have $\Sq^1x_i=0$ and $\Sq^2x_i=x_i^2$, and hence $\Sq^2$ acts as a derivation on $\Z_2[x_1,\ldots,x_m]$. Since each $x_i$ has degree two, $g^*c$ is a quadratic polynomial. For $t\ne0$, we choose a basis $t,y_2,\ldots,y_m$ of $H^2(P;\Z_2)$. On the quadratic monomials, we have
\begin{equation}
\begin{aligned}
 (\Sq^2+t)t^2&=t^3\,,\\
 (\Sq^2+t)(ty_i)&=ty_i^2\,,\quad (\Sq^2+t)y_i^2=ty_i^2\,,\\
 (\Sq^2+t)(y_i y_j)&=y_i^2y_j+y_iy_j^2+ty_iy_j\,.
\end{aligned}
\end{equation}
Here $i,j=2,\ldots,m$, with $i<j$ in the last line. The terms $t^3$ and $y_i^2y_j$ show that an element of the kernel has no $t^2$ or $y_i y_j$ component. The remaining images cancel only between $ty_i$ and $y_i^2$. Hence, the kernel on quadratic polynomials is spanned by
\begin{equation}
 ty_i+y_i^2=(\Sq^2+t)y_i\,.
\end{equation}
For $t=0$, the untwisted calculation in Eq.~\eqref{eq:app-nogo-quadratic-test} shows that the kernel is spanned by the squares $x_i^2=\Sq^2x_i$. Thus, in either case, the kernel in Eq.~\eqref{eq:app-twisted-polynomial-kernel} equals the image of $\Sq^2+t$ from linear polynomials. The degree-two and degree-four isomorphisms induced by $g^*$ then show that every class annihilating the incoming image in Eq.~\eqref{eq:app-twisted-degree-five-sequence} lies in the image of $\Sq^2+\omega_2\cupp$ on $H^2(X;\Z_2)$. The reverse inclusion follows from $(d^2)^2=0$. The incoming image and outgoing kernel have the same annihilator under the nondegenerate mod-two pairing, and hence they coincide. This proves exactness and $E^3_{4,1}=0$.

\subsubsection{Surviving degree-four layers}
\label{app:twisted-degree-four-layers}

To determine which decorations survive in degree four, we first explain why the nonzero twist $\iota_2$ on $B^2\Z_2$ gives oriented bordism, as used in Sec.~\ref{subsec:31d-bordism}. For an oriented manifold $M$, a twisted spin structure includes a background map $f:M\to B^2\Z_2$ and a choice of homotopy between $w_2(TM)$ and $\iota_2\circ f$, viewed as maps to $K(\Z_2,2)$. The classifying space for these data is the homotopy pullback of $w_2:BSO\to K(\Z_2,2)$ and $\iota_2:B^2\Z_2\to K(\Z_2,2)$. Since the latter map is homotopic to the identity, the space of choices of $f$ together with the homotopy is contractible for each oriented tangent bundle. Thus, the classifying space is homotopy equivalent to $BSO$ and the corresponding Thom spectrum is equivalent to $\MSO$.

By the signature filtration in Eq.~\eqref{eq:31d-bordism-filtration}, $\iota_2$ and $\Sq^1\iota_2$ survive as the Majorana and complex-fermion decorations, respectively. For a general nonzero twist on $X=B^2G$, Eq.~\eqref{eq:app-twisted-degree-two-kernel} leaves $\omega_2$ as the only nonzero Majorana candidate. The only differential that could still remove it is $d^3:E^3_{5,0}\to E^3_{2,2}$. The obstruction associated with $d^3$ vanishes for $\iota_2$ and hence also for its pullback $\omega_2$ along the classifying map $X\to B^2\Z_2$.

For the complex-fermion entry $E^2_{3,1}$, the outgoing $d^2$ has target $H_1(X;\Z_2)=0$, and the only possible higher outgoing differential has target $E^3_{0,3}=0$. There are no higher incoming maps. Thus, we only need to quotient by the incoming $d^2:H_5(X;\Z)\to H_3(X;\Z_2)$. A class $c\in H^3(X;\Z_2)$ annihilates this incoming image precisely when
\begin{equation}
 \tfrac12(\Sq^2c+\omega_2c)=0
 \quad\text{in }H^5(X;\RZ)\,.
 \label{eq:app-twisted-general-complex-kernel}
\end{equation}
Every degree-three mod-two cohomology class, including those from the continuous factors, is the reduction of an integral class. Hence, $\Sq^1c=0$ and Eq.~\eqref{eq:31d-bordism-complex-test} still applies. If Eq.~\eqref{eq:app-twisted-general-complex-kernel} holds, the integral Bockstein of $\Sq^2c+\omega_2c$ must vanish as well. Reducing this Bockstein modulo two then gives $c(c+\Sq^1\omega_2)=0$. Since the squares and pairwise products of the degree-three generators are linearly independent, the only possibilities are $c=0$ and $c=\Sq^1\omega_2$. The latter is the pullback of $\Sq^1\iota_2$ and hence survives whenever it is nonzero.

Thus, Eq.~\eqref{eq:31d-bordism-general-layers} also holds in the presence of continuous $\Uone$ factors. The Pontryagin duals of these two filtration pieces give the Majorana and complex-fermion layers, generated by $\omega_2$ and $\Sq^1\omega_2$, respectively.

\subsection{Reduced bordism and stacking in $3+1$D}
\label{app:twisted-degree-four-bordism}

We now determine how the degree-four layers combine under stacking. Recall that $i_4$ in Eq.~\eqref{eq:higherform-spin-image} equips a spin manifold with the trivial background. This map is injective for every twist, since the signature is invariant under oriented bordism and takes the value $-16$ on the K3 surface generating $\Omega_4^{\Spin}(\pt)$~\cite{Rokhlin1952,Stong1968}.

We quotient by $\operatorname{im}i_4$ as in Eq.~\eqref{eq:higherform-reduced-quotient}. The three remaining filtration pieces give
\begin{equation}
 \bigl|\widetilde\Omega_4^{\mathrm{twSpin}}(X)\bigr|
 =|E^\infty_{2,2}|\,|E^\infty_{3,1}|\,|E^\infty_{4,0}|\,.
 \label{eq:app-twisted-general-reduced-order}
\end{equation}
Its Pontryagin dual gives the stacking group in Eq.~\eqref{eq:31d-response-classification}. We first resolve the stacking extensions for cyclic symmetry.

\subsubsection{Cyclic symmetry}
\label{app:twisted-cyclic-bordism}

Take $X=B^2\Z_N$ with $N$ even and $\omega_2=\iota_2=[a]_2$. Since $\Sq^1\iota_2\ne0$ exactly when $N=2\pmod4$, the two fermionic layer orders are $2,2$ in that case and $2,1$ for $N=0\pmod4$. The outgoing $d^2$ on $H_4(X;\Z)=\Z_{2N}$ is zero since $(\Sq^2+\iota_2\cupp)\iota_2=0$. The targets of the outgoing differentials from $E^r_{4,0}$ vanish for $r\geqslant3$, and hence $E^\infty_{4,0}=\Z_{2N}$. Multiplying the three layer orders in Eq.~\eqref{eq:app-twisted-general-reduced-order} gives
\begin{equation}
 \left|\Omega_4^{\mathrm{twSpin}}(X)/\operatorname{im}i_4\right|
 =\begin{cases}
 8N\,,&N=2\pmod4\,,\\
 4N\,,&N=0\pmod4\,.
 \end{cases}
 \label{eq:app-twisted-cyclic-order}
\end{equation}

\paragraph{Complete geometric invariants.}
Recall from Eq.~\eqref{eq:31d-bordism-detecting-cycles} that the signature modulo sixteen and the Pontryagin square~\cite{KapustinThorngren2014DiscreteTheta} realize the pairs $(1,1)$ and $(0,8)$. These generate the subgroup of $\Z_{16}\times\Z_{2N}$ consisting of all pairs $(m,n)$ satisfying
\begin{equation}
 m=n\pmod{\gcd(8,2N)}\,.
 \label{eq:app-twisted-cyclic-congruence}
\end{equation}
Indeed, the two generators satisfy this relation. Conversely, if $(m,n)$ satisfies it, then $n-m$ is a multiple of eight modulo $2N$. Subtracting $m$ copies of $(1,1)$ therefore leaves a multiple of $(0,8)$. For each of the sixteen choices of $m$, there are $2N/\gcd(8,2N)$ choices of $n$. Thus, the subgroup has the full order in Eq.~\eqref{eq:app-twisted-cyclic-order}, which proves that the two invariants determine the reduced bordism class uniquely.

\paragraph{Response generators and relations.}
Let $S$ and $B$ denote the additive responses associated with the signature and the Pontryagin square,
\begin{equation}
 \begin{aligned}
 S(M)&=-\frac{\sigma(M)}{16}\pmod1\,,\\
 B(M,a)&=-\frac{\langle\mathfrak P(a),[M]\rangle}{2N}\pmod1\,,
 \end{aligned}
 \label{eq:app-twisted-geometric-response-generators}
\end{equation}
where the signs agree with the bosonic cochain convention and addition of responses corresponds to stacking. Although $S$ has no explicit dependence on $a$, it is evaluated on manifolds satisfying $w_2(TM)=[a]_2$. For $a=0$, $M$ is spin and $S=0\pmod1$.

Every $\RZ$-valued homomorphism on the subgroup in Eq.~\eqref{eq:app-twisted-cyclic-congruence} extends to $\Z_{16}\times\Z_{2N}$. The homomorphisms $(m,n)\mapsto-m/16$ and $(m,n)\mapsto-n/(2N)$ generate the Pontryagin dual of $\Z_{16}\times\Z_{2N}$, and hence their restrictions $S$ and $B$ generate the full response group. Evaluating on the pair $(1,1)$ gives $S=-1/16$ and $B=-1/(2N)$, and hence $S$ and $B$ have orders sixteen and $2N$, respectively.

Eq.~\eqref{eq:app-twisted-cyclic-congruence} gives the stacking relations
\begin{equation}
 2NB=0\,,\qquad
 \begin{cases}
 4S=(N/2)B\,,&N=2\pmod4\,,\\
 2S=(N/4)B\,,&N=0\pmod4\,.
 \end{cases}
 \label{eq:app-twisted-cyclic-stacking-relations}
\end{equation}
These relations allow every response to be written using $0,\ldots,2N-1$ copies of $B$ and either $0,\ldots,3$ or $0,1$ copies of $S$, respectively. The resulting upper bounds $8N$ and $4N$ equal the orders determined by the AHSS in Eq.~\eqref{eq:app-twisted-cyclic-order}. Hence, these relations give the full stacking group, with no further independent identifications.

For $N=2\pmod4$, the coefficients $4$ and $N/2$ are coprime, and an integer change of generators reduces the presentation to a single generator of order $8N$. Similarly, for $N=4\pmod8$, the coefficients $2$ and $N/4$ are coprime, giving $\Z_{4N}$. For $N=0\pmod8$, define $S'=S-(N/8)B$. The relations become $2S'=0$ and $2NB=0$, giving $\Z_{2N}\times\Z_2$. Thus, in this last case, subtracting a bosonic response from $S$ leaves an independent order-two response. This proves Eq.~\eqref{eq:31d-cyclic-classification}.

\subsubsection{\texorpdfstring{General stacking group}{General stacking group}}
\label{app:twisted-general-bordism}

We now return to $G=\Uone^r\times G_{\mathrm{fin}}$ with $\omega_2\ne0$. The twist is pulled back from $B^2G_{\mathrm{fin}}$, and the continuous factors contribute neither to $H_4(X;\Z)$ nor to $H^2(X;\Z_2)$. Together with the fermionic layers determined above, this implies that inclusion and projection between $B^2G_{\mathrm{fin}}$ and $X$ induce inverse isomorphisms on every surviving degree-four filtration piece, including the contribution from ordinary spin bordism. Comparing the filtrations therefore gives
\begin{equation}
 \mathcal F(G,\omega_2)\cong\mathcal F(G_{\mathrm{fin}},\omega_2)\,.
 \label{eq:app-twisted-compact-four-response}
\end{equation}
We first determine the bosonic subgroup. Since there are no higher differentials at $E^3_{4,0}$, we have
\begin{equation}
 E^\infty_{4,0}
 =\ker\!\left[d^2:H_4(X;\Z)\to H_2(X;\Z_2)\right]\,.
\end{equation}
Since multiplication by every positive integer is surjective on $\RZ$, every $\RZ$-valued homomorphism on this kernel extends to $H_4(X;\Z)$. Two extensions agree on the kernel precisely when their difference lies in the image of the dual of $d^2$. Acting on $x\in H^2(X;\Z_2)$, this dual map gives $\tfrac12(x^2+\omega_2x)$. Thus, we obtain $\mathcal F_{\mathrm{bos}}(G,\omega_2)$ by imposing the cochain trivialization in Eq.~\eqref{eq:31d-bosonic-quotient} on the quadratic responses in Eq.~\eqref{eq:31d-quadratic-cyclic-decomposition}.

Since $\omega_2\ne0$, the kernel of $\Sq^2+\omega_2\cupp$ on $H^2(X;\Z_2)$ is spanned by $\omega_2$. If $m$ is the number of even cyclic factors, then $H^2(X;\Z_2)$ has dimension $m$, and hence the image has dimension $m-1$. The coefficient map $1\mapsto1/2$ is injective on $H^4(X;\Z_2)$, since integral reduction onto $H_4(X;\Z_2)$ is surjective. Thus, the bosonic quotient imposes exactly $m-1$ independent order-two relations, which gives
\begin{equation}
 |\mathcal F_{\mathrm{bos}}(G,\omega_2)|
 =\frac{|H^4(X;\RZ)|}{2^{m-1}}\,.
 \label{eq:app-twisted-bosonic-order}
\end{equation}
We now consider the signature response $-\sigma/16$. Pulling back the stacking relation for $G=\Z_2$ with nonzero twist shows that this response has Majorana decoration $\omega_2$. Stacking two copies cancels the Majorana decoration and gives complex-fermion decoration $\Sq^1\omega_2$. If $\Sq^1\omega_2\ne0$, two copies remain intrinsically fermionic, while four copies are bosonic. If $\Sq^1\omega_2=0$, two copies are already bosonic. Thus, the signature response generates the quotient by the bosonic subgroup, which is $\Z_4$ in the former case and $\Z_2$ in the latter.

The stacking extension is determined by the relations established above for $\Z_2$ and $\Z_4$ symmetry. When $\Sq^1\omega_2\ne0$, pullback along $\omega_2:X\to B^2\Z_2$ gives
\begin{equation}
 4\left[-\frac{\sigma}{16}\right]
 =\left[-\frac{\mathfrak P(\omega_2)}4\right]
 \quad\text{in }\mathcal F_{\mathrm{bos}}\,.
 \label{eq:app-twisted-geometric-fourth-power}
\end{equation}
When $\Sq^1\omega_2=0$, the exact coefficient sequence $0\to\Z_2\to\Z_4\to\Z_2\to0$ supplies a lift $\lambda\in H^2(X;\Z_4)$ of $\omega_2$. Pullback of the $\Z_4$ relation then gives
\begin{equation}
 2\left[-\frac{\sigma}{16}\right]
 =\left[-\frac{\mathfrak P(\lambda)}8\right]
 \quad\text{in }\mathcal F_{\mathrm{bos}}\,.
 \label{eq:app-twisted-geometric-square}
\end{equation}
This class is independent of the choice of lift $\lambda$, since $-\mathfrak P(\lambda)/8$ agrees with $-\sigma/8$ on every twisted-spin cycle.

To verify that these relations determine the full stacking group, we combine the signature response with the bosonic subgroup. The relation expressing four or two copies of this response as a bosonic class leaves the bosonic subgroup unchanged. The resulting group therefore has order $4|\mathcal F_{\mathrm{bos}}|$ or $2|\mathcal F_{\mathrm{bos}}|$, respectively, in agreement with the AHSS. Since its generators realize every surviving layer, it maps onto the full response group, and equality of orders makes this map an isomorphism. Thus, the bordism calculation determines the general stacking extension, including all mixed quadratic responses, independently of the cochain construction in Appendix~\ref{app:cochain-twisted}. The two constructions give the same stacking group, although the chosen Majorana cochain root may differ from the signature response by a bosonic response. There is no additional free contribution from degree-five bordism, since the group in Eq.~\eqref{eq:app-twisted-general-degree-five-bordism} is finite.

\subsection{Bordism in other degrees}
\label{app:twisted-other-degrees}

In the remaining degrees through $D=5$, only the bosonic row can contribute to reduced bordism. We now determine the surviving subgroup in each degree and the corresponding responses.

\subsubsection{Degrees below four}
\label{app:twisted-lower-degree-responses}

In degrees zero and one, there are no entries with $p>0$ and hence no symmetry-dependent responses. In degree two, the bosonic entry is $H_2(X;\Z)=G_{\mathrm{fin}}$. Its only possible outgoing differential has target $H_0(X;\Z_2)=\Z_2$. This map is dual to $1\mapsto\omega_2$ and hence evaluates the twist on the background flux,
\begin{equation}
 d^2:G_{\mathrm{fin}}\longrightarrow\Z_2\,,
 \qquad a\longmapsto\omega_2(a)\,.
 \label{eq:app-twisted-degree-two-differential}
\end{equation}
Since there are no further differentials at this entry, $E^\infty_{2,0}=\ker\omega_2$. Removing the image of $i_2$ leaves
\begin{equation}
 \widetilde\Omega_2^{\mathrm{twSpin}}(X)
 =\frac{\Omega_2^{\mathrm{twSpin}}(X)}{\operatorname{im}i_2}
 \cong\ker(\omega_2:G_{\mathrm{fin}}\to\Z_2)\,.
 \label{eq:app-twisted-degree-two-quotient}
\end{equation}
As in the degree-four calculation, every $\RZ$-valued homomorphism on this kernel extends to $G_{\mathrm{fin}}$. Two extensions agree on the kernel precisely when they differ by a multiple of $\omega_2/2$. Thus, the surviving bosonic response group is
\begin{equation}
 \Hom(\ker\omega_2,\RZ)
 \cong\frac{\Hom(G_{\mathrm{fin}},\RZ)}{\langle\omega_2/2\rangle}\,.
 \label{eq:app-twisted-degree-two-responses}
\end{equation}

In degree three, the fermionic entry $E^2_{2,1}$ is removed by the exact sequence in Eq.~\eqref{eq:app-twisted-degree-three-sequence}. The remaining entry is $H_3(X;\Z)=\Z^r$. Each generator is realized by $S^3$ with the integral degree-three background of one continuous factor and trivial background for $G_{\mathrm{fin}}$. Since $S^3$ is spin, these are valid twisted-spin cycles for every $\omega_2$, which proves that all generators survive. There is no ordinary spin contribution since $\Omega_3^{\Spin}(\pt)=0$. Hence,
\begin{equation}
 \begin{aligned}
 \Omega_3^{\mathrm{twSpin}}(X)&\cong\Z^r\,,\\
 \Hom(\Omega_3^{\mathrm{twSpin}}(X),\RZ)&\cong(\RZ)^r\,.
 \end{aligned}
 \label{eq:app-twisted-degree-three-responses}
\end{equation}
Thus, the $2+1$D response is trivial for finite symmetry, while continuous factors contribute bosonic response parameters valued in $(\RZ)^r$. These degree-two and degree-three response groups agree with the cochain results in Appendix~\ref{app:free-integer-lower-dimensions} after setting the number of discrete $\Z$ factors to zero.

\subsubsection{Degree five}
\label{app:41d-bordism-details}

As we have seen in Appendix~\ref{app:twisted-low-degree-layers}, both fermionic entries in degree five vanish on the $E^3$ page. For finite symmetry, the exactness of Eq.~\eqref{eq:app-twisted-degree-five-sequence} is dual to the cochain identity in Eq.~\eqref{eq:app41d-quadratic-exactness}. It remains to show that $E^3_{5,0}$ survives to the $E^\infty$ page. This entry is the kernel of $d^2$ on $H_5(X;\Z)$ and is finite even when $r>0$, as follows from Eq.~\eqref{eq:app-nogo-compact-five-homology}.

The target of $d^3:E^3_{5,0}\to E^3_{2,2}$ vanishes for zero twist by Eq.~\eqref{eq:app-twisted-degree-two-kernel}. For nonzero twist, we showed in Appendix~\ref{app:twisted-degree-four-layers} that $E^3_{2,2}$ survives unchanged. Thus, $d^3$ vanishes in both cases. The target of $d^4$ is zero since $\Omega_3^{\Spin}(\pt)=0$. The target of $d^5$ is $E^5_{0,4}=\Z$ since $i_4$ is injective by the signature argument. As the source is finite, $d^5$ also vanishes. There are no later outgoing differentials and no incoming differentials to the bosonic row.

Since $\Omega_5^{\Spin}(\pt)=0$, the absolute and reduced degree-five groups coincide. Consequently,
\begin{equation}
 \begin{aligned}
 \Omega_5^{\mathrm{twSpin}}(X)
 &\cong\widetilde\Omega_5^{\mathrm{twSpin}}(X)\\
 &\cong\ker\!\left[d^2:H_5(X;\Z)\to H_3(X;\Z_2)\right]\,.
 \end{aligned}
 \label{eq:app-twisted-general-degree-five-bordism}
\end{equation}
As in Appendix~\ref{app:nogo-bosonic}, every response on this subgroup extends to a class $u\in H^5(X;\RZ)$. Two classes agree on the kernel precisely when their difference lies in the image of the dual of $d^2$. Thus, we have the equivalence
\begin{equation}
 u\sim u+\tfrac12(\Sq^2c+\omega_2\cupp c)\,,\quad c\in H^3(X;\Ztwo)\,.
\label{eq:app41d-bordism-answer}
\end{equation}
When $r=0$, this equivalence reproduces the cochain trivialization in Eq.~\eqref{eq:41d-oneform-bosonic-quotient}.

To see how the twist affects the continuous factors, we write a five-cycle in the decomposition of Eq.~\eqref{eq:app-nogo-compact-five-homology} as $(z,w,g)$, where $z\in H_5(B^2G_{\mathrm{fin}};\Z)$, $w\in(\Z_2)^r$, and $g=(g_1,\ldots,g_r)\in G_{\mathrm{fin}}^r$ describes the mixed cycles. With $H_3(X;\Z_2)=H_3(B^2G_{\mathrm{fin}};\Z_2)\oplus(\Z_2)^r$, the differential takes the form
\begin{equation}
d^2(z,w,g)=\bigl(d^2z,\ w+\omega_2(g)\bigr)\,,
\label{eq:app-twisted-compact-five-differential}
\end{equation}
where $d^2z$ is computed on $B^2G_{\mathrm{fin}}$ with the restricted twist and $\omega_2$ acts on each component of $g$. Indeed, the finite-factor classes and their images under $\Sq^2+\omega_2\cupp$ come entirely from $B^2G_{\mathrm{fin}}$. For each continuous factor, $\Sq^2\iota_{3,\alpha}$ detects its own five-cycle, while $\omega_2\cupp\iota_{3,\alpha}$ evaluates to $\omega_2(g_\alpha)$ on the mixed cycles.

A cycle lies in the kernel precisely when $d^2z=0$ and $w=\omega_2(g)$, with $g$ arbitrary. Consequently,
\begin{equation}
\begin{aligned}
\Omega_5^{\mathrm{twSpin}}(B^2G)
&\cong\Omega_5^{\mathrm{twSpin}}(B^2G_{\mathrm{fin}})\oplus G_{\mathrm{fin}}^r\,.
\end{aligned}
\label{eq:app-twisted-compact-five-group}
\end{equation}
Thus, the $\Uone$ factors leave the degree-four answer unchanged but add mixed bosonic responses in degree five.

For $G_{\mathrm{fin}}=\prod_{i=1}^s\Z_{N_i}$, the relations in Eq.~\eqref{eq:app41d-bosonic-relations}, derived in Appendix~\ref{subsec:41d-oneform-bosonic}, give the finite-symmetry response group in Eq.~\eqref{eq:41d-oneform-stacking-group}. Taking its Pontryagin dual and including the mixed contribution in Eq.~\eqref{eq:app-twisted-compact-five-group} gives
\begin{equation}
\begin{aligned}
\Omega_5^{\mathrm{twSpin}}(B^2G)
\cong{}&G_{\mathrm{fin}}^r\oplus\bigoplus_{i<j}\Z_{\gcd(N_i,N_j)}\\
&\oplus
\begin{cases}
\Z_2\,,&\Sq^1\omega_2\ne0\,,\\
0\,,&\Sq^1\omega_2=0\,.
\end{cases}
\end{aligned}
\label{eq:app-twisted-compact-five-invariant-factors}
\end{equation}
The response group is the Pontryagin dual and has the same decomposition into cyclic groups. The mixed cycles $g$ are detected by the responses coupling the finite and continuous factors in Eq.~\eqref{eq:app-free-phase-representatives}. Each such response has order $N_i$ for the corresponding cyclic factor $\Z_{N_i}$. Since $w=\omega_2(g)$ on the kernel of $d^2$, the continuous factors give no further independent response in degree five. Indeed, taking $c=\iota_{3,\alpha}$ in Eq.~\eqref{eq:app41d-bordism-answer} identifies $\tfrac12\Sq^2\iota_{3,\alpha}$ with the mixed response $\tfrac12\omega_2\cupp\iota_{3,\alpha}$.

Finally, the Anderson-dual classification in $4+1$D also includes integer invariants from degree-six bordism~\cite{FreedHopkins2021}. Here $E^2_{2,4}=H_2(X;\Z)=G_{\mathrm{fin}}$ is finite, as are all other entries with $q>0$ in total degree six. Since all differentials leaving the bosonic row have finite targets, the free rank is that of $H_6(X;\Z)$. As in Appendix~\ref{app:free-integer-cochains}, we denote the integral degree-three characteristic class of the $\alpha$th continuous factor by $a_{3,\alpha}$. By the K\"unneth theorem, the products $a_{3,\alpha}\cupp a_{3,\beta}$ with $\alpha<\beta$ detect the free part. Each product integrates to one on $S^3\times S^3$ with the corresponding unit backgrounds on the two spheres and all other backgrounds trivial. These integer invariants require only an orientation and are therefore bosonic. They occur only for $r\geqslant2$.

\section{Ordinary $\Z_2$ 1-Form Spin Bordism through Degree Nine}
\label{app:ordinary-bordism}

This appendix extends the ordinary $\Ztwo$ 1-form symmetry calculation beyond the no-go range to determine when a fermionic decoration layer first survives. We compute the reduced spin bordism through degree nine and identify the first such layer in $8+1$D. We set $X=K(\Ztwo,2)$ and use the homological AHSS
\begin{equation}
E^2_{p,q}
=
H_p\bigl(X;\Omega_q^{\Spin}(\pt)\bigr)
\Longrightarrow
\Omega_{p+q}^{\Spin}(X)\,.
\label{eq:app-ordinary-ahss}
\end{equation}

The mod-2 cohomology algebra is
\begin{equation}
H^\bullet(X;\Ztwo)=\Ztwo[\iota_2,\iota_3,\iota_5,\iota_9,\ldots]\,,
\label{eq:app-ordinary-cohomology}
\end{equation}
where $\iota_2$ is the degree-two generator, $\iota_3=\Sq^1\iota_2$, $\iota_5=\Sq^2\iota_3$, and $\iota_9=\Sq^4\iota_5$. The integral homology groups needed below are~\cite{Clement2002}
\begin{equation}
\begin{array}{c|cccccccc}
p&2&3&4&5&6&7&8&9\\ \hline
H_p(X;\Z)
&\Ztwo&0&\Z_4&\Ztwo&\Ztwo&\Ztwo&\Z_8\oplus\Ztwo&\Ztwo^2
\end{array}\,.
\label{eq:app-ordinary-integral-input}
\end{equation}
We also use $H_{10}(X;\Z)\cong\Ztwo^2$ when evaluating the incoming $d^2$ to $E^2_{8,1}$. The Steenrod squares used below are
\begin{align}
\Sq^2(\iota_2^2)&=\iota_3^2\,,\qquad
\Sq^2(\iota_2\iota_3)=\iota_2^2\iota_3+\iota_2\iota_5\,,\nonumber\\
\Sq^2(\iota_2^3)&=\iota_2^4+\iota_2\iota_3^2\,,\qquad
\Sq^2(\iota_3^2)=0\,,\quad\Sq^2(\iota_2^4)=0\,,\nonumber\\
\Sq^2(\iota_3\iota_5)&=\iota_5^2\,,\qquad
\Sq^2(\iota_2\iota_3^2)=\iota_2^2\iota_3^2\,,\nonumber\\
\Sq^2(\iota_2^2\iota_3)&=\Sq^2(\iota_2\iota_5)=\iota_3^3+\iota_2^2\iota_5\,.\label{eq:app-ordinary-squares}
\end{align}
Again, the $d^2$ differential is dual to $\Sq^2$ on the mod-$2$ rows, while on the integral $q=0$ row it is dual to $\Sq^2$ after mod-$2$ reduction of the source class. As established in Eq.~\eqref{eq:nogo-vanishing}, no independent fermionic decoration layer survives through degree five. We now examine degrees six through nine to determine when such a layer first survives.

\subsection{Higher AHSS differentials}
After taking $d^2$-homology, the remaining symmetry-dependent positive-$q$ terms in total degrees six through nine are
\begin{align}
\label{eq:app-ordinary-positive-E3}
p+q=6:&\quad E^3_{2,4}\cong\Ztwo\,,\\
p+q=7:&\quad E^3_{5,2}\cong\Ztwo\,,\nonumber\\
p+q=8:&\quad E^3_{6,2}\cong\Ztwo\,,\quad E^3_{4,4}\cong\Z_4\,,\nonumber\\
p+q=9:&\quad E^3_{8,1}\cong\Ztwo^2\,,\quad E^3_{7,2}\cong\Ztwo\,,\quad E^3_{5,4}\cong\Ztwo\,.\nonumber
\end{align}
By Eq.~\eqref{eq:app-ordinary-squares}, the two degree-seven generators have the same $\Sq^2$ image. It pairs nontrivially with an integral nine-cycle by Lemma~\ref{lem:cohomology-integral-detection} since its $\Sq^1$ is $\iota_2^2\iota_3^2\ne0$. Thus, the incoming $d^2$ maps to $E^2_{7,1}$ and $E^2_{7,2}$ both have rank one. The outgoing $d^2$ maps have ranks one and zero, respectively, and hence $E^3_{7,1}=0$ and $E^3_{7,2}\cong\Ztwo$.

On the bosonic row, the same $d^2$ calculation gives $E^3_{6,0}=\Ztwo$, $E^3_{7,0}=0$, and $E^3_{9,0}=\Ztwo$. Since $\Sq^2(\iota_3^2)=0$, the image of $d^2$ on $H_8(X;\Z)\cong\Z_8\oplus\Ztwo$ has order at most two by Eq.~\eqref{eq:app-ordinary-squares}. Thus, its kernel $E^3_{8,0}$ has order at least eight.

To resolve the remaining entries, we use the comparison with connective real K-theory. Let $ko$ denote its spectrum and $ko_n(X)$ its homology groups. For this space, the comparison with spin bordism gives~\cite{HebestreitJoachim2020}
\begin{equation}
 \widetilde\Omega_n^{\Spin}(X)\cong\widetilde{ko}_n(X)\,,
 \qquad n\leqslant9\,.
 \label{eq:app-ordinary-ko-comparison}
\end{equation}
In degrees six, seven, eight, and nine, the reduced groups are $\Ztwo$, $0$, $\Z_8$, and $\Ztwo$, respectively~\cite{DavisKZ22}. It remains to identify the AHSS filtration pieces that give these groups. Comparing these group orders with the remaining AHSS entries determines the following $d^3$ maps.
\begin{equation}
\begin{aligned}
d^3:E^3_{5,2}&\xrightarrow{\ \cong\ }E^3_{2,4}\,,\\
d^3:E^3_{7,2}&\longrightarrow E^3_{4,4}\,,\\
d^3:E^3_{9,0}&\xrightarrow{\ \cong\ }E^3_{6,2}\,.
\end{aligned}
\label{eq:app-ordinary-higher-differentials}
\end{equation}
The bosonic term $E^3_{6,0}=\Ztwo$ has no nonzero higher targets and already accounts for the degree-six group. The entry $E^3_{2,4}$ must therefore be removed by the incoming $d^3$ from $E^3_{5,2}$, which is an isomorphism. Since $(d^3)^2=0$, the preceding map from $E^3_{8,0}$ to $E^3_{5,2}$ vanishes. There are no later nonzero targets. Since $E^\infty_{8,0}$ is a quotient of $\widetilde\Omega_8^{\Spin}(X)\cong\Z_8$ and has order at least eight, we have $E^3_{8,0}=E^\infty_{8,0}\cong\Z_8$.

The other degree-eight entries must consequently disappear. The entry $E^3_{6,2}$ can only be removed by the incoming $d^3$ from $E^3_{9,0}$. The incoming $d^3$ from $E^3_{7,2}$ to $E^3_{4,4}$ must have image $2\Z_4$. Otherwise, the subsequent $d^4$, whose source has exponent two, could not remove the full $\Z_4$ target. The only other possible incoming map is a $d^5$ from $E^5_{9,0}$, but that source is already zero. Thus, $E^4_{4,4}=\Ztwo$.

\subsection{The complex-fermion survivor in degree nine}
We now complete the degree-nine calculation by determining the $d^4$ map on $E^4_{8,1}$. To describe its source explicitly, let $h_{2222},h_{35},h_{233}$ be the homology basis dual, respectively, to
\begin{equation}
\iota_2^4\,,\qquad \iota_3\iota_5\,,\qquad \iota_2\iota_3^2\,,
\label{eq:app-ordinary-degree-eight-bases}
\end{equation}
in $H^8(X;\Ztwo)$. By Eq.~\eqref{eq:app-ordinary-squares}, a class in $H_8(X;\Ztwo)$ lies in the kernel of the outgoing $d^2$ precisely when it pairs trivially with $\Sq^2(\iota_2^3)=\iota_2^4+\iota_2\iota_3^2$. For the incoming $d^2$ from $H_{10}(X;\Z)$, we use Eq.~\eqref{eq:app-nogo-pairing} and pair the $\Sq^2$ images of the three basis elements with reductions of integral cycles. The first image vanishes. The other two are $\iota_5^2=\Sq^1\iota_9$ and $\iota_2^2\iota_3^2=\Sq^1(\iota_2^3\iota_3)$. Both lift to integral classes since $\Sq^1$ is the mod-two reduction of the integral Bockstein. These lifts pair trivially with $H_{10}(X;\Z)$ since this group is torsion. Thus, the incoming $d^2$ vanishes. There is no nonzero $d^3$ entering or leaving $E^3_{8,1}$, and hence
\begin{equation}
E^4_{8,1}=E^3_{8,1}
=
\Ztwo\langle h_{35},h_{2222}+h_{233}\rangle
\cong\Ztwo^2\,.
\label{eq:app-ordinary-E4-81}
\end{equation}

The only remaining differential that can remove $E^4_{4,4}\cong\Ztwo$ is $d^4:E^4_{8,1}\to E^4_{4,4}$, which must therefore be surjective. Its kernel survives since there are no later incoming differentials and the remaining targets lie in the zero rows $q=5,6,7$ or in the $p=0$ column, which receives no nonzero differentials. Since $\widetilde\Omega_9^{\Spin}(X)\cong\Ztwo$ by Eq.~\eqref{eq:app-ordinary-ko-comparison}, this kernel gives the entire degree-nine group.

To identify the surviving linear combination, we multiply a generator of $\widetilde\Omega_8^{\Spin}(X)$ by the nonbounding spin circle, which generates $\Omega_1^{\Spin}(\pt)=\Ztwo$. On the $E^2$ page, this product induces mod-two reduction from the $q=0$ row to the $q=1$ row.

The degree-eight generator maps to an order-eight class in $H_8(X;\Z)$, and hence its mod-two reduction is nonzero. This reduction pairs trivially with
\begin{equation}
 \Sq^1(\iota_2\iota_5)
   =\iota_3\iota_5+\iota_2\iota_3^2\,,
\end{equation}
and the $d^2$ cycle condition also requires it to pair trivially with $\Sq^2(\iota_2^3)=\iota_2^4+\iota_2\iota_3^2$. Consequently, this reduction is $h_{2222}+h_{233}+h_{35}$. This class survives since multiplication by the spin circle commutes with the differentials and the incoming image is zero.

It follows that $d^4$ takes both $h_{35}$ and $h_{2222}+h_{233}$ to the nonzero element of $E^4_{4,4}$. Pairing with $\iota_2^2$, which detects this element, we can write the differential for $z\in E^4_{8,1}$ as
\begin{equation}
 \left\langle\iota_2^2,d^4z\right\rangle
 =\left\langle\iota_2^4+\iota_3\iota_5,z\right\rangle\,.
 \label{eq:app-ordinary-d4-pairing}
\end{equation}
Thus, the surviving filtration piece is
\begin{equation}
 E^\infty_{8,1}=E^5_{8,1}=\Ker d^4
 =\Ztwo\langle h_{2222}+h_{233}+h_{35}\rangle\,.
 \label{eq:app-ordinary-infty-81}
\end{equation}

Combining these results with the calculation through degree five in Appendix~\ref{app:nogo-bosonic}, we obtain
\begin{equation}
\begin{array}{c|cccccccccc}
d&0&1&2&3&4&5&6&7&8&9\\ \hline
\widetilde\Omega_d^{\Spin}(X)
&0&0&\Ztwo&0&\Ztwo&0&\Ztwo&0&\Z_8&\Ztwo
\end{array}\,.
\label{eq:app-ordinary-reduced-table}
\end{equation}
Through degree eight, all nonzero reduced bordism groups come from the bosonic row. In degree nine, the entire group comes from $E^\infty_{8,1}$ in Eq.~\eqref{eq:app-ordinary-infty-81}. After forgetting the spin structure, we can fill the circle by a disk since the background is pulled back from the eight-manifold. Thus, every oriented bosonic response is trivial on this generator. The first intrinsically fermionic layer for untwisted $\Ztwo$ 1-form symmetry is the complex-fermion layer in $8+1$D.

The degree-eight result also illustrates the restriction of a continuous 1-form anomaly to a finite subgroup~\cite{Jia:2026jhj}. Under $\Z_2\hookrightarrow\Uone$, the mod-two reduction $u$ of the universal integral degree-three class on $B^2\Uone$ pulls back to $\iota_3=\Sq^1\iota_2$. The $7+1$D response $\tfrac12u\cupp\Sq^2u$ therefore restricts to $\tfrac12\iota_3\cupp\iota_5$. Its evaluation on the degree-eight generator found above is $1/2$ modulo one, and hence it gives the nontrivial order-two element of the bosonic $\Z_8$ response group.

\bibliography{references}

\end{document}